\documentclass[11pt]{article}
\usepackage{lmodern}
\usepackage[a4paper,margin=1in]{geometry}
\usepackage{amsmath,amssymb,amsfonts}
\usepackage{booktabs}
\usepackage{graphicx}
\usepackage{subfig}
\usepackage[hypertexnames=false]{hyperref}
\usepackage{xurl}
\usepackage{enumitem}
\usepackage{float}
\usepackage{titletoc}
\usepackage[section]{placeins}

\usepackage[authordate,backend=biber]{biblatex-chicago}
\usepackage[backend=biber]{biblatex}

\author{Amir ABDUL REDA\thanks{African Institute for Research in Economics \& Social Sciences (AIRESS), Faculté de Gouvernance, Sciences Economiques et Sociales (FGSES), University Mohammed VI Polytechnic, Rabat, Morocco. An earlier version of this paper was presented at the 2022 PolMeth Europe Conference. We would like to thank Maha Fahli, Michel Agossou, Manikou Anoun-Somda and Yusuf Assarssah for their work as RAs at various stages of this project. We are also indebted to David S. Meyer, Kristin Michelitch, Amine Aboussalah, Christopher Cochrane, Emmanuel Selorm Tsyawo, Kangwook Han, and Sebastian Thieme for their feedback and advice on specific modeling aspects of the paper. All remaining errors are unintentional. Word count: 13844}\and
Mohamed EL GUIDE \thanks{African Institute for Research in Economics \& Social Sciences (AIRESS), Faculté de Gouvernance, Sciences Economiques et Sociales (FGSES), University Mohammed VI Polytechnic, Rabat, Morocco.}}

\title{\textbf{Finding Lorelei? A Tensor-Spectral Approach to Protest Cycles}}
\date{\today}

\begin{document}
\maketitle

\begin{abstract}
Do protest cycles exist, and if so, what do they reveal about contentious politics? In this paper, we introduce a new method for identifying protest cycles and show its value by using it to address key debates in the study of protests. Based on a tensor spectral approach, it improves on past methods by allowing the identification of cyclical structures across multi-country panels and irregular, time-varying dynamics. We apply it on weekly protest data for all African countries from 1997 to 2023 using the ACLED dataset. We find no sustained cyclical structure before the late 2000s, but detect annual (52-week) and, more prominently, biannual (104-week) cycles emerging around 2008 and receding around 2020--episodic waves consistent with regionally interconnected mobilization after the global financial crisis. The method also locates individual protests within their cycles. We show that protest contagion within cycles are carried by a few large cities, and driven mainly by aggregate protests rather than issue-specific movement families. Also, participation follows an inverted-U across the timeline of a cycle, whereas repression tracks accumulated protest activity rather than cycle position.   

%We introduce a tensor-spectral approach that identifies cyclical structure across multi-country panels while allowing for irregular, time-varying dynamics, and apply it to weekly protest data for all African countries from 1997 to 2023 (ACLED). We find no sustained cyclical structure before the late 2000s, but detect annual (52-week) and, more prominently, biannual (104-week) cycles emerging around 2008 and receding around 2020--episodic waves consistent with regionally interconnected mobilization after the global financial crisis. Because the method locates each protest within its cycle, it also enables theory testing. The cycles are concentrated in North Africa, carried by a few large cities, and driven mainly by aggregate protest rather than issue-specific movement families. Participation follows an inverted-U across the cycle, whereas repression tracks accumulated protest activity rather than cycle position. The cycles we detect are thus cycles of mobilization.
\end{abstract}

\newpage

\section{Introduction} 

Do protest cycles exist, and if so, what do they look like? How do different phases of these cycles shape the behavior of governments and protesters? 

The idea that collective action unfolds in waves is not new. Early work described clustering in social movements under various labels until Charles Tilly formalized the concept of “cycles of protestation” \autocite{lee_collective_1951, klapp_currents_1972, mccarthy_resource_1977}. Subsequent empirical studies—especially in Western Europe—have largely confirmed the intuition that protest activity tends to cluster in time \autocite{della_porta_unwanted_1986, shorter_strikes_1974, tarrow_struggling_1983, tilly_mobilization_1978, tilly_rebellious_1975, della_porta_clandestine_2013, staggenborg_social_1998}.

Despite this longstanding, early interest, political scientists still lack the tools necessary to generate theories about protest cycles and test them in an empirical way. Two obstacles are central. First, if protest cycles exist, they are unlikely to follow regular, repeating patterns, which limits the usefulness of conventional time-series methods that rely on periodicity. Second, protest cycles are often conceptualized as cross-national or cross-regional phenomena—such as the Arab Spring or the Occupy movement—while many available methods are designed for single time series rather than interconnected systems \autocite{ghaziani_cycles_2016, della_porta_competitive_2014}. As a result, even recent methodological advances, such as wavelet analysis, remain constrained in their ability to capture shared, irregular dynamics across countries \autocite{aguiar-conraria_cycles_2012}.

The concept of protest cycles  remains ubiquitous despite existing methodological limitations. They are typically understood as phases of heightened contention during which collective action diffuses across groups and locations through dense interaction between challengers and authorities \autocite{tarrow_cycles_1998}. A large literature has elaborated on this idea—explaining why cycles emerge, describing their features, or incorporating them into broader theories of mobilization \autocite{mueller_master_1992, staggenborg_social_1998, liu_digital_2016, milkman_new_2017, estanque_new_2013, della_porta_competitive_2014, mcdonnell_dynamic_2015, reuter_legislatures_2015, tertytchnaya_electoral_2020, jung_disentangling_2010, chang_structure_2021}. However, relatively few studies engage directly with how to measure and model cycles themselves, and those that do offer limited advances in identifying cyclical structure in protest data \autocite{taylor_social_1989, oliver_diffusion_1998, jung_disentangling_2010, chang_structure_2021}. As a result, an important gap remains: scholars recognize that the stage of a protest cycle matters, but lack systematic tools to operationalize it.

By contrast, research on electoral cycles has progressed more rapidly. Because elections occur at known intervals, scholars can clearly define positions within the cycle and study their effects on outcomes such as voter attitudes, government spending, or policy activity \autocite{michelitch_electoral_2018, han_political_2021, konig_agenda_2022}. Protest cycles lack this structure. Protest activity is irregular, often contingent on strategic interaction between protesters and the state, and rarely has clearly defined start or end points. This makes it difficult to identify cycles using existing computational approaches.

%In practice, many studies rely on manual classification. For example, \textcite{jung_disentangling_2010} identifies protest cycles using hand-coded start and end dates based on prior datasets \autocite{kriesi_new_1995}. This approach is inherently subjective, difficult to replicate, and costly to scale. Given the increasing availability of high-frequency protest event dataset and advances in computational methods, this reliance on manual coding represents a growing constraint on both theory development and empirical testing.

Our paper addresses these gaps. We motivate the issue both theoretically and empirically in the second section, and introduce the data we use for the rest of the paper in the third section. In the fourth section, we move to introduce the method around which this paper revolves: it rests on a tensor-spectral framework that recovers temporal structure shared across units while allowing for irregular, time-varying dynamics\footnote{We organize protest data as a country--feature--time tensor, estimate spectral energy across candidate periods, and apply rolling-window analysis with permutation-based thresholds to identify when cyclical components become statistically detectable. In doing so, we turn the stage of the cycle--long invoked but rarely measured--into an estimable quantity.}. 

In sections five and six, we demonstrate the empirical value of the method. In the fifth section, we do so by focusing on \emph{ theory building} by characterizing protest cycles across a region, using weekly ACLED protest event data for all African countries from 1997 to 2023. We find no sustained cyclical structure before 2008, but annual and, more prominently, biannual cycles emerge around 2008 and dissipate around 2020. This timing coincides with the global financial crisis and its attendant hardship (rising unemployment, food prices, and inequality) and with the spread of social media as a mobilizing tool. Because the cycles appear only under acute economic and political stress, they are best read not as mechanical rhythms but as the temporal signature of protest waves triggered and sustained by shared shocks.

In the sixth section, we show the value of our method by focusing on \emph{theory testing}. Because our measures locate any protest within its cycle--something debates in the field have long lacked--we can bring systematic evidence to two longstanding questions. The first is protest contagion and what drives them \autocite{gonzalez-rostani_are_2026}. Decomposing the regional ensembles, we find that cycles are concentrated in North Africa, carried by a few large cities, and driven mainly by aggregate protest rather than issue-specific movement families. In fact, we find only partial support for the view that cycles are organized by "movement families" sharing ideologies and demands \autocite{della_porta_protest_2013, mcadam_initiator_1995, mueller_master_1992}. Cycles are driven mainly by aggregate protest activity, although specific issues matter in some countries. The second question is how a protest's position within a cycle, along with the activity accumulated before it, shapes participation and repression--two outcomes central to the study of contention \autocite{brockett_protest-cycle_1993, steinert-threlkeld_how_2021, steinert-threlkeld_how_2022, ives_rallies_2020, lewis_repression_2025}. Focusing on Egypt, Morocco, and Tunisia, where detected episodes are strongest, we find that participation follows an inverted-U across the cycle. This pattern holds at both horizons and survives economic and institutional controls. Fatalities and repression, by contrast, are episodic and track the buildup of protest activity rather than cycle position. The cycles we detect are thus best understood as cycles of mobilization rather than of escalation or repression

\section{Background: Cycles and Politics}
\subsection{Literature Review and Motivation}
Political scientists have long been interested in cyclical dynamics, from patterns in conflict onset to fluctuations in electoral behavior \autocite{goldstein_long_1988, beck_illusion_1991, norpoth_is_1995, shi_political_2006, lebo_pm_2007, merrill_cycles_2008, merrill_british_2011, pierskalla_unpaved_2018, michelitch_electoral_2018, han_political_2021}. Early efforts to study political cycles were constrained by limited data and methodological tools, which raised doubts about whether time-series models could reliably detect cyclical structure in political phenomena \autocite{weakliem_time_2010, aguiar-conraria_cycles_2012, goldstein_long_1988, beck_illusion_1991}. Although subsequent work introduced more flexible approaches, these methods have seen limited adoption in applied political science.

Interest in cycles has recently re-emerged, particularly in the study of electoral dynamics. Because elections occur at known intervals, scholars can construct simple yet powerful measures of position within the cycle, enabling new insights into outcomes such as voter behavior, public spending, and policy activity \autocite{kohno_study_1990, shi_political_2006, vergne_democracy_2009, saez_political_2010, pierskalla_unpaved_2018, michelitch_electoral_2018, han_political_2021}. This progress underscores a broader point: advances in theory often follow from tractable ways of measuring temporal structure.

By contrast, the study of protest cycles remains methodologically underdeveloped despite a rich theoretical literature. A small number of recent contributions have begun to address this gap, but important limitations remain. For example, \textcite{jung_disentangling_2010} develops a compelling account of inter-cycle dynamics, yet operationalizes cycles using a coarse binary distinction between phases of ascendance and decline. This approach captures broad shifts in mobilization but cannot represent more nuanced temporal variation within cycles. Moreover, its empirical scope—focused on new social movements in a small set of advanced democracies—limits external validity. Similarly, \cite{chang_structure_2021}  propose a network-based perspective that illuminates how information and tactics diffuse across protest events. However, their framework largely abstracts away from cyclical structure, effectively redefining “cycles” as patterns of diffusion rather than temporal clustering.

More broadly, existing approaches tend to rely on crude proxies for cyclicality or to sidestep the problem altogether. Critiques of event-count measures—for instance, the claim that they treat protests as independent observations—overstate the issue, as commonly used models such as the negative binomial explicitly allow for temporal dependence and overdispersion \autocite{jung_disentangling_2010, steinert-threlkeld_longitudinal_2017}. The deeper problem is not the use of event data per se, but the lack of tools to extract meaningful temporal structure from it. This limits our ability to develop and test theories about how protest dynamics evolve within and across cycles.

Identifying such structure is substantively important. If protest activity exhibits recurring temporal components—whether annual or multi-year—these patterns may reflect underlying political, economic, or social rhythms, including institutional calendars, economic fluctuations, diffusion across countries, or cycles of mobilization and demobilization. Existing work suggests that different stages of contention may be associated with distinct outcomes, such as the escalation of violence or the adoption of new tactics \autocite{della_porta_competitive_2014, swart_league_1995, ghaziani_cycles_2016, jacobsson_after_2015}. Yet much of this evidence remains rooted in case studies, making it difficult to generalize across contexts \autocite{staggenborg_social_1998}.

The difficulty in studying protest cycles scientifically is partly methodological once more. Protest event data differ in fundamental ways from the macroeconomic time series for which classical cycle-detection tools were designed--such as Fourier Analysis and ARMA models. They are sparse, highly clustered, and heterogeneous across countries, and the dominant temporal scales of protest activity may shift over time rather than remain constant. These features make it challenging to identify cycles using standard approaches, but also highlight the value of methods tailored to the structure of protest data. To be precise, the main issue lies in the fact that Fourier analysis provides a global frequency decomposition, but it loses time localization. For their part, ARMA models provide a benchmark for persistence, but they are not designed to recover time-varying periodic structure in sparse event panels. 

Some have tried to address the issues of classical cycle detection tools by applying another method to political data: the Wavelet Analysis. Aguiar-Conraria,  \textcite{aguiar-conraria_cycles_2012}, argue that Wavelet analysis is particularly useful because cycles in political data should not be analyzed using tools that impose constant periodicity over the full sample. Their core insight is that standard Fourier-based spectral methods and ARMA-type models are ill-suited to settings where cycles are transient, irregular, or subject to structural breaks. Wavelet analysis addresses this limitation by allowing researchers to ask not only \emph{whether} a cycle exists, but also \emph{when} it exists. This shift is particularly valuable for protest activity, which is likely to unfold in historically specific waves rather than fixed, repeating oscillations. Wavelet analysis therefore provides an important foundation for the study of protest cycles. By relaxing the assumption of regular periodicity, it enables the detection of time-varying cyclical components within individual country time series. This is a significant advance over earlier approaches, which often relied—implicitly or explicitly—on the assumption of stable temporal patterns. 

However, wavelet methods are primarily designed for single time series and do not naturally extend to settings where cycles may be shared across multiple units, especially when those units exhibit substantial sparsity, as protest data often do. This limitation is consequential in the study of protest. A large body of work suggests that protest activity can diffuse across countries through processes of contagion, imitation, or shared exposure to shocks \autocite{gonzalez-rostani_are_2026, weyland_why_2019, fyfe_causal_2024}. Prominent examples include the Arab Spring, the Occupy movement, and more recent waves of protest linked to the COVID-19 pandemic. In such contexts, the relevant object of interest is not only whether a cycle exists within a given country, but whether temporal patterns are synchronized or partially shared across countries.

Standard approaches struggle to capture this structure. Estimating cycles separately for each country is often unstable because protest data are sparse and dominated by zeros. At the same time, aggregating across countries can obscure meaningful heterogeneity: a strong signal in a few high-activity countries may dominate the aggregate, while weaker but widespread patterns may go undetected. This creates a gap between the time-localized logic of wavelet analysis and the empirical structure of multi-country protest data.

\section{Tensorization and Data}
\label{sec:data_tensorization}

\subsection{A Way Forward: The Tensor Spectral Approach}

To address the methodological gap, we propose a tensor-spectral approach. Tensor methods, developed in multilinear algebra and signal processing, are designed for data with multiple dimensions and are now widely used in fields such as computer vision, neuroscience, and network analysis \autocite{kolda_tensor_2009, kilmer_factorization_2011, lu_tensor_2020}. Their appeal in this context is straightforward: protest data vary simultaneously across countries, event features, and time. Treating the data as a single time series discards this structure, while analyzing each country in isolation fails to leverage shared information.

We therefore represent the data as a country–feature–time tensor and apply the t-product/t-SVD framework to extract periodic components that are shared across countries. After transforming the tensor along the time dimension, each frequency corresponds to a country-by-feature matrix. Singular values summarize how much cross-country structure is concentrated at a given period, while singular vectors identify which countries contribute most strongly to that component. To retain time localization, we implement this procedure in rolling windows, and we use period-specific permutation thresholds to determine when particular frequencies—such as annual or multi-year cycles—are statistically detectable.

In this sense, our approach extends rather than replaces the wavelet perspective. Like wavelet analysis, it emphasizes time-varying cycles; unlike wavelet analysis, it explicitly models cross-sectional structure. This allows us to study not only when cycles occur, but also how they are distributed across countries.

\FloatBarrier
\subsection{Protest-event data and weekly aggregation}
\label{subsec:data}

The first step in our method is to turn sparse protest-event records into the object analyzed in the paper. The goal is not only to build a weekly panel, but also to preserve the fact that protest activity varies simultaneously across countries, across outcome features, and across time. This is the key empirical motivation for using a tensor representation rather than a single aggregate time series or a collection of unrelated country-level series.

We use the Africa sample of the Armed Conflict Location \& Event Data Project \autocite{raleigh_introducing_2010}. ACLED records geo-coded and dated events of political violence and protest. For the purpose of detecting medium-run protest cycles, we aggregate event-level observations to the country--week level. The resulting panel covers 57 African countries and 1,409 ISO weeks, from 1996-12-30 to 2023-12-25. Africa is a useful empirical setting because ACLED provides its lengthiest, fullest temporal coverage for this region in particular. Also, protest activity is sufficiently frequent to study temporal structure, and the region contains meaningful cross-national and regional variation.

Let $Y_{c,d}$ denote the number of protest events in country $c$ on day $d$, and let $F_{c,d}$ denote associated fatalities. We aggregate daily events to ISO weeks according to
\[
Y_{c,t}=\sum_{d\in t}Y_{c,d}, \qquad F_{c,t}=\sum_{d\in t}F_{c,d},
\]
where $t$ indexes weeks. The baseline outcome is the transformed protest count $\log(1+Y_{c,t})$. This transformation preserves zeros, reduces the leverage of very large protest weeks, and is standard for sparse count-like series. Appendix~\ref{AppendixB} shows that the main finding is not specific to this baseline outcome: the 104-week component remains visible when we use protest onset and fatalities-based specifications.

The baseline design is summarized in Table~\ref{tab:data_spec}. We use a rolling window of 312 weeks, corresponding to six years of weekly observations, and move the window by four weeks at a time. The target periods are 26, 52, and 104 weeks. These periods are not assumed to be the only possible cycles; rather, they provide interpretable semiannual, annual, and biannual benchmarks for studying protest-wave dynamics.

\begin{table}[h!]
\centering
\caption{Baseline data specification}
\label{tab:data_spec}
\small
\begin{tabular}{lccccccc}
\toprule
Countries & Weeks & Start & End & Share $Y>0$ & Feature & Rank & Window / Step \\
\midrule
57 & 1,409 & 1996-12-30 & 2023-12-25 & 0.256 & $\log(1+Y)$ & 5 & 312 / 4 \\
\bottomrule
\end{tabular}
\end{table}

\FloatBarrier
\subsection{Why tensorize protest panels?}
\label{subsec:why_tensor}

The methodological problem is that protest cycles are unlikely to be regular, country-specific, and stationary. Classical spectral analysis can identify average frequency content, but it loses the timing of cycles. Wavelet analysis improves on this by recovering time-localized periodicity, which is why Aguiar-Conraria, Magalh\~aes, and Soares provide the natural benchmark for this paper \autocite{aguiar-conraria_cycles_2012}. Their central insight is that political cycles may be transient or irregular, so the relevant question is not only whether a cycle exists, but also when it exists. Wavelets are well suited to this problem in a single time series because they recover spectral information across time.

The protest setting adds another dimension. Protest waves are often discussed as cross-country or regional phenomena rather than isolated national series. A country-by-country analysis can be unstable because many country-week protest series are sparse and dominated by zeros. Conversely, a continent-wide aggregate can hide which countries generate the signal, and it can also obscure components shared by many moderate-activity countries. The contribution of the tensor approach is to keep the time-localized logic of wavelet analysis while adding a cross-sectional layer: we ask whether candidate periodic components are shared across countries, and which countries carry them.

\FloatBarrier
\subsection{The country--feature--time tensor}
\label{subsec:tensor_object}

We organize the weekly panel as a third-order tensor
\[
\mathcal{X}\in\mathbb{R}^{C\times K\times T},
\]
where $C$ is the number of countries, $K$ is the number of feature channels, and $T$ is the number of weeks. In the baseline specification, $C=57$, $K=1$, and the single feature is $\log(1+Y_{c,t})$. More generally, the same framework can accommodate multiple channels such as fatalities, protest onset, or thematic protest categories.

The tensor is indexed as $\mathcal{X}_{c,k,t}$. The first mode preserves the country dimension, the second mode preserves the feature dimension, and the third mode preserves time. The analysis focuses on the third mode because cycles are temporal objects, but it does not collapse the first mode. This is what allows the method to distinguish a genuine panel-wide periodic component from a component driven by a small subset of countries.

\section{The Tensor-Spectral Methodology}
\label{sec:methodology}

This section explains the four steps of the empirical procedure for the methodology that we bring forward in this paper to identify protest cycles. First, we transform the tensor along the time mode and compute a global spectrum. Second, we use rolling windows to localize candidate periods in time. Third, we compare rolling energy to period-specific permutation thresholds. Fourth, we use singular vectors and band-limited reconstructions to interpret the detected components.

\FloatBarrier
\subsection{Frequency slices and tensor-spectral energy}
\label{subsec:global_spectrum_method}

Let $\widehat{\mathcal{X}}=\mathrm{fft}(\mathcal{X},[],3)$ denote the discrete Fourier transform of the tensor along the time mode. For each frequency index $j$, the transformed tensor provides a frequency slice
\[
\widehat{X}^{(j)}\in\mathbb{C}^{C\times K}.
\]
This slice is a country-by-feature matrix. We then compute its singular values,
\[
\sigma_1^{(j)}\geq \sigma_2^{(j)}\geq\cdots,
\]
and define the rank-$R$ tensor-spectral energy score as
\[
E(j)=\sum_{r=1}^{R}\left(\sigma_r^{(j)}\right)^2.
\]
A large value of $E(j)$ means that the corresponding frequency contains coherent cross-country structure. In the baseline specification, we use $R=5$. Appendix~\ref{AppendixC} shows that the annual and biannual findings are robust to varying both the retained rank and the rolling-window length.

This statistic is deliberately simple. It does not claim that every country has the same cycle. Rather, it asks whether a low-rank country--feature structure is concentrated at a given period. This is the key difference from aggregate Fourier analysis, which decomposes one aggregate time series, and from country-specific wavelets, which localize cycles in time but do not directly estimate shared panel structure.

\FloatBarrier
\subsection{Rolling cycle strength}
\label{subsec:rolling_method}

A global spectrum identifies candidate periods averaged over the full sample, but it does not tell us when these periods are active. To recover time localization, we compute the tensor spectrum inside rolling windows of length $W=312$ weeks. The window advances by four weeks at a time. For each window and each target period $P\in\{26,52,104\}$, we record the tensor-spectral energy at the Fourier bin closest to $P$. Because $W=312$, the target periods map exactly to bins 12, 6, and 3, respectively.

The resulting rolling energy series is our measure of cycle strength. It should be interpreted as a time-varying measure of how much shared country-level structure is present at a given periodic horizon. This directly mirrors the Aguiar-Conraria emphasis on time localization, but applies it to a multi-country tensor rather than to a single time series.

\FloatBarrier
\subsection{Period-specific permutation thresholds}
\label{subsec:thresholds_method}

To decide whether the rolling energy is large relative to what one would obtain from temporally unstructured data, we use period-specific permutation thresholds. For each country series, we randomly permute the temporal order, recompute the rolling tensor spectra, and record the maximum rolling energy at each target period. Repeating this procedure produces a null distribution for each period. We then use the 95\% and 99\% quantiles as detection thresholds.

The thresholds are period-specific because different frequencies have different finite-sample behavior. A component is interpreted as detected when the observed rolling energy exceeds the relevant threshold. In the tables below, we also emphasize persistent detection episodes: consecutive rolling windows above the threshold. Appendix~\ref{AppendixG} reports the permutation null distributions and shows that the observed maxima for the 52-week and 104-week components are far to the right of the corresponding null distributions.

\FloatBarrier
\subsection{Loadings and reconstructed components}
\label{subsec:loadings_method}

Detection alone is not enough for substantive interpretation. Once a component is detected, we use the leading left singular vector of the corresponding frequency slice to identify which countries load most strongly on the component. Large absolute loadings indicate that a country contributes strongly to the detected annual or biannual structure. We also reconstruct band-limited low-rank components in the time domain. These reconstructions help visualize the shape of the annual and biannual components and show whether they look like fixed periodic rhythms or time-varying waves. The method does not merely say that a cycle exists; it dates the component, estimates its strength, and identifies the countries most associated with it.

\FloatBarrier
\subsection{Relationship to classical benchmarks}
\label{subsec:classical_benchmarks_method}

The proposed method is best understood as an extension, not a replacement, of classical cycle tools. Fourier analysis provides a global frequency decomposition, but it loses time localization. ARMA models provide a benchmark for persistence, but they are not designed to recover time-varying periodic structure in sparse event panels. Wavelet analysis recovers time-localized periodicity and is therefore the closest methodological benchmark. However, when applied to regional or country aggregates, it still treats each series separately. The tensor-spectral approach adds the missing cross-sectional dimension: it detects time-varying periodic components as shared structures across units.

Appendix~\ref{app:cycle-shape-comparison} compares the shapes recovered by the tensor method with Fourier band-pass, ARMA band-pass, and Morlet wavelet band components. The comparison shows that classical methods can reproduce annual and biannual shapes once the target period is imposed, but the tensor approach remains distinct because it detects and reconstructs these components while preserving cross-sectional structure.

\section{Theory Building: Detecting Protest Cycles in Africa (1997-2023)}
\label{sec:empirical_results}

%\FloatBarrier
%\subsection{Candidate periods in the global tensor spectrum}
%\label{subsec:global_spectrum_results}
In this section, we illustrate the empirical value of the tensor-spectral approach using weekly protest data from African countries between 1997 and 2023. As mentioned earlier, we use the whole universe of protest event data from the ACLED dataset, aggregated at the state level here as a full time series cross section at the weekly interval. We begin by examining the global tensor spectrum, which provides a first look at the temporal structure of protest activity across the full sample.

\begin{figure}[H]
\centering
\includegraphics[width=0.92\textwidth]{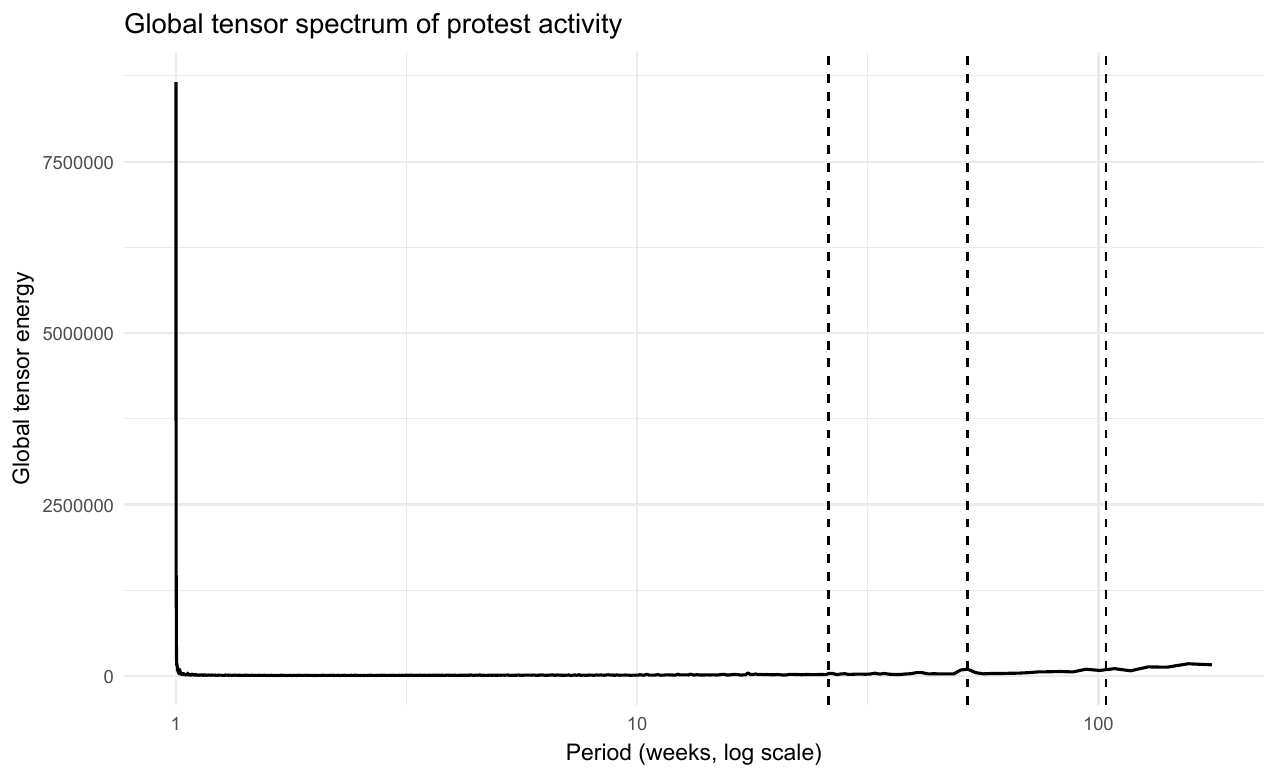}
\caption{Global tensor spectrum of protest activity. The x-axis reports periods in weeks on a log scale; the y-axis reports the global tensor-spectral energy score.}
\label{fig:global_spectrum}
\end{figure}

Figure~\ref{fig:global_spectrum} plots the global tensor spectrum, with periods (in weeks) on the x-axis and spectral energy on the y-axis. The key pattern is that spectral energy is concentrated at low frequencies, indicating that protest activity is primarily organized over longer time horizons rather than short, regular cycles. In other words, the dominant temporal structure in the data reflects multi-year dynamics rather than high-frequency fluctuations.

The vertical reference lines mark three candidate periodicities—semiannual (26 weeks), annual (52 weeks), and biannual (104 weeks)—which we examine more closely in the rolling-window analysis below. It is important to emphasize that the global spectrum serves as a screening device: it highlights where cyclical structure may exist, but does not indicate when these cycles are active or whether they are statistically meaningful. The main evidence therefore comes from the time-localized analysis, which combines rolling estimates of cycle strength with permutation-based significance thresholds.

\FloatBarrier

Table~\ref{tab:thresholds} links each target period to its exact Fourier frequency within the 312-week rolling window and reports the corresponding permutation-based significance thresholds\footnote{This mapping is important because it ensures that each hypothesized cycle—semiannual (26 weeks), annual (52 weeks), and biannual (104 weeks)—is evaluated at the precise frequency implied by the data window, rather than approximated by nearby bins. Given the relatively coarse frequency resolution in finite samples, even small deviations in bin selection can blur or attenuate cyclical signals.}. It also provides period-specific thresholds derived from permutation tests, which serve as the benchmark for statistical detection \footnote{These thresholds vary across periods because the distribution of spectral energy is not uniform across frequencies: lower-frequency components (longer cycles) tend to exhibit different baseline variability than higher-frequency ones. As a result, detecting a biannual cycle is not directly comparable to detecting an annual or semiannual cycle without adjusting for these differences.}. Substantively, the thresholds define what constitutes a meaningful cycle in the data. A cycle at a given period is considered statistically detectable only when its estimated spectral energy exceeds the corresponding threshold (at the 95\% or 99\% level). This ensures that the identified cycles are unlikely to arise from random fluctuations in protest activity, particularly in a setting where the data are sparse and noisy. In practice, these period-specific cutoffs play a central role in distinguishing transient fluctuations from sustained, interpretable temporal structure.

\begin{table}[h!]
\centering
\caption{Target-period bins and period-specific permutation thresholds}
\label{tab:thresholds}
\small
\begin{tabular}{ccccc}
\toprule
Target period & FFT bin & Implied period & 95\% threshold & 99\% threshold \\
\midrule
26 weeks  & 12 & 26  & 12,364.46 & 13,148.26 \\
52 weeks  & 6  & 52  & 12,679.02 & 12,862.22 \\
104 weeks & 3  & 104 & 12,106.77 & 14,085.34 \\
\bottomrule
\end{tabular}
\end{table}

\begin{figure}[H]
\centering
\includegraphics[width=0.86\textwidth]{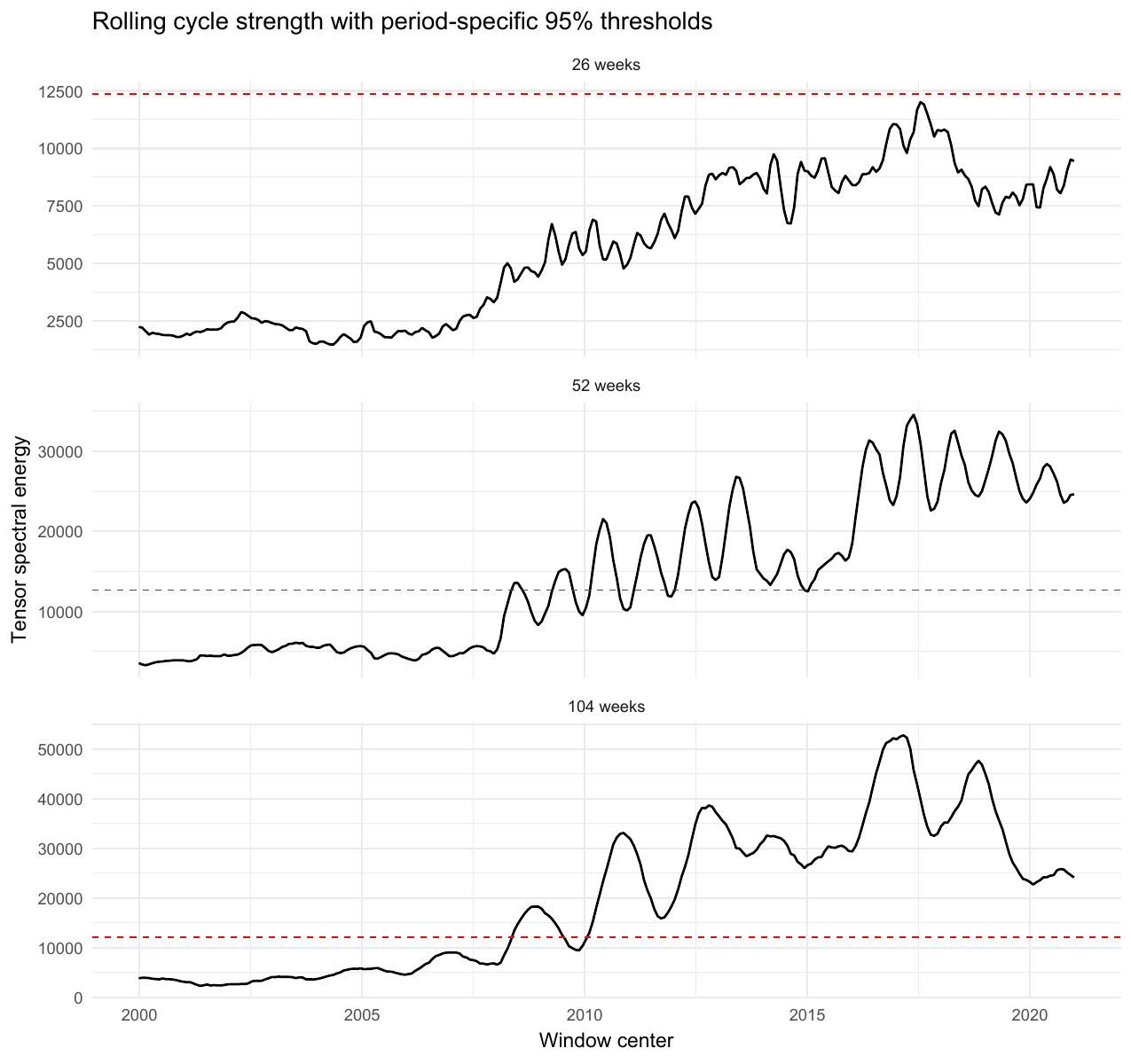}
\caption{Rolling cycle strength with period-specific 95\% thresholds. The solid line gives rolling tensor-spectral energy and the dashed line gives the period-specific 95\% permutation threshold.}
\label{fig:rolling_strength}
\end{figure}

The second substantive intuition derived from the application of the Tensor-Spectral approach to African data for 1997 to 2023 is illustrated in Figure~\ref{fig:rolling_strength}, which plots rolling tensor-spectral energy for the 26-, 52-, and 104-week components alongside their period-specific 95\% permutation thresholds. This figure allows us to assess not only whether these cycles exist, but when they become statistically detectable. In fact, it reveals the existence of a clear hierarchy of temporal structure in protest cycles. It shows that protest activity is not organized around short, regular cycles, but instead exhibits intermittent annual rhythms and more durable multi-year dynamics. This reinforces the broader claim that protest cycles are episodic and uneven, rather than fixed periodic processes.

The first result is negative but substantively important: the 26-week component never exceeds its threshold at any point in the sample. This can be seen in the top panel, in said figure, and provides strong evidence against the presence of a systematic semiannual rhythm in protest activity. In other words, short, clock-like cycles do not organize the data. The second result is that the 52-week (annual) component becomes intermittently detectable, with more frequent and sustained threshold crossings beginning in the early 2010s. This can be seen in the middle panel in the figure, and suggests that annual regularities emerge during specific periods rather than persisting throughout the sample. Finally, the third—and most consequential—result concerns the 104-week (biannual) component--the bottom panel in the figure. Its spectral energy exceeds the threshold for an extended period starting in the 2010s and until the end of the panel in 2023, indicating a more persistent and stable temporal structure over this longer horizon and time period. Compared to the annual cycle, the biannual component appears less episodic and more deeply embedded in the data.

\FloatBarrier

Table~\ref{tab:summary} summarizes how often each candidate cycle is statistically detectable over the sample period. It complements Figure~\ref{fig:rolling_strength} by aggregating the rolling-window results into a set of simple, comparable metrics. Taken together, they both reinforce a central empirical conclusion: protest dynamics in this setting are characterized by intermittent annual regularities and more persistent multi-year structure, rather than by short, fixed periodic cycles.

Three patterns stand out. First, the 26-week component is never detected, reinforcing the conclusion that semiannual cycles do not play a meaningful role in structuring protest activity. This null result is informative: it rules out a class of short-term, regularly recurring dynamics that might otherwise be expected. Second, both the 52-week (annual) and 104-week (biannual) components are detected in a substantial share of windows—approximately 52\% and 58\%, respectively, at the 95\% threshold. This indicates that cyclical structure is present for a large portion of the sample, but not continuously. In other words, these cycles are recurring but not permanent features of the data. Third, the timing of detection is similar for both components: they emerge around 2008 and remain detectable through the end of 2020. This suggests a common historical window during which protest activity exhibits pronounced temporal structure. However, the higher detection rate for the 104-week component points to a key difference: the biannual cycle is not only present, but more consistently sustained across time.

\begin{table}[h!]
\centering
\caption{Summary of period-specific detections}
\label{tab:summary}
\small
\begin{tabular}{lcccc}
\toprule
Period & Share above 95\% & Share above 99\% & First 95\% detection & Last 95\% detection \\
\midrule
26 weeks  & 0.000 & 0.000 & -- & -- \\
52 weeks  & 0.516 & 0.513 & 2008-06-02 & 2020-12-28 \\
104 weeks & 0.575 & 0.560 & 2008-06-02 & 2020-12-28 \\
\bottomrule
\end{tabular}
\end{table}

\begin{figure}[H]
\centering
\includegraphics[width=0.86\textwidth]{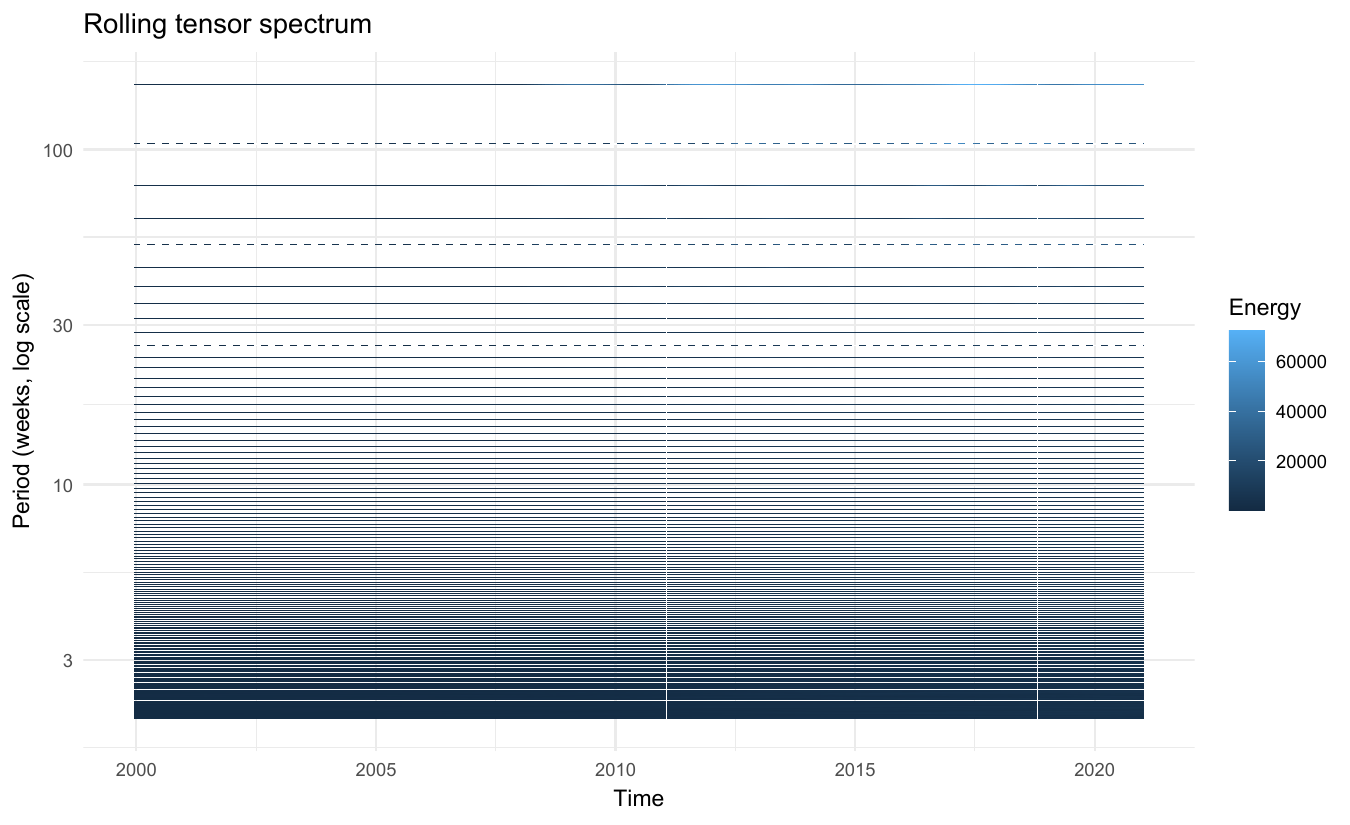}
\caption{Rolling tensor spectrum. Darker values indicate greater spectral energy; the heatmap is computed over rolling windows of 312 weeks.}
\label{fig:heatmap}
\end{figure}

If protest cycles are not short, fixed periodic affairs but rather intermittent annual irregularities or persistent multi-year dynamics, then when do they exist in the time sequence of African protest events? The rolling time--period heatmap in Figure~\ref{fig:heatmap} gives a broader view of the temporal distribution of protest cycles by focusing on tensor energy in the data. It shows that low-frequency structure strengthens after the late 2000s, with visible annual and biannual bands during the 2010s. This reinforces the interpretation that the cycles are historically localized rather than permanent.

\FloatBarrier

When do the detected cycles begin and end? What do these episodes reveal about protest dynamics in Africa? Table~\ref{tab:episodes} addresses this question by identifying contiguous periods during which each cycle is persistently detectable.

Two patterns are particularly clear. First, the annual (52-week) component is episodic. It appears in short bursts prior to 2012, with relatively brief detection windows between 2008 and 2011. After 2012, however, it becomes more sustained, culminating in a long episode from 2015 to 2020. This suggests that annual regularities in protest activity are not a stable feature of the data, but instead emerge and consolidate over time. Second, the biannual (104-week) component is markedly more coherent. Following a short initial episode in 2008–2009, it remains continuously detectable from 2010 through 2020. Compared to the annual cycle, this longer-term component exhibits greater persistence and temporal stability, indicating that multi-year dynamics play a central role in structuring protest activity over this period.

Taken together, these results point to a clear temporal break around the late 2000s. Prior to 2008, there is no evidence of sustained continent-wide cyclical structure at either the annual or biannual horizon. This does not imply the absence of protest activity, but rather the absence of synchronized or shared temporal patterns across countries. After 2008, by contrast, both annual and biannual components emerge and persist for extended periods, indicating a shift toward more structured and potentially interconnected protest dynamics.

This shift is consistent with the interpretation that the 2010s represent a period of regionally linked protest waves rather than isolated national episodes. The timing of the first sustained detections coincides with a series of major political and economic shocks, including the global financial crisis and the wave of uprisings associated with the Arab Spring. Another substantial change at this time is the rise of social media use for the diffusion of protests, which has been well documented to substantially spread protests in North African countries--with the Arab Spring--and elsewhere starting in the early 2010s \autocite{earl_dynamics_2010, rane_social_2012, gonzalez-bailon_broadcasters_2013}. While the analysis does not establish causality, the alignment between these events and the emergence of detectable cycles suggests that large-scale shocks may play a role in synchronizing protest dynamics across countries.

The results also indicate that this period of sustained cyclical structure comes to an end around 2020. One possible interpretation is that the COVID-19 pandemic disrupted existing patterns of mobilization, breaking the continuity of prior cycles and potentially initiating a new, as yet unobserved phase of protest dynamics. More broadly, the findings underscore that protest cycles are historically contingent: they emerge, persist, and dissipate in response to changing political and economic conditions rather than following fixed, deterministic rhythms.

\begin{table}[h!]
\centering
\caption{Detected cycle episodes}
\label{tab:episodes}
\small
\begin{tabular}{lllc}
\toprule
Period & Start & End & Number of rolling windows \\
\midrule
52 weeks  & 2008-06-02 & 2008-07-28 & 3 \\
52 weeks  & 2009-05-04 & 2009-09-21 & 6 \\
52 weeks  & 2010-03-08 & 2010-09-20 & 8 \\
52 weeks  & 2011-03-07 & 2011-10-17 & 9 \\
52 weeks  & 2012-02-06 & 2014-12-08 & 38 \\
52 weeks  & 2015-02-02 & 2020-12-28 & 78 \\
104 weeks & 2008-06-02 & 2009-06-29 & 15 \\
104 weeks & 2010-02-08 & 2020-12-28 & 143 \\
\bottomrule
\end{tabular}
\end{table}

\begin{figure}[H]
\centering
\includegraphics[width=0.86\textwidth]{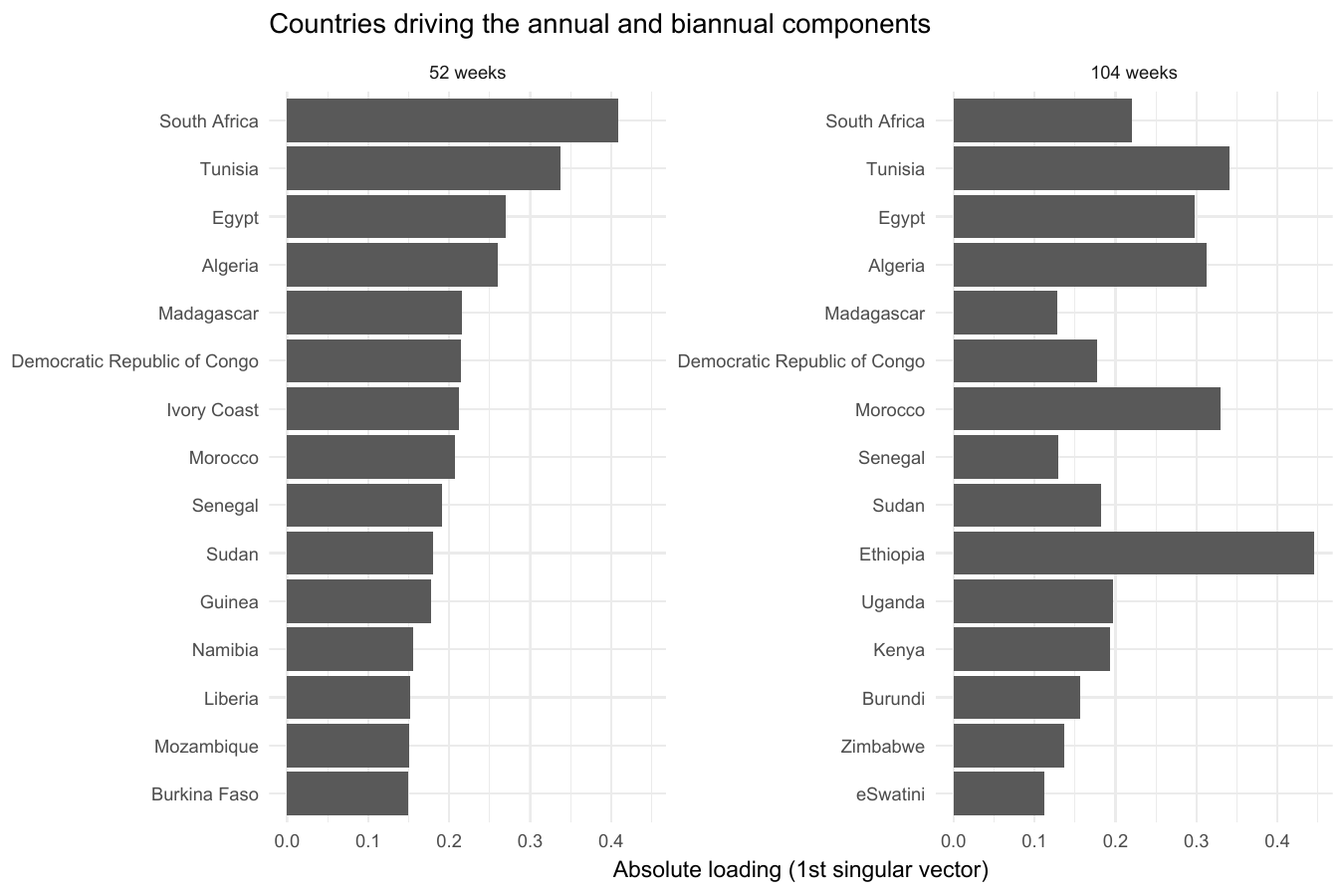}
\caption{Countries driving the annual and biannual components. Bars report absolute loadings from the first singular vector at the corresponding target period.}
\label{fig:loadings}
\end{figure}

Figure~\ref{fig:loadings} identifies which countries contribute most to the cycles documented in Table~\ref{tab:episodes}. It reports the largest absolute loadings from the first singular vector for the 52-week and 104-week components. These loadings translate the spectral results into a substantively meaningful decomposition by showing where the detected temporal structure is concentrated.

Two patterns stand out. For the annual (52-week) component, the largest contributions come from South Africa and several North African countries, including Tunisia, Egypt, Algeria, and Morocco. This suggests that annual regularities are driven in part by countries with relatively high protest activity and, in some cases, shared political or seasonal dynamics.

The composition of the biannual (104-week) component differs in important ways. Ethiopia emerges as the single largest contributor, followed by Tunisia, Morocco, Algeria, Egypt, and South Africa. This indicates that the longer-term cycle is not simply a scaled-up version of the annual component, but reflects a distinct configuration of countries and, potentially, different underlying processes.

Two broader implications follow. First, the detected cycles are not artifacts of any single country; rather, they reflect shared structure across multiple cases. Second, the cross-sectional sources of cyclical dynamics vary by temporal scale. Annual and biannual components are driven by overlapping but non-identical sets of countries, reinforcing the idea that protest cycles are heterogeneous in both time and space.

This is precisely where the tensor-spectral approach adds value. While an aggregate spectrum could identify peaks at particular frequencies, it would obscure the distribution of those patterns across countries. By contrast, the tensor framework reveals which countries carry each component, allowing us to distinguish between broadly shared cycles and those driven by a narrower subset of influential cases. Appendix~\ref{AppendixF} further shows that the main results are not driven by any single country, although contributions are unevenly distributed.

\FloatBarrier

\begin{figure}[H]
\centering
\includegraphics[width=0.86\textwidth]{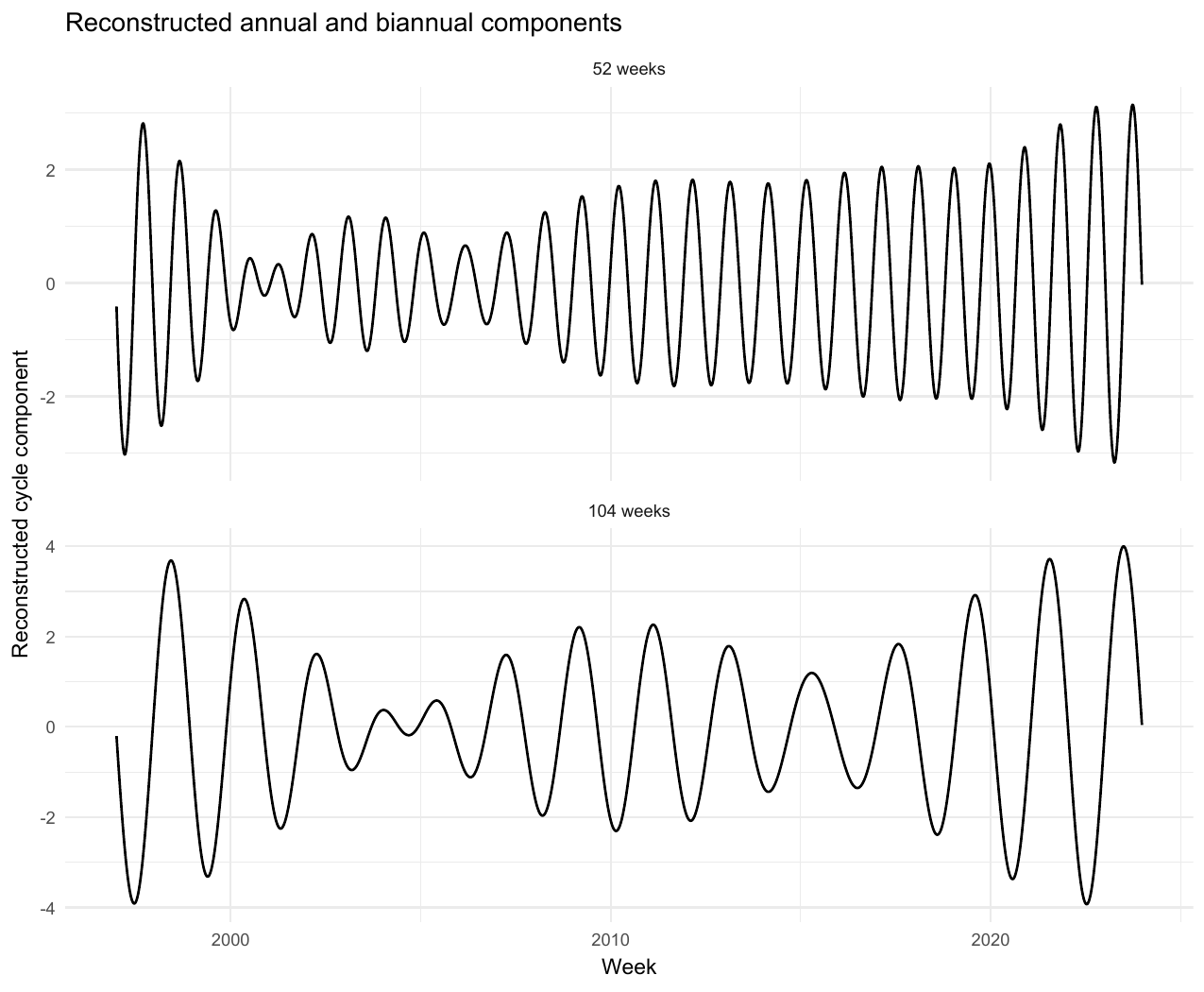}
\caption{Reconstructed annual and biannual components from band-limited low-rank tensor reconstructions.}
\label{fig:reconstructed}
\end{figure}

Finally, Figure~\ref{fig:reconstructed} provides a direct visualization of the detected periodic components by reconstructing the band-limited low-rank signals associated with the 52-week and 104-week cycles. These reconstructions make the time-varying nature of the estimated structure visually explicit. The key feature is that neither component resembles a deterministic cycle with constant amplitude or stable periodic behavior. Instead, both exhibit clear temporal variation in amplitude, with periods of stronger and weaker cyclical structure over time. In particular, both components become more pronounced in the post-2010 period, consistent with the episode-based results reported earlier.

African protest dynamics therefore display statistically detectable annual and 104-week fluctuations, but no comparable evidence of a lower-frequency semiannual rhythm. Crucially, these are not fixed or mechanical cycles. They are episodic, time-varying components embedded within broader waves of contention. The appropriate interpretation is therefore not one of regular periodicity, but of structured yet historically contingent temporal organization. The next section (section 6, after the robustness checks), asks whether this structure remains visible at more politically meaningful levels of aggregation and whether the timing of detected episodes is associated with mobilization, fatalities, and repression.

\FloatBarrier

\FloatBarrier
\subsection{Robustness and Benchmark Evidence}
\label{subsec:robustness_main}

In the Appendix, we compute several robustness checks that support the results we show in this first empirical section of the paper. First, Appendix~\ref{AppendixB} shows that the results on cycle detection shown in here are robust to alternative outcome definitions, including protest onset and fatalities. In Appendix~\ref{AppendixC}, we show that the annual and biannual findings are stable across different rolling-window lengths and retained ranks. In Appendix ~\ref{app:completion_macro_controls} we show that the second stage cycle completion models are robust to adding macroeconomic and political controls--log of GDP per capita, GDP growth, democracy score, and political rights.

The main sticking point in our approach is the definition of the regional ensemble of interest. Indeed, different observers may have different views on what countries should be taken together to define the "region" of interest to our approach. In this paper, we focused on Africa as a whole, which is something supported by the literature \autocite{ives_rallies_2020, lewis_repression_2025}. Yet, some protest cycles are arguably very sub region specific--the Arab Spring for instance is a clearly North African affair, with little to no link with sub-Saharan Africa. In fact, to the contrary of Europe, Africa is an enormous continent with arguably very different sub regional ensembles. To address this issue, we repeat the analysis presented in Empirical Analysis I~\ref{sec:empirical_results} after aggregating countries into regional ensembles and constructing a region-feature-time tensor in Appendix~\ref{app:region-unit-tensor}. The detection rates are weaker, as expected after aggregation, but the qualitative ordering remains the same: no 26-week component, a weaker 52-week component, and an even more robust 104-week component, and Appendix~\ref{AppendixG} reports permutation null distributions.

A second concern is whether the tensor-spectral approach simply repackages classical frequency-domain tools. Appendix~\ref{app:cycle-shape-comparison} compares the reconstructed tensor components with Fourier band-pass, ARMA band-pass, and Morlet wavelet benchmarks. The comparison shows that classical methods can reproduce parts of the annual and 104-week shapes once the target period is imposed. However, they do not answer the same question. Fourier analysis loses timing, ARMA models persistence rather than time-varying periodicity, and wavelets remain primarily univariate in this application. The tensor approach is distinct because it estimates periodic components as shared structures in a sparse panel and identifies the units that carry those components.

\section{Theory Testing: Protest Contagion \& Participation - Repression}
\label{sec:empirical_results_theorytesting}

We now turn to the method's value for theory testing. The measures our approach produces allow us to bring systematic evidence to bear on longstanding debates in the study of social movements and protests--debates that have historically lacked a means of locating where a given protest sits within a cycle. We develop two applications. First, we examine protest contagion in regional ensembles, contributing to the literature on protest cascade and diffusion \autocite{gonzalez-rostani_are_2026}. In Appendix~\ref{app:feature_loadings_country}, we extend this study of contagion to contagion across "movement families" marked by similar ideologies and demands \autocite{della_porta_protest_2013, mcadam_initiator_1995}, based on protest issues. Second, we investigate how within protest cycle features--positionality in a single cycle, and duration of a cycle--shape participation and repression, two outcomes central to the study of contention \autocite{brockett_protest-cycle_1993, steinert-threlkeld_how_2021, steinert-threlkeld_how_2022, ives_rallies_2020, lewis_repression_2025}. Across both applications, we derive empirically grounded, reproducible conclusions for questions that have long animated protest research.

\subsection{Protest Cycles and Contagion Across Geographic Ensembles}

The baseline analysis establishes that African protest activity contains detectable annual and biannual components, with the strongest evidence at the 104-week horizon. This finding, however, raises an important substantive question. If protest cycles are ensemble-level waves, what is the relevant ensemble? Africa as a whole is a useful starting point because it provides a long and internally varied protest panel. In fact, it offers arguably the longest cross section time series data for any region of the world disaggregated at such a low geographical level and time interval. Yet  theories of protest diffusion and contagion imply that cycles should also be visible at more politically meaningful scales \autocite{gonzalez-rostani_are_2026, oliver_diffusion_1998}--regional systems and clusters of related countries, such as North African countries, or West African countries. Another relevant type of ensembles is subnational spaces inside key cases--such as the Rif mountains--and their equivalent provinces--in Morocco, or the Northern regions in Cote d'Ivoire, historically associated with opposition to the Abidjan government until the coups attempts in the early 2000s. 

In sum, theories of protest cycles are more interested in their development across regional ensembles of countries and sub regions within a country than across a continent as large and culturally different than Africa. Any empirical study of protest cycles with African data therefore ought to account for this, to the risk of looking for said cycles in the wrong places. This section therefore extends the analysis in two directions. First, we examine whether the country-level findings survive when the cross-sectional unit is changed from countries to regional ensembles. Second, we focus on North Africa and use detected subnational cycle episodes to study whether cycle timing is associated with protester participation, fatalities, and repression. The first exercise asks whether the main periodic components are robust to a different tensor construction. The second asks whether the detected cycles have substantive content once they are translated into measures of cycle position.

The first extension replaces the country mode of the tensor with a regional-ensemble mode. Formally, we construct
\[
\mathcal{X}^{R} \in \mathbb{R}^{R \times K \times T},
\]
where \(R\) denotes regional protest ensembles, \(K\) denotes protest features, and \(T\) denotes weeks. This exercise is useful because the baseline country tensor may detect structure that is distributed unevenly across countries, while a regional tensor asks whether broader protest systems also display annual or biannual components.

The region-unit results support the main interpretation. The 26-week component remains weak and does not cross the detection threshold. The 52-week component appears but is less persistent than in the country-level tensor. The 104-week component remains the clearest periodic structure. This ordering is substantively important: aggregation into regional units smooths country-level heterogeneity, but it does not reverse the main conclusion. Protest dynamics still appear to be organized around annual and especially biannual components rather than short semiannual cycles.

The regional loadings are also informative. North Africa is the dominant regional ensemble for both the annual and biannual components, while Southern Africa, West Africa, and East Africa contribute differently depending on the target period. This result links the statistical structure to recognizable political geography. It suggests that the detected components are not abstract frequency-domain objects only; they are associated with identifiable regional protest systems.

\begin{figure}[H]
    \centering
    \includegraphics[width=0.88\textwidth]{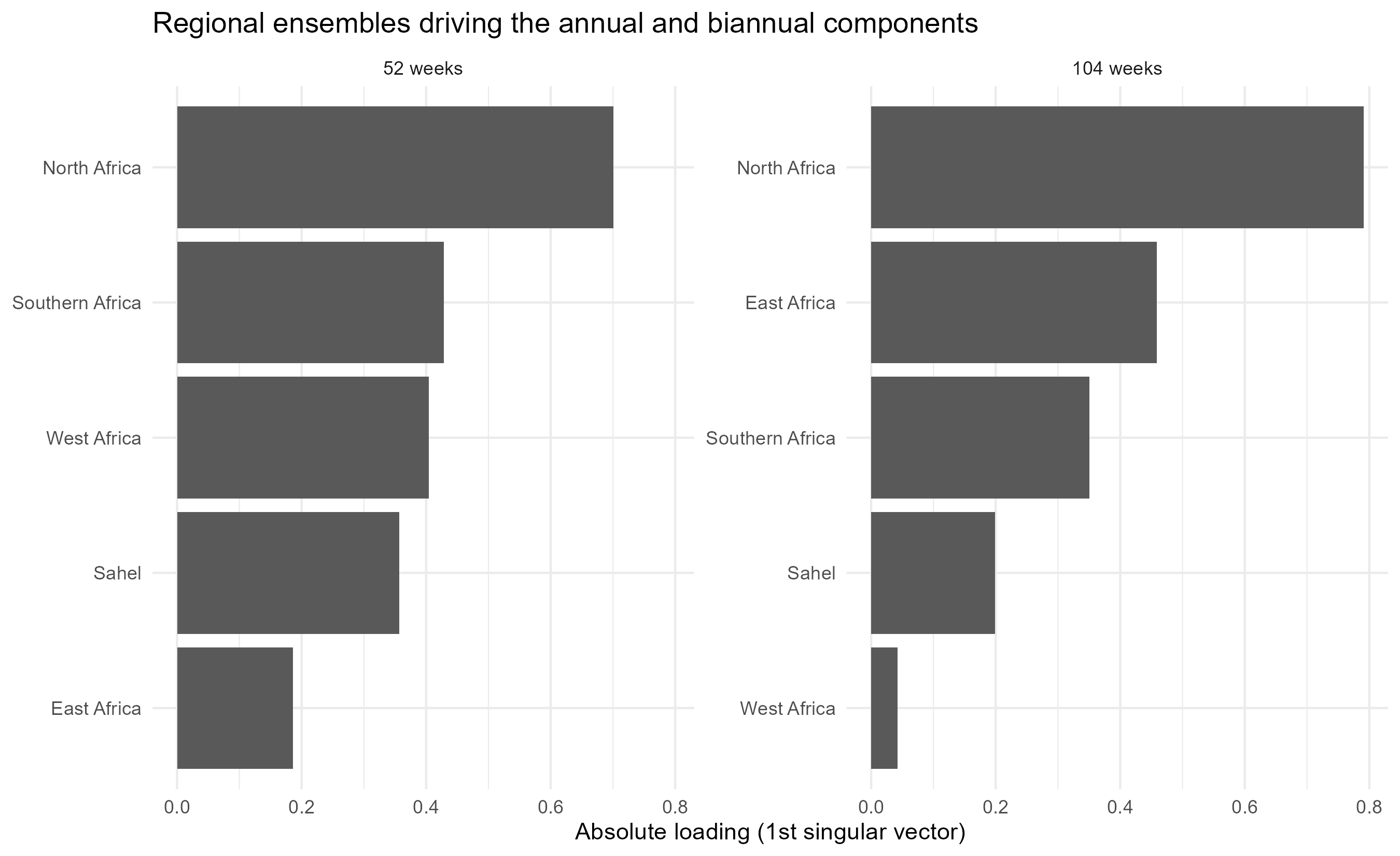}
    \caption{Regional ensembles driving the annual and biannual components. Bars report absolute loadings from the first singular vector in the region-unit tensor.}
    \label{fig:regional_loadings_main}
\end{figure}
The regional analysis should not be read as replacing the country-level tensor. On the contrary, it clarifies why the tensor framework is useful. Aggregating countries into regions smooths cross-country heterogeneity and therefore weakens some of the detected signal. Yet the qualitative ordering remains unchanged: the semiannual component is absent, the annual component is present but weaker, and the 104-week component remains the clearest structure. This is consistent with the interpretation that protest cycles are ensemble-level waves. They may be visible at the continental level, but their strength depends on the regional and country-level units that carry them.

The regional-ensemble results identify North Africa as the main regional carrier of both the annual and 104-week components. This can make sense substantially speaking, given the number of protests that emerged in the region since the Arab Spring of 2011. Yet it also raises further questions: What sub-regions within these countries are relevant to the protest cycles that we detect at the regional level? At the methodological level, is the North African signal only an artifact of aggregating countries into one regional series, or is it also visible inside individual countries? To address these questions, we repeat the rolling tensor procedure using subnational units within North African countries. The cross-sectional mode is now composed of the equivalent of districts inside each country, while the time mode remains weekly. This exercise is not yet the second-stage outcome analysis. Its purpose is diagnostic: it verifies whether the annual and 104-week components detected at higher levels of aggregation have a subnational structure and identifies which subregions carry them.

\begin{figure}[H]
    \centering
    \includegraphics[width=\textwidth]{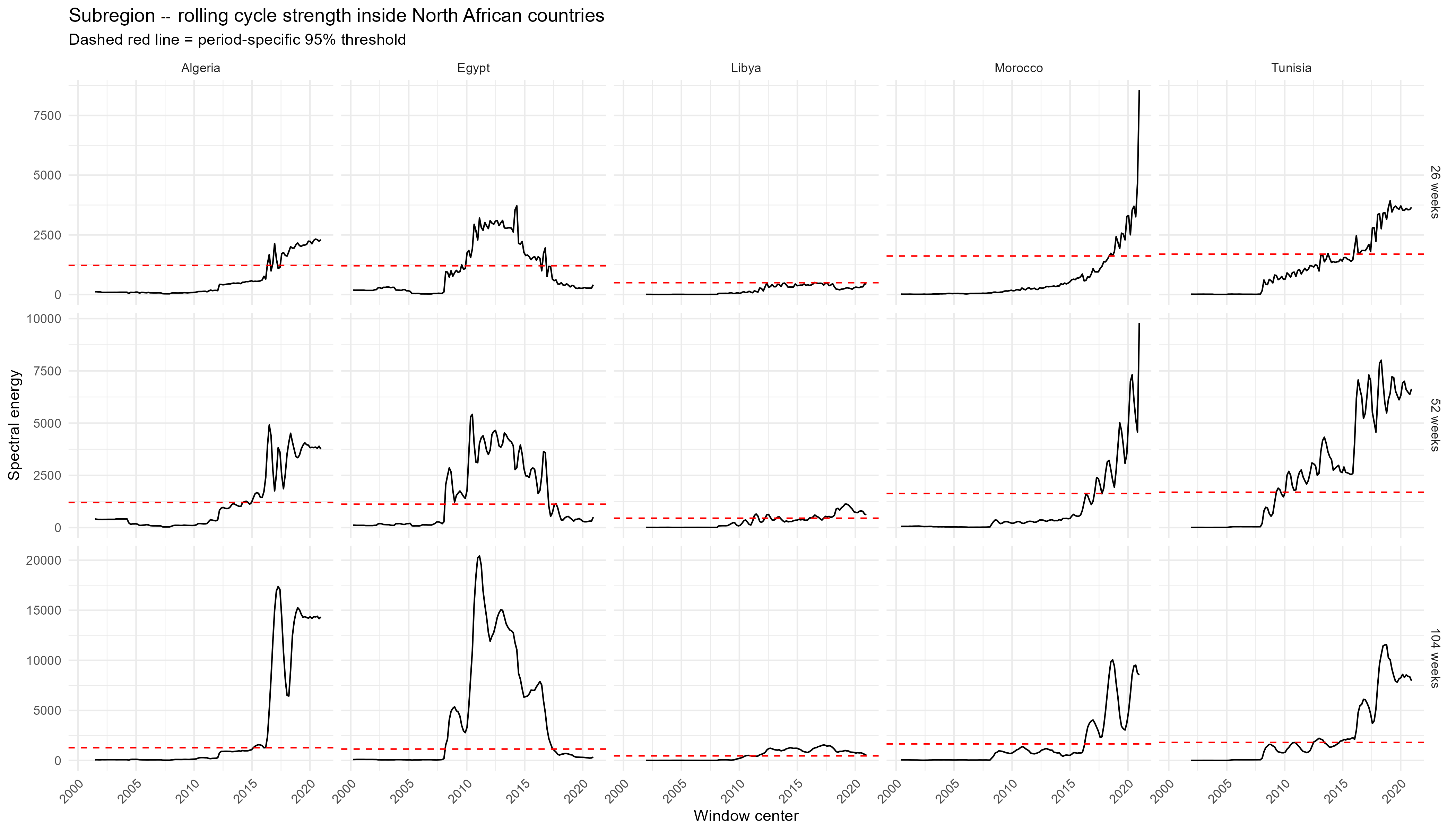}
    \caption{Subnational rolling cycle strength inside North African countries. The solid line reports rolling tensor-spectral energy for subregional units inside each country. The dashed red line gives the period-specific 95\% threshold.}
    \label{fig:subreg2_rolling_na}
\end{figure}

Figure~\ref{fig:subreg2_rolling_na} reports rolling cycle strength for Algeria, Egypt, Libya, Morocco, and Tunisia at the 26-, 52-, and 104-week horizons. The figure shows substantial heterogeneity across countries, but it also confirms that the North African signal is not confined to a single national series. Egypt displays strong annual and 104-week components around the late 2000s and early 2010s, after which the signal weakens. Morocco shows a sharp strengthening of all three components in the late 2010s, with especially large increases in the annual and 104-week bands. Tunisia displays persistent annual and 104-week structure over much of the post-2010 period. Algeria also shows clear late-sample annual and 104-week activation, while Libya exhibits a weaker and less stable signal. The 26-week component is less central and more uneven, which is consistent with the baseline finding that short semiannual structure is not the main organizing rhythm of protest activity.

The subnational loading figures further show that the detected country-level components are carried by identifiable locations rather than by a diffuse average across all subregions. In fact, they corroborate the idea that large cities are central to the diffusion of protests in specific countries. For Algeria, the largest loadings for the protest cycles are concentrated in places such as Tizi Ouzou, Constantine, Oran, and Bejaia. In Egypt, Cairo is central, with Al Waily the dominant subregion at both the annual and 104-week horizons, alongside other Cairo, Alexandria, Giza, Suez, and Port Said locations. In Libya, the annual component is driven mainly by western and southern subregions, including Tripoli, An Nuqat al Khams, and Sabha, whereas the 104-week component is dominated by Benghazi. In Morocco, Rabat is the strongest contributor at both horizons, followed by Casablanca, Marrakech, Oriental, and Souss-Massa subregions. In Tunisia, the annual component is led by Tunis--El Omrane, while the 104-week component is led by Tunis--La Medina and Tunis--El Omrane, with additional contributions from Kairouan, Medenine, Gabes, Jendouba, Beja, and Kasserine.

The full set of country-specific subregion loadings is reported in Appendix~\ref{app:subreg2_loadings_na}. Appendix~\ref{app:feature_loadings_country} reports complementary feature loadings.  Appendix~\ref{app:subreg2_loadings_na} identifies which subregions carry the detected country-level components. In Appendix~\ref{app:feature_loadings_country}, we address the idea suggested by many before us that the ups and downs of protests are aggregated by "movement families" marked by similar ideologies and demands \autocite{della_porta_protest_2013, mcadam_initiator_1995}. We look at drivers of said protest cycles in North African countries by disaggregating protests by protest issues, akin to the "master frames" that likely aggregate protests together according to some \autocite{mueller_master_1992}. We explain in We explain in Appendix~\ref{app:protest_issues} how we come about generating measures for protest issues. We find that these cycles are driven by an aggregation of all protests, but that different protest issues do drive protests in some of these countries over the last twenty years. 

These results are useful for two reasons. First, they strengthen the interpretation of protest cycles as multilevel structures: the same broad North African signal is visible at the regional level, inside countries, and across subnational units. Second, they justify the second-stage analysis below. The cycle-position measures used in that analysis are not imposed on a flat national aggregate; they are built from detected country-period episodes that have meaningful subnational carriers. Because the strongest and most interpretable detected episodes are found in Egypt, Morocco, and Tunisia, the second-stage analysis focuses on these three cases.

\subsection{Within-Protest Cycle Features and Protest Participation, Repression}
\label{subsec:subnational_na_detection}

The conventional wisdom in the quantitative, empirical literature on violence and protests today does not model features of the protest cycle and makes the implicit assumption that protest events are independent from each other over time by only accounting for country fixed effects \autocite{kurtz_does_2022}. One of our contributions in this piece is to propose a simple measurement for the protest cycle in the aim to explain the impact of the sequence of past events by time \textit{t} on the rest of the cycle. What is the impact of different positions within protest cycles on the behavior of the state? On the behavior of protesters? Does the state tend to kill more / less when protests have reached a momentum--with more days into a protest cycle--or when the cycle is just beginning?  The method we bring to the table helps us answer these valuable theoretical questions that have animated discussions in political science for decades \autocite{brockett_protest-cycle_1993, oliver_diffusion_1998, jacobsson_after_2015, goren_pliable_2021, koopmans_political_2006, jung_disentangling_2010}. 

The regional results point to North Africa as a particularly important ensemble. This is substantively plausible. The region experienced major waves of mobilization during and after the Arab Spring, and protest dynamics there are likely to involve both cross-country diffusion and country-specific trajectories \autocite{rane_social_2012, gonzalez-bailon_broadcasters_2013, steinert-threlkeld_spontaneous_2017}. We therefore use Egypt, Morocco, and Tunisia as subnational case studies. The unit of analysis is the subregion-week--we again use the equivalent of country districts, sitting right above the city level.

This second-stage exercise is deliberately descriptive. The tensor procedure first detects episodes in which annual or 104-week components are present. This is the most significant contribution we bring to the table here for such exercises--cycle detection in something as transient, non periodic, and even subjective as protest cycles does not have to be done by hand anymore. We then ask whether weeks located at different positions inside those episodes are associated with different levels of protester participation, fatalities, or repression. We take inspiration from some interesting innovations in the field, coming from the study of election cycles \autocite{michelitch_electoral_2018, han_political_2021}. The findings of this approach here, and its potential for future studies is illustrated by the rising numbers of similar such studies fields where the "cyclical" is much more evident, such as for policy cycles \autocite{konig_agenda_2022}. The goal is not to claim that cycle position causes these outcomes. Rather, the goal is to assess whether the detected cycles have substantive content once they are translated into empirically interpretable measures. 

For each subregion \(i\) and week \(t\), we define three families of cycle-position measures. The first is cycle completion:
\[
Completion_{i,t}=\frac{t-t_{0}}{t_{1}-t_{0}},
\]
where \(t_{0}\) and \(t_{1}\) are the start and end dates of the detected episode. We also include \(Completion_{i,t}^{2}\) to allow for buildup-and-slowdown dynamics. The second family divides the cycle into beginning, middle, and decline phases. The third family measures momentum using standardized weeks since the beginning of the episode and the log of cumulative protests since the start of the episode.

The outcome models are descriptive second-stage specifications:
\[
\log(1+y_{i,t})=
\alpha_i+\gamma_t+\beta_1 Completion_{i,t}
+\beta_2 Completion_{i,t}^{2}
+\varepsilon_{i,t},
\]
\[
\log(1+y_{i,t})=
\alpha_i+\gamma_t+\beta_1 Middle_{i,t}
+\beta_2 Decline_{i,t}
+\varepsilon_{i,t},
\]
and
\[
\log(1+y_{i,t})=
\alpha_i+\gamma_t+\beta_1 WeeksSinceStart_{i,t}
+\beta_2 \log(1+CumulativeProtests_{i,t})
+\varepsilon_{i,t}.
\]

The outcomes are protester participation, fatalities, and repression. Measures of fatalities--deadly repression--are clear and unambiguous in ACLED--this is not always the case for protester participation and for non lethal repression, which we term "repression" here. We explain in Appendix~\ref{app:protesters_repression} how we come about generating measures for protester participation and repression. We use \(\log(1+y)\) because protester participation, fatalities, and repression are sparse and skewed, with many zero observations and a small number of large events. The transformation keeps zero outcomes in the sample while reducing the influence of extreme weeks. The pooled models include subregion fixed effects and calendar-week fixed effects, so the estimates compare the same subregion to itself over time while absorbing shocks common to all subregions in the same week. Country-specific models use district fixed effects together with year and week-of-year fixed effects. This specification controls for broad annual shocks and seasonal patterns while preserving enough within-country variation to estimate the cycle-position variables.

 The cycle is itself estimated from protest data, so the estimates should be read as post hoc descriptive associations. The question is instead whether detected cycles have political content: once a cycle is underway, do different moments of the cycle correspond to different levels of participation, fatalities, or repression? This is logical because for protest cyles, unlike for electoral cycles, individuals and observers know when they start only after they've started and do not know when they end because it is based on the tit for tat between protesters and the state, affected by meeting protester demands or repressing them out of the streets \autocite{oliver_diffusion_1998}.
\begin{table}[H]
\centering
\caption{Detected subnational cycle episodes used in the second-stage analysis}
\label{tab:subnational_episodes}
\small
\begin{tabular}{lcllcc}
\toprule
Country & Period & Episode & Start & End & Windows \\
\midrule
Egypt   & 52  & Egypt\_52\_1   & 2008-03-10 & 2016-12-05 & 58 \\
Egypt   & 104 & Egypt\_104\_1  & 2008-03-10 & 2017-05-22 & 61 \\
Morocco & 52  & Morocco\_52\_2 & 2017-11-27 & 2020-12-21 & 21 \\
Morocco & 104 & Morocco\_104\_1 & 2016-05-16 & 2020-12-21 & 31 \\
Tunisia & 52  & Tunisia\_52\_2 & 2010-01-18 & 2020-12-07 & 72 \\
Tunisia & 104 & Tunisia\_104\_2 & 2014-10-20 & 2020-12-07 & 41 \\
\bottomrule
\end{tabular}
\begin{flushleft}
\footnotesize \emph{Notes:} The column ``Windows'' reports the number of rolling estimation windows in which the target-period component is detected during the corresponding episode. Larger values indicate more persistent detected episodes.
\end{flushleft}
\end{table}
Table~\ref{tab:subnational_episodes} shows that the three countries differ sharply in the persistence and timing of detected episodes. Egypt has long continuous annual and biannual episodes beginning in 2008. Morocco displays a shorter annual episode, a longer annual episode from late 2017 to 2020, and a biannual episode from 2016 to 2020. Tunisia has one short early annual episode, a long annual episode from 2010 to 2020, and two biannual episodes. These differences are useful for interpretation because they show that the same annual or biannual horizon can correspond to different political histories.
Table~\ref{tab:pooled_second_stage} combines the main coefficients from three separate model families: the completion model, the stage model, and the momentum model. 
\begin{table}[H]
\centering
\caption{Pooled second-stage estimates}
\label{tab:pooled_second_stage}
\resizebox{\textwidth}{!}{%
\begin{tabular}{llcccccc}
\toprule
Period & Outcome & Completion & Completion$^2$ & Middle & Decline & Weeks since start (z) & Log cumulative protests \\
\midrule
52 & Protester participation 
& 0.602$^{***}$ & -0.450$^{***}$ & 0.085$^{***}$ & 0.104$^{***}$ & 0.020$^{**}$ & 0.021$^{**}$ \\
& & (0.086) & (0.067) & (0.016) & (0.025) & (0.007) & (0.007) \\

52 & Fatalities 
& 0.015$^{*}$ & -0.014$^{.}$ & 0.003$^{.}$ & -0.001 & 0.000 & 0.001 \\
& & (0.007) & (0.008) & (0.001) & (0.002) & (0.001) & (0.001) \\

52 & Repression 
& 0.008$^{**}$ & -0.006$^{*}$ & 0.000 & -0.000 & -0.000 & 0.002$^{***}$ \\
& & (0.002) & (0.002) & (0.001) & (0.001) & (0.000) & (0.000) \\

104 & Protester participation 
& 0.224$^{***}$ & -0.157$^{***}$ & 0.048$^{***}$ & 0.027$^{***}$ & 0.007$^{*}$ & 0.024$^{***}$ \\
& & (0.056) & (0.038) & (0.013) & (0.007) & (0.003) & (0.005) \\

104 & Fatalities 
& 0.005 & -0.010$^{**}$ & -0.000 & -0.003 & -0.002$^{.}$ & 0.002$^{*}$ \\
& & (0.005) & (0.004) & (0.001) & (0.002) & (0.001) & (0.001) \\

104 & Repression 
& 0.001 & -0.006$^{**}$ & -0.000 & -0.003$^{**}$ & -0.002$^{**}$ & 0.002$^{***}$ \\
& & (0.002) & (0.002) & (0.001) & (0.001) & (0.001) & (0.000) \\
\bottomrule
\end{tabular}}
\begin{flushleft}
\footnotesize \emph{Notes:} Entries are coefficient estimates with clustered standard errors in parentheses. Outcomes are transformed as \(\log(1+x)\). Significance codes: \(^{***}p<0.001\), \(^{**}p<0.01\), \(^{*}p<0.05\), \(^{.}p<0.1\).
\end{flushleft}
\end{table}

The clearest pattern in Table~\ref{tab:pooled_second_stage} concerns protester participation. For both the 52-week and 104-week episodes, the coefficient on cycle completion is positive while the coefficient on completion squared is negative. This indicates an inverted-U relationship: participation rises as the cycle develops, but the increase weakens later in the cycle. This is not unsimilar to the pattern identified by others on the impact of violence on protests \autocite{steinert-threlkeld_how_2022}, suggesting that such U shaped patterns may be very common in protest dynamics. The stage models lead to the same conclusion. Participation is higher in the middle and decline phases than at the beginning of the cycle. Momentum, measured by accumulated protests since the start of the episode, is also positively associated with participation.

The results for fatalities and repression are more cautious. Fatalities do not follow a smooth cycle-completion pattern. They are rare and appear more as spikes than as a gradual function of cycle position. This is unlike suggestions that others before us that when repression takes place very early in the protest cycle—“before its onset”—it serves to kill off the cycle, while it throws oil on the fire by provoking more mass mobilization instead when it takes place during ascendent phases \autocite{brockett_protest-cycle_1993}. Repression is more strongly related to accumulated protest activity than to completion alone. This suggests that governments respond less to the abstract position of the cycle than to the buildup of protest activity within it, such as protester behavior and issue of contention. Taken together, the evidence indicates that detected protest cycles are most clearly mobilization cycles. Their timing is associated with participation, while lethal escalation and repression remain more episodic and context-dependent. 

As a robustness check, we re-estimate the completion models after adding country-year macroeconomic and institutional controls. Specifically, we control for log GDP per capita, GDP growth, democracy, and political rights. These variables are not used to define the cycle itself; rather, they account for broader economic and institutional conditions that may affect protest intensity. The results are reported in Appendix~\ref{app:completion_macro_controls}.

The main conclusion is unchanged. Protester participation continues to display a positive and concave relationship with cycle completion. In the pooled specification, the coefficient on completion remains positive and statistically significant, while the coefficient on completion squared remains negative and statistically significant. The same inverted-U pattern is also visible separately for the 52-week and 104-week components. Protest-event counts display a similar pattern, especially at the 104-week horizon. By contrast, fatalities and repression remain less consistently related to cycle completion, reinforcing the interpretation that the detected episodes are primarily mobilization cycles rather than cycles of lethal escalation or state repression.

\section{Discussion and Conclusion}
\label{sec:discussion_conclusion}

This paper asks whether protest cycles exist and, if they do, what form they take. This question is in and of itself a longstanding interrogation in the study of protests and social movements, that has often lacked a clear and reproducible measurement of cycles. We answer this question based on a new method--a tensor spectral approach--and show that protest activity does not follow a fixed deterministic clock. The evidence instead points to irregular and historically localized periodic structure. We find no evidence of a persistent 26-week component. We do find a time-varying annual component and a stronger biannual-scale component, with the most coherent episode running through the 2010s.

The methodological contribution itself is substantial and  extends the time-localized logic of \textcite{aguiar-conraria_cycles_2012} to a panel setting. Their wavelet approach shows why political cycles should not be forced into constant-period models. Our tensor-spectral approach keeps this insight but adds the cross-sectional structure required for protest-event data. It allows students of classicality to ask whether a component is shared across countries, when it is active, and which countries contribute most strongly to it.

The paper also moves beyond technical discussions of cycle measurements. Two empirical sections show the value of the new approach it introduces to the study of protest and social movement cycles. First, for theory building, as the results suggest that African protest activity contains annual and biannual-scale fluctuations embedded in broader waves of contention. These components are strongest after the late 2000s and especially in the 2010-2020 period--post 2008 financial crisis. The country loadings further show that the annual and biannual components are not driven by the same set of countries. This matters because theories of protest cycles often emphasize diffusion, contagion, and cross-national synchronization, but standard empirical tools either collapse the panel into an aggregate or analyze countries separately.

A second range of empirical applications focuses on theory testing, and uses the measures proposed by our new method to assess three longstanding debates in the study of protests. One of the is the issue of contagion across nations and sub regions of a given geographical ensemble. Another one is the impact of economic variables on protest cycle activity. A final one is the impact of cycle positionality (where individuals and the state find themselves in a cycle of protest determined by one start date and an upcoming end date), on protester behavior (more / less protesters going to the streets), and repression (both deadly, when the state kills people, and non deadly, when the state stiffles protesters but does not kill). 

We see this paper as a call to a new agenda of research on protests and social movements, but also on all matter of variables akin to the sparse and irregular event count data. By bringing to the table this new measure of the cyclical dynamic of protests we reinvigorate an already dynamic interest on protests, and revive some of its strands (like the protest cycle and repression literature \autocite{brockett_protest-cycle_1993}). We do so by offering a simple measurement scholars can use to avoid falling into the trap of assuming protests happen independently of one another \autocite{kurtz_does_2022}.

%%%%%%%%%%%%%%%%%%%%%%%%%%%%%%%%%%%%%%%%%   Bibliography    %%%%%%%%%%%%%%%%%%%%%%%%%%%%%%%%%%%%%%%%%  
\pagebreak 
\printbibliography

@article{lu_tensor_2020,
	title = {Tensor {Robust} {Principal} {Component} {Analysis} with a {New} {Tensor} {Nuclear} {Norm}},
	volume = {42},
	issn = {1939-3539},
	url = {https://ieeexplore.ieee.org/abstract/document/8606166},
	doi = {10.1109/TPAMI.2019.2891760},
	number = {4},
	urldate = {2026-06-29},
	journal = {IEEE Transactions on Pattern Analysis and Machine Intelligence},
	author = {Lu, Canyi and Feng, Jiashi and Chen, Yudong and Liu, Wei and Lin, Zhouchen and Yan, Shuicheng},
	month = apr,
	year = {2020},
	pages = {925--938},
}

@article{kilmer_factorization_2011,
	series = {Special {Issue}: {Dedication} to {Pete} {Stewart} on the occasion of his 70th birthday},
	title = {Factorization strategies for third-order tensors},
	volume = {435},
	issn = {0024-3795},
	url = {https://www.sciencedirect.com/science/article/pii/S0024379510004830},
	doi = {10.1016/j.laa.2010.09.020},
	number = {3},
	urldate = {2026-04-29},
	journal = {Linear Algebra and its Applications},
	author = {Kilmer, Misha E. and Martin, Carla D.},
	month = aug,
	year = {2011},
	pages = {641--658},
}

@article{kolda_tensor_2009,
	title = {Tensor {Decompositions} and {Applications}},
	volume = {51},
	issn = {0036-1445},
	url = {https://epubs.siam.org/doi/abs/10.1137/07070111x},
	doi = {10.1137/07070111X},
	number = {3},
	urldate = {2026-04-29},
	journal = {SIAM Review},
	publisher = {Society for Industrial and Applied Mathematics},
	author = {Kolda, Tamara G. and Bader, Brett W.},
	month = aug,
	year = {2009},
	pages = {455--500},
}

@article{fyfe_causal_2024,
	title = {Causal {Evidence} for {Theories} of {Contagious} {Civil} {Unrest}},
	volume = {68},
	issn = {0020-8833},
	url = {https://doi.org/10.1093/isq/sqae124},
	doi = {10.1093/isq/sqae124},
	number = {4},
	urldate = {2026-04-29},
	journal = {International Studies Quarterly},
	author = {Fyfe, Rebekah and Desmarais, Bruce},
	month = dec,
	year = {2024},
	pages = {sqae124},
}

@article{weyland_why_2019,
	title = {Why {Some} {Democracy} {Protests} {Do} {Diffuse}},
	volume = {63},
	issn = {0022-0027},
	url = {https://www.jstor.org/stable/48597329},
	number = {10},
	urldate = {2026-04-29},
	journal = {The Journal of Conflict Resolution},
	publisher = {Sage Publications, Inc.},
	author = {Weyland, Kurt},
	year = {2019},
	pages = {2390--2401},
}

@article{gonzalez-rostani_are_2026,
	title = {Are protests contagious? {The} dynamics of temporal and spatial diffusion of political protests},
	volume = {36},
	issn = {1745-7289},
	shorttitle = {Are protests contagious?},
	url = {https://doi.org/10.1080/17457289.2025.2504860},
	doi = {10.1080/17457289.2025.2504860},
	number = {2},
	urldate = {2026-04-29},
	journal = {Journal of Elections, Public Opinion and Parties},
	publisher = {Routledge},
	author = {González-Rostani, Valentina and Nonnemacher, Jeffrey},
	month = apr,
	year = {2026},
	note = {\_eprint: \url{https://doi.org/10.1080/17457289.2025.2504860}},
	pages = {527--541},
}

@article{mccarthy_resource_1977,
	title = {Resource {Mobilization} and {Social} {Movements}: {A} {Partial} {Theory}},
	volume = {82},
	issn = {0002-9602},
	shorttitle = {Resource {Mobilization} and {Social} {Movements}},
	url = {https://www.journals.uchicago.edu/doi/abs/10.1086/226464},
	doi = {10.1086/226464},
	number = {6},
	urldate = {2026-04-10},
	journal = {American Journal of Sociology},
	publisher = {The University of Chicago Press},
	author = {McCarthy, John D. and Zald, Mayer N.},
	month = may,
	year = {1977},
	pages = {1212--1241},
}

@article{lewis_repression_2025,
	title = {Repression, backlash, and the duration of protests in {Africa}},
	volume = {62},
	issn = {0022-3433},
	url = {https://doi.org/10.1177/00223433231186449},
	doi = {10.1177/00223433231186449},
	language = {EN},
	number = {1},
	urldate = {2025-08-07},
	journal = {Journal of Peace Research},
	publisher = {SAGE Publications Ltd},
	author = {Lewis, Jacob S and Ives, Brandon},
	month = jan,
	year = {2025},
	pages = {21--35},
}

@article{steinert-threlkeld_how_2022,
	title = {How {State} and {Protester} {Violence} {Affect} {Protest} {Dynamics}},
	volume = {84},
	issn = {0022-3816},
	url = {https://www.journals.uchicago.edu/doi/abs/10.1086/715600},
	doi = {10.1086/715600},
	number = {2},
	urldate = {2025-06-04},
	journal = {The Journal of Politics},
	publisher = {The University of Chicago Press},
	author = {Steinert-Threlkeld, Zachary C. and Chan, Alexander M. and Joo, Jungseock},
	month = apr,
	year = {2022},
	pages = {798--813},
}

@article{raleigh_introducing_2010,
	title = {Introducing {ACLED}: {An} {Armed} {Conflict} {Location} and {Event} {Dataset}},
	volume = {47},
	issn = {0022-3433},
	shorttitle = {Introducing {ACLED}},
	url = {https://doi.org/10.1177/0022343310378914},
	doi = {10.1177/0022343310378914},
	language = {EN},
	number = {5},
	urldate = {2025-05-12},
	journal = {Journal of Peace Research},
	publisher = {SAGE Publications Ltd},
	author = {Raleigh, Clionadh and Linke, rew and Hegre, Håvard and Karlsen, Joakim},
	month = sep,
	year = {2010},
	pages = {651--660},
}

@article{khawaja_repression_1993,
	title = {Repression and popular collective action: {Evidence} from the {West} {Bank}},
	volume = {8},
	issn = {1573-7861},
	shorttitle = {Repression and popular collective action},
	url = {https://doi.org/10.1007/BF01112330},
	doi = {10.1007/BF01112330},
	language = {en},
	number = {1},
	urldate = {2025-04-14},
	journal = {Sociological Forum},
	author = {Khawaja, Marwan},
	month = mar,
	year = {1993},
	pages = {47--71},
}

@article{brockett_protest-cycle_1993,
	title = {A {Protest}-{Cycle} {Resolution} of the {Repression}/{Popular}-{Protest} {Paradox}},
	volume = {17},
	issn = {0145-5532, 1527-8034},
	url = {https://www.cambridge.org/core/journals/social-science-history/article/abs/protestcycle-resolution-of-the-repressionpopularprotest-paradox/3675A7F67511D869245DE100143809E8},
	doi = {10.2307/1171433},
	language = {en},
	number = {3},
	urldate = {2024-11-18},
	journal = {Social Science History},
	author = {Brockett, Charles D.},
	month = oct,
	year = {1993},
	pages = {457--484},
}

@book{della_porta_clandestine_2013,
	address = {Cambridge},
	series = {Cambridge {Studies} in {Contentious} {Politics}},
	title = {Clandestine {Political} {Violence}},
	isbn = {978-0-521-19574-4},
	url = {https://www.cambridge.org/core/books/clandestine-political-violence/79E708148D611D2739D4F9FBDF5C03CC},
	doi = {10.1017/CBO9781139043144},
	urldate = {2021-09-15},
	publisher = {Cambridge University Press},
	author = {Della Porta, Donatella},
	year = {2013},
}

@article{konig_agenda_2022,
	title = {Agenda {Control} and {Timing} of {Bill} {Initiation}: {A} {Temporal} {Perspective} on {Coalition} {Governance} in {Parliamentary} {Democracies}},
	volume = {116},
	issn = {0003-0554, 1537-5943},
	shorttitle = {Agenda {Control} and {Timing} of {Bill} {Initiation}},
	url = {https://www.cambridge.org/core/journals/american-political-science-review/article/agenda-control-and-timing-of-bill-initiation-a-temporal-perspective-on-coalition-governance-in-parliamentary-democracies/A34146E7CC3D7093C6353D88A7D44378},
	doi = {10.1017/S0003055421000897},
	language = {en},
	number = {1},
	urldate = {2023-12-05},
	journal = {American Political Science Review},
	publisher = {Cambridge University Press},
	author = {König, Thomas and Lin, Nick and Lu, Xiao and Silva, Thiago N. and Yordanova, Nikoleta and Zudenkova, Galina},
	month = feb,
	year = {2022},
	pages = {231--248},
}

@article{kurtz_does_2022,
	title = {Does {Free}-{Market} {Reform} {Induce} {Protest}? {Selection}, {Post}-{Treatment} {Bias}, and {Depoliticization}},
	volume = {52},
	issn = {0007-1234, 1469-2112},
	shorttitle = {Does {Free}-{Market} {Reform} {Induce} {Protest}?},
	url = {https://www.cambridge.org/core/journals/british-journal-of-political-science/article/abs/does-freemarket-reform-induce-protest-selection-posttreatment-bias-and-depoliticization/69016C9E4276CCB22F3A0CA493FD7E68},
	doi = {10.1017/S0007123420000605},
	language = {en},
	number = {2},
	urldate = {2023-09-22},
	journal = {British Journal of Political Science},
	publisher = {Cambridge University Press},
	author = {Kurtz, Marcus J. and Lauretig, Adam},
	month = apr,
	year = {2022},
	pages = {968--976},
}

@article{merrill_cycles_2008,
	title = {Cycles in {American} {National} {Electoral} {Politics}, 1854–2006: {Statistical} {Evidence} and an {Explanatory} {Model}},
	volume = {102},
	issn = {1537-5943, 0003-0554},
	shorttitle = {Cycles in {American} {National} {Electoral} {Politics}, 1854–2006},
	url = {https://www.cambridge.org/core/journals/american-political-science-review/article/abs/cycles-in-american-national-electoral-politics-18542006-statistical-evidence-and-an-explanatory-model/934203CEF7DB40282A74A2A5F82DBAF9},
	doi = {10.1017/S0003055408080064},
	language = {en},
	number = {1},
	urldate = {2023-08-23},
	journal = {American Political Science Review},
	publisher = {Cambridge University Press},
	author = {Merrill, Samuel and Grofman, Bernard and Brunell, Thomas L.},
	month = feb,
	year = {2008},
	pages = {1--17},
}

@article{opp_repression_1990,
	title = {Repression, {Micromobilization}, and {Political} {Protest}},
	volume = {69},
	issn = {0037-7732},
	url = {http://www.jstor.org/stable/2579672},
	doi = {10.2307/2579672},
	number = {2},
	urldate = {2022-02-22},
	journal = {Social Forces},
	publisher = {Oxford University Press},
	author = {Opp, Karl-Dieter and Roehl, Wolfgang},
	year = {1990},
	pages = {521--547},
}

@article{steinert-threlkeld_how_2021,
	title = {How social networks affect the repression-dissent puzzle},
	volume = {16},
	issn = {1932-6203},
	url = {https://journals.plos.org/plosone/article?id=10.1371/journal.pone.0250784},
	doi = {10.1371/journal.pone.0250784},
	language = {en},
	number = {5},
	urldate = {2022-02-16},
	journal = {PLOS ONE},
	publisher = {Public Library of Science},
	author = {Steinert-Threlkeld, Shane and Steinert-Threlkeld, Zachary},
	month = may,
	year = {2021},
	pages = {e0250784},
}

@article{koopmans_political_2006,
	title = {Political {Claims} {Analysis}: {Integrating} {Protest} {Event} and {Political} {Discourse} {Approaches}},
	volume = {4},
	issn = {1086-671X},
	shorttitle = {Political {Claims} {Analysis}},
	url = {https://doi.org/10.17813/maiq.4.2.d7593370607l6756},
	doi = {10.17813/maiq.4.2.d7593370607l6756},
	number = {2},
	urldate = {2022-02-11},
	journal = {Mobilization: An International Quarterly},
	author = {Koopmans, Ruud and Statham, Paul},
	month = feb,
	year = {2006},
	pages = {203--221},
}

@article{jung_disentangling_2010,
	title = {Disentangling {Protest} {Cycles}: {An} {Event}-{History} {Analysis} of {New} {Social} {Movements} in {Western} {Europe}},
	volume = {15},
	issn = {1086-671X},
	shorttitle = {Disentangling {Protest} {Cycles}},
	url = {https://doi.org/10.17813/maiq.15.1.86260543m3110705},
	doi = {10.17813/maiq.15.1.86260543m3110705},
	number = {1},
	urldate = {2022-02-11},
	journal = {Mobilization: An International Quarterly},
	author = {Jung, Jai},
	month = apr,
	year = {2010},
	pages = {25--44},
}

@article{chang_structure_2021,
	title = {The {Structure} of {Protest} {Cycles}: {Inspiration} and {Bridging} in {South} {Korea}’s {Democracy} {Movement}},
	volume = {100},
	issn = {0037-7732},
	shorttitle = {The {Structure} of {Protest} {Cycles}},
	url = {https://doi.org/10.1093/sf/soaa130},
	doi = {10.1093/sf/soaa130},
	number = {2},
	urldate = {2022-02-11},
	journal = {Social Forces},
	author = {Chang, Paul Y and Lee, Kangsan},
	month = dec,
	year = {2021},
	pages = {879--904},
}

@article{ives_rallies_2020,
	title = {From {Rallies} to {Riots}: {Why} {Some} {Protests} {Become} {Violent}},
	volume = {64},
	issn = {0022-0027},
	shorttitle = {From {Rallies} to {Riots}},
	url = {https://doi.org/10.1177/0022002719887491},
	doi = {10.1177/0022002719887491},
	language = {en},
	number = {5},
	urldate = {2021-10-12},
	journal = {Journal of Conflict Resolution},
	publisher = {SAGE Publications Inc},
	author = {Ives, Brandon and Lewis, Jacob S.},
	month = may,
	year = {2020},
	pages = {958--986},
}

@article{norpoth_is_1995,
	title = {Is {Clinton} {Doomed}? {An} {Early} {Forecast} for 1996.},
	volume = {28},
	issn = {1537-5935, 1049-0965},
	shorttitle = {Is {Clinton} {Doomed}?},
	url = {https://www.cambridge.org/core/journals/ps-political-science-and-politics/article/abs/is-clinton-doomed-an-early-forecast-for-19961/ECC7A4C3D6DD9C96B85480FE45D49B3E},
	doi = {10.2307/420346},
	language = {en},
	number = {2},
	urldate = {2021-09-23},
	journal = {PS: Political Science \& Politics},
	publisher = {Cambridge University Press},
	author = {Norpoth, Helmut},
	year = {1995},
	pages = {201--207},
}

@article{merrill_british_2011,
	title = {Do {British} {Party} {Politics} {Exhibit} {Cycles}?},
	volume = {41},
	issn = {1469-2112, 0007-1234},
	url = {https://www.cambridge.org/core/journals/british-journal-of-political-science/article/abs/do-british-party-politics-exhibit-cycles/63F204773BAB56EDDDB35AA857B6DACE},
	doi = {10.1017/S000712341000030X},
	language = {en},
	number = {1},
	urldate = {2021-09-23},
	journal = {British Journal of Political Science},
	publisher = {Cambridge University Press},
	author = {Merrill, Samuel and Grofman, Bernard and Brunell, Thomas L.},
	month = jan,
	year = {2011},
	pages = {33--55},
}

@article{lebo_pm_2007,
	title = {The {PM} and the {Pendulum}: {Dynamic} {Forecasting} of {British} {Elections}},
	volume = {37},
	issn = {1469-2112, 0007-1234},
	shorttitle = {The {PM} and the {Pendulum}},
	url = {https://www.cambridge.org/core/journals/british-journal-of-political-science/article/abs/pm-and-the-pendulum-dynamic-forecasting-of-british-elections/13423D647F1BE428CDB0C5D40A115A90},
	doi = {10.1017/S000712340700004X},
	language = {en},
	number = {1},
	urldate = {2021-09-23},
	journal = {British Journal of Political Science},
	publisher = {Cambridge University Press},
	author = {Lebo, Matthew J. and Norpoth, Helmut},
	month = jan,
	year = {2007},
	pages = {71--87},
}

@book{goldstein_long_1988,
	address = {New Haven},
	title = {Long {Cycles}: {Prosperity} and {War} in the {Modern} {Age}},
	isbn = {978-0-300-04112-5},
	shorttitle = {Long {Cycles}},
	language = {Anglais},
	publisher = {Yale University Press},
	author = {Goldstein, Joshua S.},
	year = {1988},
}

@article{beck_illusion_1991,
	title = {The {Illusion} of {Cycles} in {International} {Relations}},
	volume = {35},
	issn = {0020-8833},
	url = {https://doi.org/10.2307/2600950},
	doi = {10.2307/2600950},
	number = {4},
	urldate = {2021-09-23},
	journal = {International Studies Quarterly},
	author = {Beck, Nathaniel},
	month = dec,
	year = {1991},
	pages = {455--476},
}

@incollection{weakliem_time_2010,
	address = {New York},
	title = {Time {Series} {Analysis} of {Political} {Change}},
	booktitle = {Handbook of {Politics}: {State} and {Society} in {Global} {Perspective}},
	publisher = {Springer},
	author = {Weakliem, David L.},
	editor = {Leicht, Kevin T. and Jenkins, J. Craig},
	year = {2010},
	pages = {637--51},
}

@article{saez_political_2010,
	title = {Political {Cycles}, {Political} {Institutions} and {Public} {Expenditure} in {India}, 1980–2000},
	volume = {40},
	issn = {1469-2112, 0007-1234},
	url = {https://www.cambridge.org/core/journals/british-journal-of-political-science/article/abs/political-cycles-political-institutions-and-public-expenditure-in-india-19802000/C6384169F0E687FA6BB383F9F08C30C7},
	doi = {10.1017/S0007123409990226},
	language = {en},
	number = {1},
	urldate = {2021-09-22},
	journal = {British Journal of Political Science},
	publisher = {Cambridge University Press},
	author = {Sáez, Lawrence and Sinha, Aseema},
	month = jan,
	year = {2010},
	pages = {91--113},
}

@article{aguiar-conraria_cycles_2012,
	title = {Cycles in {Politics}: {Wavelet} {Analysis} of {Political} {Time} {Series}},
	volume = {56},
	issn = {1540-5907},
	shorttitle = {Cycles in {Politics}},
	url = {https://onlinelibrary.wiley.com/doi/abs/10.1111/j.1540-5907.2011.00566.x},
	doi = {10.1111/j.1540-5907.2011.00566.x},
	language = {en},
	number = {2},
	urldate = {2021-09-22},
	journal = {American Journal of Political Science},
	author = {Aguiar-Conraria, Luís and Magalhães, Pedro C. and Soares, Maria Joana},
	year = {2012},
	note = {\_eprint: \url{https://onlinelibrary.wiley.com/doi/pdf/10.1111/j.1540-5907.2011.00566.x}},
	pages = {500--518},
}

@article{vergne_democracy_2009,
	title = {Democracy, elections and allocation of public expenditures in developing countries},
	volume = {25},
	issn = {0176-2680},
	url = {https://www.sciencedirect.com/science/article/pii/S0176268008000748},
	doi = {10.1016/j.ejpoleco.2008.09.003},
	language = {en},
	number = {1},
	urldate = {2021-09-22},
	journal = {European Journal of Political Economy},
	author = {Vergne, Clémence},
	month = mar,
	year = {2009},
	pages = {63--77},
}

@article{kohno_study_1990,
	title = {A {Study} of the {Electoral} {Business} {Cycle} in {Japan}: {Elections} and {Government} {Spending} on {Public} {Construction}},
	volume = {22},
	issn = {0010-4159},
	shorttitle = {A {Study} of the {Electoral} {Business} {Cycle} in {Japan}},
	url = {http://www.jstor.org/stable/422311},
	doi = {10.2307/422311},
	number = {2},
	urldate = {2021-09-22},
	journal = {Comparative Politics},
	publisher = {Comparative Politics, Ph.D. Programs in Political Science, City University of New York},
	author = {Kohno, Masaru and Nishizawa, Yoshitaka},
	year = {1990},
	pages = {151--166},
}

@article{pierskalla_unpaved_2018,
	title = {Unpaved {Road} {Ahead}: {The} {Consequences} of {Election} {Cycles} for {Capital} {Expenditures}},
	volume = {80},
	issn = {0022-3816},
	shorttitle = {Unpaved {Road} {Ahead}},
	url = {https://www.journals.uchicago.edu/doi/full/10.1086/694547},
	doi = {10.1086/694547},
	number = {2},
	urldate = {2021-09-22},
	journal = {The Journal of Politics},
	publisher = {The University of Chicago Press},
	author = {Pierskalla, Jan H. and Sacks, Audrey},
	month = apr,
	year = {2018},
	pages = {510--524},
}

@article{shi_political_2006,
	title = {Political budget cycles: {Do} they differ across countries and why?},
	volume = {90},
	issn = {0047-2727},
	shorttitle = {Political budget cycles},
	url = {https://www.sciencedirect.com/science/article/pii/S004727270500143X},
	doi = {10.1016/j.jpubeco.2005.09.009},
	language = {en},
	number = {8},
	urldate = {2021-09-21},
	journal = {Journal of Public Economics},
	author = {Shi, Min and Svensson, Jakob},
	month = sep,
	year = {2006},
	pages = {1367--1389},
}

@incollection{della_porta_competitive_2014,
	title = {Competitive {Escalation} {During} {Protest} {Cycles}: {Comparing} {Left}-wing and {Religious} {Conflicts}},
	isbn = {978-1-315-57832-3},
	shorttitle = {Competitive {Escalation} {During} {Protest} {Cycles}},
	booktitle = {Dynamics of {Political} {Violence}},
	publisher = {Routledge},
	author = {Della Porta, Donatella},
	year = {2014},
	note = {Num Pages: 22},
}

@article{mcdonnell_dynamic_2015,
	title = {A {Dynamic} {Process} {Model} of {Private} {Politics}: {Activist} {Targeting} and {Corporate} {Receptivity} to {Social} {Challenges}},
	volume = {80},
	issn = {0003-1224},
	shorttitle = {A {Dynamic} {Process} {Model} of {Private} {Politics}},
	url = {https://doi.org/10.1177/0003122415581335},
	doi = {10.1177/0003122415581335},
	language = {en},
	number = {3},
	urldate = {2021-09-15},
	journal = {American Sociological Review},
	publisher = {SAGE Publications Inc},
	author = {McDonnell, Mary-Hunter and King, Brayden G and Soule, Sarah A.},
	month = jun,
	year = {2015},
	pages = {654--678},
}

@article{milkman_new_2017,
	title = {A {New} {Political} {Generation}: {Millennials} and the {Post}-2008 {Wave} of {Protest}},
	volume = {82},
	issn = {0003-1224},
	shorttitle = {A {New} {Political} {Generation}},
	url = {https://doi.org/10.1177/0003122416681031},
	doi = {10.1177/0003122416681031},
	language = {en},
	number = {1},
	urldate = {2021-09-15},
	journal = {American Sociological Review},
	publisher = {SAGE Publications Inc},
	author = {Milkman, Ruth},
	month = feb,
	year = {2017},
	pages = {1--31},
}

@article{han_political_2021,
	title = {Political {Budgetary} {Cycles} in {Autocratic} {Redistribution}},
	issn = {0010-4140},
	url = {https://doi.org/10.1177/00104140211036038},
	doi = {10.1177/00104140211036038},
	language = {en},
	urldate = {2021-09-13},
	journal = {Comparative Political Studies},
	publisher = {SAGE Publications Inc},
	author = {Han, Kangwook},
	month = aug,
	year = {2021},
	pages = {00104140211036038},
}

@article{tertytchnaya_electoral_2020,
	title = {Electoral {Protests} and {Political} {Attitudes} under {Electoral} {Authoritarianism}},
	volume = {82},
	issn = {0022-3816},
	url = {https://www.journals.uchicago.edu/doi/10.1086/705815},
	doi = {10.1086/705815},
	number = {1},
	urldate = {2021-09-08},
	journal = {The Journal of Politics},
	publisher = {The University of Chicago Press},
	author = {Tertytchnaya, Katerina and Lankina, Tomila},
	month = jan,
	year = {2020},
	pages = {285--299},
}

@article{michelitch_electoral_2018,
	title = {Electoral {Cycle} {Fluctuations} in {Partisanship}: {Global} {Evidence} from {Eighty}-{Six} {Countries}},
	copyright = {© 2018 by the Southern Political Science Association. All rights reserved.},
	issn = {0022-3816},
	shorttitle = {Electoral {Cycle} {Fluctuations} in {Partisanship}},
	url = {https://www.journals.uchicago.edu/doi/abs/10.1086/694783},
	doi = {10.1086/694783},
	language = {en},
	urldate = {2021-09-08},
	journal = {The Journal of Politics},
	publisher = {University of Chicago PressChicago, IL},
	author = {Michelitch, Kristin and Utych, Stephen},
	month = feb,
	year = {2018},
}

@article{reuter_legislatures_2015,
	title = {Legislatures, {Cooptation}, and {Social} {Protest} in {Contemporary} {Authoritarian} {Regimes}},
	copyright = {© 2015 by the Southern Political Science Association. All rights reserved.},
	issn = {0022-3816},
	url = {https://www.journals.uchicago.edu/doi/abs/10.1086/678390},
	doi = {10.1086/678390},
	language = {en},
	urldate = {2021-09-08},
	journal = {The Journal of Politics},
	publisher = {University of Chicago PressChicago, IL},
	author = {Reuter, Ora John and Robertson, Graeme B.},
	month = jun,
	year = {2015},
}

@article{goren_pliable_2021,
	title = {Pliable {Prejudice}: {The} {Case} of {Welfare}},
	volume = {n/a},
	issn = {1540-5907},
	shorttitle = {Pliable {Prejudice}},
	url = {https://onlinelibrary.wiley.com/doi/abs/10.1111/ajps.12652},
	doi = {10.1111/ajps.12652},
	language = {en},
	number = {n/a},
	urldate = {2021-09-08},
	journal = {American Journal of Political Science},
	author = {Goren, Paul},
	year = {2021},
	note = {\_eprint: \url{https://onlinelibrary.wiley.com/doi/pdf/10.1111/ajps.12652}},
}

@article{swart_league_1995,
	title = {The {League} of {Nations} and the {Irish} {Question}:},
	volume = {36},
	issn = {1533-8525},
	shorttitle = {The {League} of {Nations} and the {Irish} {Question}},
	url = {https://onlinelibrary.wiley.com/doi/abs/10.1111/j.1533-8525.1995.tb00448.x},
	doi = {10.1111/j.1533-8525.1995.tb00448.x},
	language = {en},
	number = {3},
	urldate = {2021-09-07},
	journal = {The Sociological Quarterly},
	author = {Swart, William J.},
	year = {1995},
	note = {\_eprint: \url{https://onlinelibrary.wiley.com/doi/pdf/10.1111/j.1533-8525.1995.tb00448.x}},
	pages = {465--481},
}

@article{jacobsson_after_2015,
	title = {After a {Cycle} of {Contention}: {Post}-{Gothenburg} {Strategies} of {Left}-{Libertarian} {Activists} in {Sweden}},
	volume = {14},
	issn = {1474-2837},
	shorttitle = {After a {Cycle} of {Contention}},
	url = {https://doi.org/10.1080/14742837.2015.1027763},
	doi = {10.1080/14742837.2015.1027763},
	number = {6},
	urldate = {2021-09-07},
	journal = {Social Movement Studies},
	publisher = {Routledge},
	author = {Jacobsson, Kerstin and Sörbom, Adrienne},
	month = nov,
	year = {2015},
	note = {\_eprint: \url{https://doi.org/10.1080/14742837.2015.1027763}},
	pages = {713--732},
}

@article{taylor_social_1989,
	title = {Social {Movement} {Continuity}: {The} {Women}'s {Movement} in {Abeyance}},
	volume = {54},
	issn = {0003-1224},
	shorttitle = {Social {Movement} {Continuity}},
	url = {https://www.jstor.org/stable/2117752},
	doi = {10.2307/2117752},
	number = {5},
	urldate = {2021-09-07},
	journal = {American Sociological Review},
	publisher = {[American Sociological Association, Sage Publications, Inc.]},
	author = {Taylor, Verta},
	year = {1989},
	pages = {761--775},
}

@article{ghaziani_cycles_2016,
	title = {Cycles of {Sameness} and {Difference} in {LGBT} {Social} {Movements}},
	volume = {42},
	url = {https://doi.org/10.1146/annurev-soc-073014-112352},
	doi = {10.1146/annurev-soc-073014-112352},
	number = {1},
	urldate = {2021-09-07},
	journal = {Annual Review of Sociology},
	author = {Ghaziani, Amin and Taylor, Verta and Stone, Amy},
	year = {2016},
	note = {\_eprint: \url{https://doi.org/10.1146/annurev-soc-073014-112352}},
	pages = {165--183},
}

@article{liu_digital_2016,
	title = {Digital {Media}, {Cycle} of {Contention}, and {Sustainability} of {Environmental} {Activism}: {The} {Case} of {Anti}-{PX} {Protests} in {China}},
	volume = {19},
	issn = {1520-5436},
	shorttitle = {Digital {Media}, {Cycle} of {Contention}, and {Sustainability} of {Environmental} {Activism}},
	url = {https://doi.org/10.1080/15205436.2016.1203954},
	doi = {10.1080/15205436.2016.1203954},
	number = {5},
	urldate = {2021-09-07},
	journal = {Mass Communication and Society},
	publisher = {Routledge},
	author = {Liu, Jun},
	month = sep,
	year = {2016},
	note = {\_eprint: \url{https://doi.org/10.1080/15205436.2016.1203954}},
	pages = {604--625},
}

@incollection{della_porta_protest_2013,
	title = {Protest {Cycles} and {Waves}},
	isbn = {978-0-470-67487-1},
	url = {https://onlinelibrary.wiley.com/doi/abs/10.1002/9780470674871.wbespm168},
	doi = {10.1002/9780470674871.wbespm168},
	language = {en},
	urldate = {2021-09-06},
	booktitle = {The {Wiley}-{Blackwell} {Encyclopedia} of {Social} and {Political} {Movements}},
	publisher = {American Cancer Society},
	author = {Della Porta, Donatella},
	year = {2013},
	note = {\_eprint: \url{https://onlinelibrary.wiley.com/doi/pdf/10.1002/9780470674871.wbespm168}},
}

@book{tilly_rebellious_1975,
	address = {Cambridge},
	edition = {First Edition},
	title = {The {Rebellious} {Century}: 1830–1930},
	isbn = {978-0-674-74955-9},
	shorttitle = {The {Rebellious} {Century}},
	language = {English},
	publisher = {Harvard University Press},
	author = {Tilly, Charles and Tilly, Louise and Tilly, Richard},
	month = jan,
	year = {1975},
}

@book{tilly_mobilization_1978,
	address = {Reading, Mass},
	title = {From {Mobilization} to {Revolution}},
	isbn = {978-0-201-07571-7},
	language = {Anglais},
	publisher = {Longman Higher Education},
	author = {Tilly, Charles},
	year = {1978},
}

@article{della_porta_unwanted_1986,
	title = {Unwanted children: {Political} violence and the cycle of protest in {Italy}, 1966–1973},
	volume = {14},
	issn = {1475-6765},
	shorttitle = {Unwanted children},
	url = {https://ejpr.onlinelibrary.wiley.com/doi/abs/10.1111/j.1475-6765.1986.tb00852.x},
	doi = {10.1111/j.1475-6765.1986.tb00852.x},
	language = {en},
	number = {5-6},
	urldate = {2021-09-07},
	journal = {European Journal of Political Research},
	author = {Della Porta, Donatella and Tarrow, Sidney},
	year = {1986},
	note = {\_eprint: \url{https://ejpr.onlinelibrary.wiley.com/doi/pdf/10.1111/j.1475-6765.1986.tb00852.x}},
	pages = {607--632},
}

@book{tarrow_struggling_1983,
	title = {Struggling to {Reform}: {Social} {Movements} and {Policy} {Change} {During} {Cycles} of {Protest}},
	shorttitle = {Struggling to {Reform}},
	publisher = {Cornell University Press},
	author = {Tarrow, Sidney},
	month = jan,
	year = {1983},
}

@book{shorter_strikes_1974,
	address = {London, New York},
	edition = {1St Edition},
	title = {Strikes in {France} 1830–1968},
	isbn = {978-0-521-20293-0},
	language = {English},
	publisher = {Cambridge University Press},
	author = {Shorter, Edward and Tilly, Charles},
	month = aug,
	year = {1974},
}

@book{klapp_currents_1972,
	address = {New York},
	title = {Currents of {Unrest}: {An} {Introduction} to {Collective} {Behavior}},
	isbn = {978-0-03-085305-0},
	shorttitle = {Currents of {Unrest}},
	language = {English},
	publisher = {Holt Rinehart and Winston},
	author = {Klapp, Orrin Edgar},
	month = jan,
	year = {1972},
}

@incollection{lee_collective_1951,
	address = {New York},
	title = {Collective {Behavior}},
	booktitle = {Principles of {Sociology}},
	publisher = {Barnes \& Noble},
	author = {Blumer, H.},
	editor = {Lee, A. M.},
	year = {1951},
	pages = {67--121},
}

@incollection{mueller_master_1992,
	address = {USA},
	title = {Master {Frames} and {Cycles} of {Protest}},
	isbn = {978-0-300-05486-6},
	language = {en},
	booktitle = {Frontiers in {Social} {Movement} {Theory}},
	publisher = {Yale University Press},
	author = {Snow, David A. and Benford, Robert D.},
	editor = {Mueller, Carol McClurg},
	month = jan,
	year = {1992},
	note = {Google-Books-ID: 2kxcGwv2\_u4C},
	pages = {133--223},
}

@article{staggenborg_social_1998,
	title = {Social {Movement} {Communities} and {Cycles} of {Protest}: {The} {Emergence} and {Maintenance} of a {Local} {Women}'s {Movement}},
	volume = {45},
	issn = {0037-7791},
	shorttitle = {Social {Movement} {Communities} and {Cycles} of {Protest}},
	url = {http://www.jstor.org/stable/3097243},
	doi = {10.2307/3097243},
	number = {2},
	urldate = {2021-09-06},
	journal = {Social Problems},
	publisher = {[Oxford University Press, Society for the Study of Social Problems]},
	author = {Staggenborg, Suzanne},
	year = {1998},
	pages = {180--204},
}

@inproceedings{oliver_diffusion_1998,
	address = {Montreal},
	title = {Diffusion {Models} of {Cycles} of {Protest} as a {Theory} of {Social} {Movements}},
	url = {https://www.semanticscholar.org/paper/Diffusion-Models-of-Cycles-of-Protest-as-a-Theory-Oliver-Myers/21a4317f854f2419b7571f5f46072b0c1244da22},
	language = {en},
	urldate = {2021-09-06},
	booktitle = {Social movements, collective action, and social change},
	author = {Oliver, P. and Myers, D. J.},
	year = {1998},
}

@inproceedings{estanque_new_2013,
	title = {The new global cycle of protest and the portuguese case},
	volume = {12},
	copyright = {openAccess},
	issn = {1618-5293},
	url = {https://estudogeral.sib.uc.pt/handle/10316/43838},
	doi = {10.4119/UNIBI/jsse-v12-i1-1217},
	language = {eng},
	number = {1},
	urldate = {2021-09-03},
	booktitle = {Journal of {Social} {Science} {Education}},
	publisher = {Sowi-online},
	author = {Estanque, Elísio and Costa, Hermes Augusto and Soeiro, José},
	year = {2013},
	note = {Accepted: 2017-10-10T17:12:26Z},
	pages = {31--40},
}

@incollection{tarrow_cycles_1998,
	address = {Cambridge},
	edition = {2},
	series = {Cambridge {Studies} in {Comparative} {Politics}},
	title = {Cycles of {Contention}},
	isbn = {978-0-511-81324-5},
	url = {https://www.cambridge.org/core/books/power-in-movement/cycles-of-contention/4822FECC7E62E9D1D067235F6F03B027},
	doi = {10.1017/CBO9780511813245.011},
	urldate = {2021-09-02},
	booktitle = {Power in {Movement}: {Social} {Movements} and {Contentious} {Politics}},
	publisher = {Cambridge University Press},
	editor = {Tarrow, Sidney},
	year = {1998},
	pages = {141--160},
}

@article{gonzalez-bailon_broadcasters_2013,
	title = {Broadcasters and {Hidden} {Influentials} in {Online} {Protest} {Diffusion}},
	volume = {57},
	issn = {0002-7642},
	url = {https://doi.org/10.1177/0002764213479371},
	doi = {10.1177/0002764213479371},
	language = {en},
	number = {7},
	urldate = {2021-09-02},
	journal = {American Behavioral Scientist},
	publisher = {SAGE Publications Inc},
	author = {González-Bailón, Sandra and Borge-Holthoefer, Javier and Moreno, Yamir},
	month = jul,
	year = {2013},
	pages = {943--965},
}

@incollection{mcadam_initiator_1995,
	address = {USA: Duke University Press},
	title = {"{Initiator}" and "{Spin} {Off}" {Movements}: {Diffusion} {Processes} in {Protest} {Cycles}},
	booktitle = {Repertoires and {Cycles} of {Collective} {Action}},
	author = {McAdam, Doug},
	editor = {Traugott, Mark},
	year = {1995},
	pages = {217--241},
}

@article{earl_dynamics_2010,
	title = {The {Dynamics} of {Protest}-{Related} {Diffusion} on the {Web}},
	volume = {13},
	issn = {1369-118X},
	url = {https://doi.org/10.1080/13691180902934170},
	doi = {10.1080/13691180902934170},
	number = {2},
	urldate = {2021-08-31},
	journal = {Information, Communication \& Society},
	publisher = {Routledge},
	author = {Earl, Jennifer},
	month = mar,
	year = {2010},
	note = {\_eprint: \url{https://doi.org/10.1080/13691180902934170}},
	pages = {209--225},
}

@article{steinert-threlkeld_longitudinal_2017,
	title = {Longitudinal {Network} {Centrality} {Using} {Incomplete} {Data}},
	volume = {25},
	issn = {1047-1987, 1476-4989},
	url = {http://www.cambridge.org/core/journals/political-analysis/article/longitudinal-network-centrality-using-incomplete-data/D2D59F17EB02D8F4B996EB65B05899F0},
	doi = {10.1017/pan.2017.6},
	language = {en},
	number = {3},
	urldate = {2020-05-14},
	journal = {Political Analysis},
	publisher = {Cambridge University Press},
	author = {Steinert-Threlkeld, Zachary C.},
	month = jul,
	year = {2017},
	pages = {308--328},
}

@article{steinert-threlkeld_spontaneous_2017,
	title = {Spontaneous {Collective} {Action}: {Peripheral} {Mobilization} {During} the {Arab} {Spring}},
	volume = {111},
	issn = {0003-0554, 1537-5943},
	shorttitle = {Spontaneous {Collective} {Action}},
	url = {http://www.cambridge.org/core/journals/american-political-science-review/article/spontaneous-collective-action-peripheral-mobilization-during-the-arab-spring/2E9A10C26CA53918CCAD479E6F7E4646},
	doi = {10.1017/S0003055416000769},
	language = {en},
	number = {2},
	urldate = {2020-05-14},
	journal = {American Political Science Review},
	publisher = {Cambridge University Press},
	author = {Steinert-Threlkeld, Zachary C.},
	month = may,
	year = {2017},
	pages = {379--403},
}

@article{rane_social_2012,
	title = {Social media, social movements and the diffusion of ideas in the {Arab} uprisings},
	volume = {18},
	issn = {1321-6597},
	url = {https://doi.org/10.1080/13216597.2012.662168},
	doi = {10.1080/13216597.2012.662168},
	number = {1},
	urldate = {2018-07-25},
	journal = {The Journal of International Communication},
	author = {Rane, Halim and Salem, Sumra},
	month = apr,
	year = {2012},
	pages = {97--111},
}
%%%%%%%%%%%%%%%%%%%%%%%%%%%%%%%%%%%%%%%%% 

%%%%%%%%%%%%%%%%%%%%%%%%%%%%%%%%%%%%%%%%%       Appendix    %%%%%%%%%%%%%%%%%%%%%%%%%%%%%%%%%%%%%%%%% 

\clearpage
\appendix
\pagenumbering{arabic}

\renewcommand\thefigure{A\arabic{figure}} 
\setcounter{figure}{0}

\renewcommand\thefigure{A\arabic{figure}} 
\setcounter{figure}{0} 

\renewcommand\thesection{S\arabic{section}}
\renewcommand{\thesubsection}{S\arabic{section}.\arabic{subsection}}
\setcounter{section}{0} 

\renewcommand\thetable{A\arabic{table}}
\setcounter{table}{0}

\renewcommand\thefootnote{\arabic{footnote}}
\setcounter{footnote}{0}

\setcounter{page}{1}

\begin{center}
{\Large \textbf{Appendix} \\ 
Finding Lorelei? A Tensor-Spectral Approach to Protest Cycles}
\end{center}

\bigskip 

\startcontents[appendix]   % START collecting

% --- Now print ToC ---
\printcontents[appendix]{l}{1}{\section*{Appendix Table of Contents}}

\newpage

\section{Descriptive Statistics}\label{AppendixA}

\subsection{Country Specific Protest Cycles}
\renewcommand{\thesubfigure}{\arabic{subfigure}}
\footnotesize
\begin{figure}[H]
    \centering
    \subfloat[Algeria]{\includegraphics[width=0.4\textwidth]{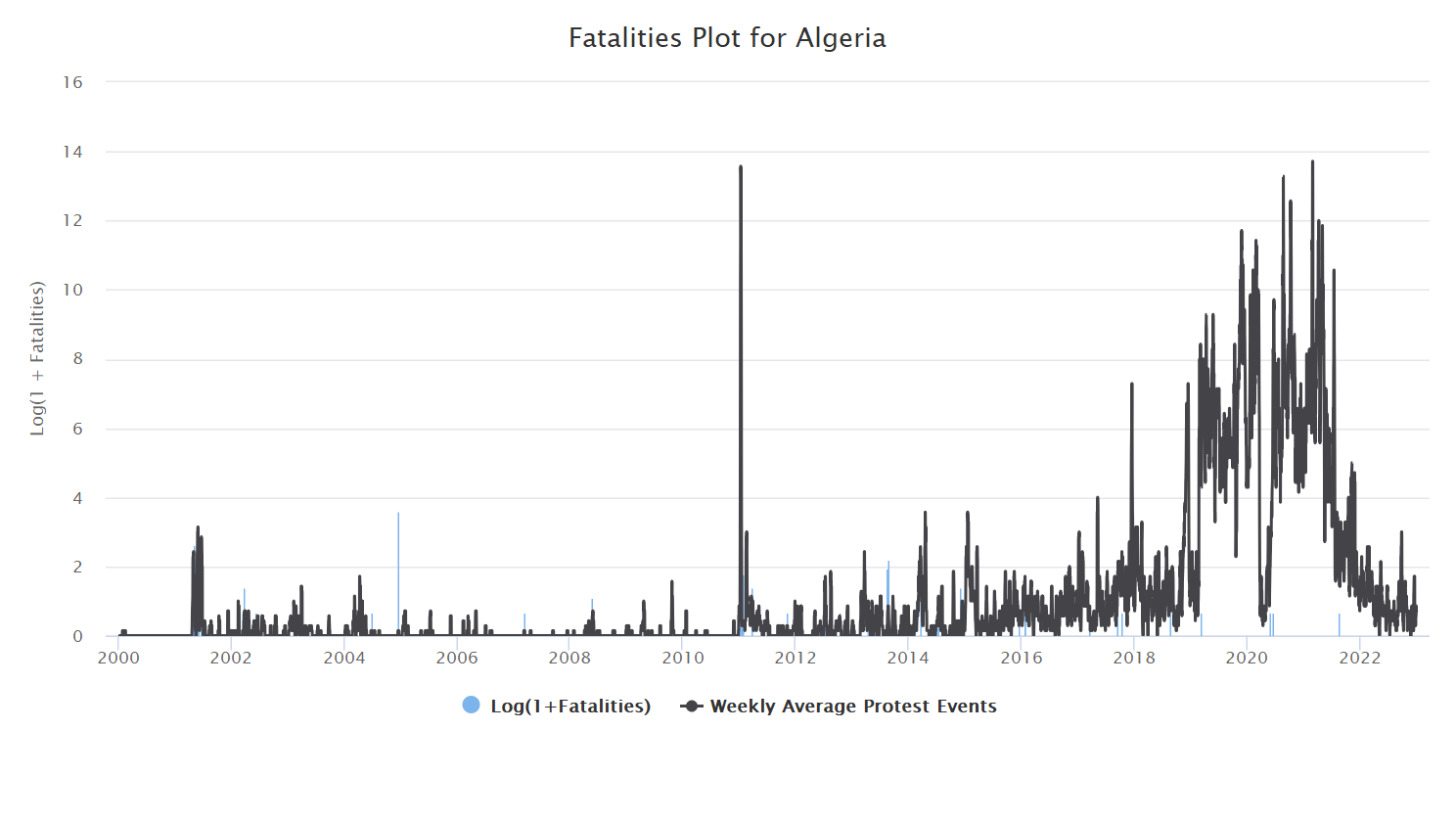}}
    \subfloat[Angola]{\includegraphics[width=0.4\textwidth]{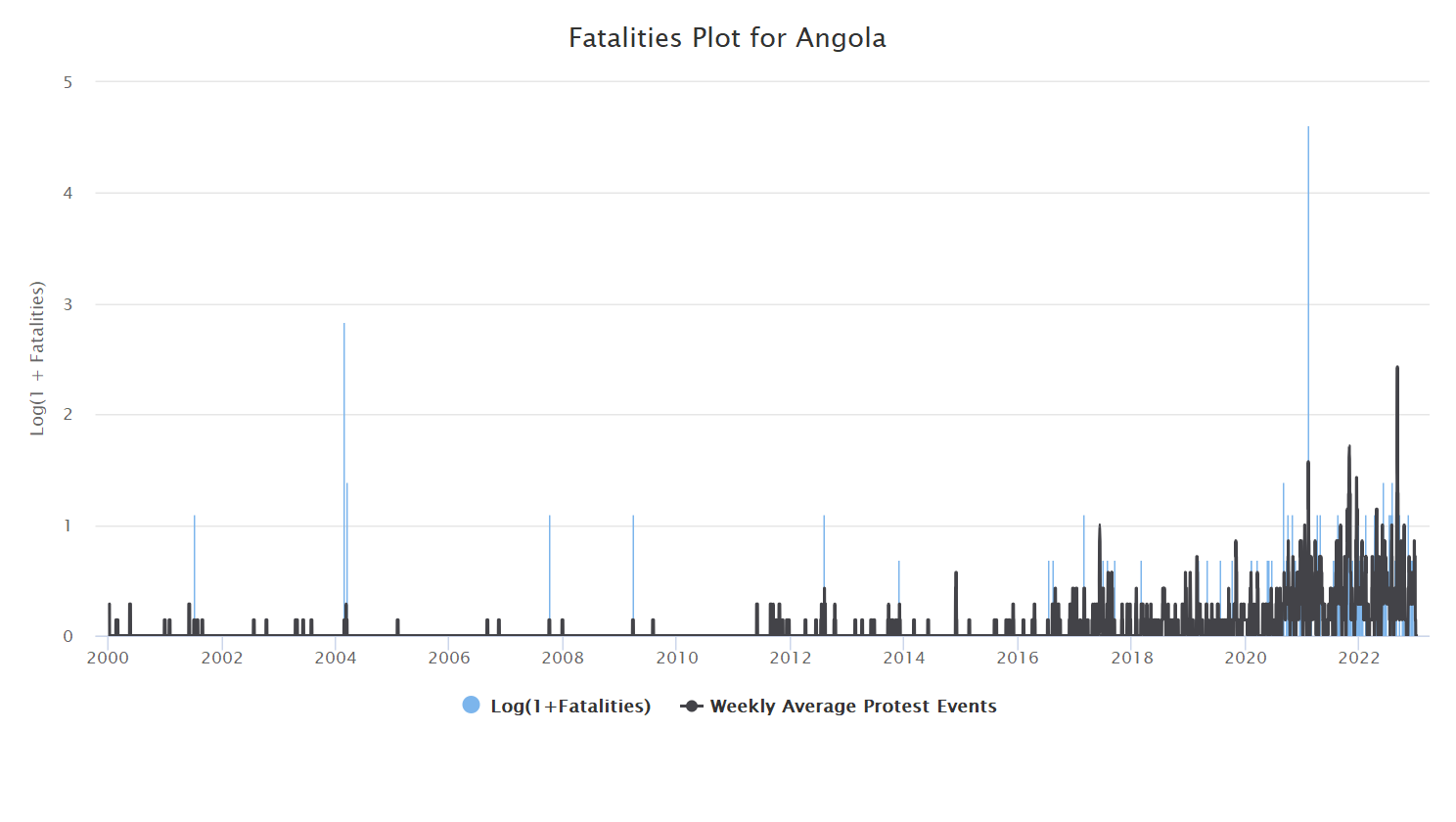}}\\
    \subfloat[Benin]{\includegraphics[width=0.4\textwidth]{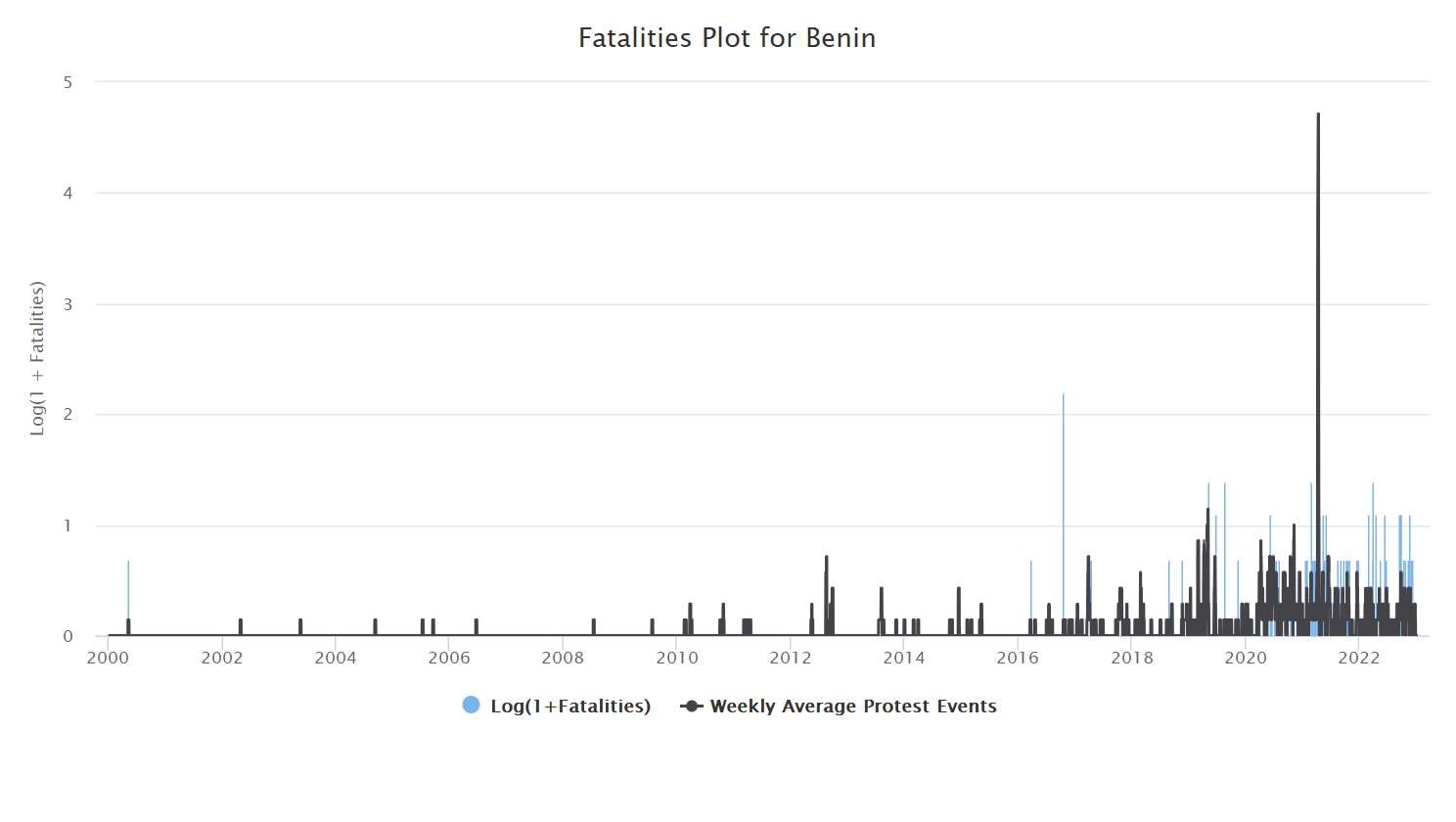}}
    \subfloat[Botswana]{\includegraphics[width=0.4\textwidth]{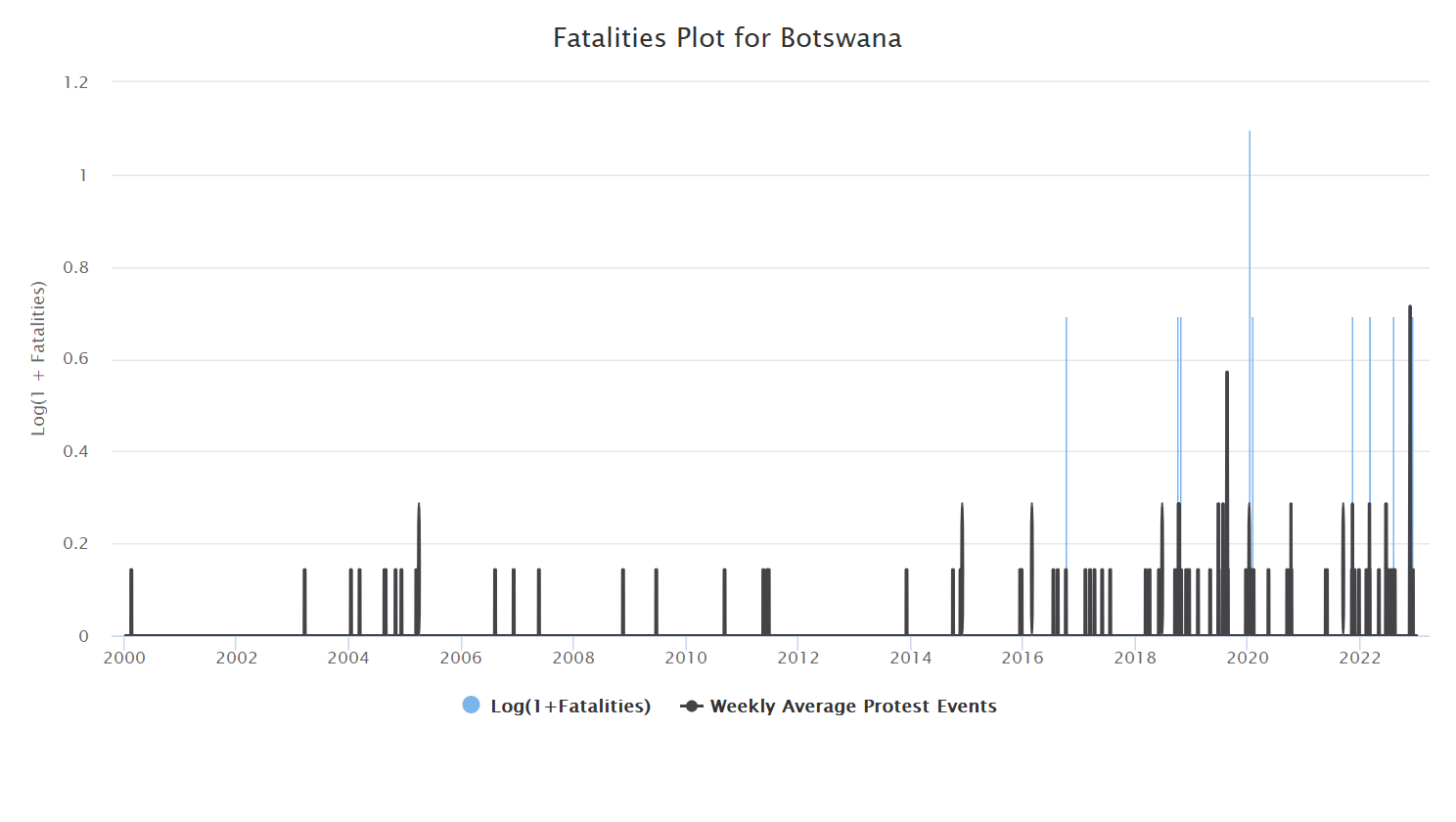}}\\
    \subfloat[Burkina Faso]{\includegraphics[width=0.4\textwidth]{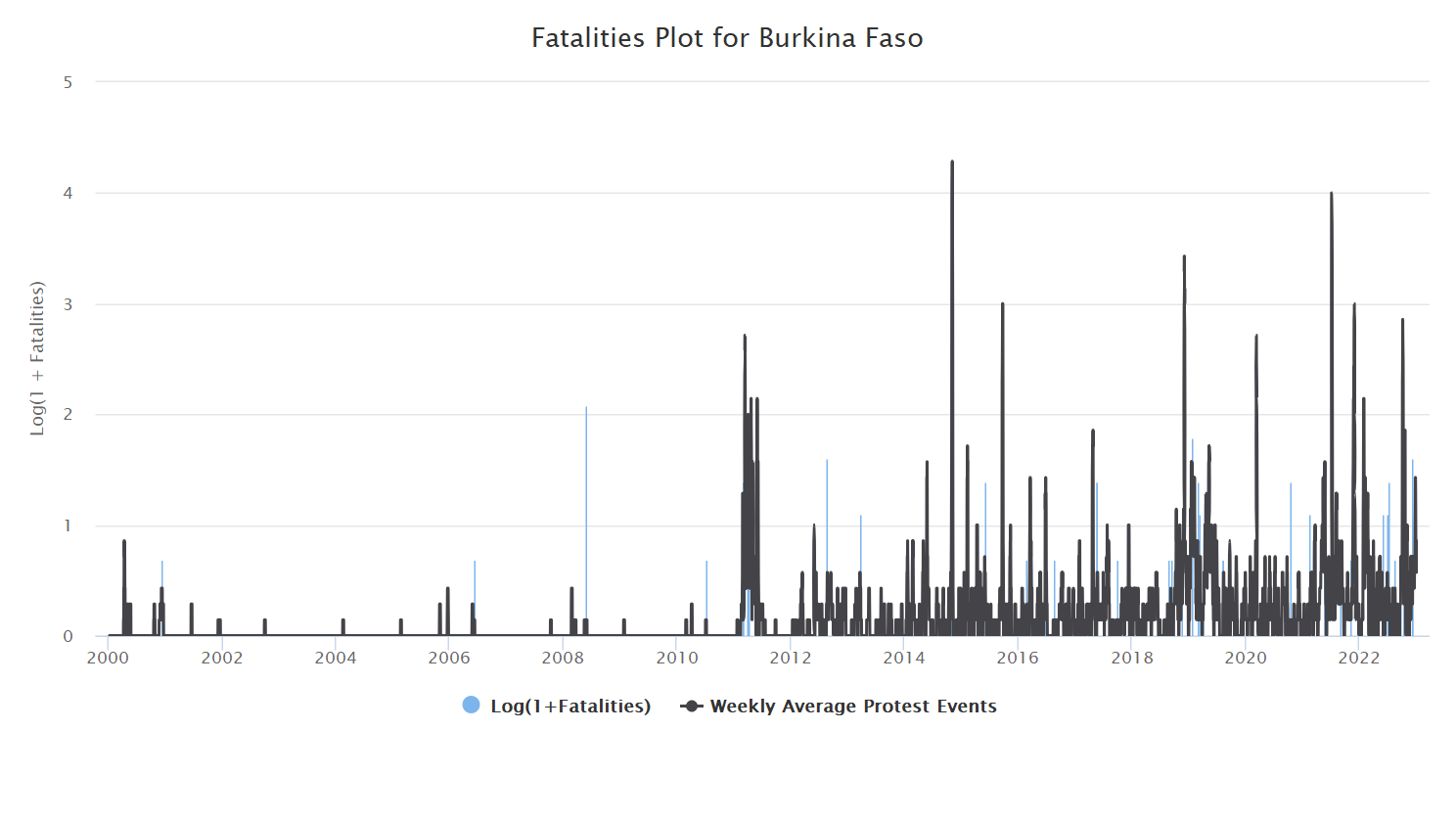}}
    \subfloat[Burundi]{\includegraphics[width=0.4\textwidth]{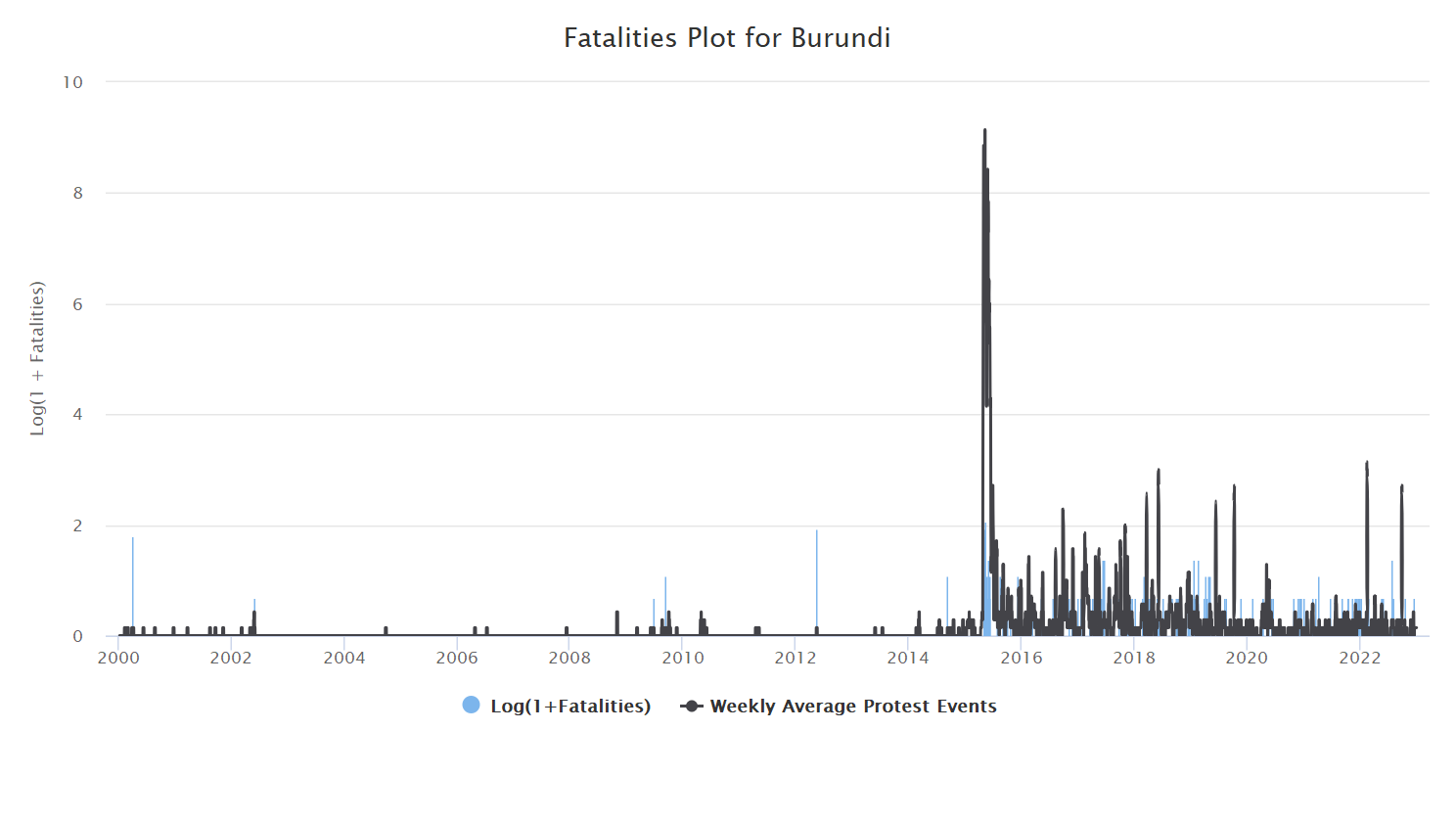}}\\
    \subfloat[Côté d'Ivoire]{\includegraphics[width=0.4\textwidth]{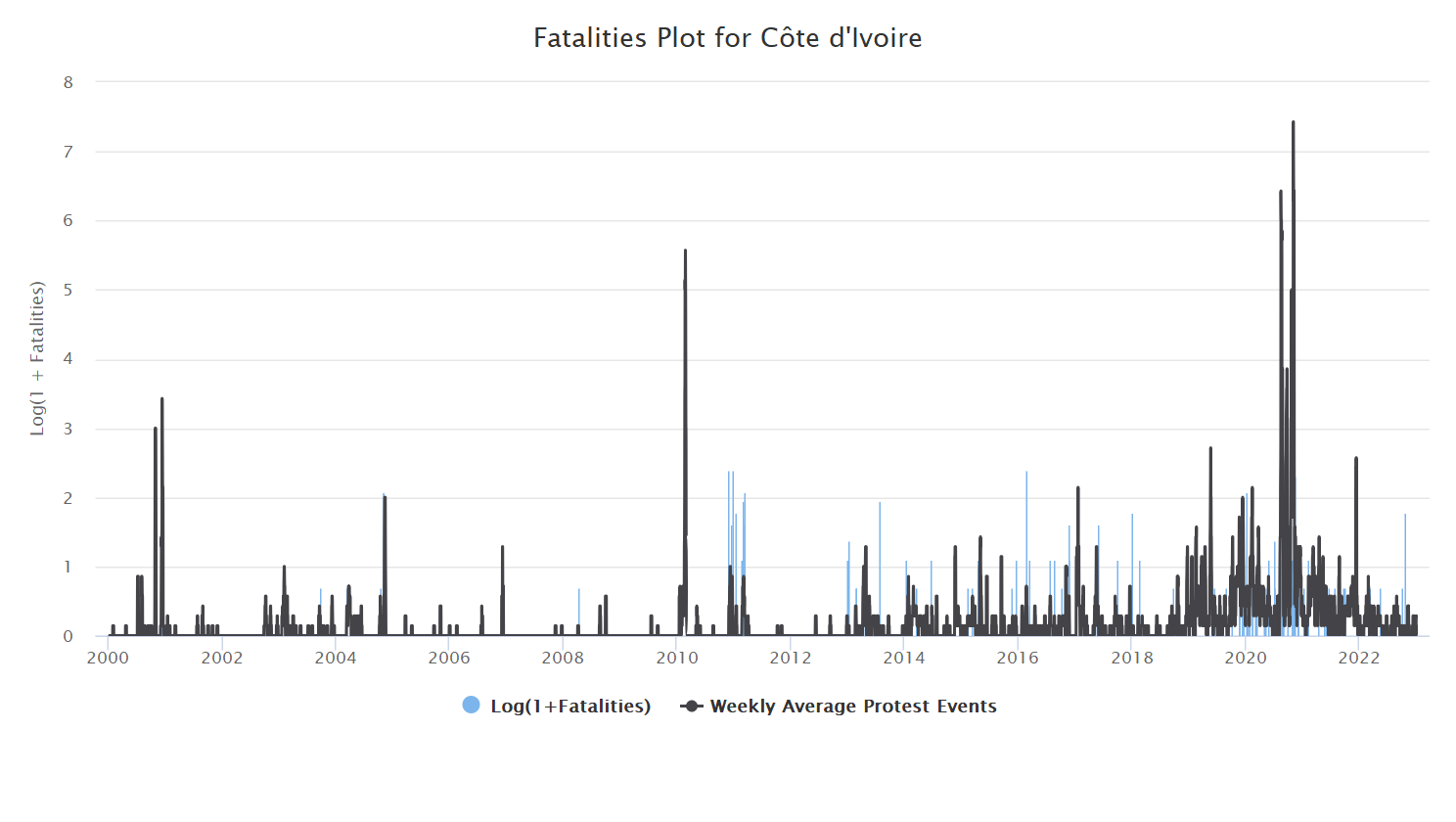}}
    \subfloat[Cameroon]{\includegraphics[width=0.4\textwidth]{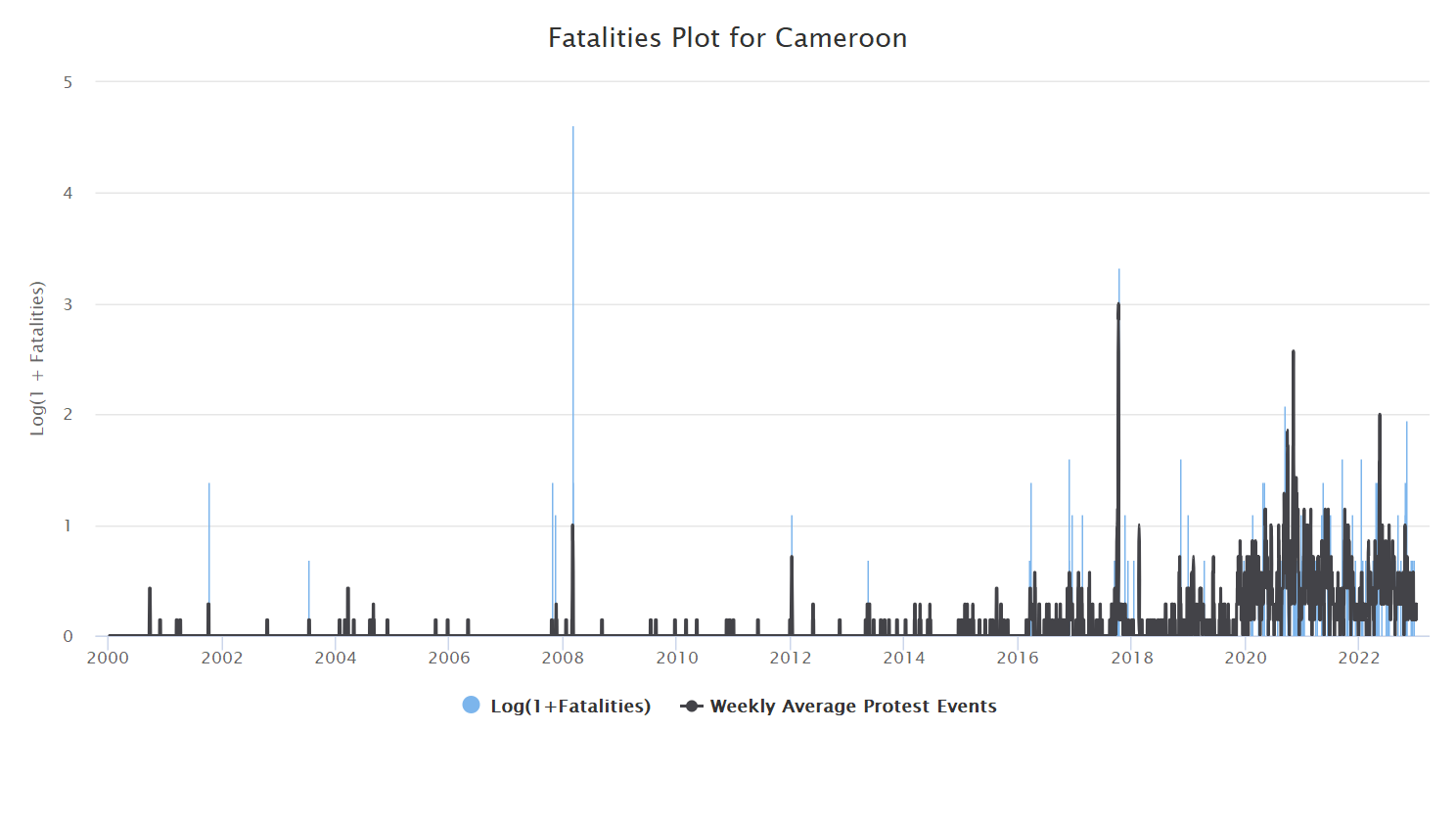}}\\
    \subfloat[Cape Verde]{\includegraphics[width=0.4\textwidth]{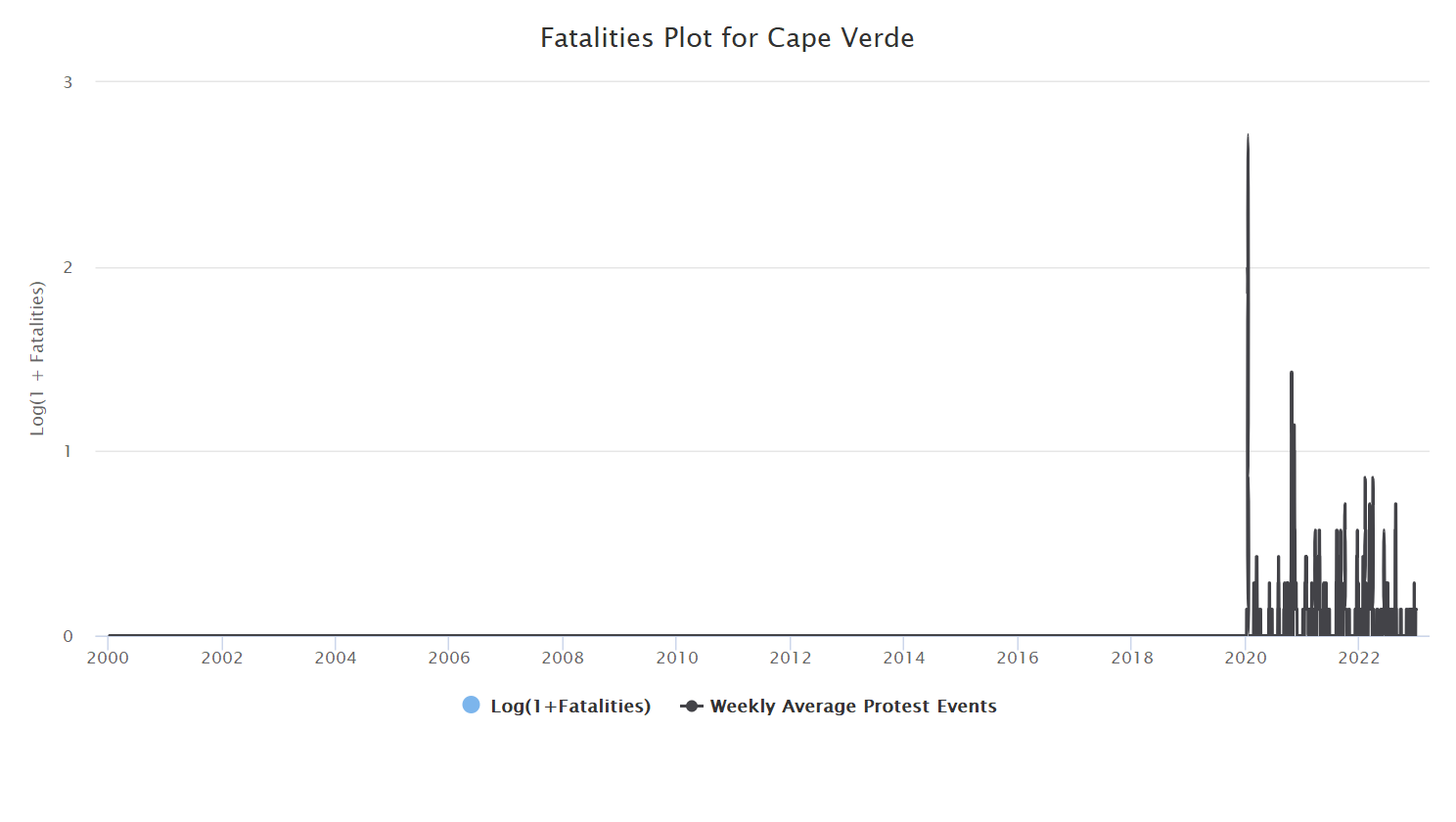}}
    \subfloat[Central African Republic]{\includegraphics[width=0.4\textwidth]{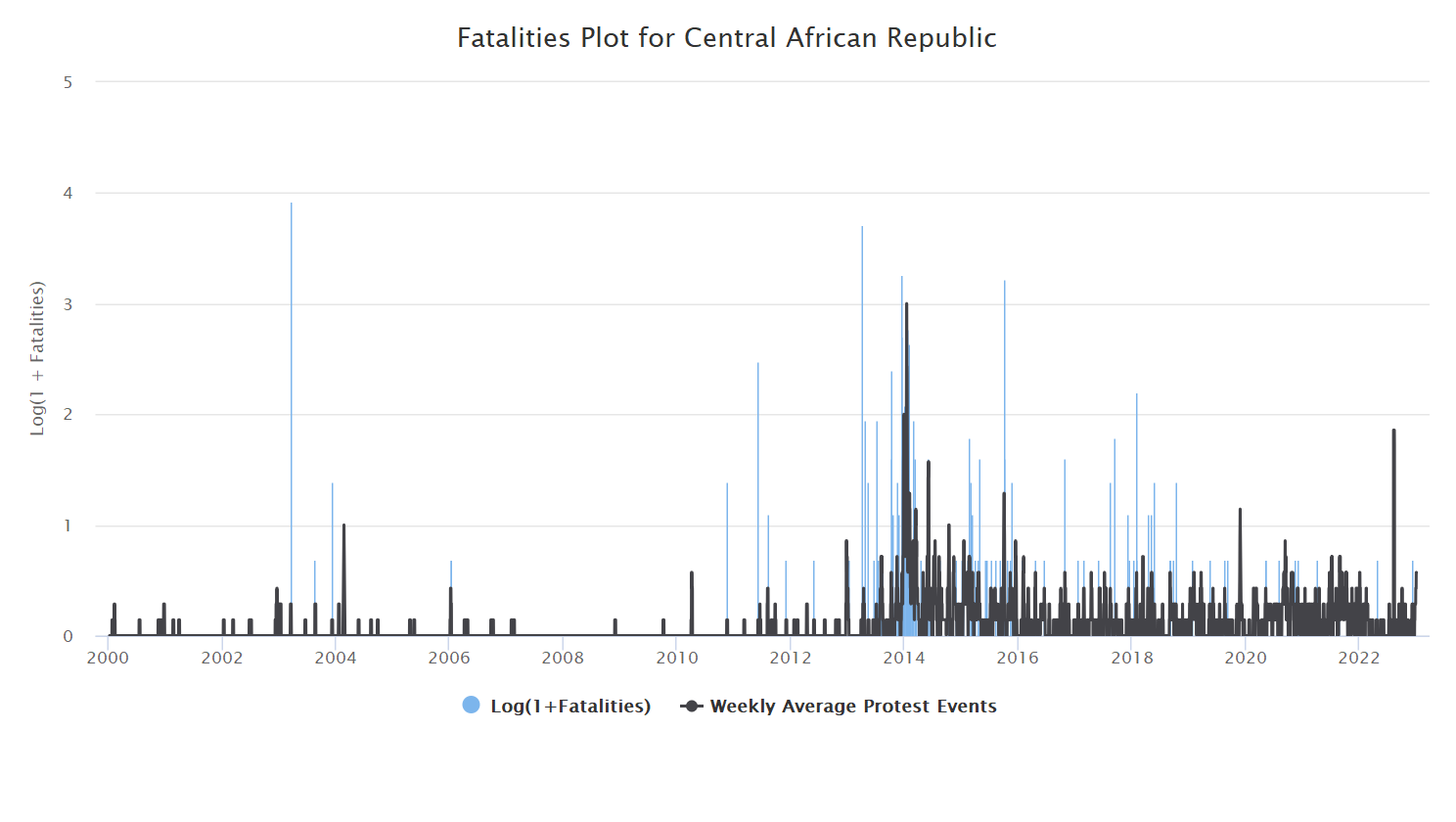}}
\end{figure}
\begin{figure}[H]
    \centering
    \subfloat[Chad]{\includegraphics[width=0.4\textwidth]{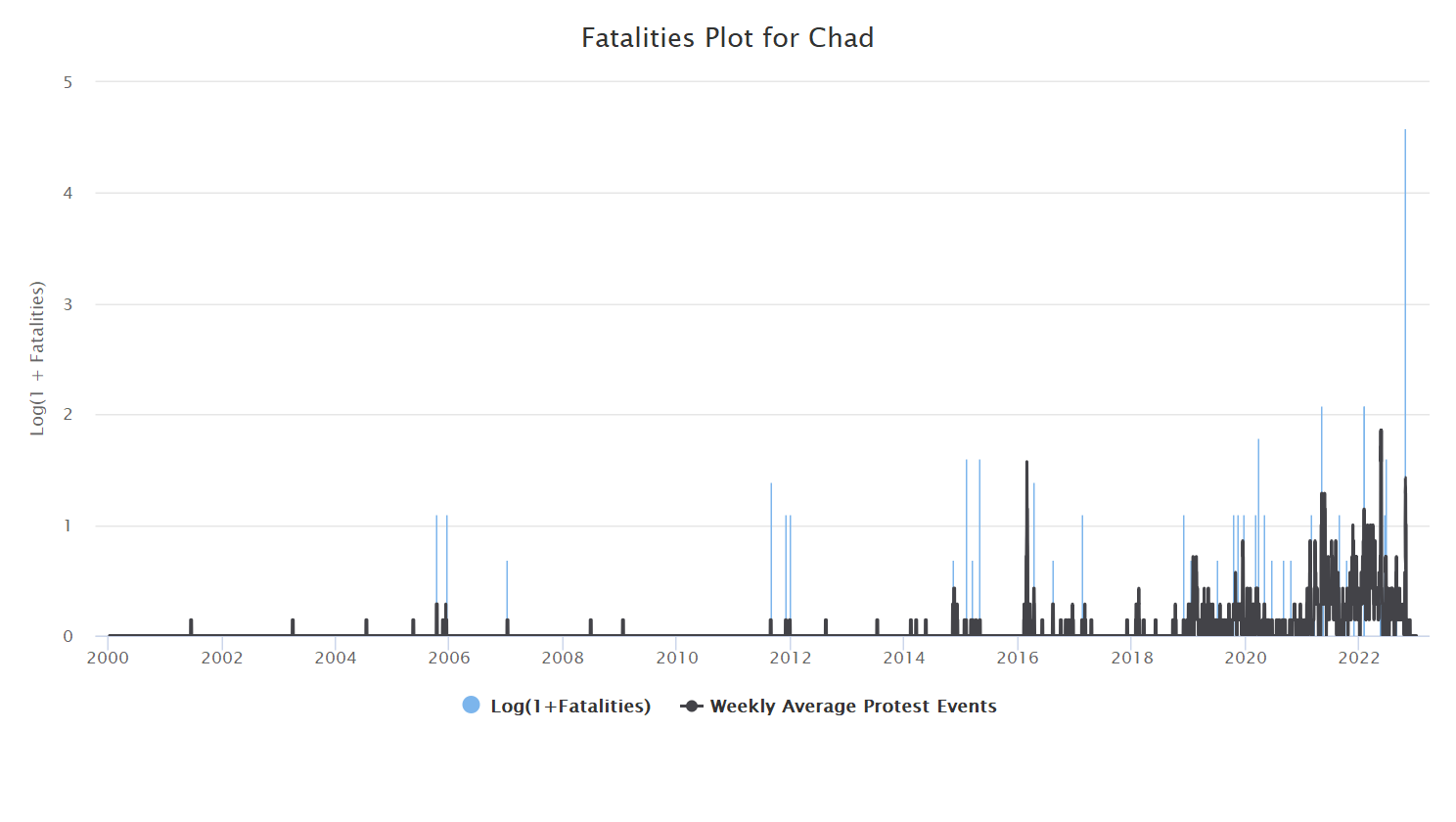}}
    \subfloat[Comoros]{\includegraphics[width=0.4\textwidth]{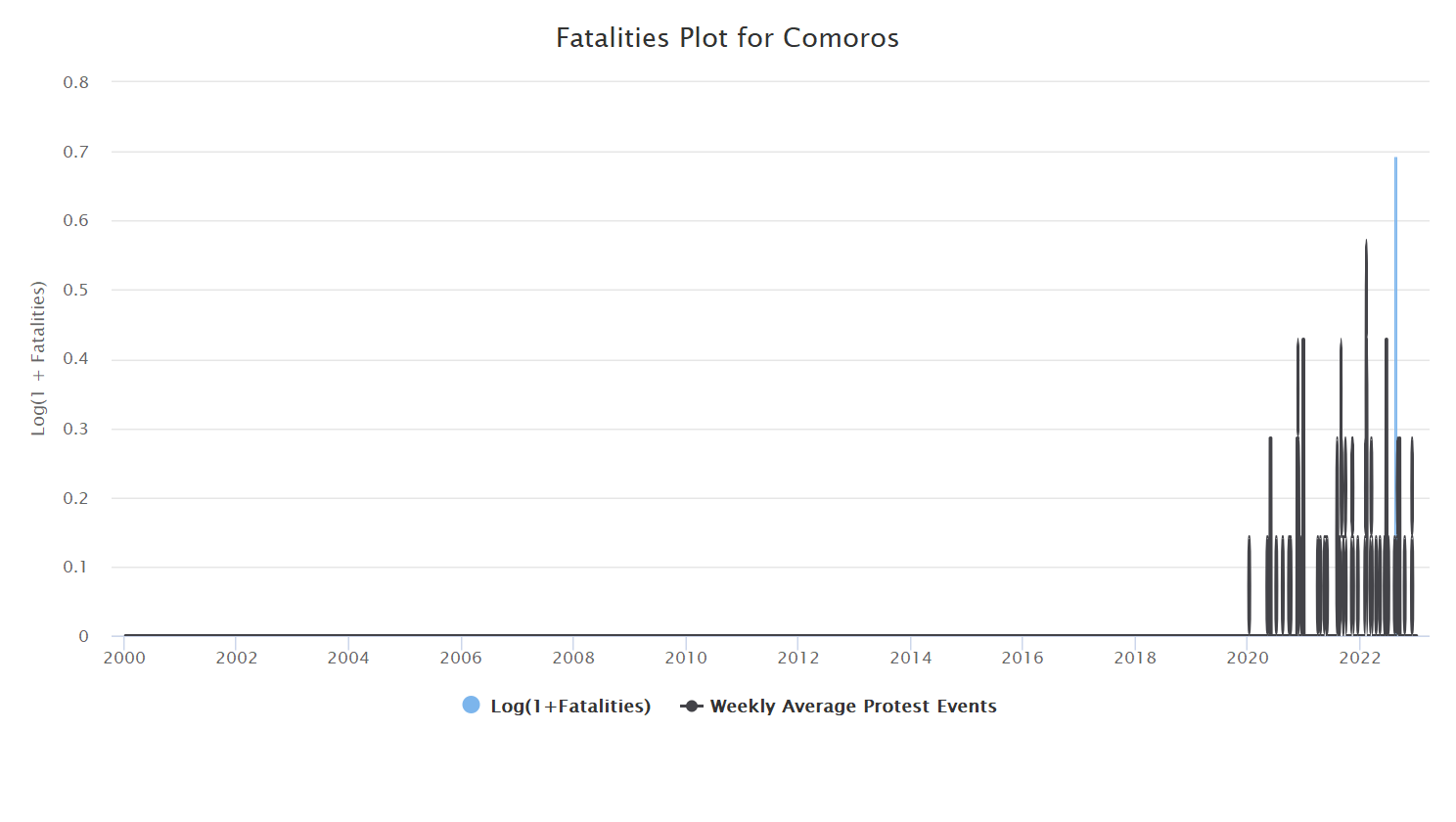}}\\
    \subfloat[Democratic Republic of Congo]{\includegraphics[width=0.4\textwidth]{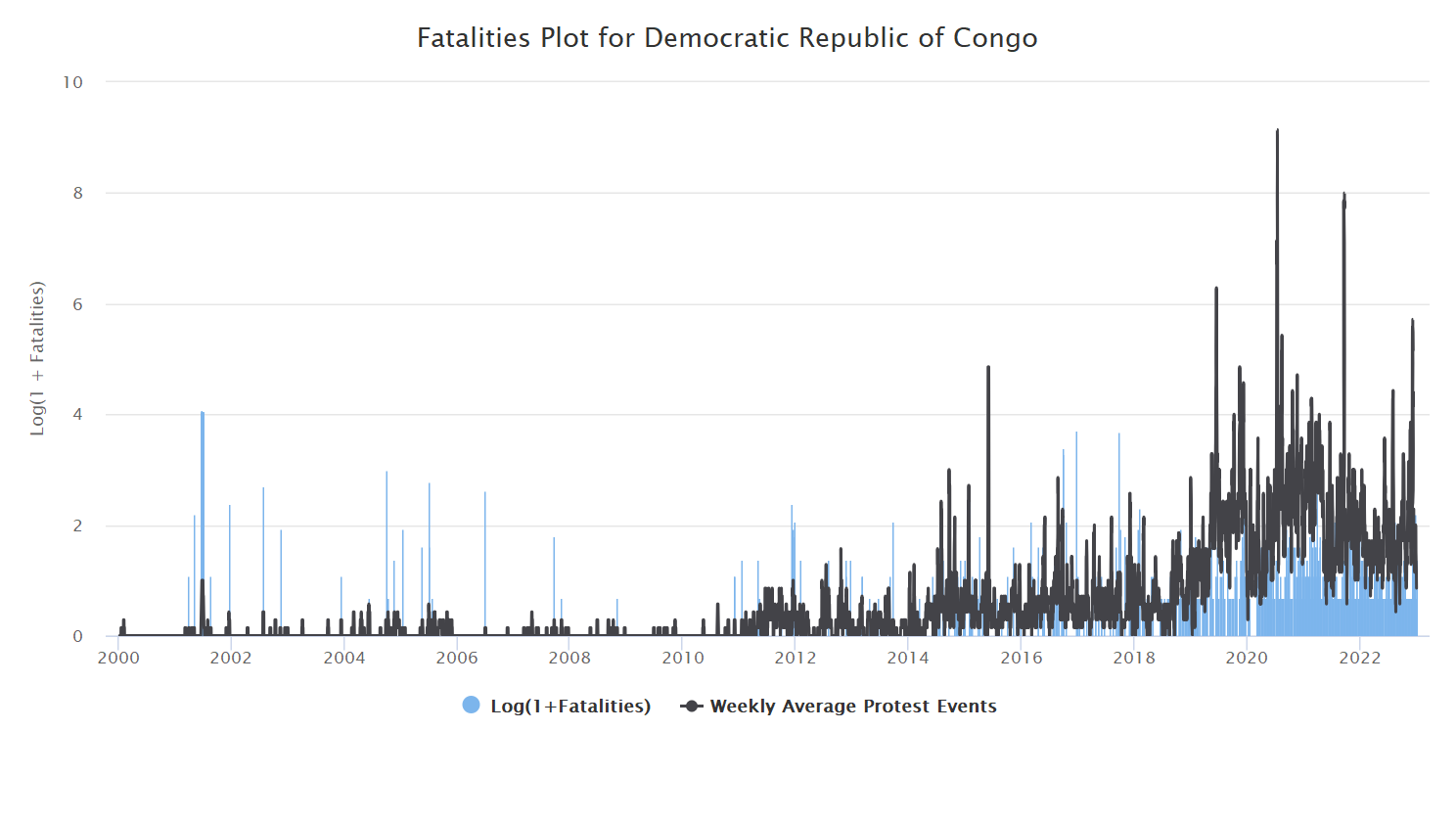}}
    \subfloat[Djibouti]{\includegraphics[width=0.4\textwidth]{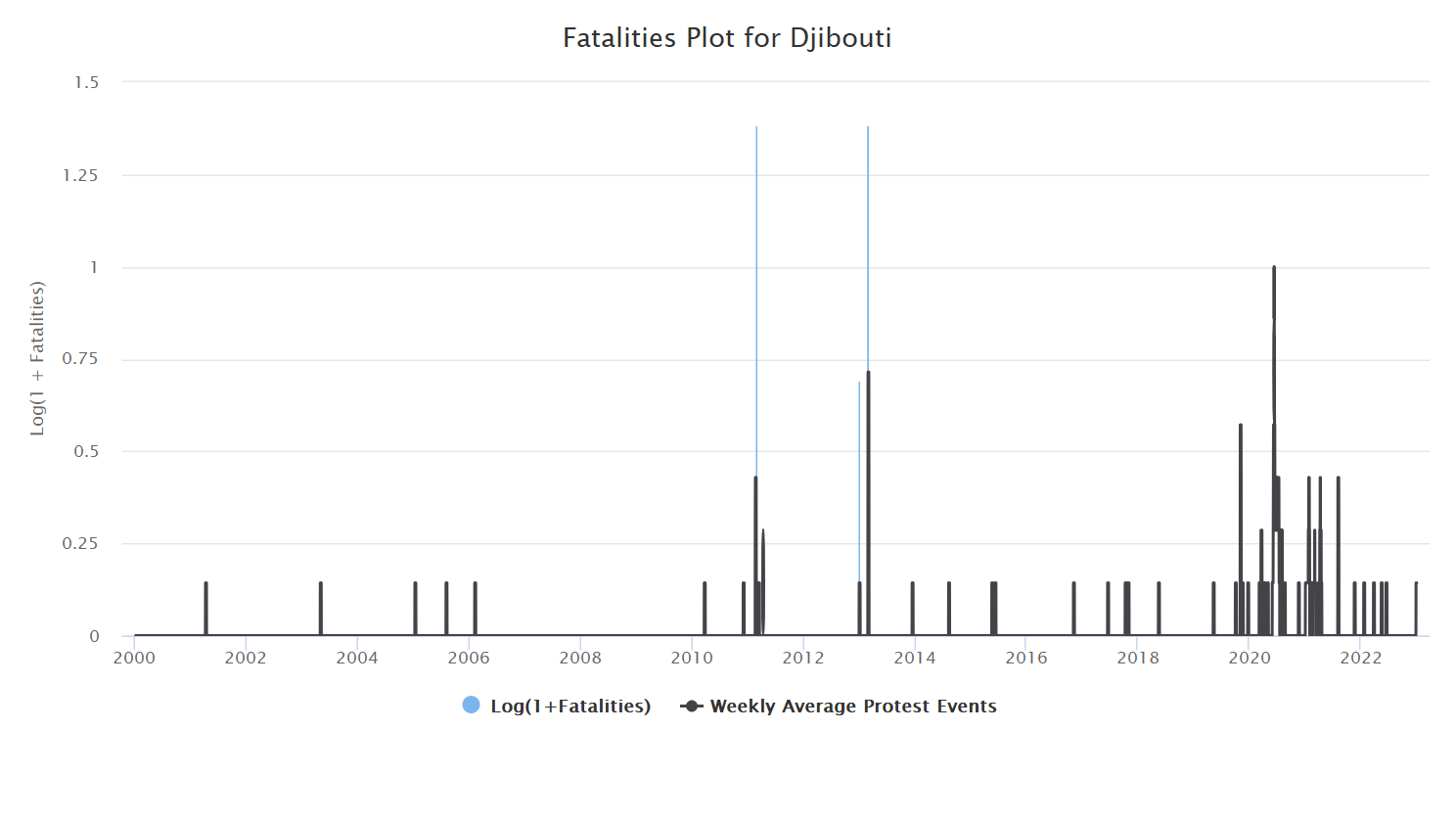}}\\
    \subfloat[Egypt]{\includegraphics[width=0.4\textwidth]{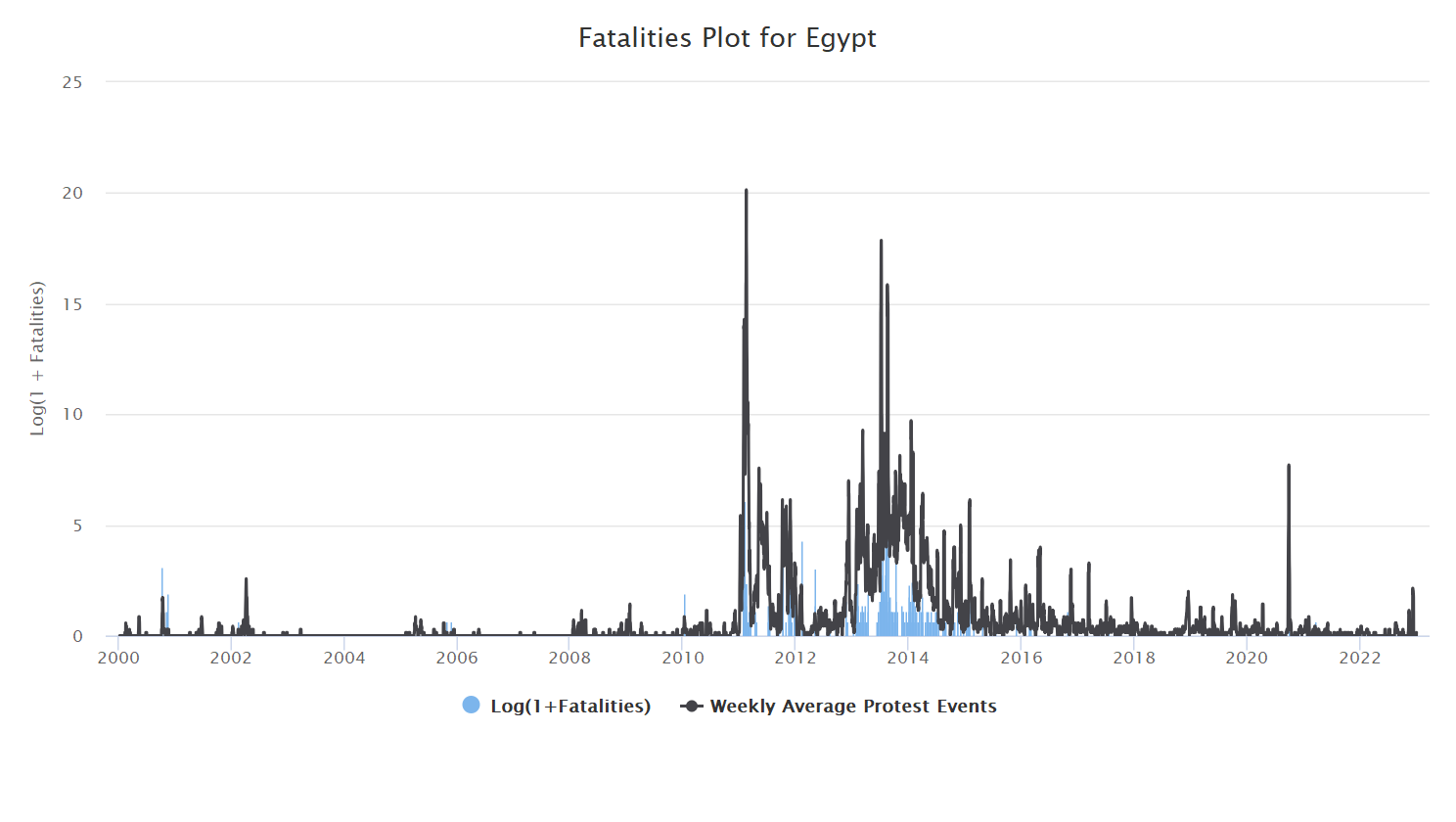}}
    \subfloat[Equatorial Guinea]{\includegraphics[width=0.4\textwidth]{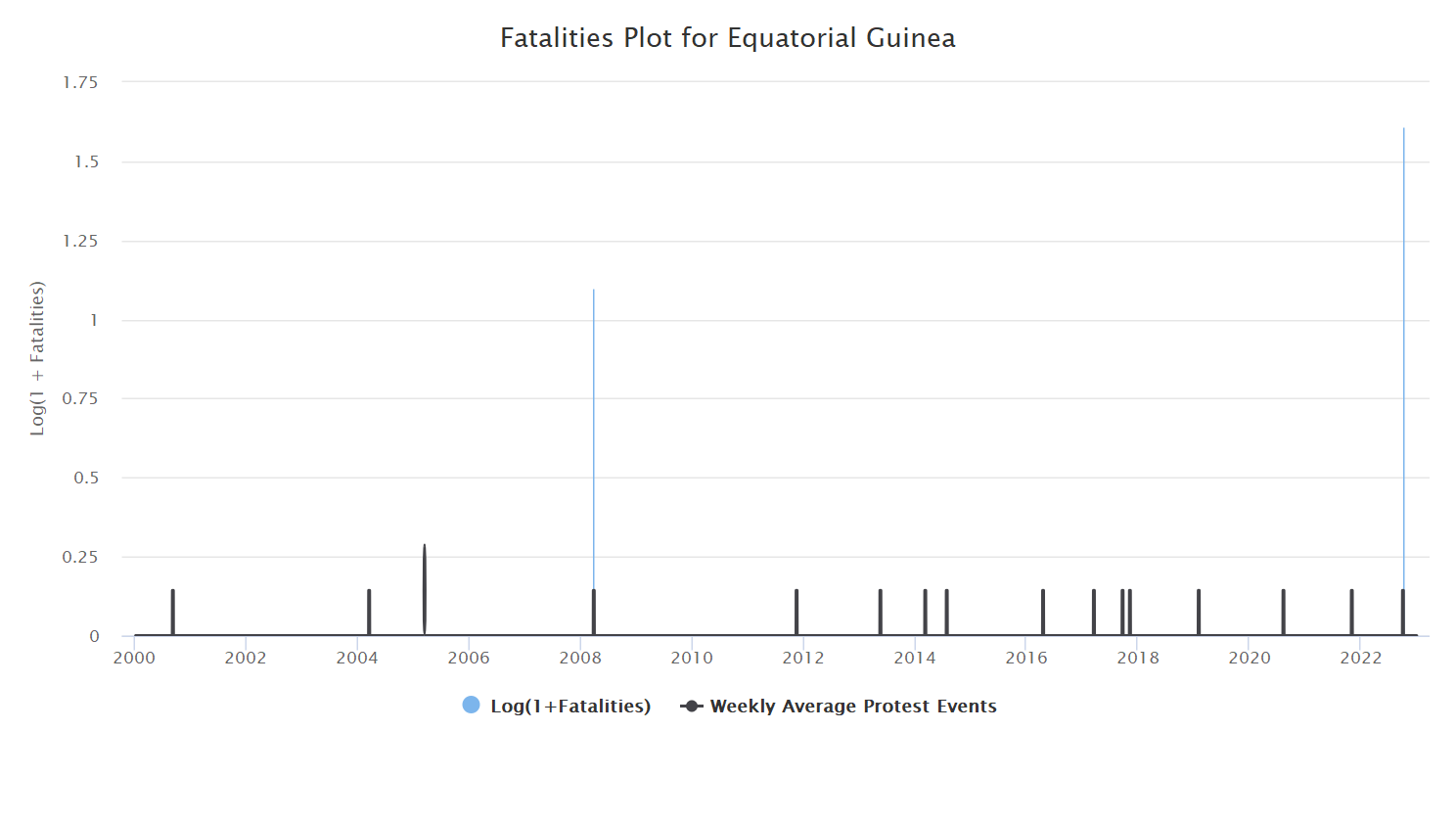}}\\
    \subfloat[Eswatini]{\includegraphics[width=0.4\textwidth]{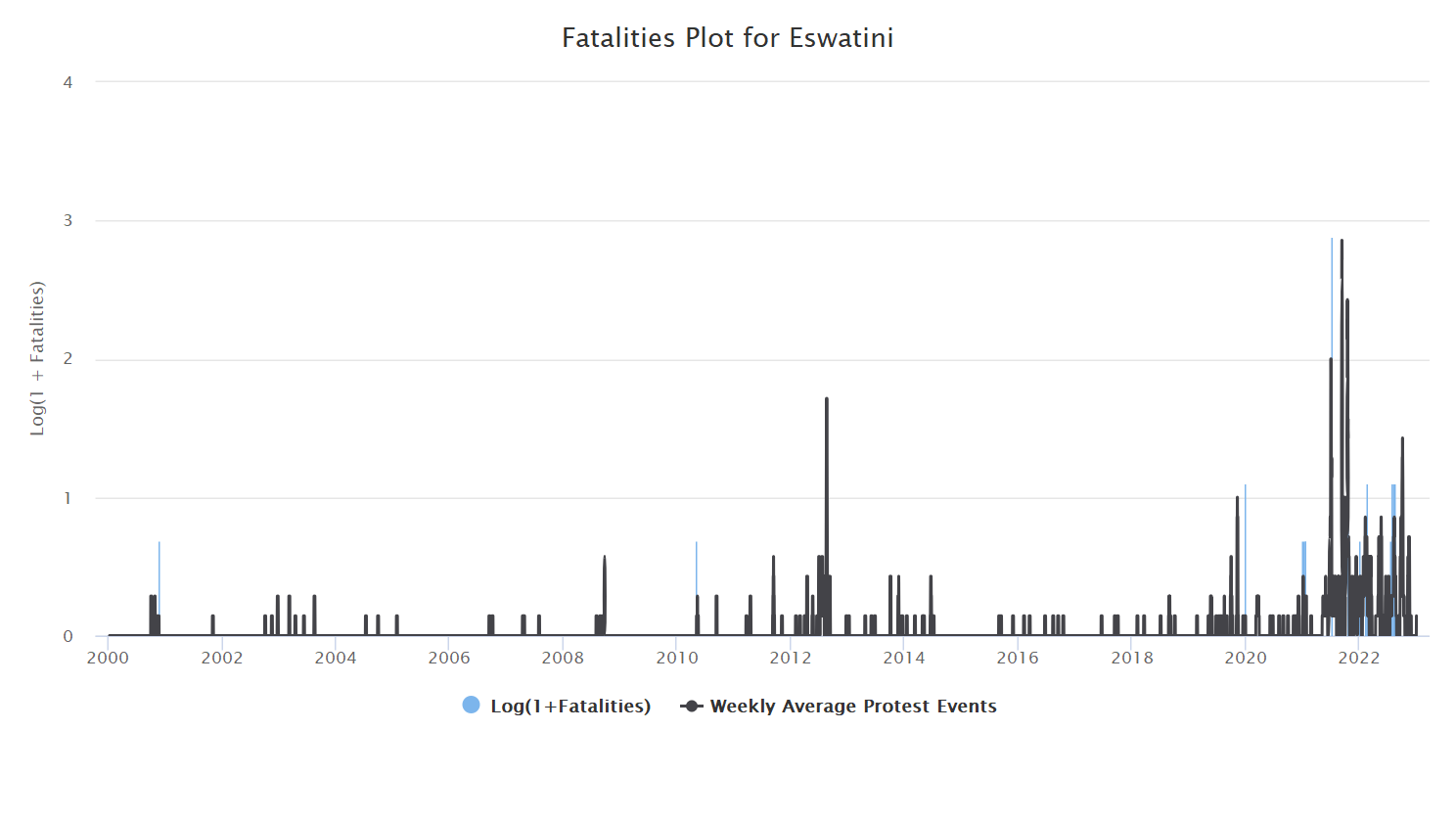}}
    \subfloat[Ethiopia]{\includegraphics[width=0.4\textwidth]{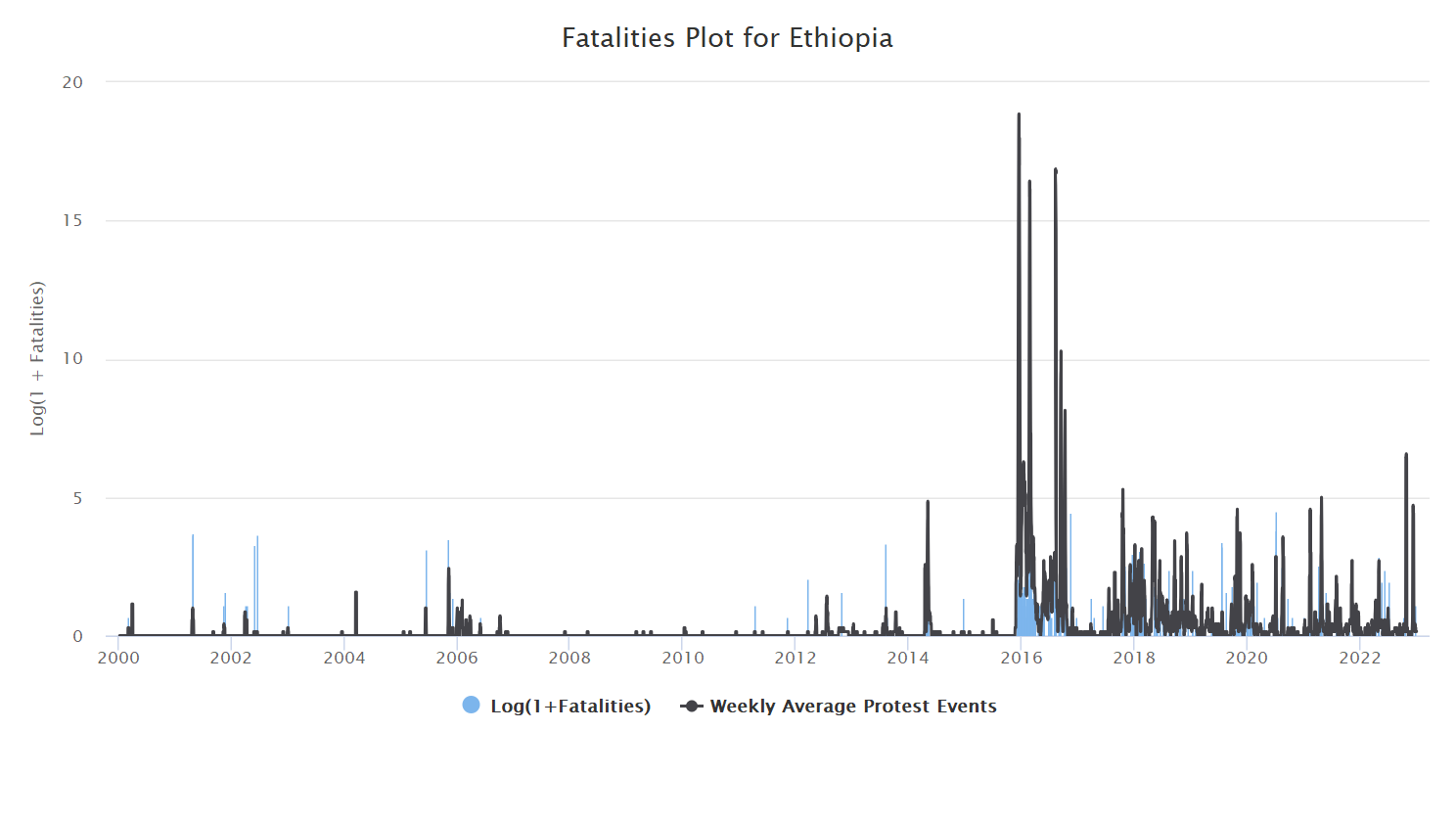}}\\
    \subfloat[Gabon]{\includegraphics[width=0.4\textwidth]{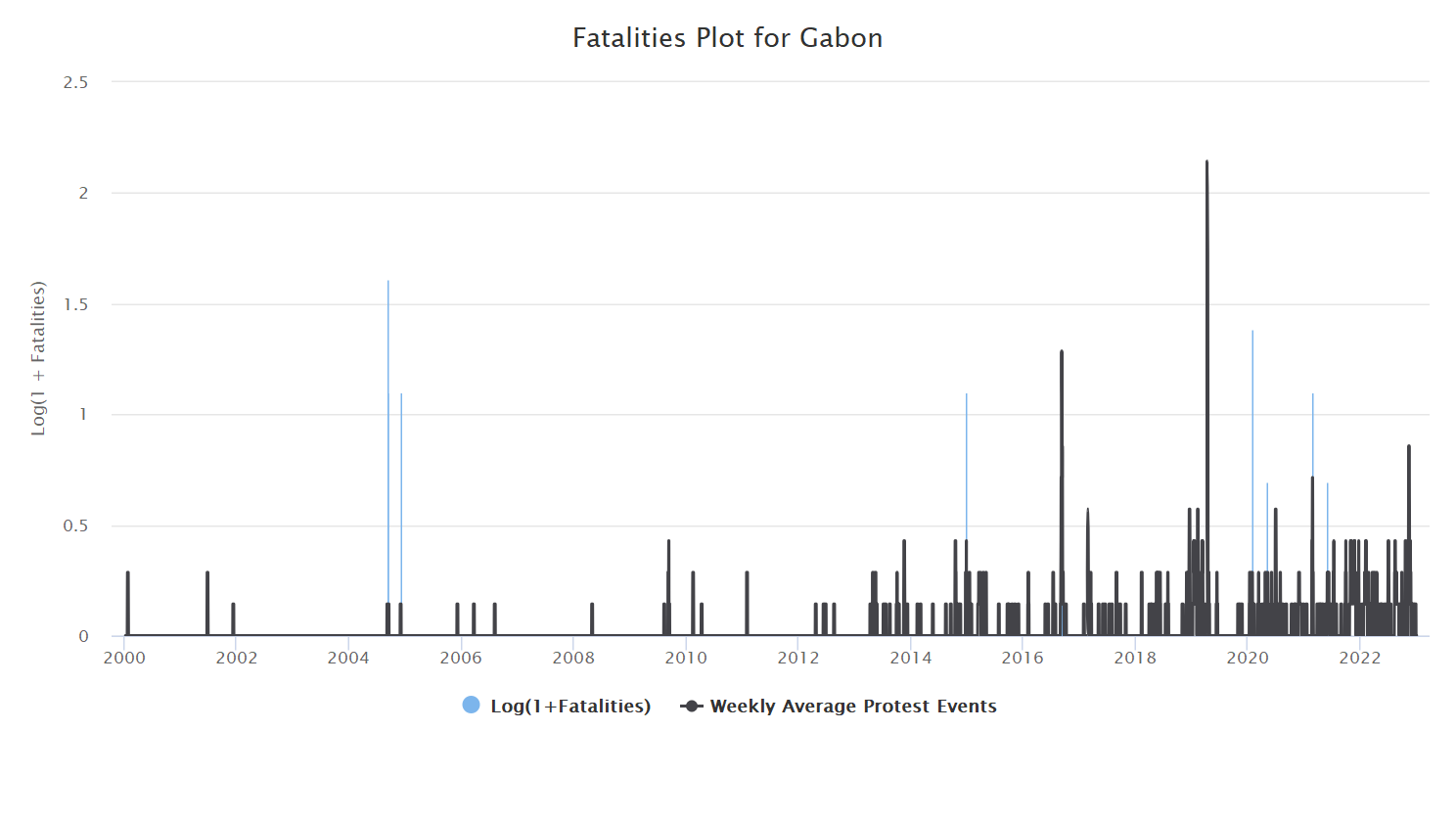}}
    \subfloat[Gambia]{\includegraphics[width=0.4\textwidth]{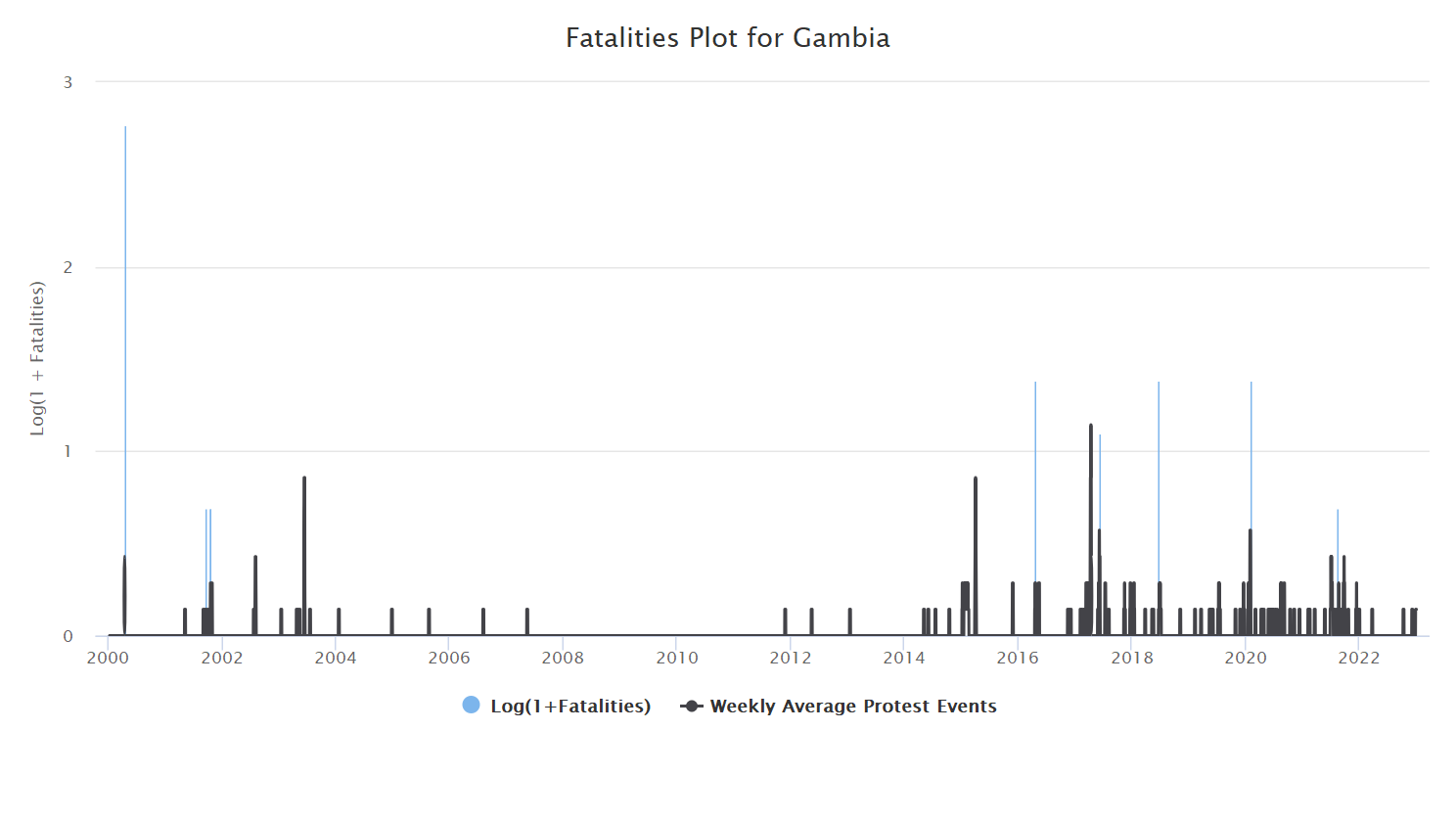}}
\end{figure}
\begin{figure}[H]
    \centering
    \subfloat[Ghana]{\includegraphics[width=0.4\textwidth]{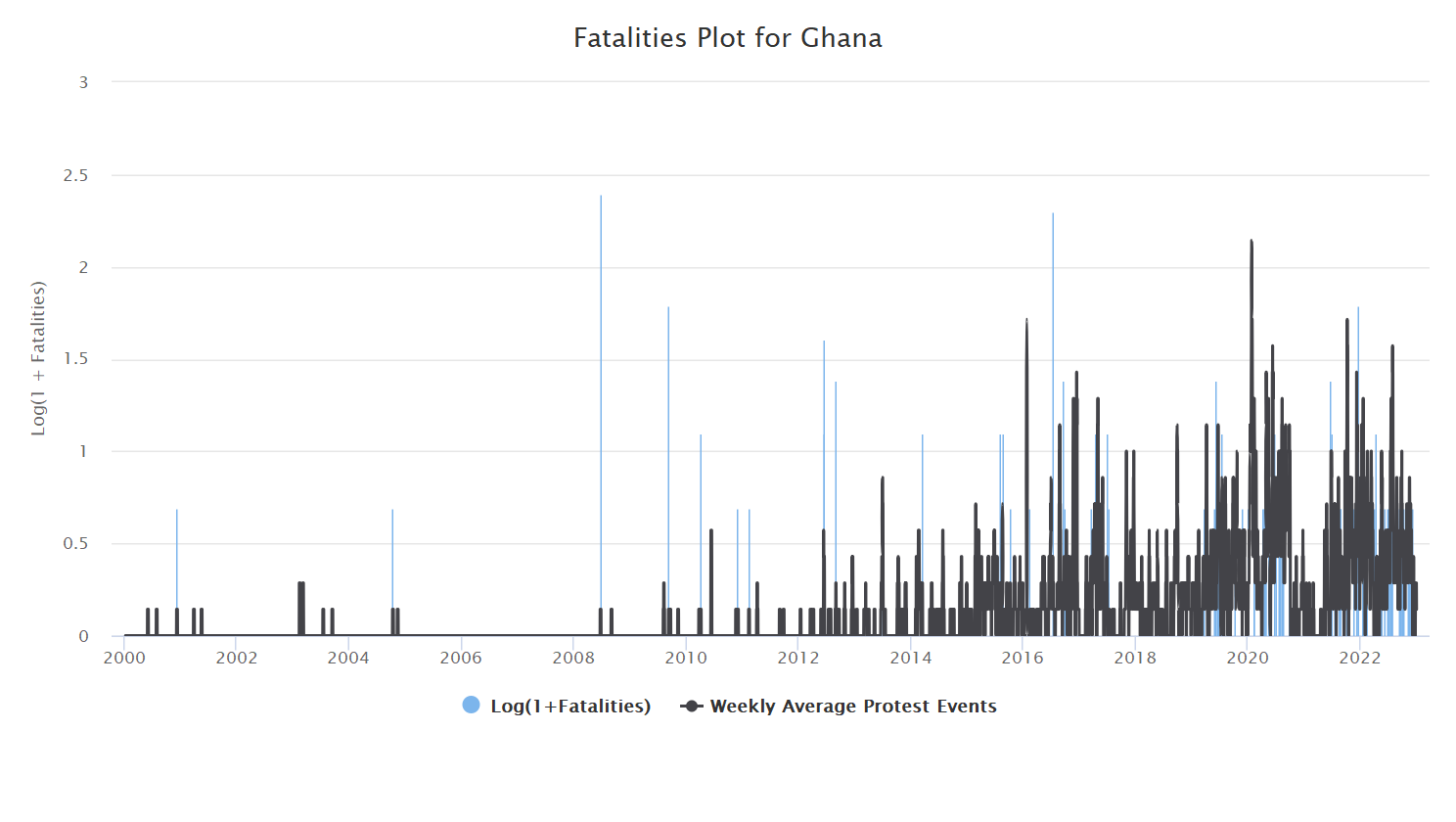}}
    \subfloat[Guinea Bissau]{\includegraphics[width=0.4\textwidth]{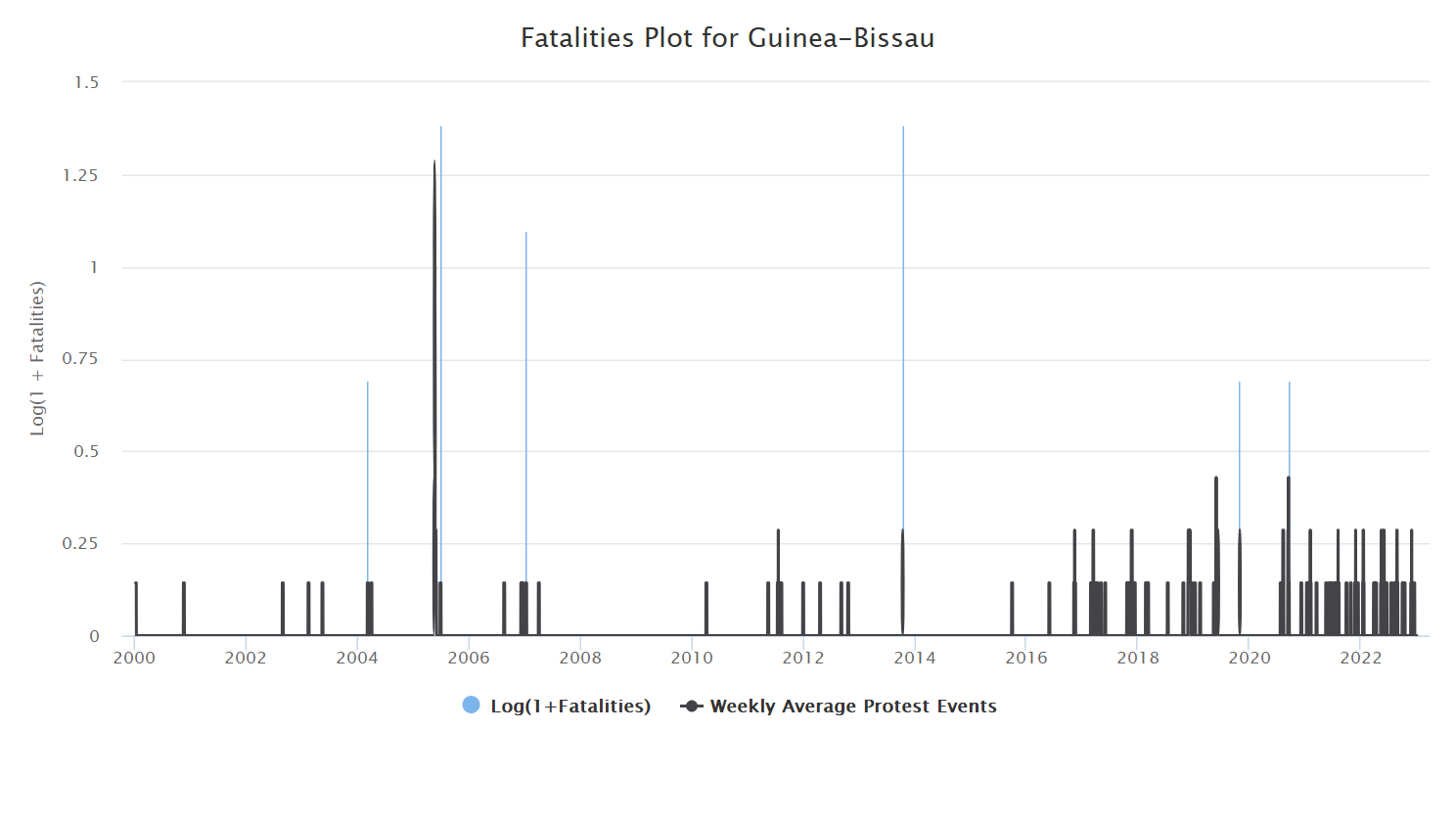}}\\
    \subfloat[Guinea]{\includegraphics[width=0.4\textwidth]{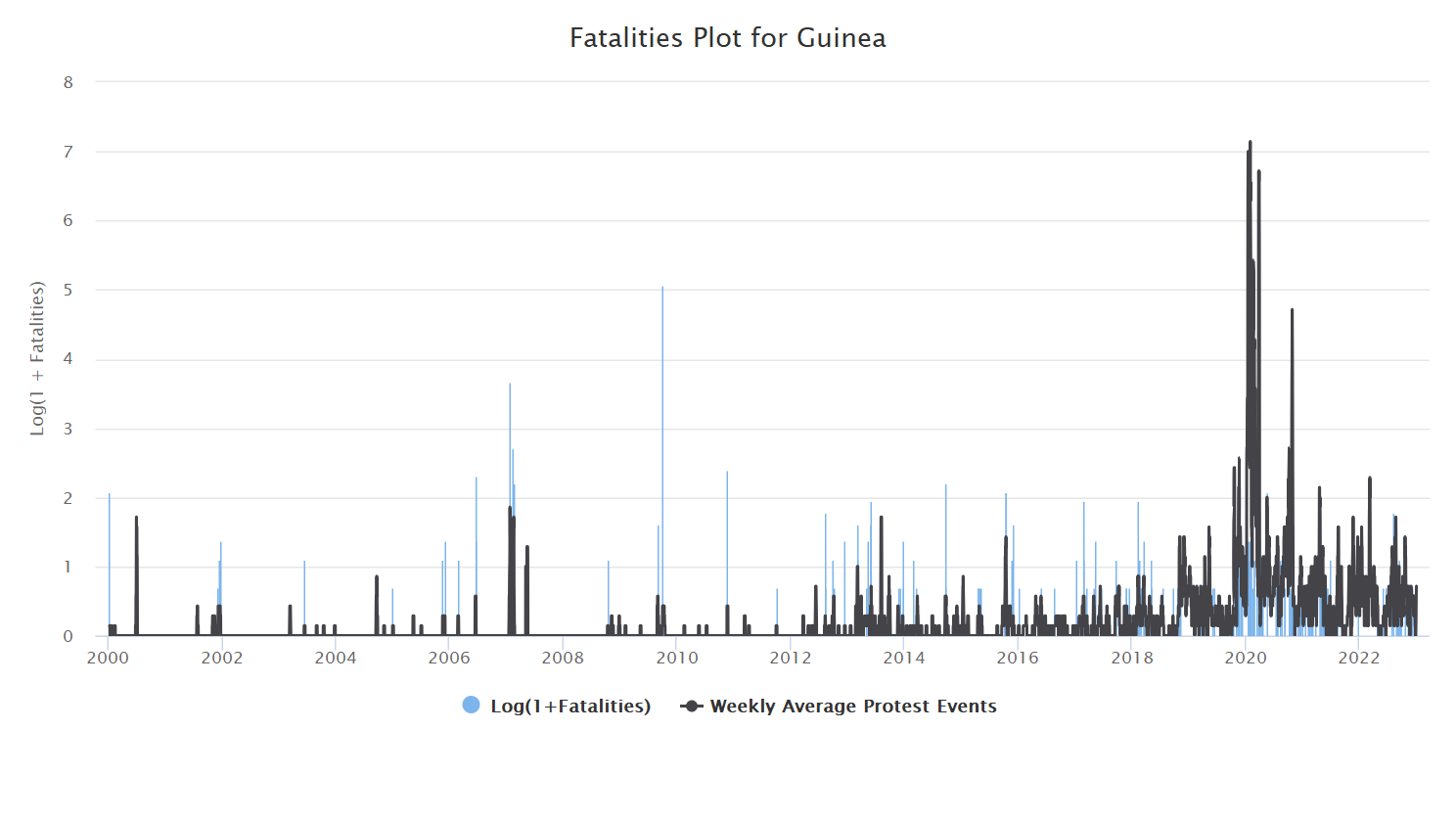}}
    \subfloat[Kenya]{\includegraphics[width=0.4\textwidth]{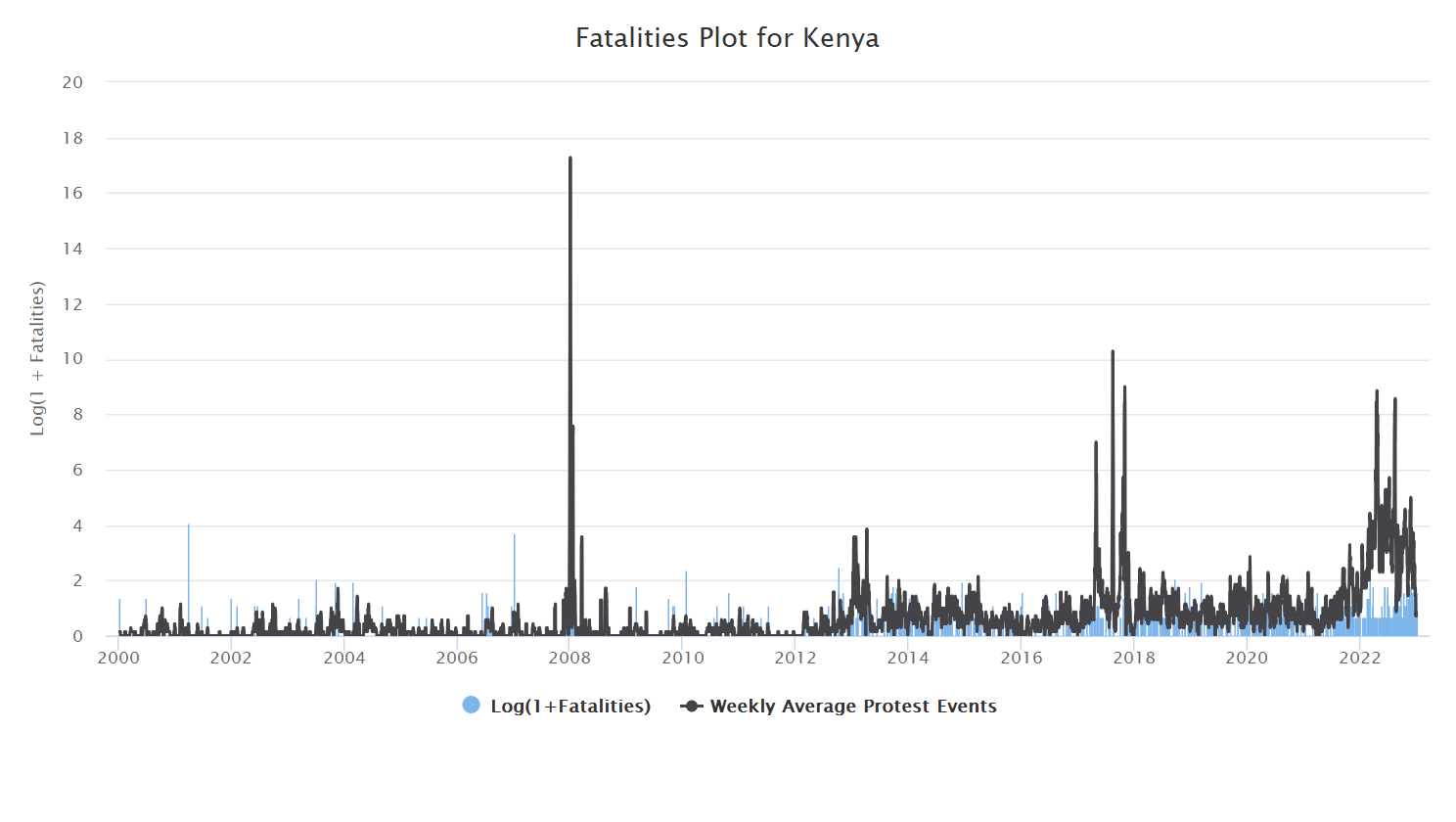}}\\
    \subfloat[Lesotho]{\includegraphics[width=0.4\textwidth]{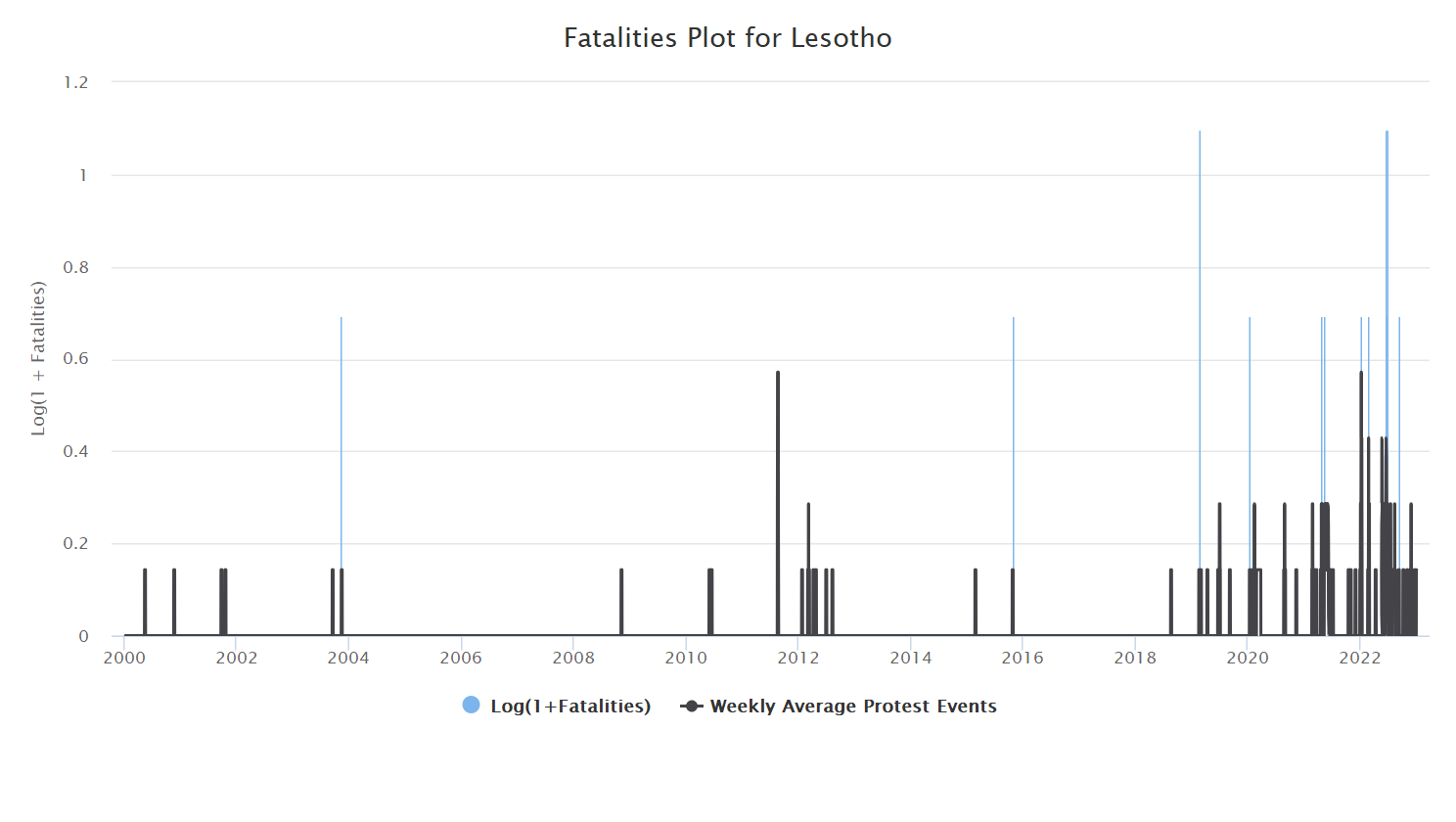}}
    \subfloat[Liberia]{\includegraphics[width=0.4\textwidth]{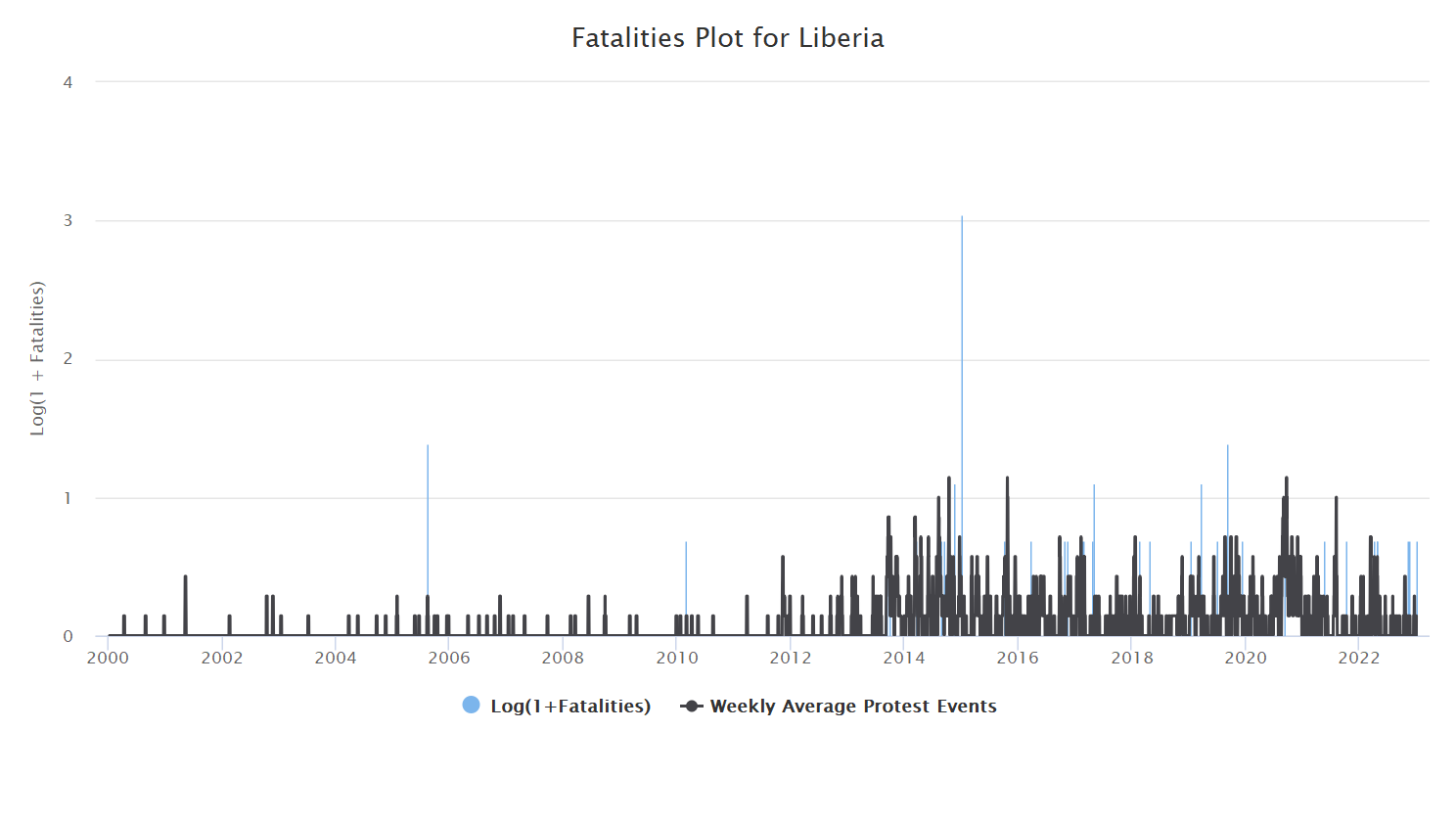}}\\
    \subfloat[Libya]{\includegraphics[width=0.4\textwidth]{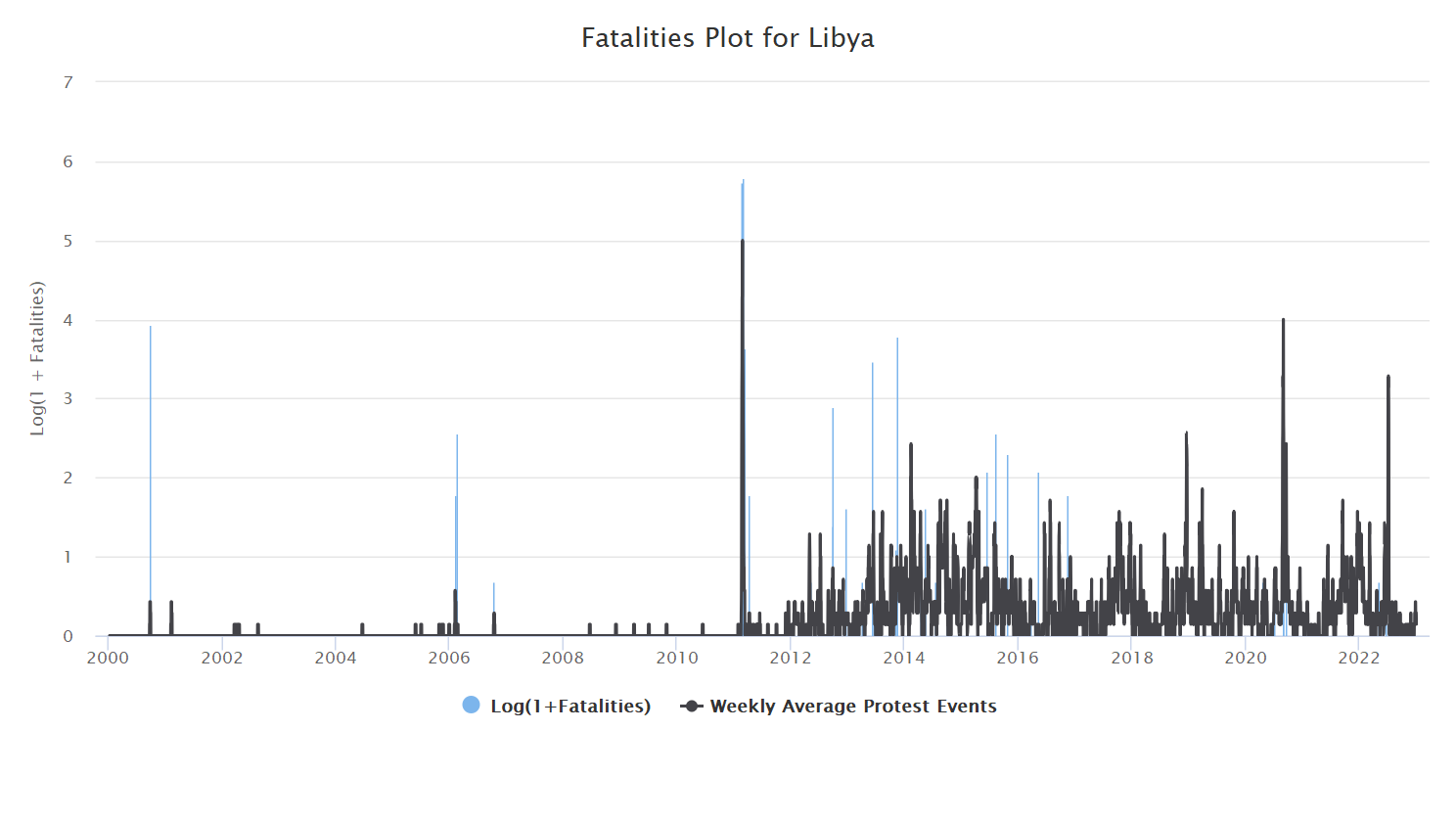}}
    \subfloat[Madagascar]{\includegraphics[width=0.4\textwidth]{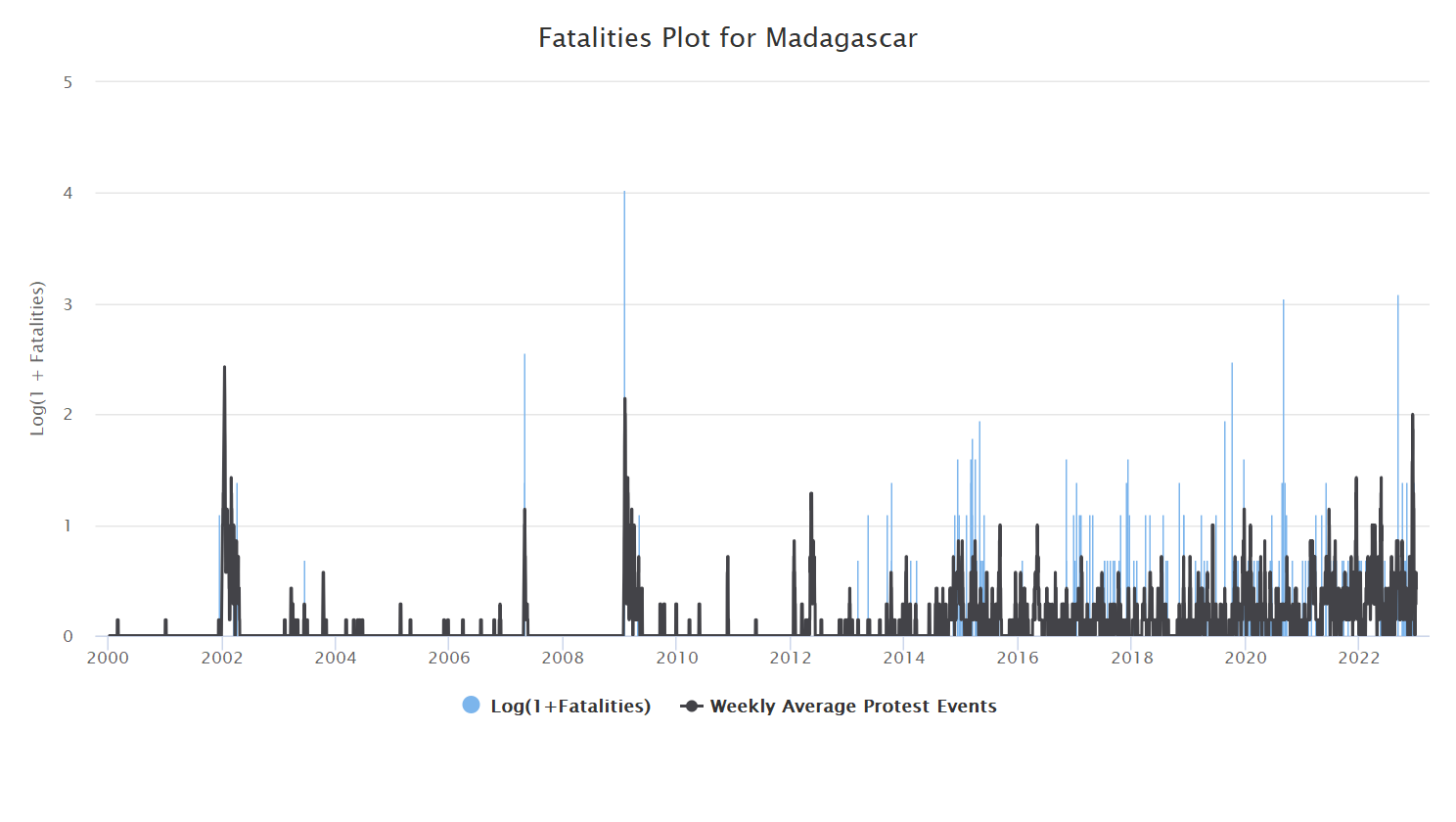}}\\
    \subfloat[Malawi]{\includegraphics[width=0.4\textwidth]{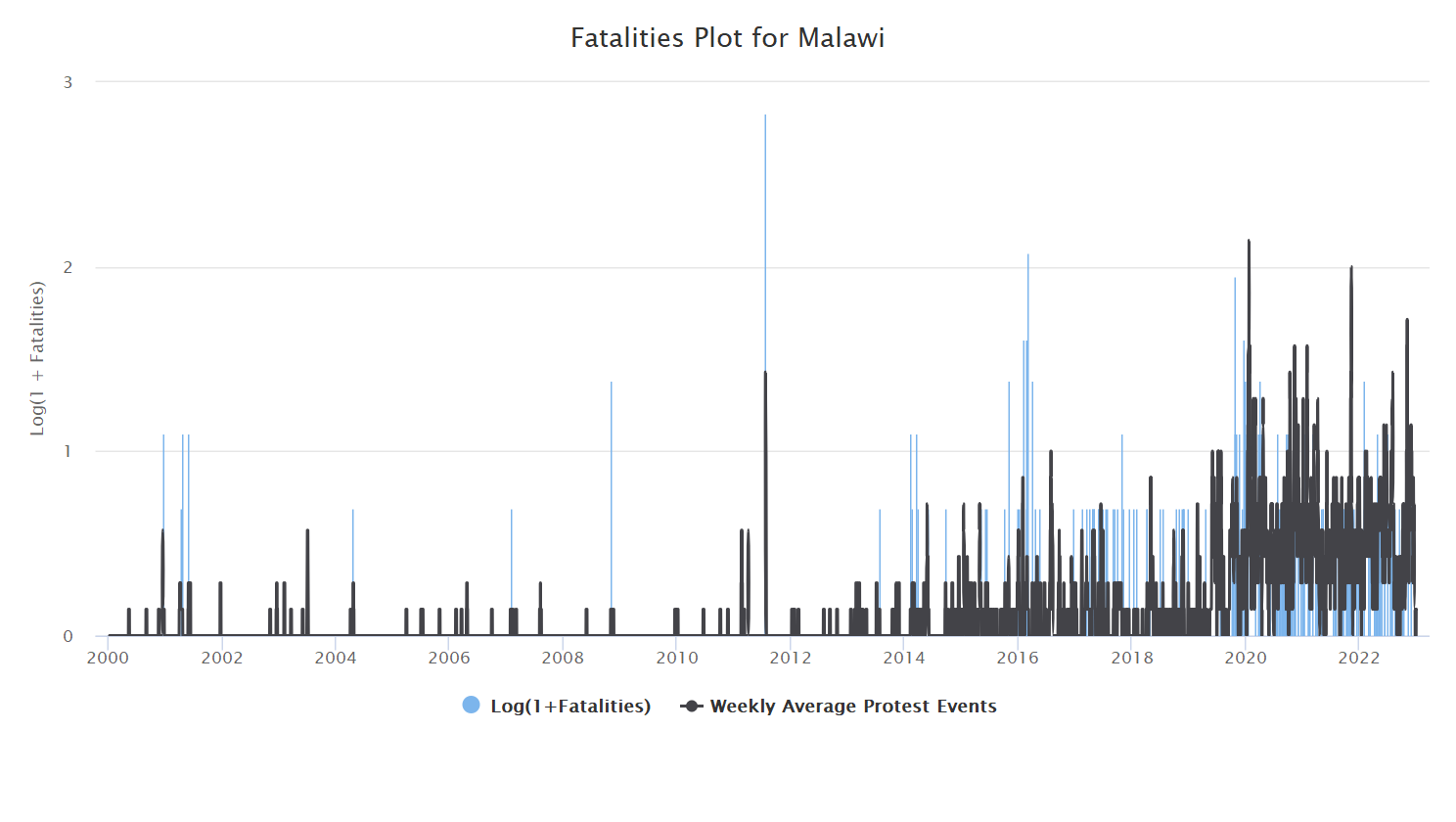}}
    \subfloat[Mali]{\includegraphics[width=0.4\textwidth]{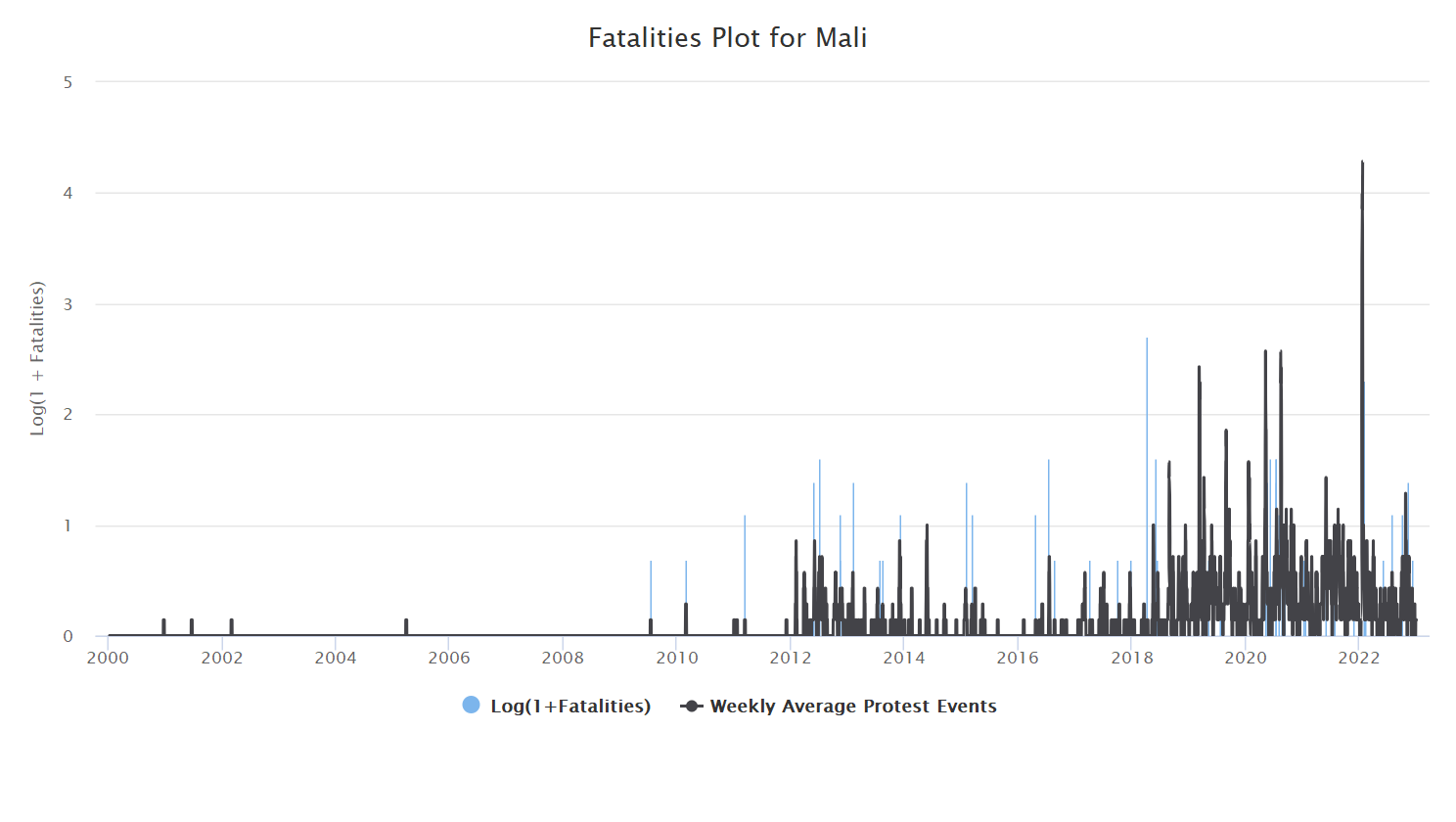}}\\
   
\end{figure}
\begin{figure}[H]
    \centering
    \subfloat[Mauritania]{\includegraphics[width=0.4\textwidth]{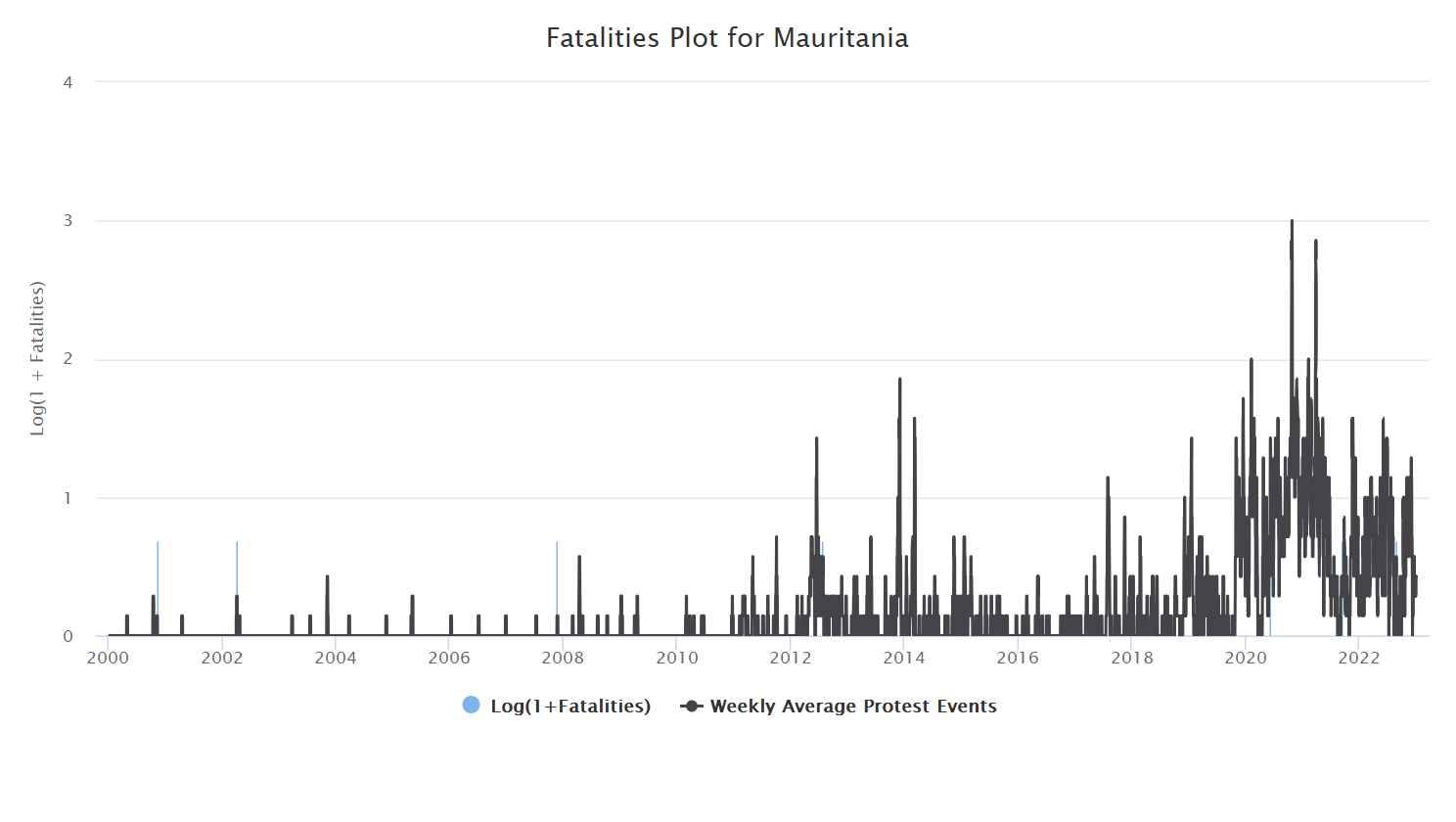}}
    \subfloat[Mauritius]{\includegraphics[width=0.4\textwidth]{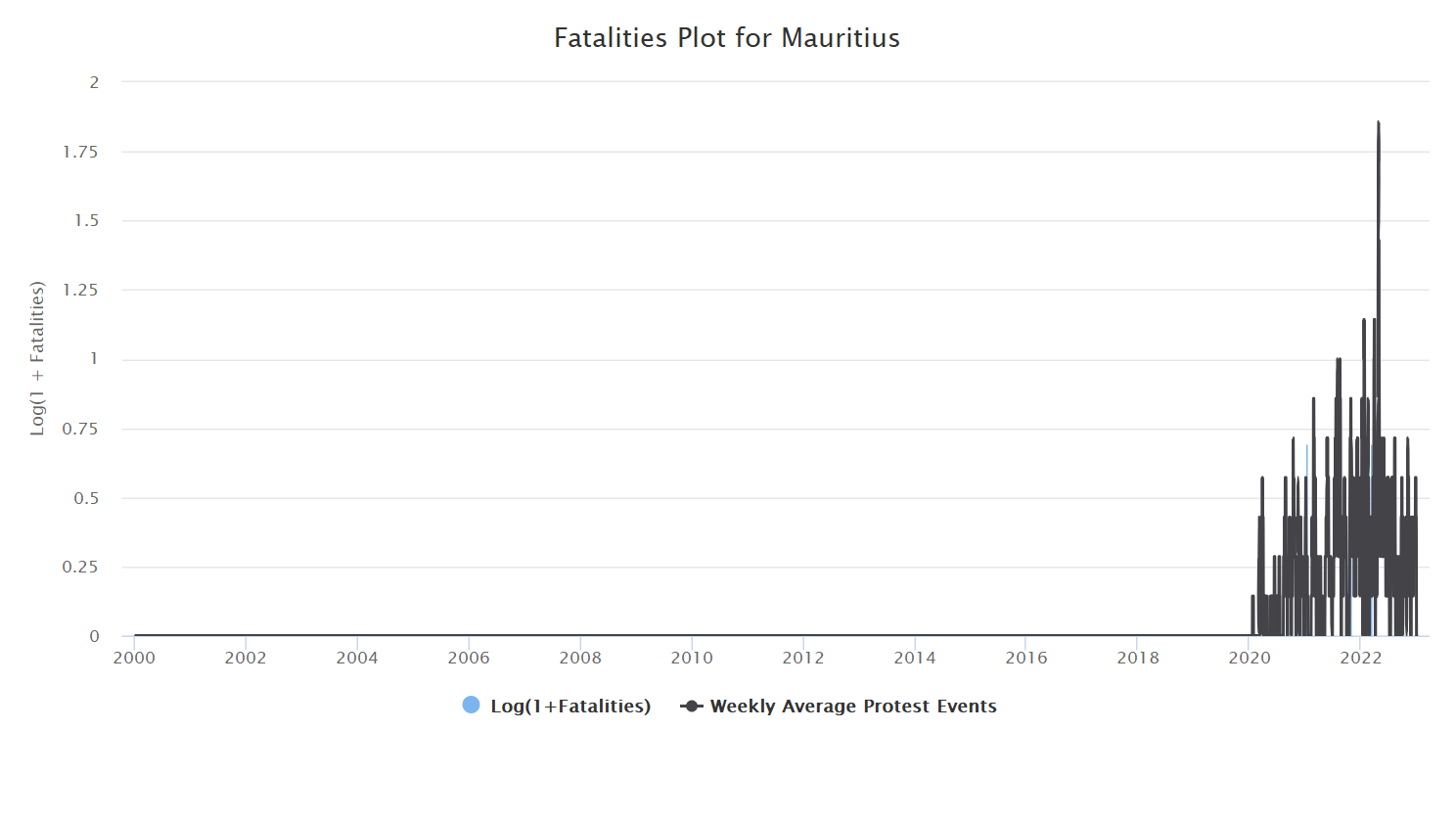}}\\
    \subfloat[Morocco]{\includegraphics[width=0.4\textwidth]{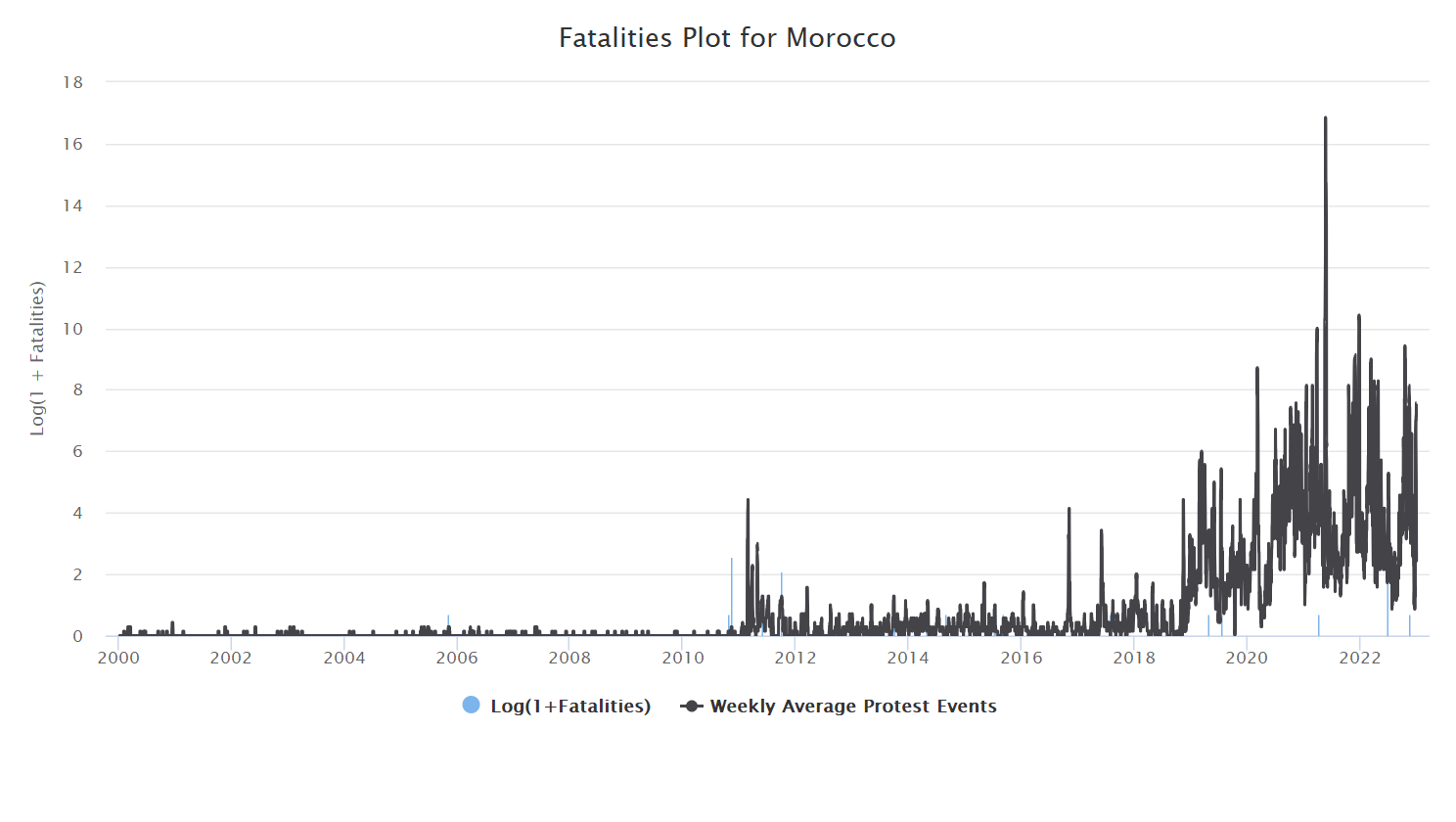}}
    \subfloat[Mozambique]{\includegraphics[width=0.4\textwidth]{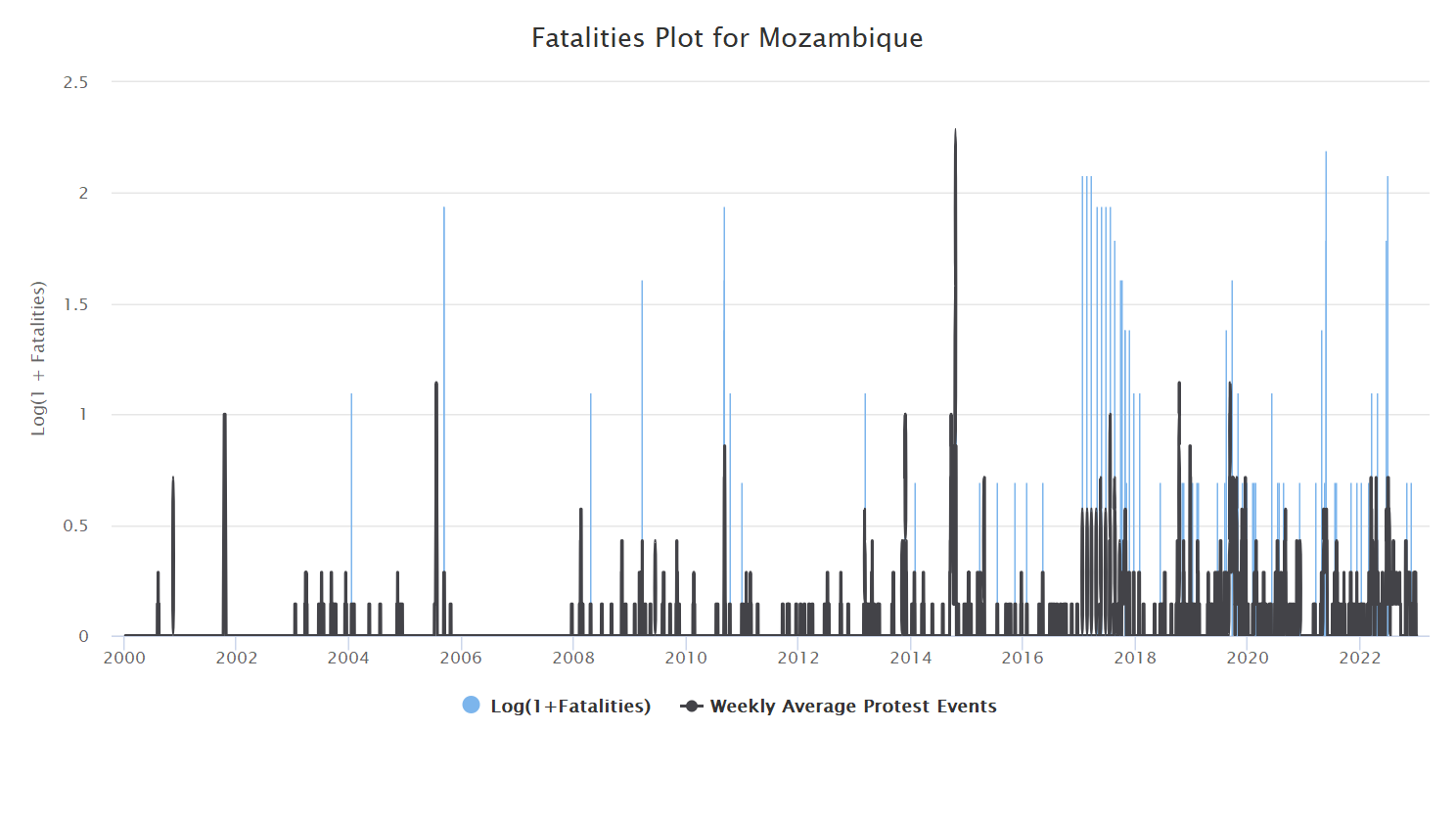}}\\
    \subfloat[Namibia]{\includegraphics[width=0.4\textwidth]{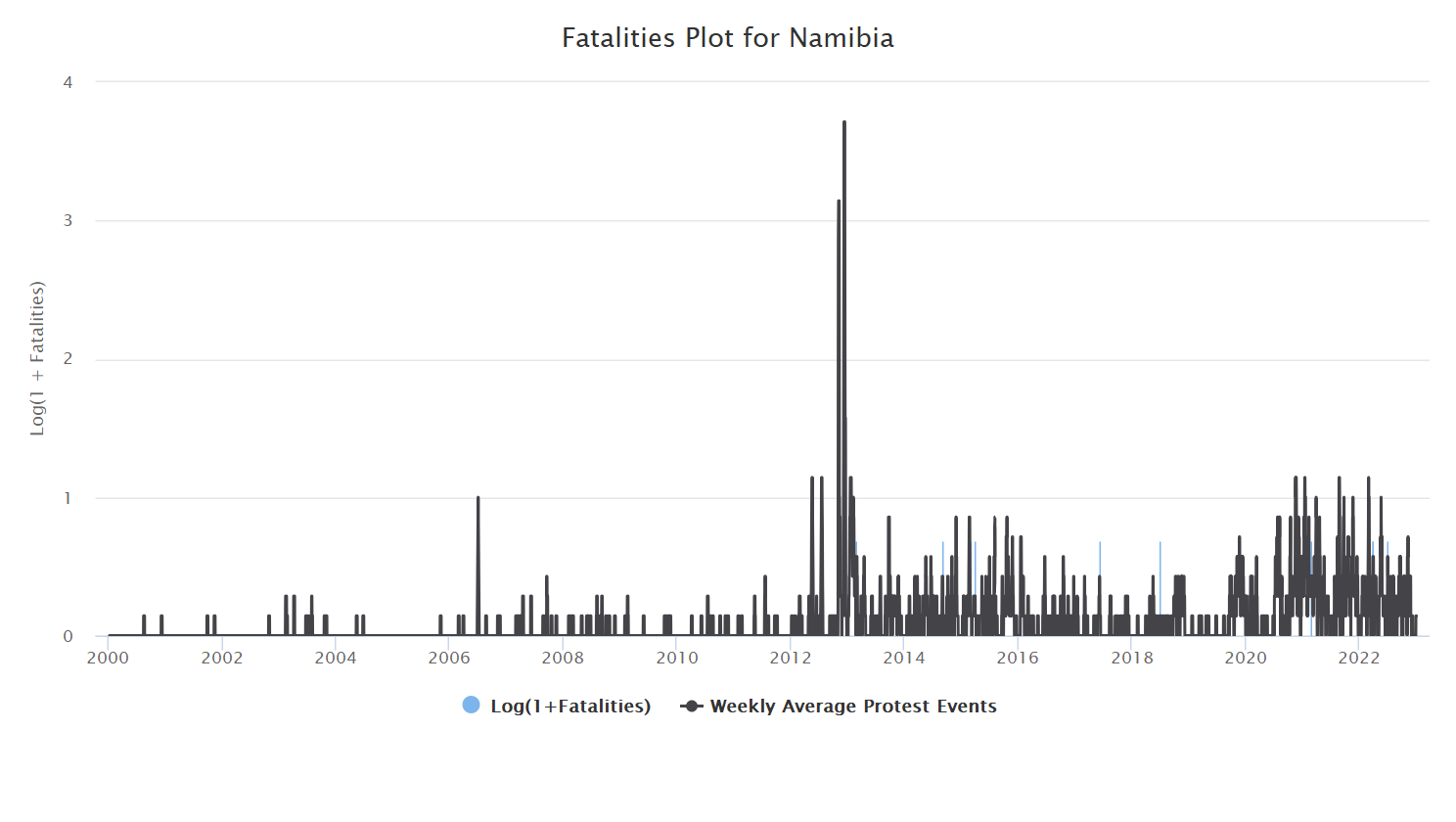}}
    \subfloat[Niger]{\includegraphics[width=0.4\textwidth]{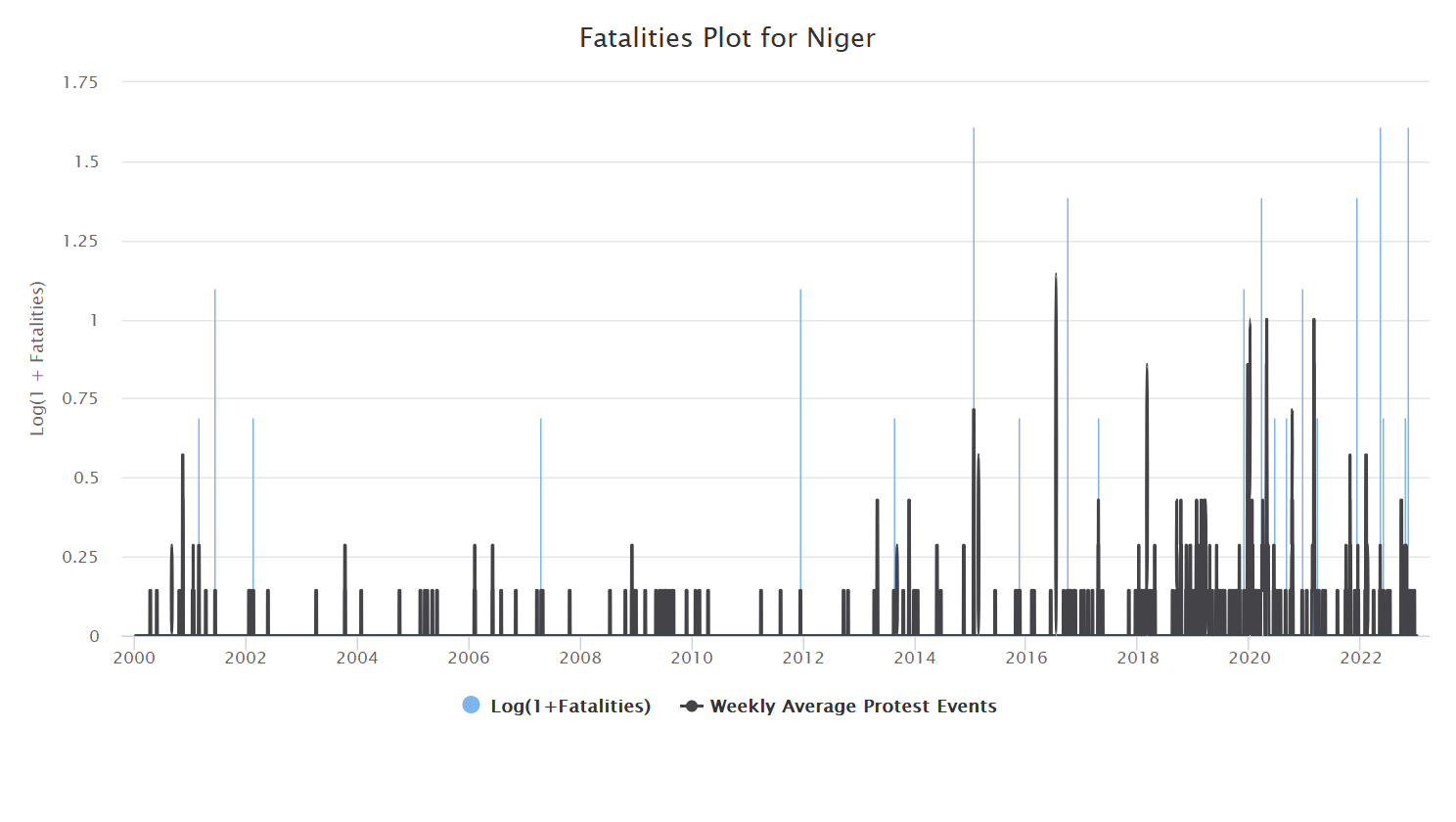}}\\
    \subfloat[Nigeria]{\includegraphics[width=0.4\textwidth]{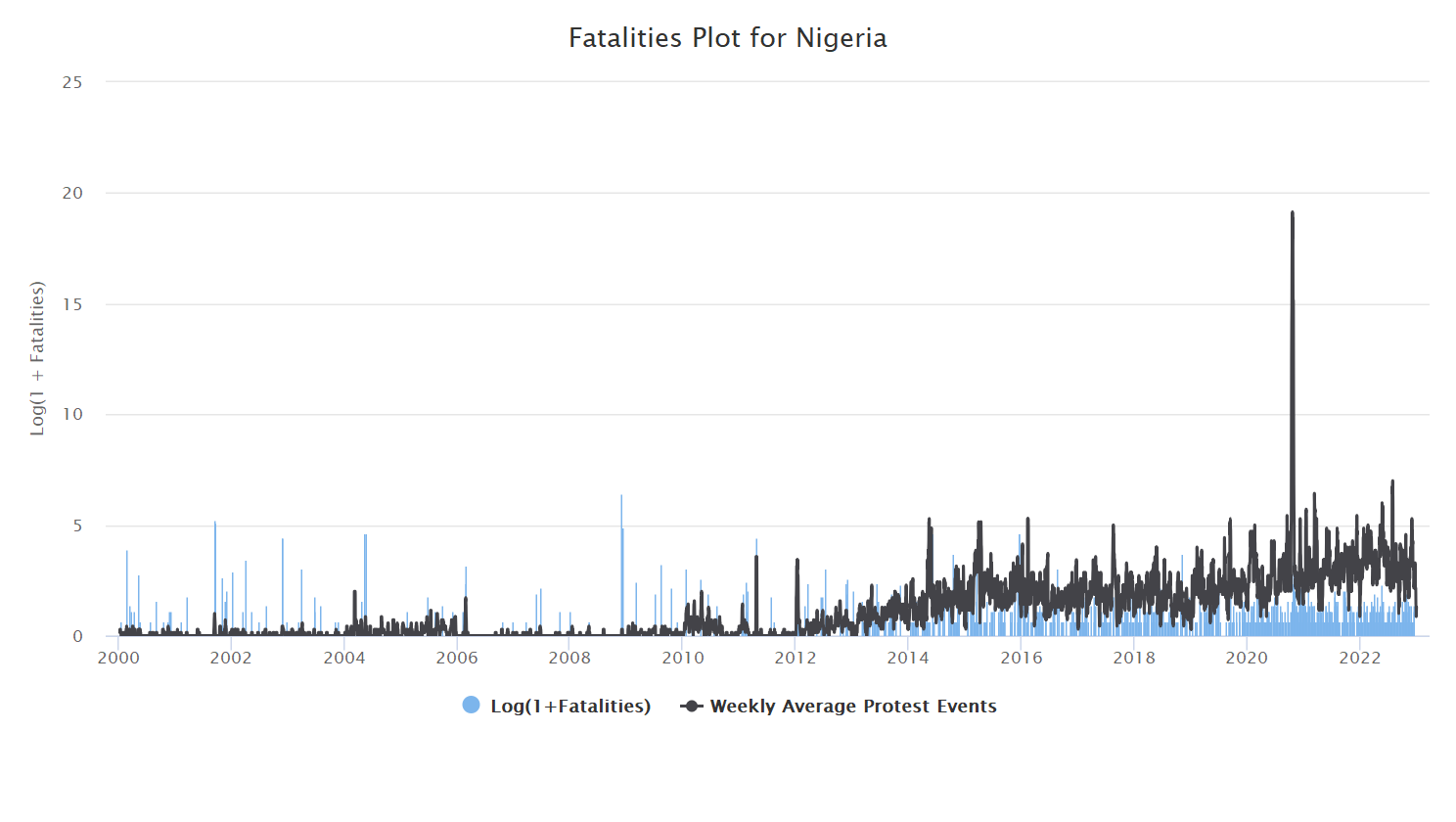}}
    \subfloat[Réunion]{\includegraphics[width=0.4\textwidth]{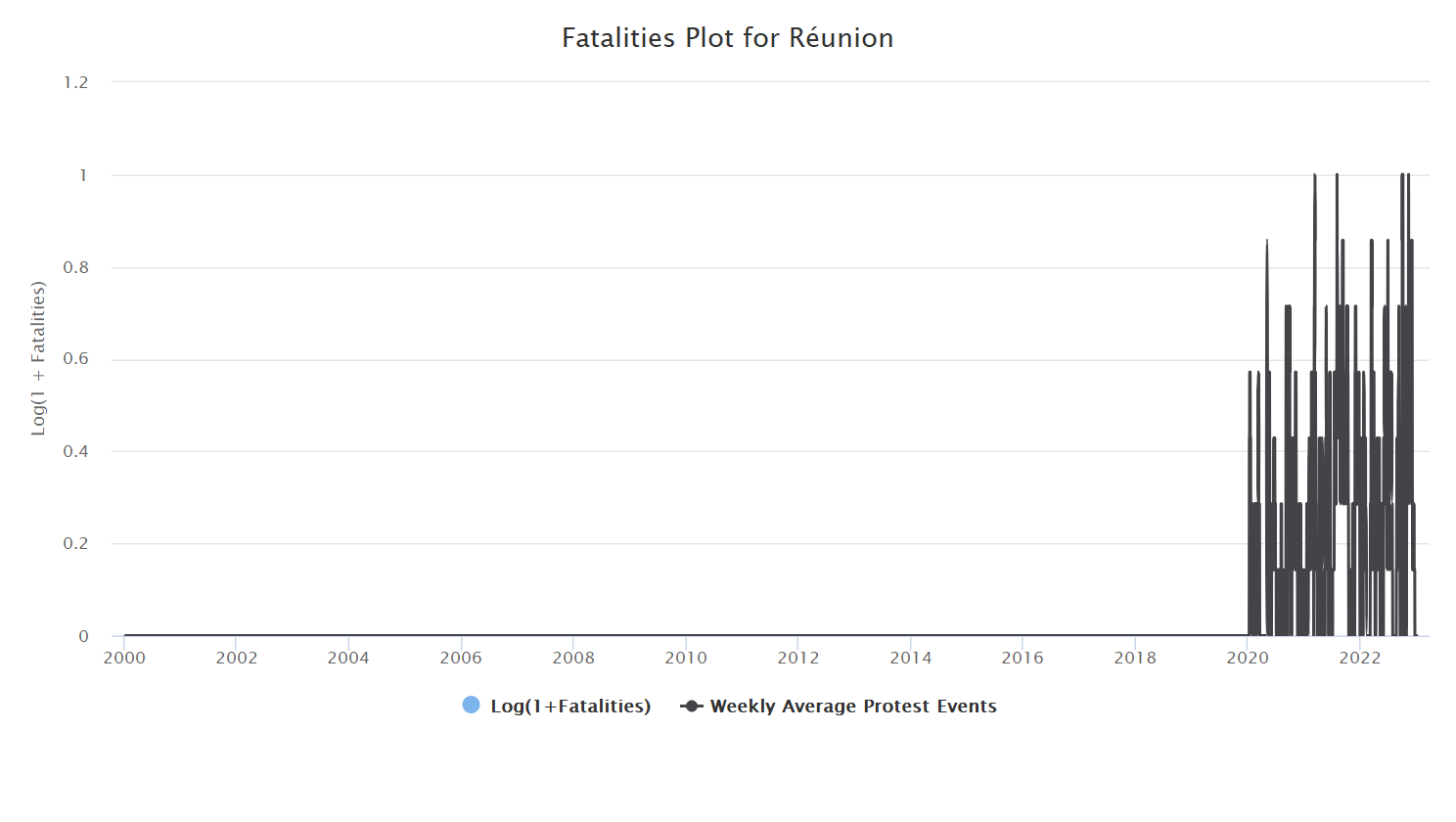}}\\
    \subfloat[Republic of Congo]{\includegraphics[width=0.4\textwidth]{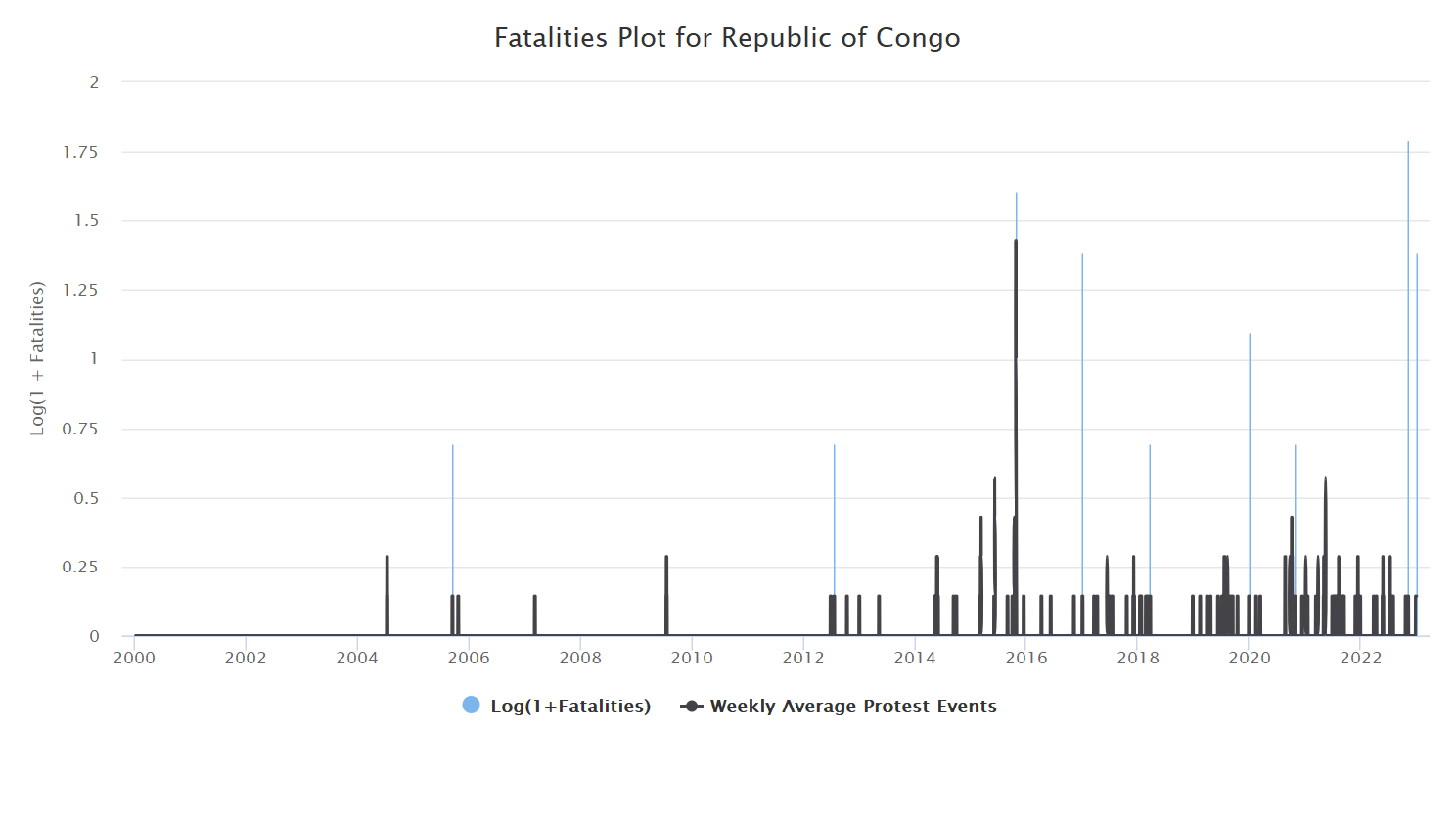}}
    \subfloat[Rwanda]{\includegraphics[width=0.4\textwidth]{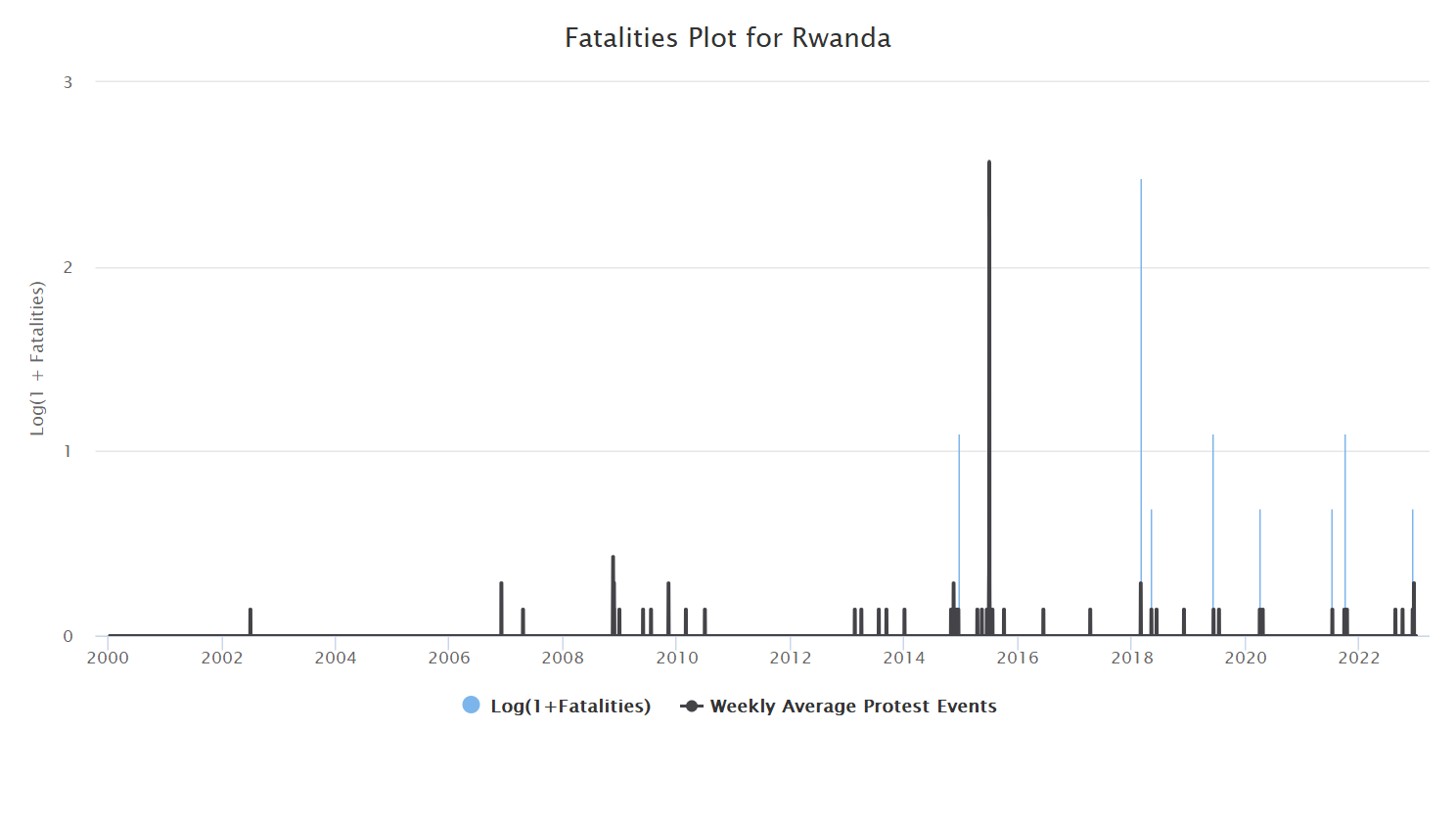}}\\
\end{figure}
\begin{figure}[H]
    \centering
    \subfloat[Sao Tome and Principe]{\includegraphics[width=0.4\textwidth]{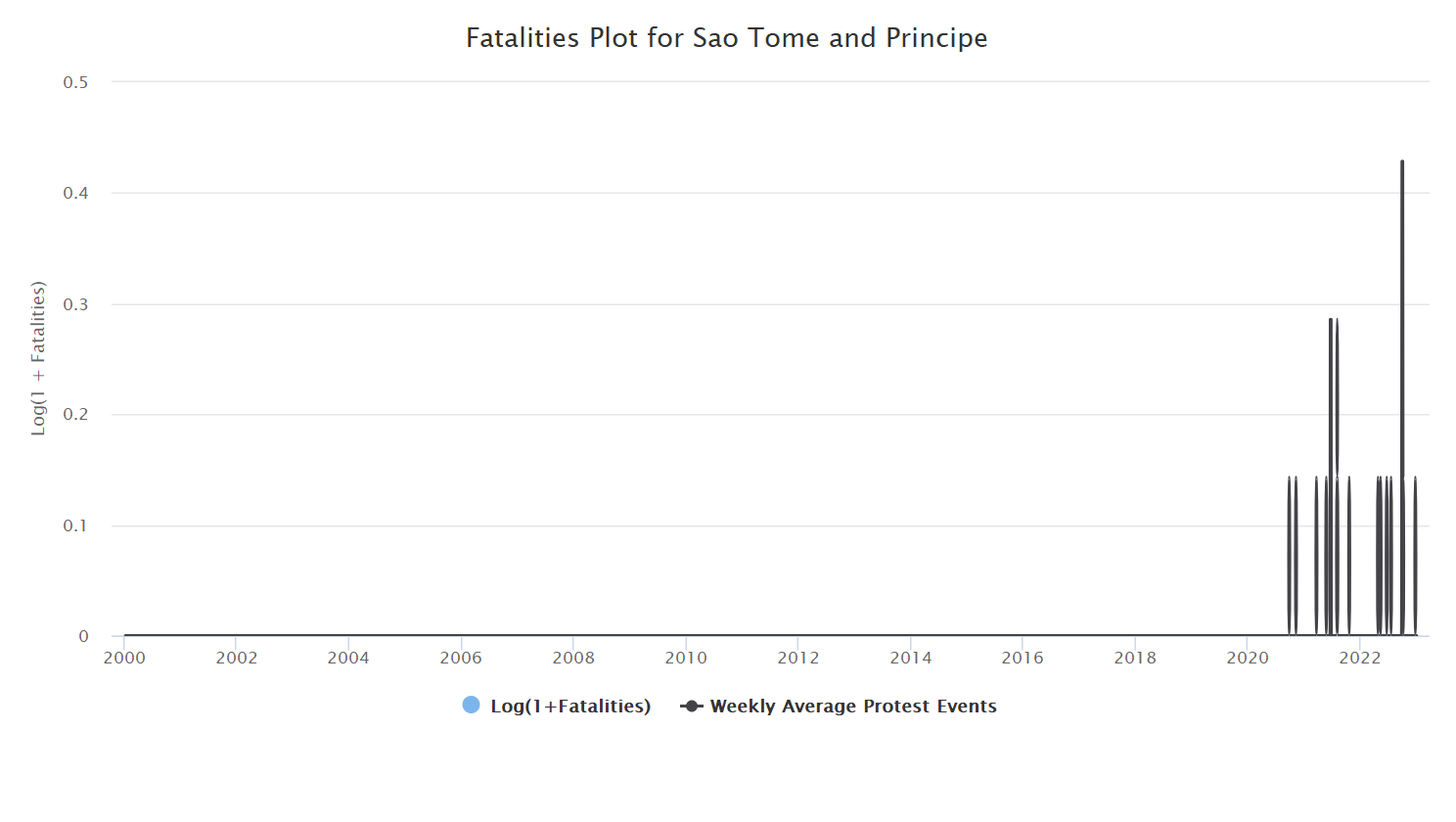}}
    \subfloat[Senegal]{\includegraphics[width=0.4\textwidth]{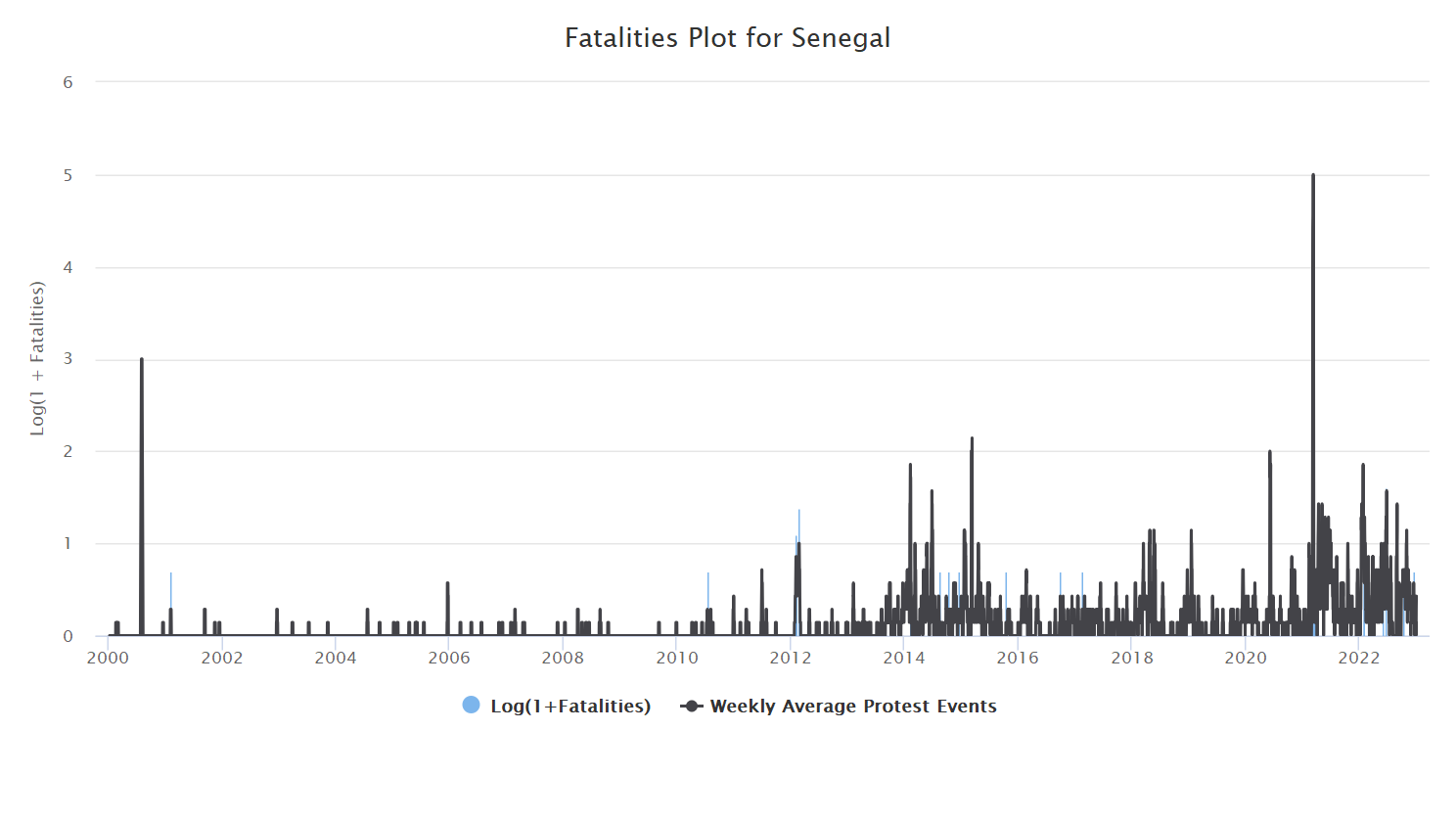}}\\
    \subfloat[Seychelles]{\includegraphics[width=0.4\textwidth]{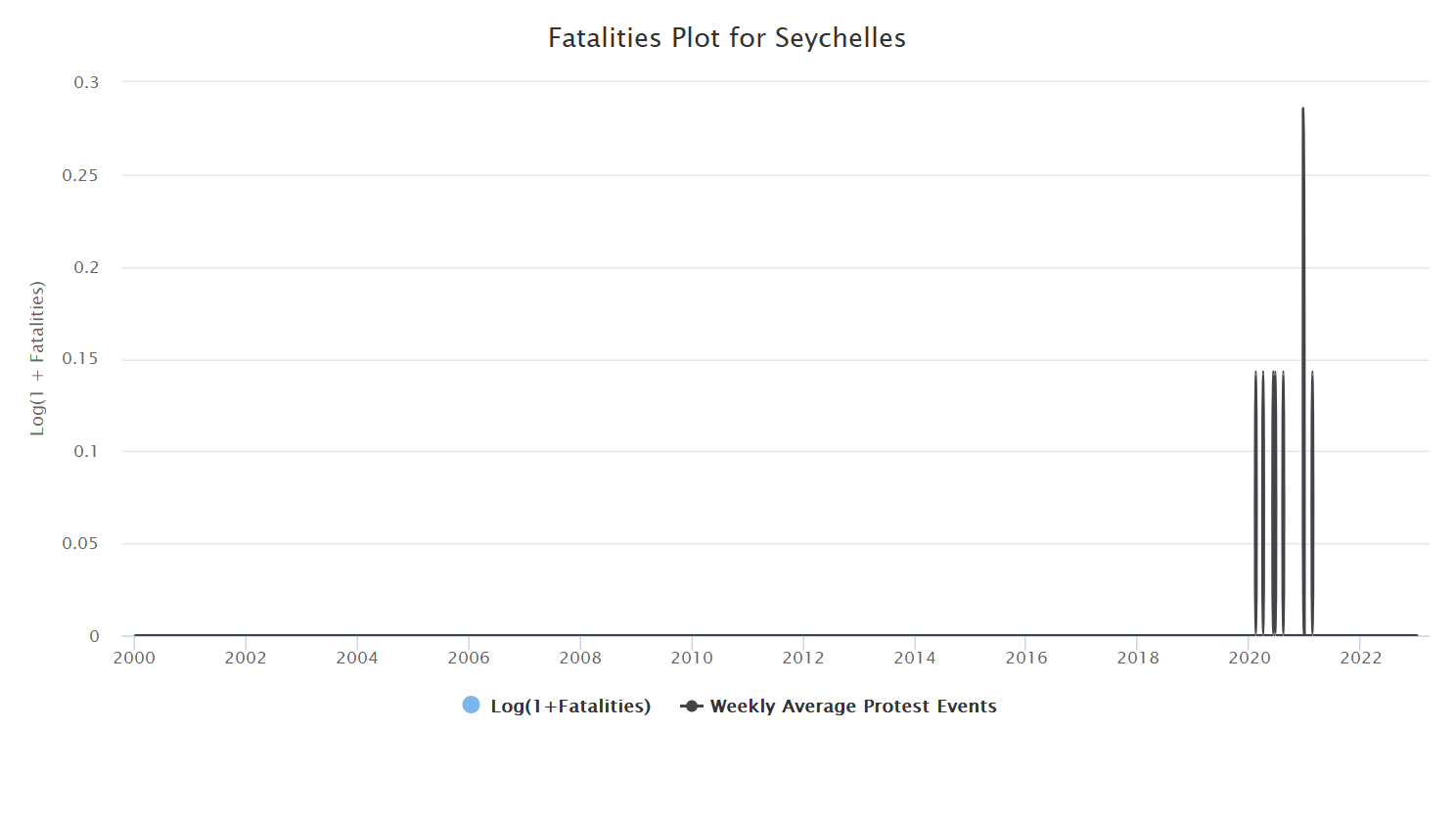}}
    \subfloat[Sierra Leone]{\includegraphics[width=0.4\textwidth]{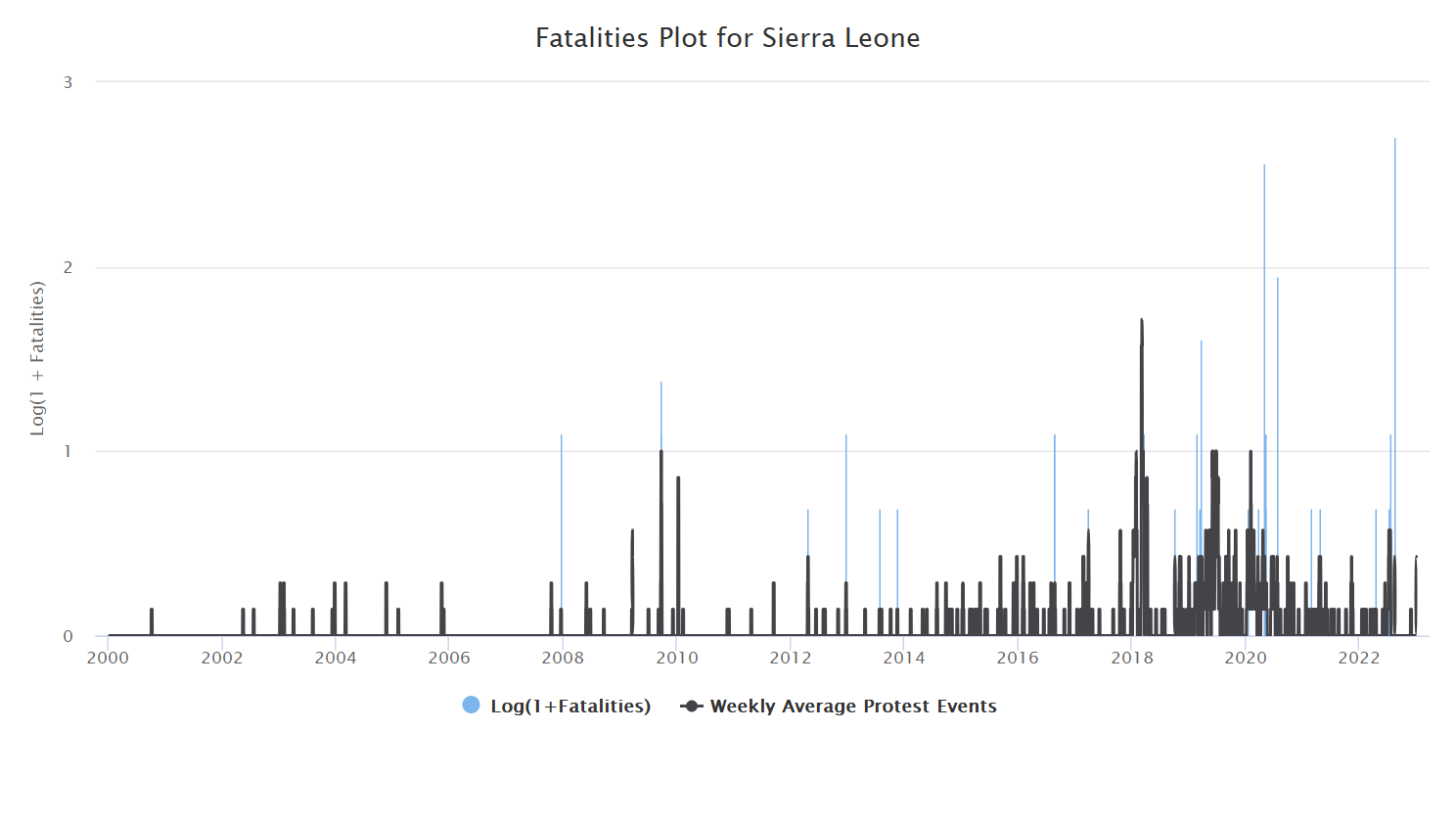}}\\
    \subfloat[Somalia]{\includegraphics[width=0.4\textwidth]{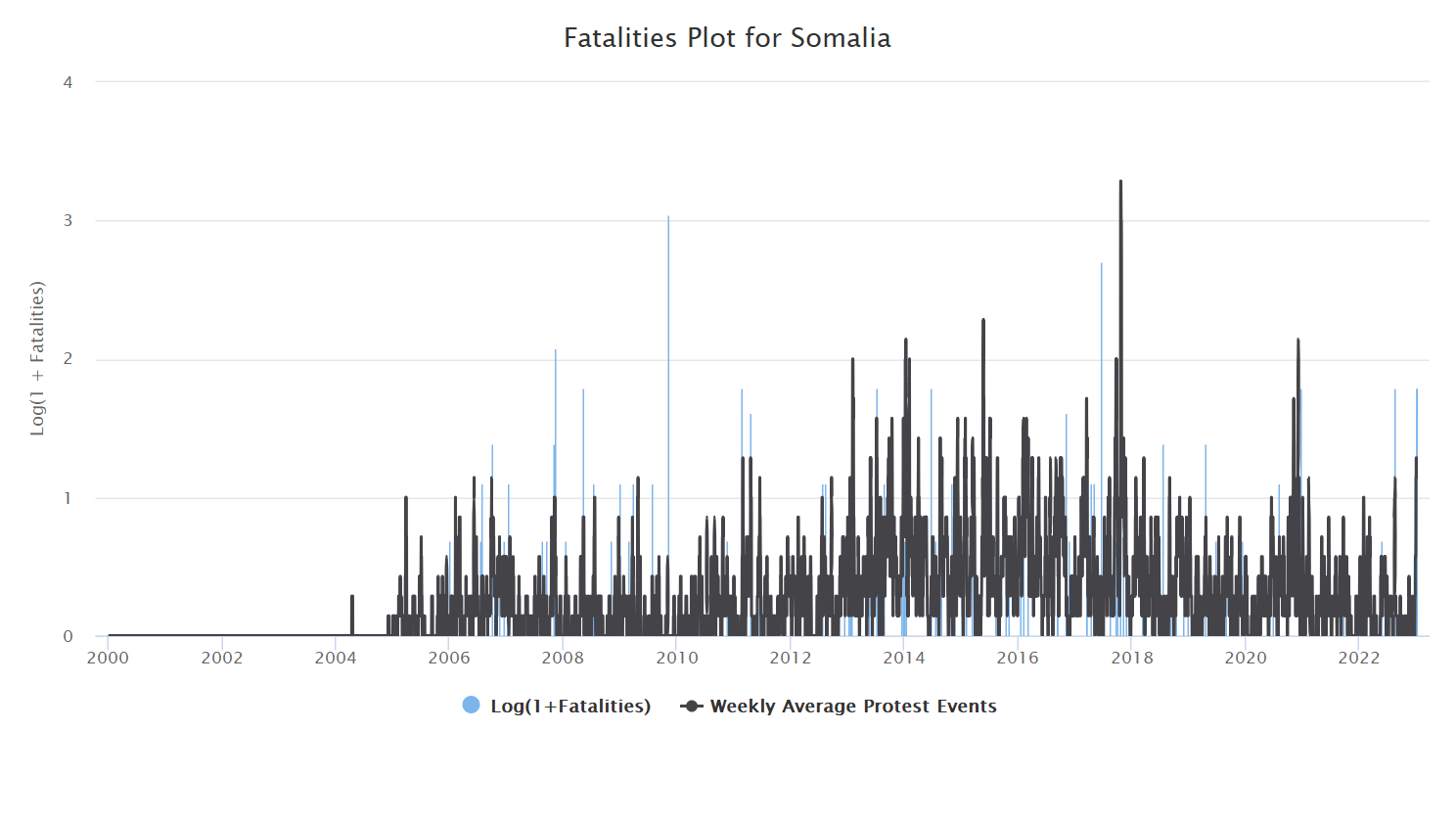}}
    \subfloat[South Africa]{\includegraphics[width=0.4\textwidth]{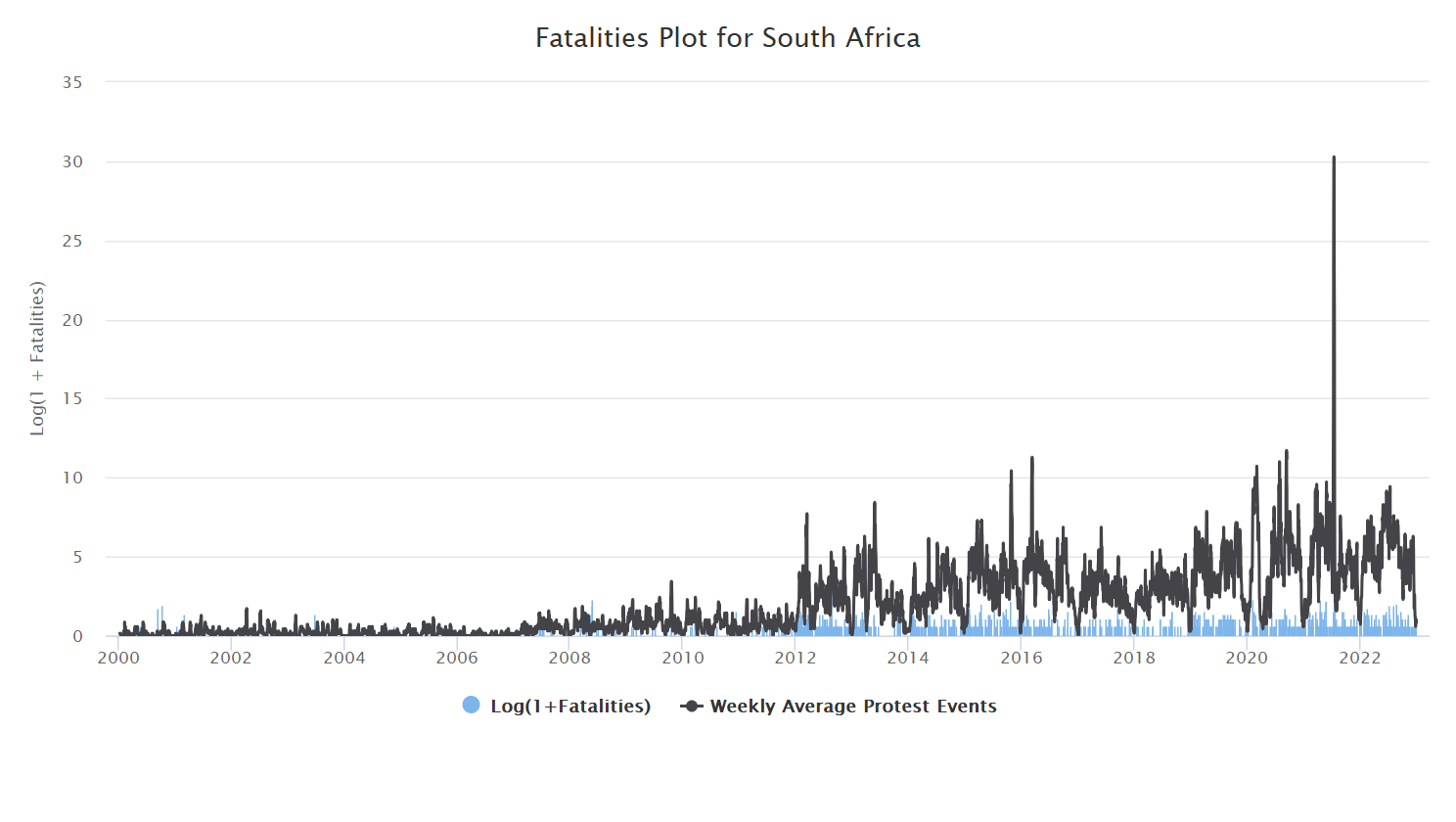}}\\
    \subfloat[South Sudan]{\includegraphics[width=0.4\textwidth]{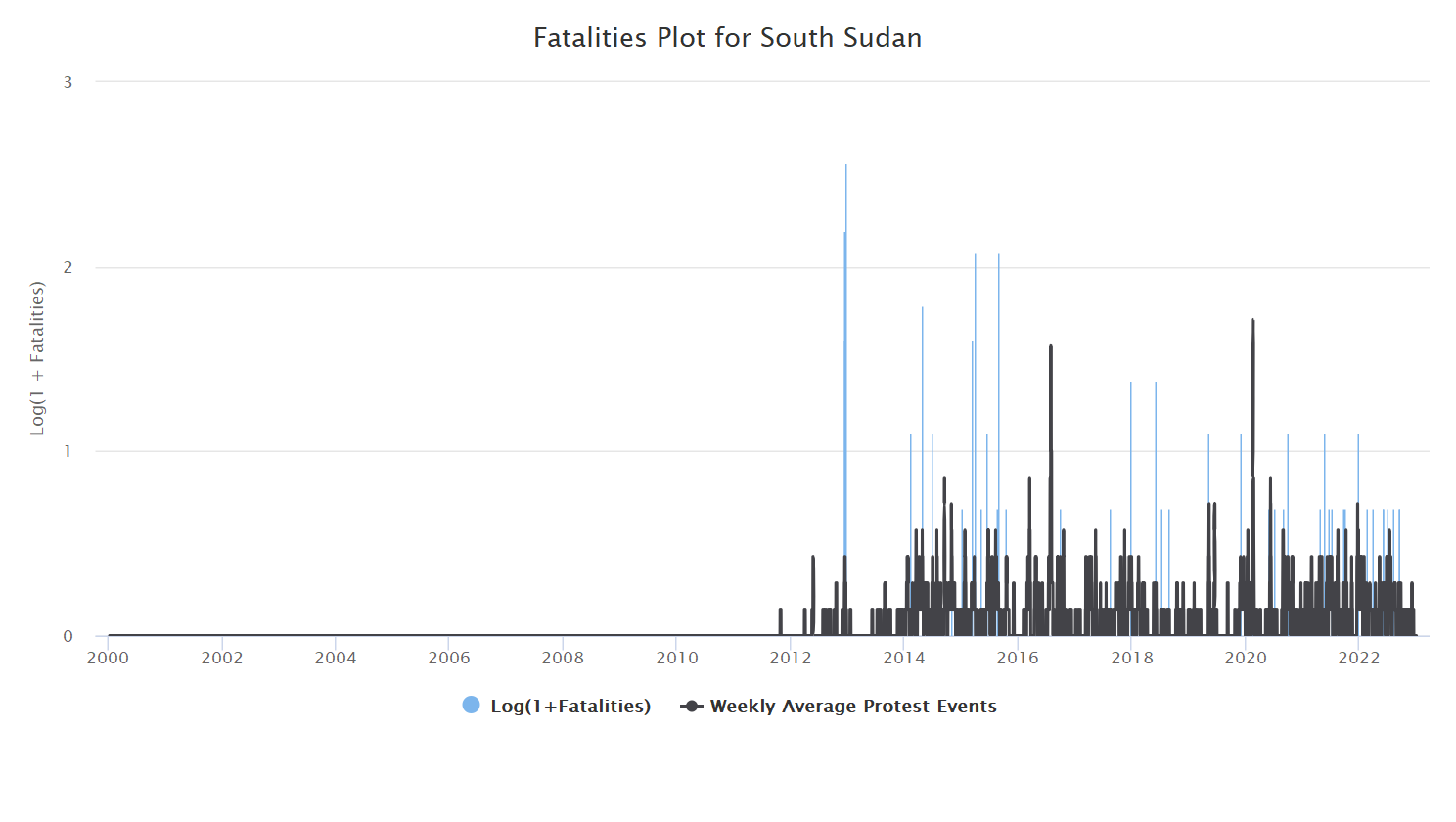}}
    \subfloat[Sudan]{\includegraphics[width=0.4\textwidth]{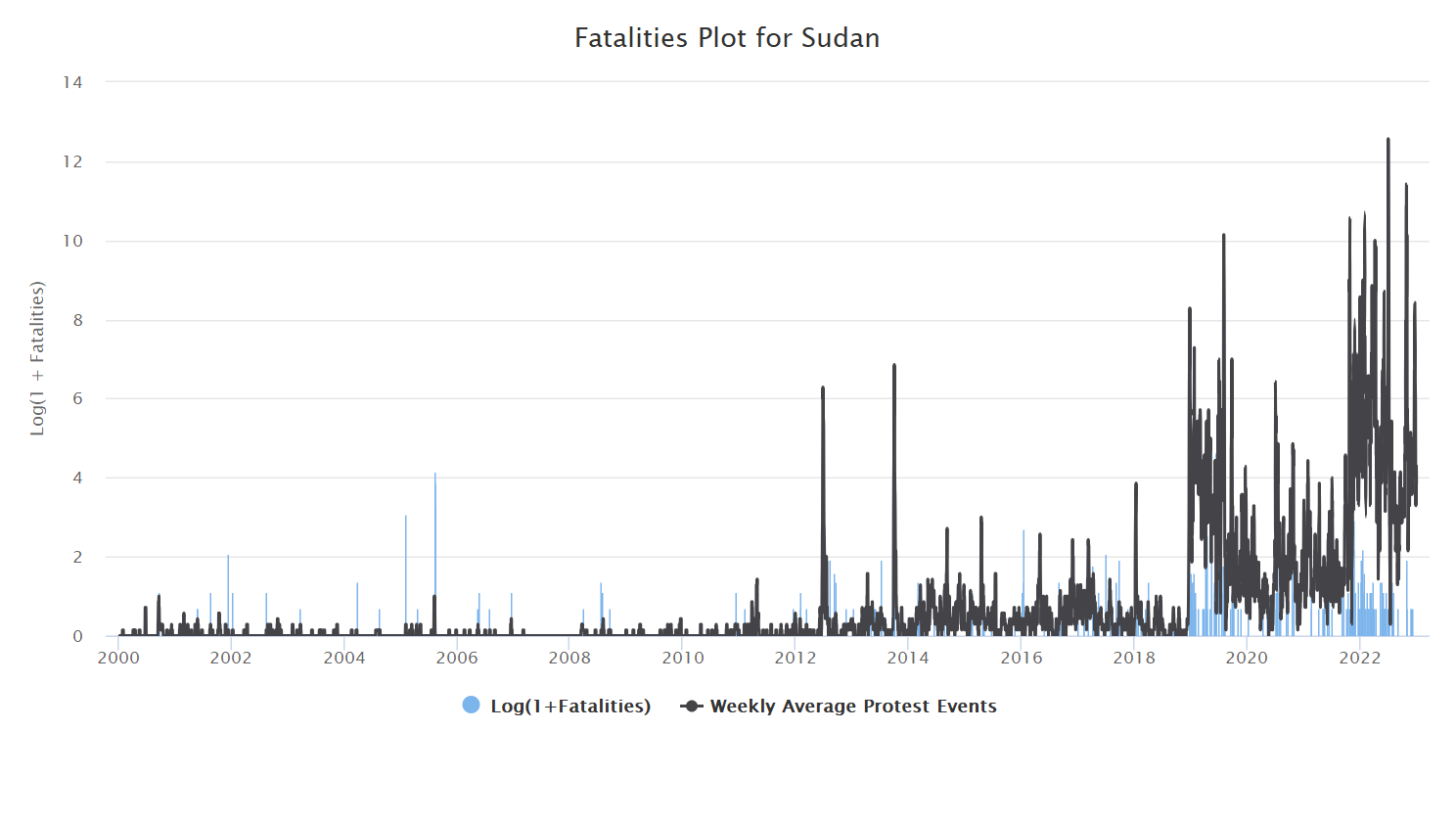}}\\
    \subfloat[Tanzania]{\includegraphics[width=0.4\textwidth]{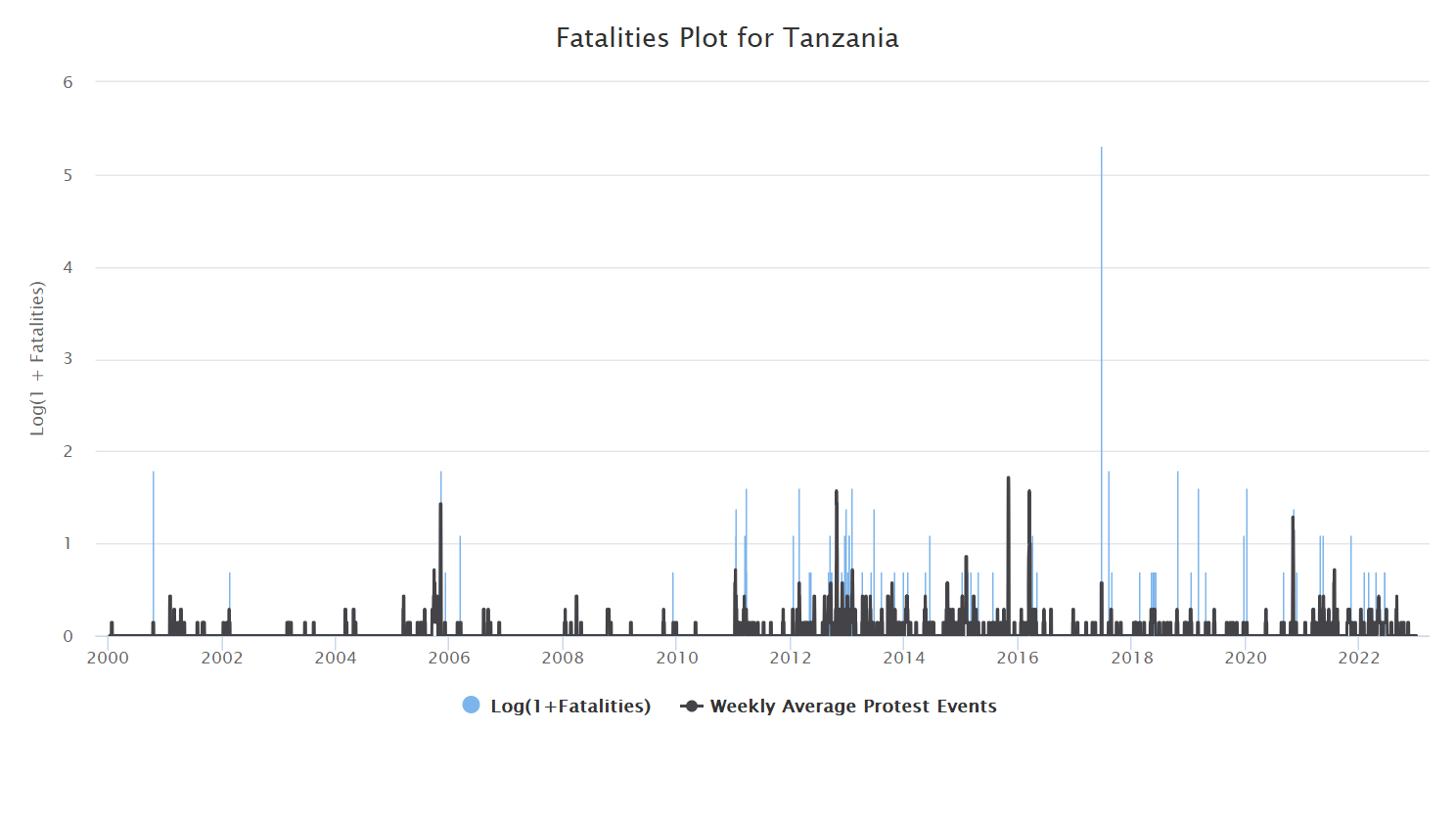}}
    \subfloat[Togo]{\includegraphics[width=0.4\textwidth]{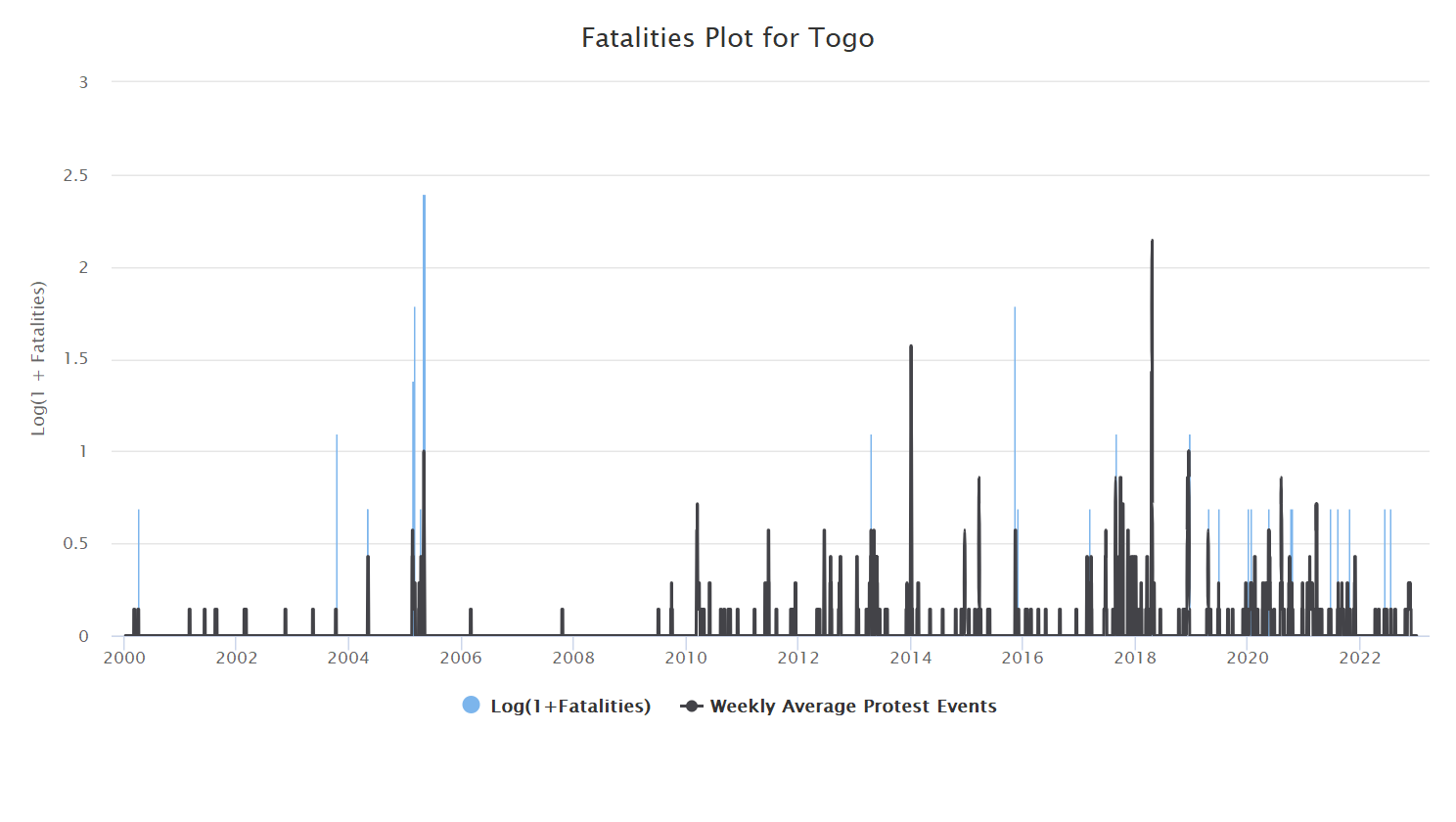}}
    
\end{figure}
\begin{figure}[H]
    \centering
    \subfloat[Tunisia]{\includegraphics[width=0.4\textwidth]{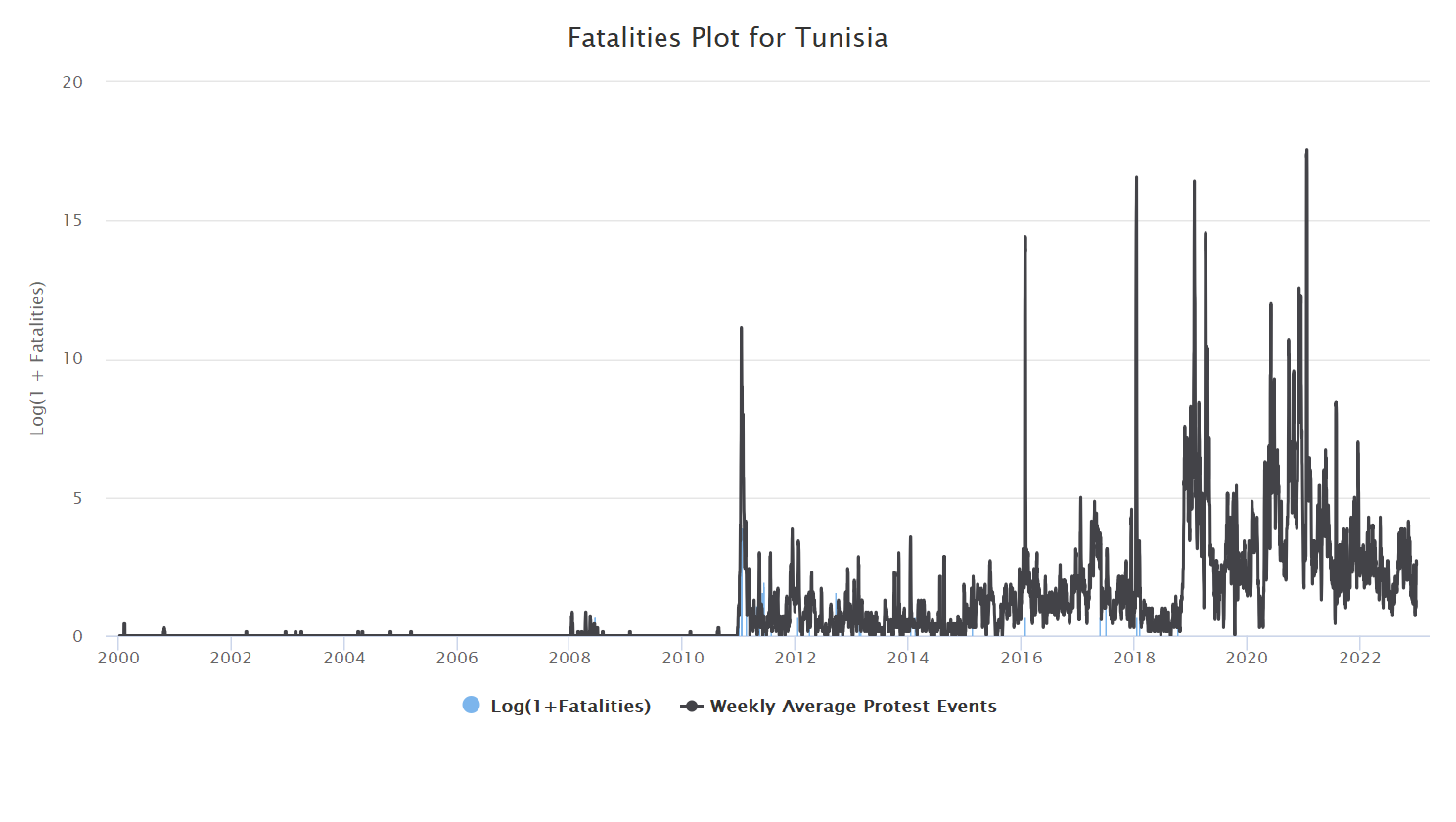}}
    \subfloat[Uganda]{\includegraphics[width=0.4\textwidth]{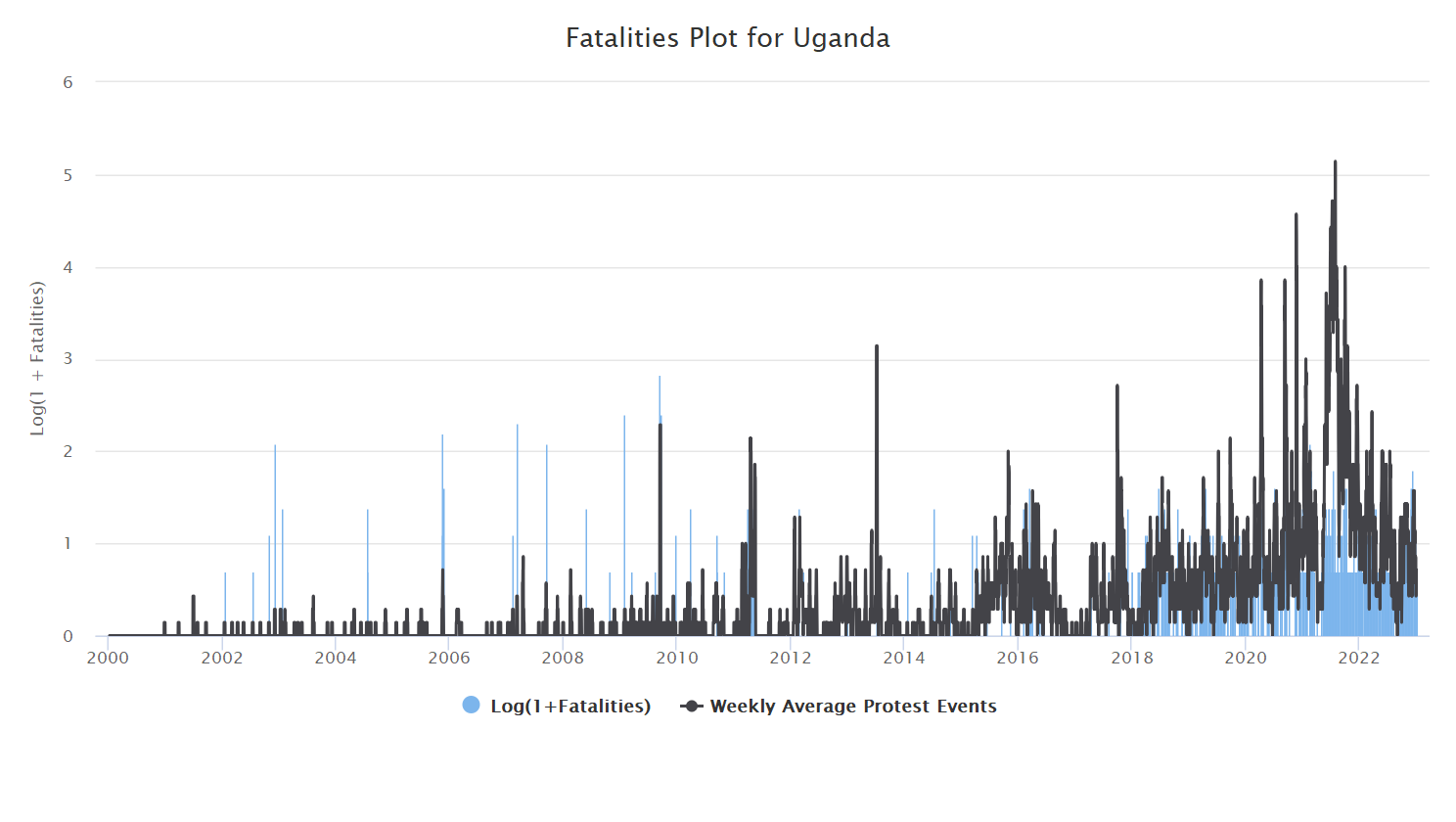}}\\
    \subfloat[Zambia]{\includegraphics[width=0.4\textwidth]{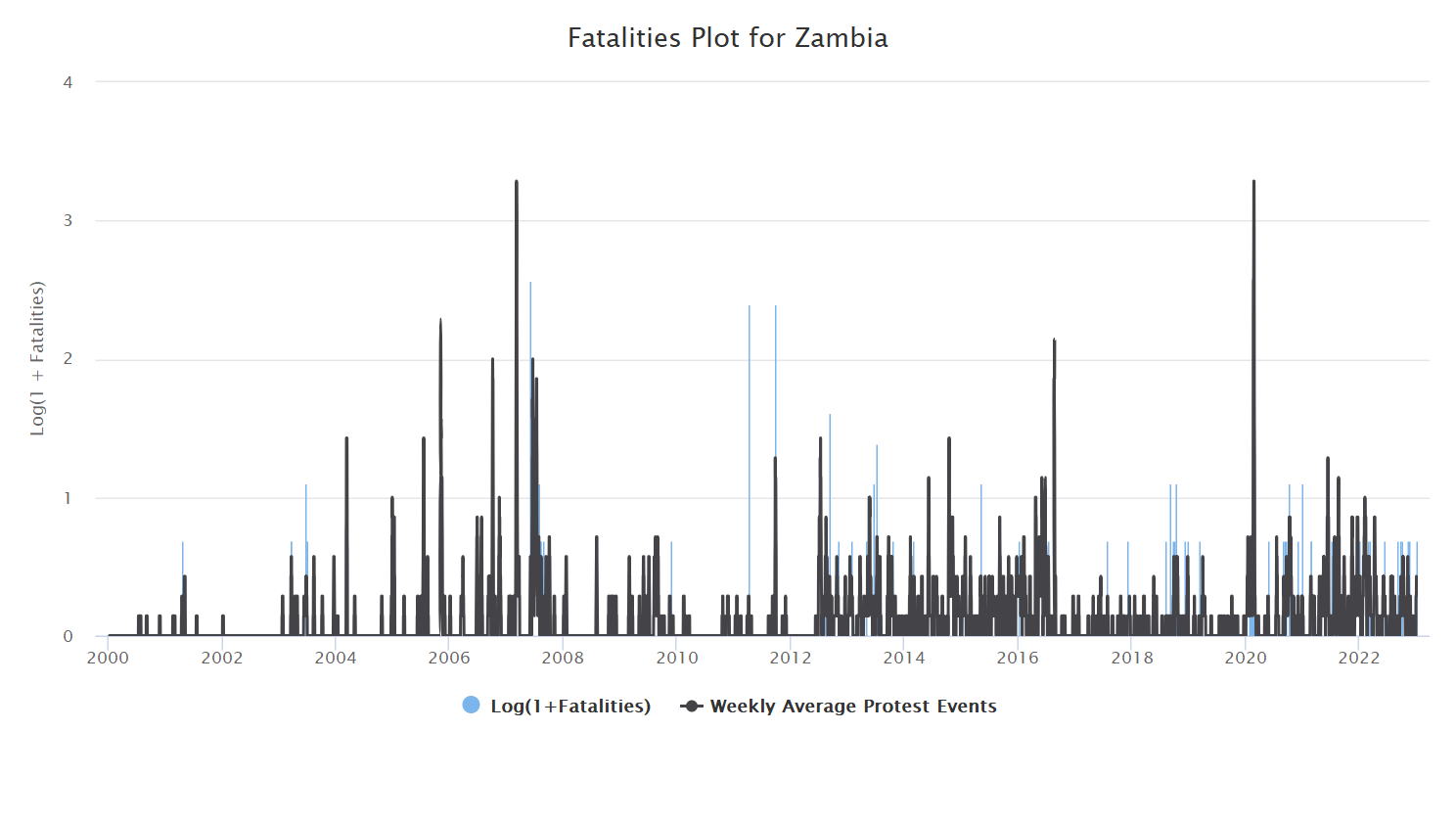}}
    \subfloat[Zimbabwe]{\includegraphics[width=0.4\textwidth]{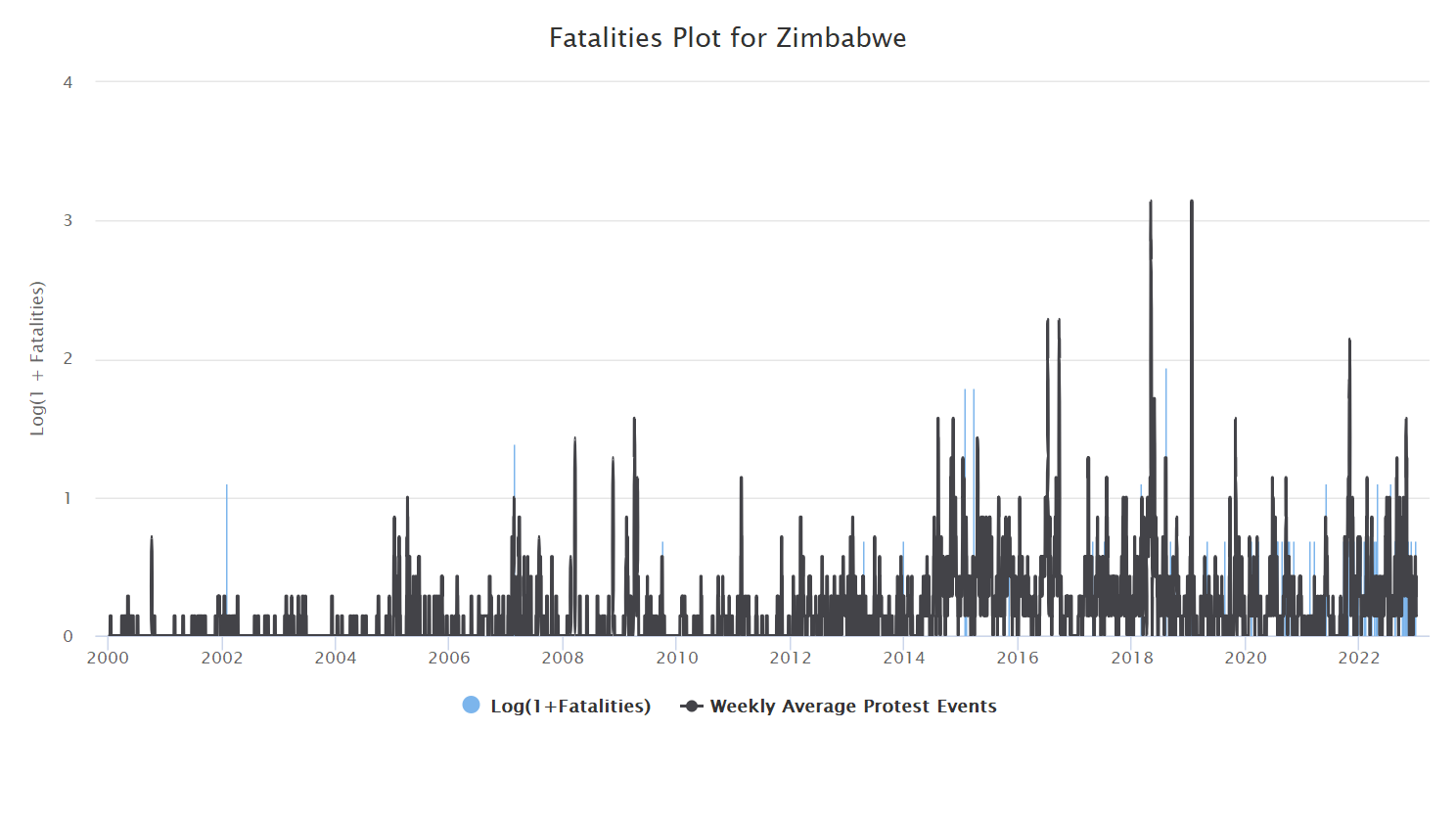}}
\end{figure}

\clearpage

\section{Robustness to the outcome definition}\label{AppendixB}
\begin{figure}[H]
\centering
\includegraphics[width=0.92\textwidth]{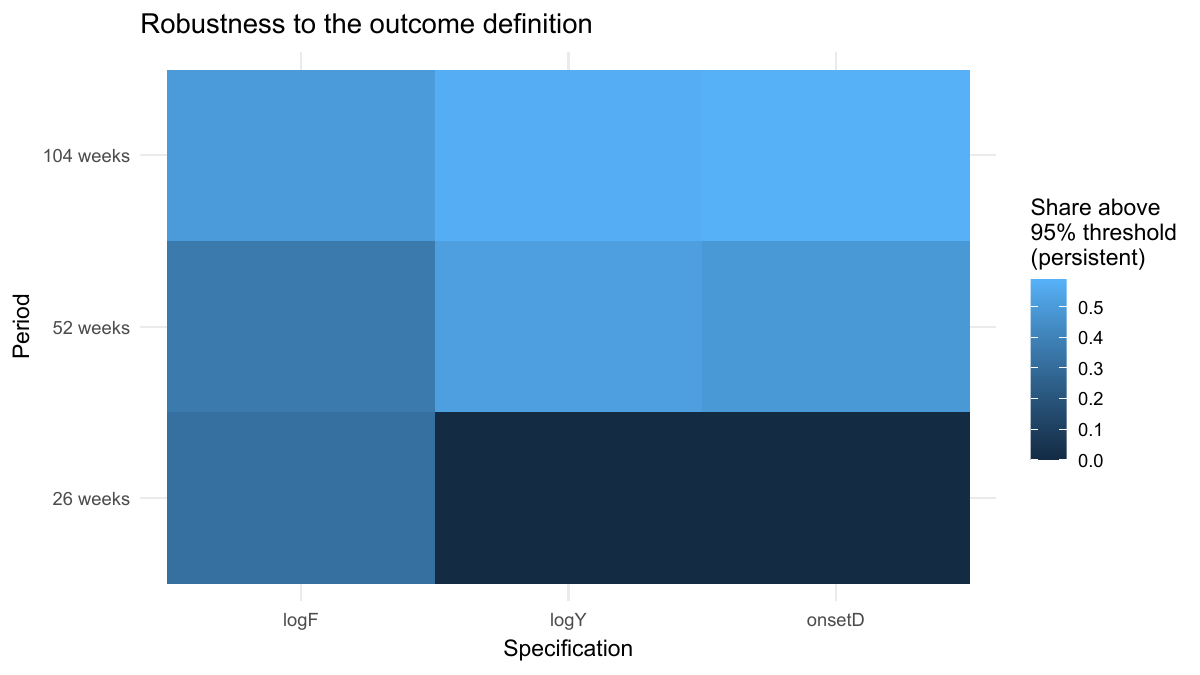}
\caption{Robustness to the outcome definition. Cells report the share of rolling windows in which each target period remains above its period-specific 95\% threshold under the persistent-run criterion.}
\label{fig:app_transform}
\end{figure}

Figure~\ref{fig:app_transform} compares three alternative definitions of the outcome: $\log(1+Y)$, protest onset $D$, and $\log(1+F)$. The main message is that the 104-week component remains visible across all three definitions, while the 52-week component also persists but is somewhat weaker. By contrast, the 26-week component does not emerge as a stable, persistent signal once attention is restricted to the baseline count and onset specifications. This pattern suggests that the main temporal structure concerns the timing of protest waves rather than a short, semiannual rhythm.

\FloatBarrier

\section{Robustness to window length and rank}\label{AppendixC}
\begin{figure}[H]
\centering
\includegraphics[width=0.82\textwidth]{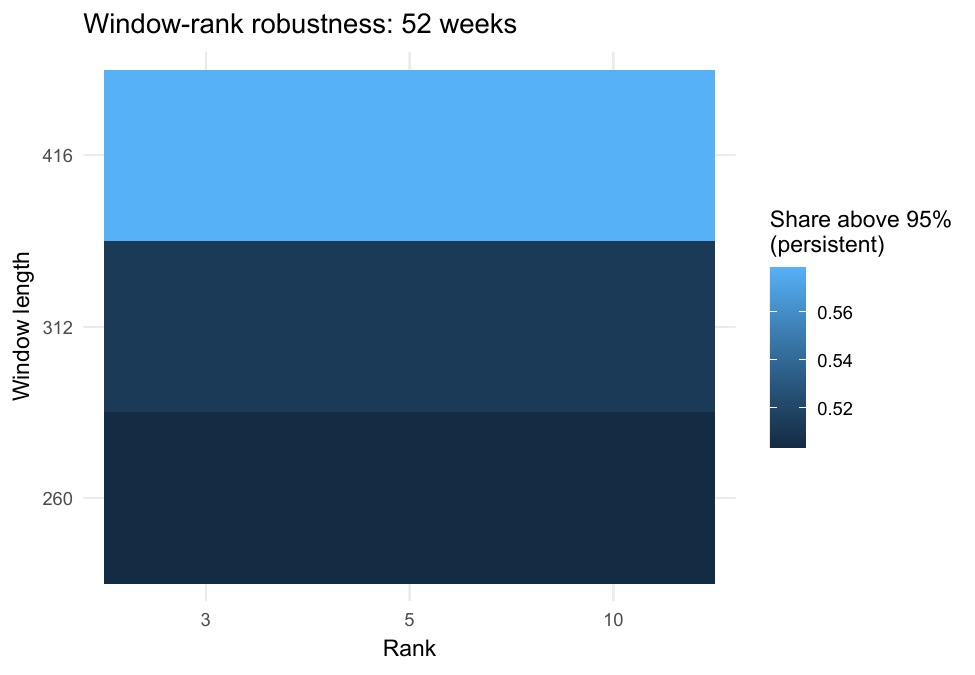}
\caption{Window-rank robustness for the 52-week component.}
\label{fig:app_window52}
\end{figure}

\begin{figure}[H]
\centering
\includegraphics[width=0.82\textwidth]{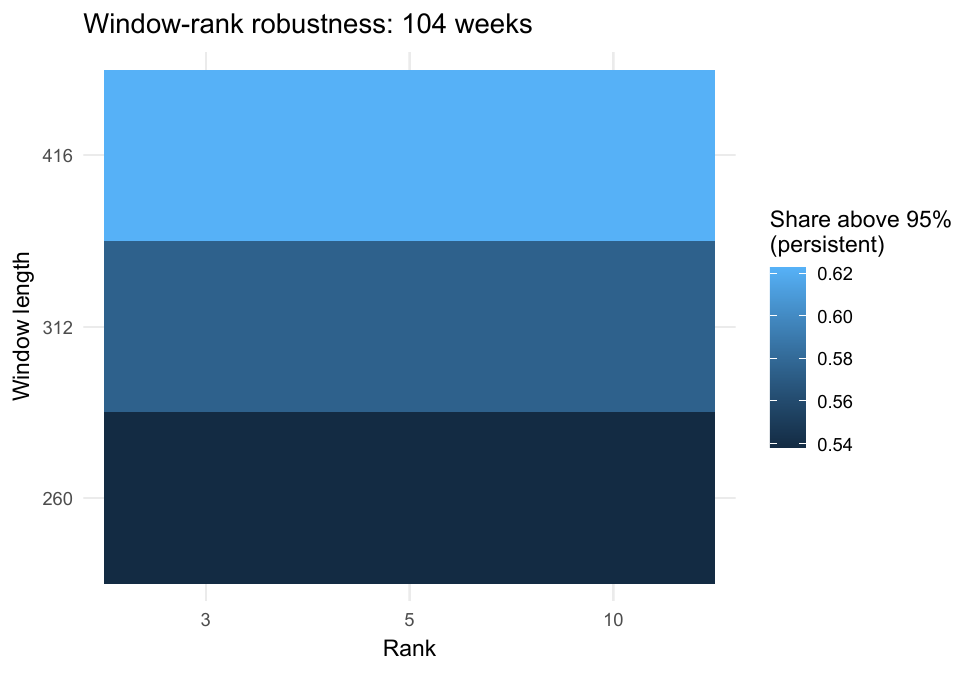}
\caption{Window-rank robustness for the 104-week component.}
\label{fig:app_window104}
\end{figure}

Figure~\ref{fig:app_window52} and Figure~\ref{fig:app_window104} vary the rolling-window length and the retained tensor rank. Both figures show that the results are not driven by one arbitrary hyperparameter choice. The 52-week component remains present across all tested combinations and becomes somewhat stronger as the window length increases. The 104-week component is even more stable and also strengthens with longer windows. Variation across rank is comparatively small, indicating that the results reflect low-frequency structure in the panel rather than sensitivity to the exact truncation choice.

\FloatBarrier
\FloatBarrier

\clearpage

\section{Robustness to macroeconomic and institutional controls}
\label{app:completion_macro_controls}

This appendix reports robustness checks for the second-stage cycle-completion models. The baseline models in the main text estimate whether protester participation, protest-event counts, fatalities, and repression vary with position inside detected protest-cycle episodes. Here, we re-estimate those models after adding country-year macroeconomic and institutional controls: log GDP per capita, GDP growth, democracy, and political rights.

The goal is to assess whether the cycle-completion pattern documented in the main text is simply absorbing broader country-year differences in economic development, economic performance, or institutional context.

The results in Table~\ref{tab:completion_macro_controls} show that the main participation finding is robust. In the pooled model, completion remains positive and statistically significant, while completion squared remains negative and statistically significant. This pattern is also present in the 52-week and 104-week specifications. Protest-event counts show a similar, though somewhat weaker, completion profile. Fatalities and repression are less consistently associated with cycle completion, which supports the interpretation that the detected cycles are primarily mobilization cycles rather than cycles of lethal escalation or state repression.

\begin{table}[!htbp]
\centering
\caption{Robustness of cycle-completion estimates to macroeconomic and institutional controls}
\label{tab:completion_macro_controls}
\scriptsize
\resizebox{\textwidth}{!}{
\begin{tabular}{lcccc}
\toprule
 & Protesters & Protest events & Fatalities & Repression \\
\midrule
\multicolumn{5}{l}{\textbf{Panel A: Pooled}} \\
Completion 
& 0.240$^{***}$ & 0.106$^{***}$ & -0.007$^{**}$ & 0.001 \\
& (0.058) & (0.031) & (0.002) & (0.001) \\
Completion$^2$ 
& -0.223$^{***}$ & -0.080$^{**}$ & 0.006$^{*}$ & -0.001 \\
& (0.056) & (0.027) & (0.003) & (0.001) \\
Log GDP per capita 
& 0.012 & -0.003 & -0.002$^{**}$ & -0.001$^{*}$ \\
& (0.009) & (0.006) & (0.001) & (0.000) \\
GDP growth 
& 0.031$^{***}$ & -0.000 & -0.001$^{.}$ & -0.000 \\
& (0.007) & (0.002) & (0.001) & (0.000) \\
Democracy 
& 0.006 & 0.019 & 0.007$^{***}$ & 0.002$^{*}$ \\
& (0.004) & (0.013) & (0.002) & (0.001) \\
Political rights 
& -0.018$^{***}$ & -0.044$^{***}$ & -0.004$^{***}$ & -0.001$^{**}$ \\
& (0.005) & (0.006) & (0.001) & (0.000) \\
\midrule
\multicolumn{5}{l}{\textbf{Panel B: 52-week cycles}} \\
Completion 
& 0.596$^{***}$ & 0.222$^{**}$ & -0.017$^{**}$ & 0.002 \\
& (0.118) & (0.069) & (0.006) & (0.003) \\
Completion$^2$ 
& -0.482$^{***}$ & -0.063 & 0.024$^{**}$ & 0.002 \\
& (0.107) & (0.056) & (0.008) & (0.003) \\
Log GDP per capita 
& 0.007 & -0.012$^{.}$ & -0.002$^{**}$ & -0.001$^{*}$ \\
& (0.009) & (0.007) & (0.001) & (0.000) \\
GDP growth 
& 0.033$^{***}$ & -0.002 & -0.001$^{.}$ & -0.000 \\
& (0.008) & (0.003) & (0.001) & (0.000) \\
Democracy 
& -0.030$^{***}$ & -0.006 & 0.006$^{***}$ & 0.001 \\
& (0.009) & (0.012) & (0.002) & (0.001) \\
Political rights 
& 0.019$^{.}$ & -0.038$^{***}$ & -0.006$^{***}$ & -0.001$^{**}$ \\
& (0.011) & (0.010) & (0.001) & (0.001) \\
\midrule
\multicolumn{5}{l}{\textbf{Panel C: 104-week cycles}} \\
Completion 
& 0.225$^{**}$ & 0.182$^{***}$ & 0.001 & 0.004$^{*}$ \\
& (0.068) & (0.039) & (0.003) & (0.002) \\
Completion$^2$ 
& -0.162$^{**}$ & -0.185$^{***}$ & -0.015$^{***}$ & -0.008$^{***}$ \\
& (0.062) & (0.036) & (0.004) & (0.002) \\
Log GDP per capita 
& 0.042$^{**}$ & 0.014$^{.}$ & -0.000 & -0.000 \\
& (0.013) & (0.008) & (0.000) & (0.000) \\
GDP growth 
& -0.019$^{**}$ & -0.008$^{.}$ & 0.000$^{.}$ & 0.000 \\
& (0.007) & (0.004) & (0.000) & (0.000) \\
Political rights 
& -0.009 & -0.032$^{***}$ & -0.000 & 0.000 \\
& (0.007) & (0.006) & (0.001) & (0.000) \\
\bottomrule
\end{tabular}
}
\begin{flushleft}
\scriptsize
\textit{Notes:} The table reports second-stage cycle-completion models with country-year macroeconomic and institutional controls. Outcomes are transformed as $\log(1+x)$. Protesters refers to protester participation; protest events refers to the number of protest events; fatalities refers to event fatalities; repression refers to the non-lethal repression score. Completion is normalized from 0 to 1 within detected cycle episodes. Log GDP per capita, GDP growth, democracy, and political rights are standardized. Democracy is omitted in the 104-week specifications because of collinearity. Standard errors are reported in parentheses. Significance codes: $^{***}p<0.001$, $^{**}p<0.01$, $^{*}p<0.05$, $^{.}p<0.1$.
\end{flushleft}
\end{table}

\clearpage

\section{Region-unit tensor analysis}
\label{app:region-unit-tensor}

As an additional robustness exercise, we repeat the tensor-spectral analysis after changing the cross-sectional unit of the tensor. In the baseline analysis, the first tensor mode corresponds to countries. Here, instead, we first aggregate countries into regional protest ensembles and construct a region--feature--time tensor. The resulting object can be written as
\[
\mathcal{X}^{R} \in \mathbb{R}^{R \times K \times T},
\]
where \(R\) denotes regional ensembles, \(K\) denotes protest features, and \(T\) denotes weeks. This exercise asks whether the annual and biannual components detected in the country-level tensor also appear when the cross-sectional units are broader regional protest systems.

\begin{figure}[H]
    \centering
    \includegraphics[width=\textwidth]{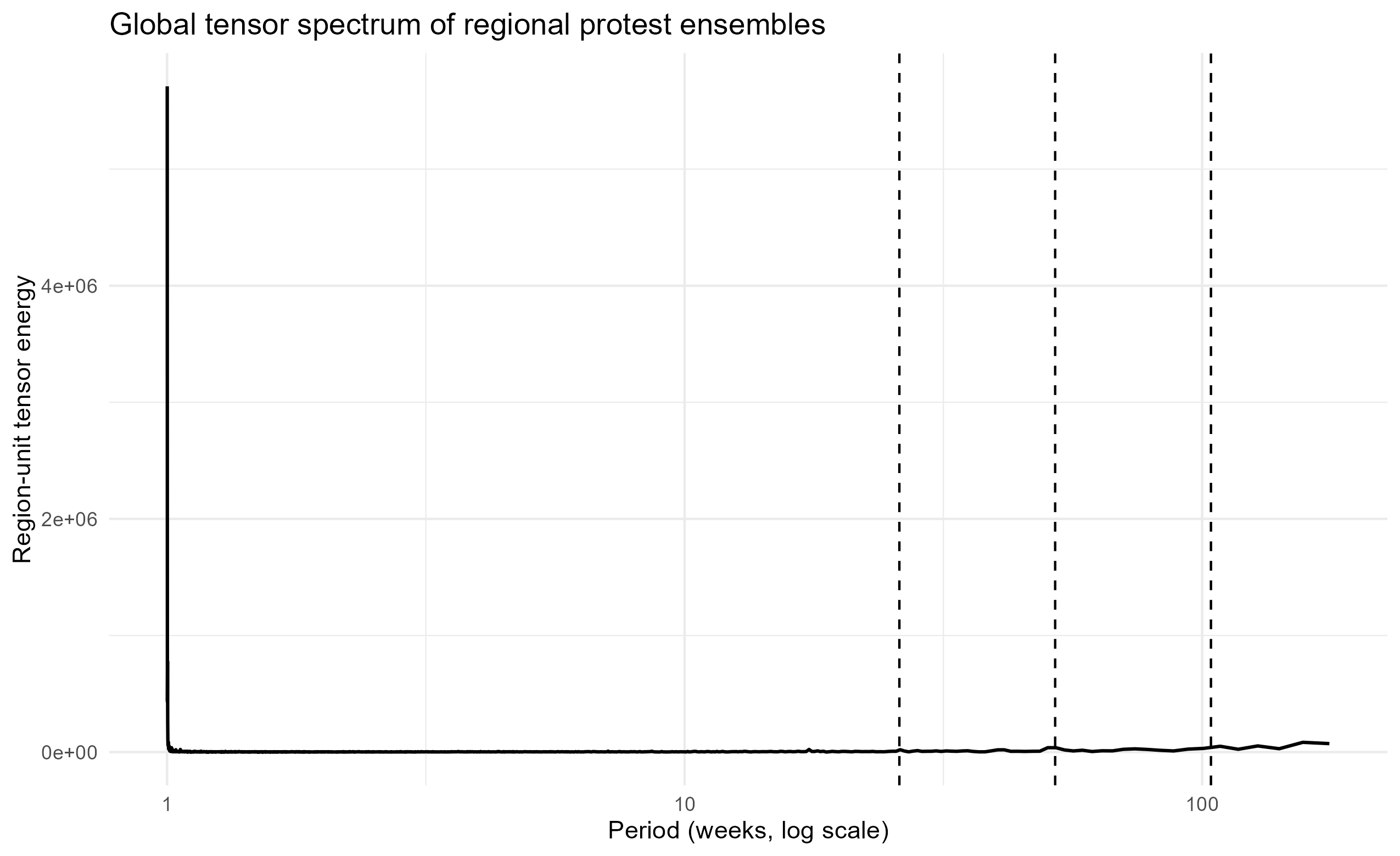}
    \caption{Global tensor spectrum of regional protest ensembles.}
    \label{fig:region-unit-spectrum}
\end{figure}

\begin{figure}[H]
    \centering
    \includegraphics[width=\textwidth]{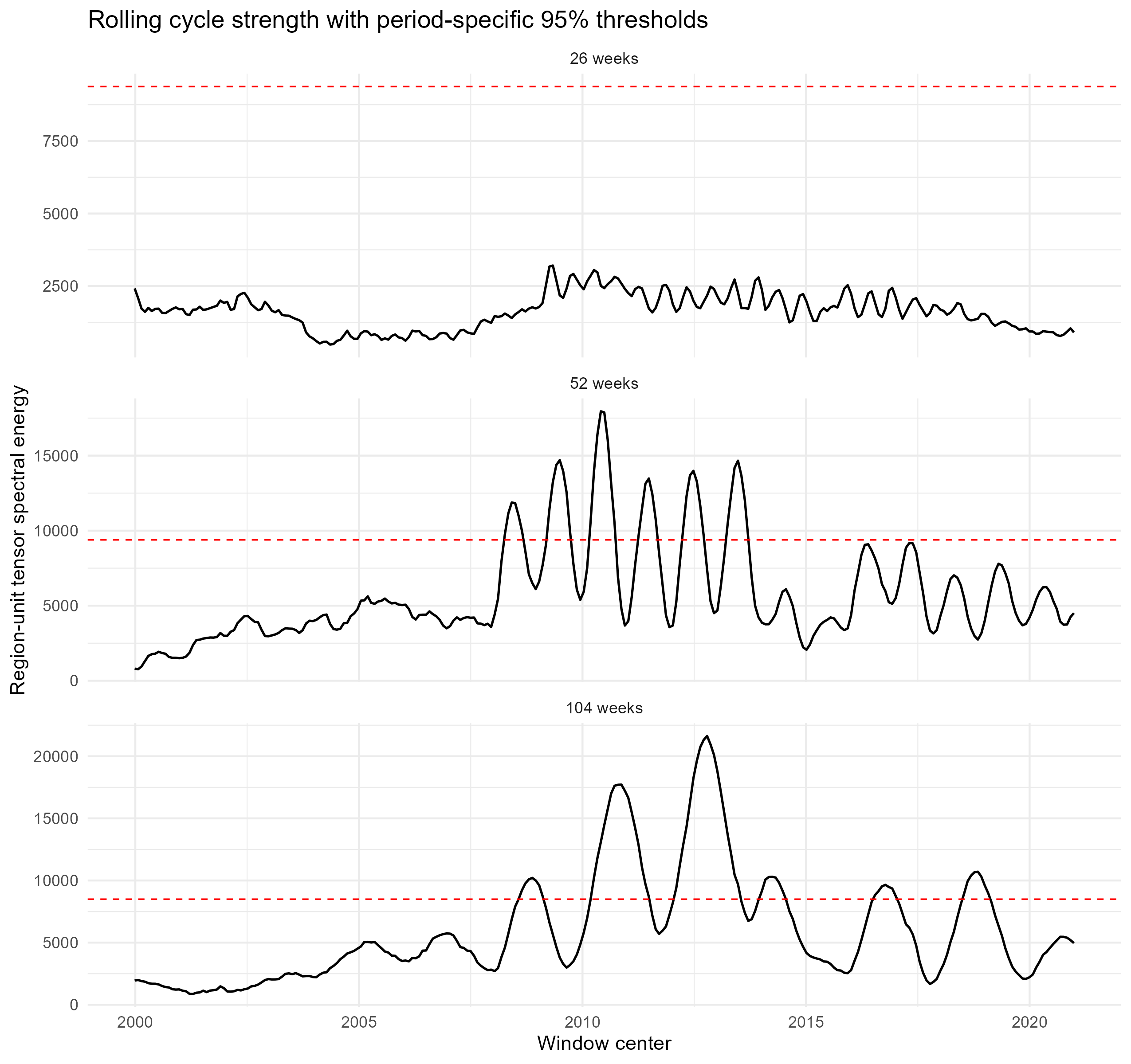}
    \caption{Rolling cycle strength in the region-unit tensor. Dashed red lines denote period-specific 95\% permutation thresholds.}
    \label{fig:region-unit-rolling}
\end{figure}

Figure~\ref{fig:region-unit-spectrum} reports the global tensor spectrum for the region-unit tensor. The spectrum is dominated by very low-period variation, which is expected in sparse event-count data, but the marked annual and biannual bands remain substantively relevant once we move to the rolling analysis. Figure~\ref{fig:region-unit-rolling} shows the rolling cycle strength using period-specific 95\% thresholds. The 26-week component remains weak and never crosses the detection threshold. By contrast, the 52-week and 104-week components cross the threshold during the 2010s, with the 104-week component again displaying the clearer and more persistent structure.

\FloatBarrier

\FloatBarrier

\begin{figure}[H]
    \centering
    \includegraphics[width=\textwidth]{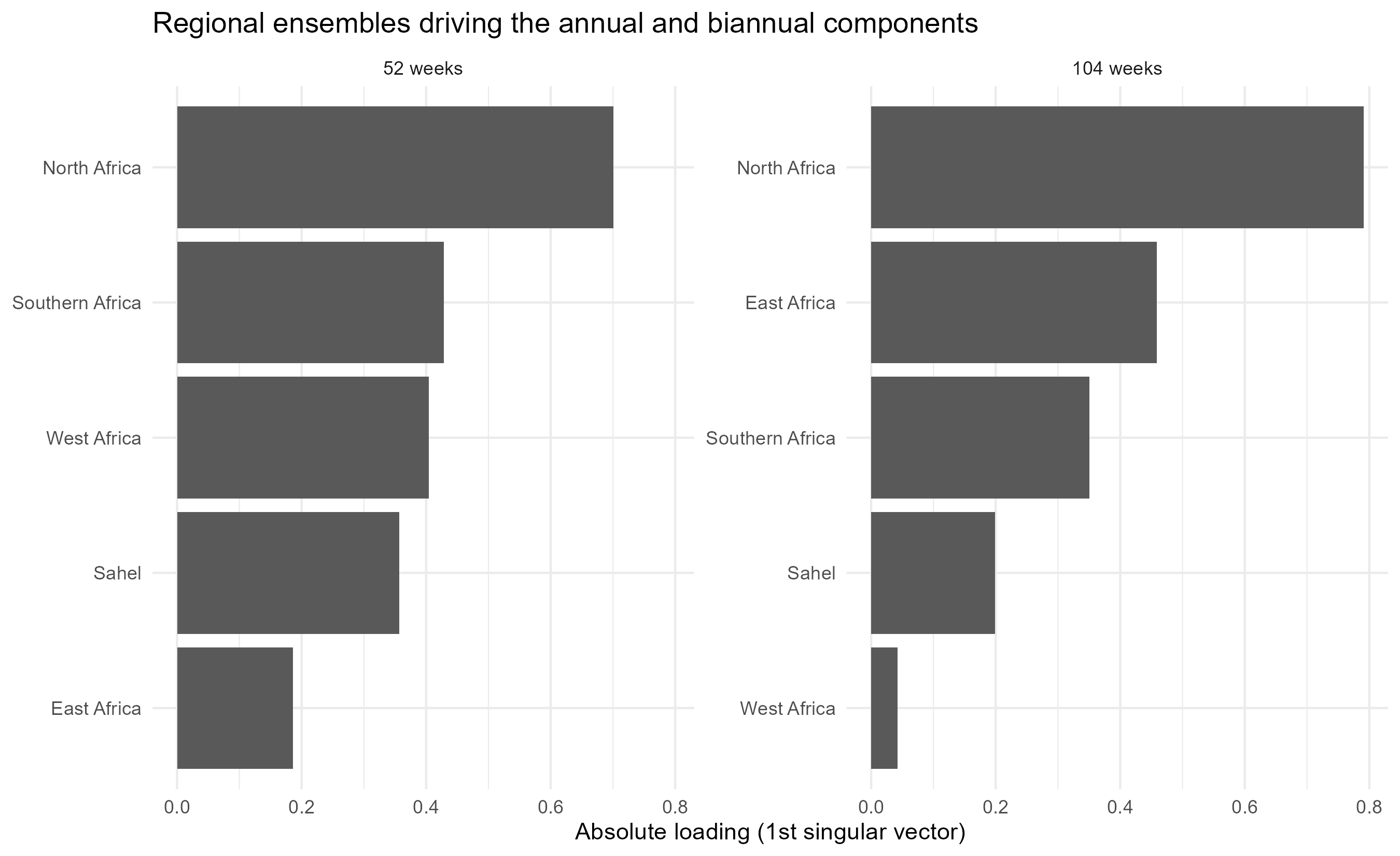}
    \caption{Regional ensembles driving the annual and biannual components.}
    \label{fig:region-unit-loadings}
\end{figure}

Figure~\ref{fig:region-unit-loadings} reports the regional loadings associated with the annual and biannual components. North Africa is the dominant regional ensemble for both the 52-week and 104-week components. For the 52-week component, Southern Africa and West Africa also contribute substantially, while the Sahel and East Africa contribute less. For the 104-week component, North Africa remains dominant, followed by East Africa and Southern Africa. These loadings are useful because they show that the detected components are not merely abstract frequency-domain objects; they are associated with identifiable regional protest systems.

\FloatBarrier

\begin{figure}[H]
    \centering
    \includegraphics[width=\textwidth]{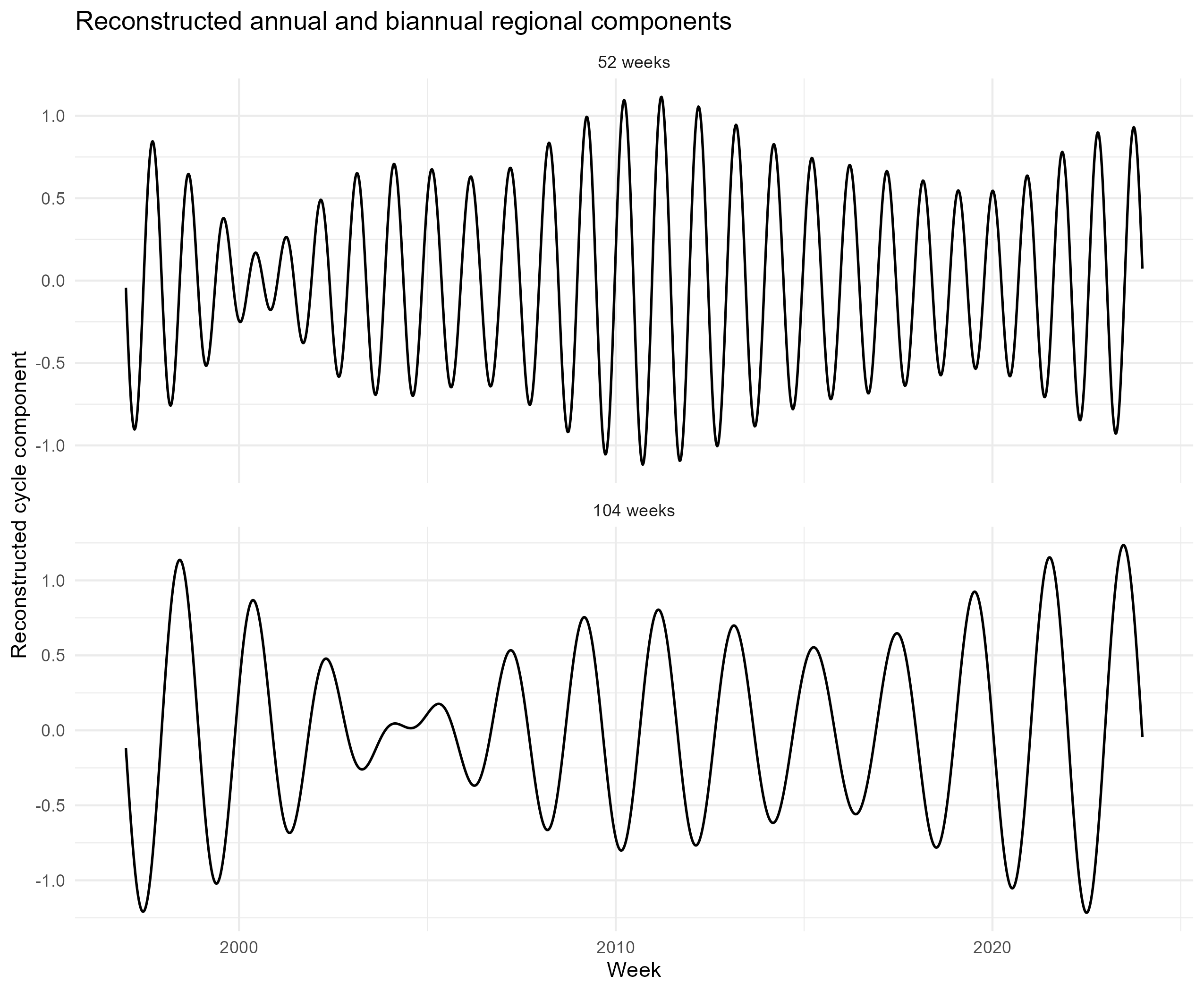}
    \caption{Reconstructed annual and biannual regional components.}
    \label{fig:region-unit-reconstruction}
\end{figure}

Figure~\ref{fig:region-unit-reconstruction} reconstructs the annual and biannual components from the region-unit tensor. The annual component shows a regular oscillatory structure whose amplitude varies over time, while the biannual component displays broader low-frequency fluctuations. These reconstructed components reinforce the interpretation that the detected cycles are not fixed deterministic rhythms, but time-varying components embedded in broader protest waves.

\FloatBarrier

\begin{figure}[H]
    \centering
    \includegraphics[width=0.85\textwidth]{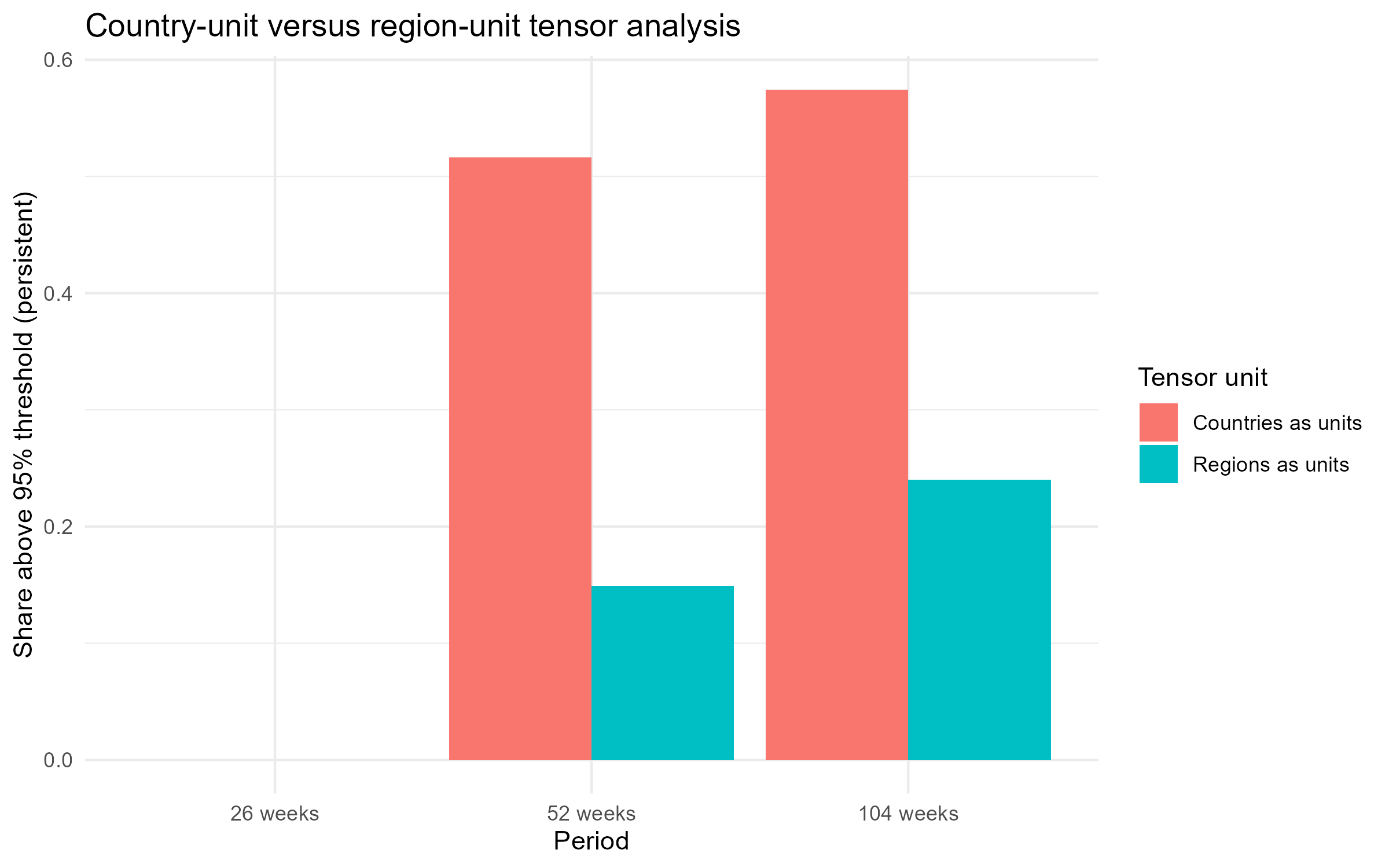}
    \caption{Country-unit versus region-unit tensor analysis.}
    \label{fig:country-vs-region-unit}
\end{figure}

Finally, Figure~\ref{fig:country-vs-region-unit} compares the country-unit and region-unit tensor analyses. The country-level tensor detects substantially stronger and more persistent 52-week and 104-week components than the region-unit tensor. This is expected: aggregation into regional units smooths and compresses cross-country heterogeneity. The important point is that the qualitative ordering is preserved. The 26-week component remains absent, the 52-week component appears but is weaker, and the 104-week component remains the most robust periodic structure.

\FloatBarrier

Overall, the region-unit analysis supports the main findings of the paper. It shows that the annual and especially biannual components are not artifacts of a particular tensor construction at the country level. At the same time, the weaker detection rates in the region-unit tensor indicate that part of the signal comes from cross-country heterogeneity within regions. This reinforces the methodological motivation for using tensor methods: they allow us to study protest cycles as shared structures while preserving information about the units that carry those structures.

\section{Leave-one-country-out influence}\label{AppendixF}
\begin{figure}[H]
\centering
\includegraphics[width=0.96\textwidth]{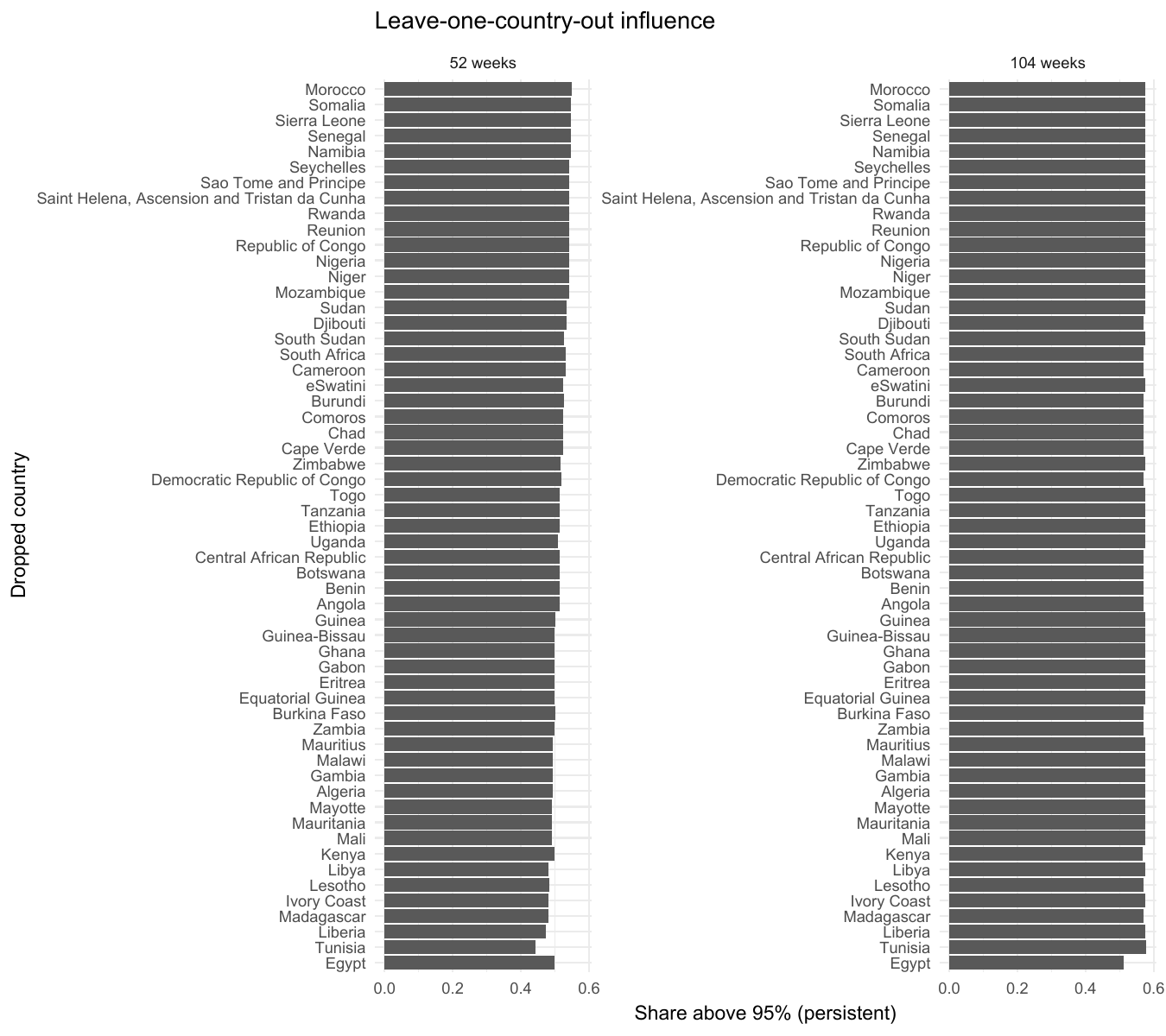}
\caption{Leave-one-country-out influence. The bars report the share of persistent windows above the 95\% threshold after dropping one country at a time.}
\label{fig:app_loo}
\end{figure}

Figure~\ref{fig:app_loo} reports the leave-one-country-out exercise. Dropping any single country leaves the overall pattern intact: the 52-week and 104-week components remain present for roughly similar shares of rolling windows. This indicates that the baseline findings are not driven by one dominant series. At the same time, the larger declines associated with a small set of countries---notably Egypt, Tunisia, Libya, Liberia, and Madagascar for the annual component---show that some countries contribute more strongly than others to the detected temporal structure.
\FloatBarrier
\section{Null distributions}\label{AppendixG}
\begin{figure}[H]
\centering
\includegraphics[width=0.95\textwidth]{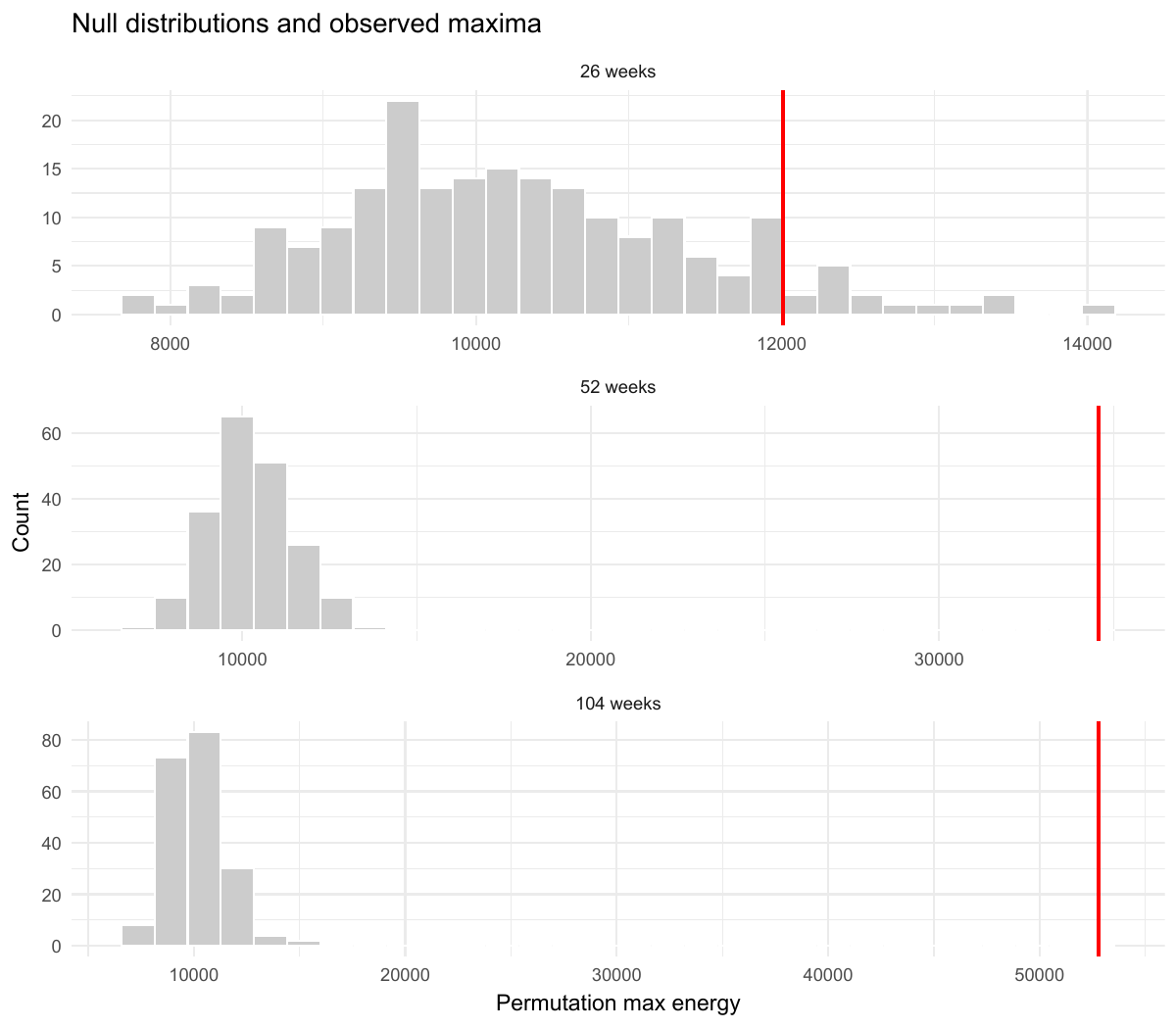}
\caption{Permutation null distributions and observed maxima. Red lines mark the observed maxima of the rolling energy series.}
\label{fig:app_null}
\end{figure}

Figure~\ref{fig:app_null} compares the observed maxima of the rolling energy series with permutation-based null distributions. For the 52-week and 104-week components, the observed maxima lie far to the right of the null distributions, confirming that these signals are not consistent with random re-orderings of the panel. For the 26-week component, the observed maximum is less separated from the null, which is consistent with the fact that it fails to generate persistent episodes in the main text.
\FloatBarrier
\section{Cycle-shape comparison with classical benchmarks: Fourier Analysis and ARMA}
\label{app:cycle-shape-comparison}

This appendix compares the shape of the cycle components recovered by the tensor-spectral approach with three classical benchmarks: aggregate Fourier band-pass filtering, ARMA fitted band-pass filtering, and a Morlet wavelet band component in the spirit of Aguiar-Conraria et al. The purpose of this exercise is not to use the classical methods for formal detection, but to assess whether the temporal shapes recovered by the tensor approach are consistent with more familiar time-series decompositions once the relevant periodic band is imposed.

For each regional aggregate and each target period, we extract the corresponding band component at 26, 52, and 104 weeks. The Fourier benchmark retains only frequencies around the target period. The ARMA benchmark first fits a univariate persistence model and then extracts the same target-period band from the fitted values. The wavelet benchmark uses a Morlet continuous wavelet transform and extracts the component associated with the corresponding period band. All components are standardized within region, period, and method, so that the comparison focuses on shape rather than scale.

\begin{figure}[H]
    \centering
    \includegraphics[width=\textwidth]{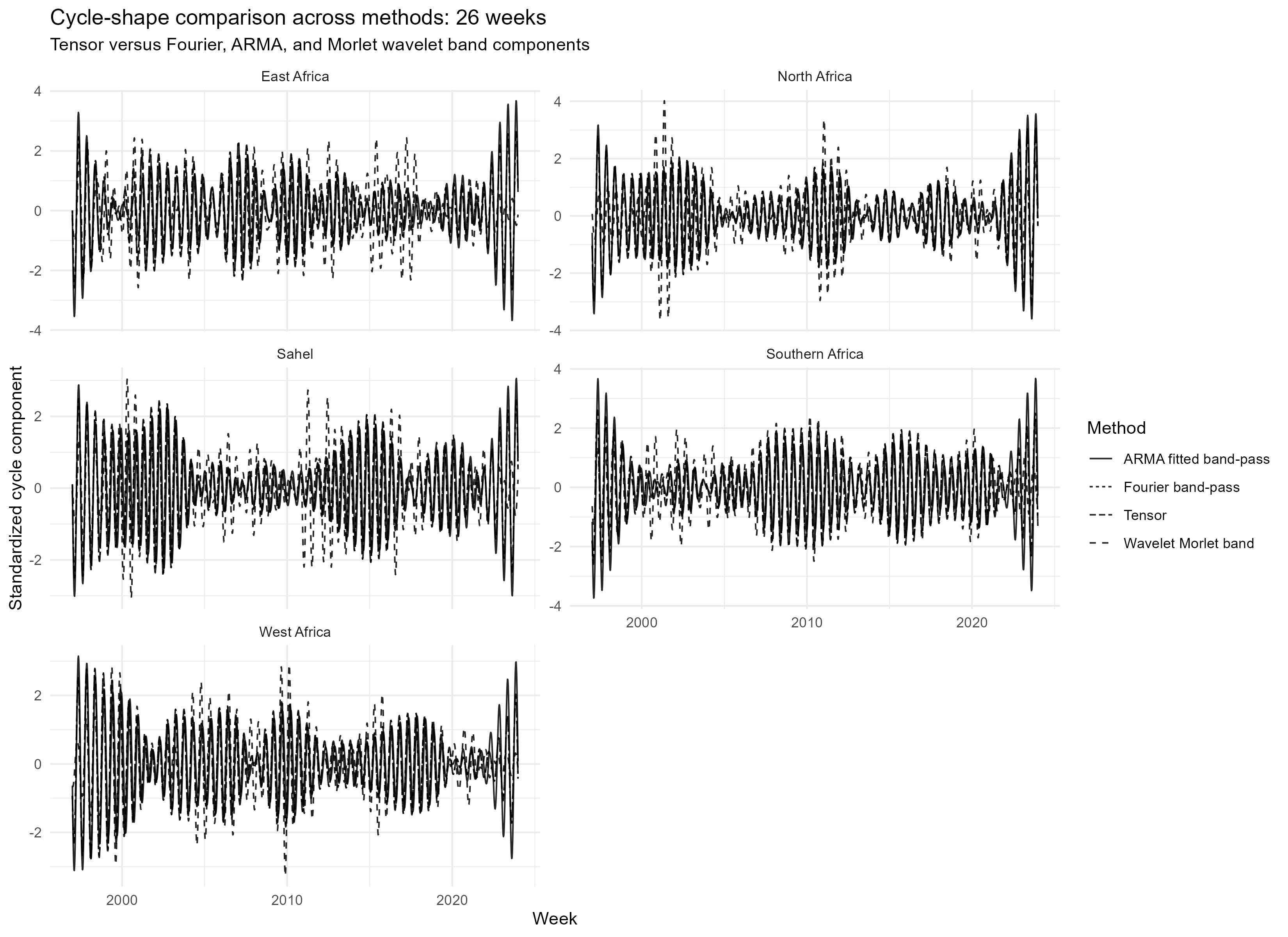}
    \caption{Cycle-shape comparison across methods: 26-week component.}
    \label{fig:shape-26-all}
\end{figure}

\begin{figure}[H]
    \centering
    \includegraphics[width=\textwidth]{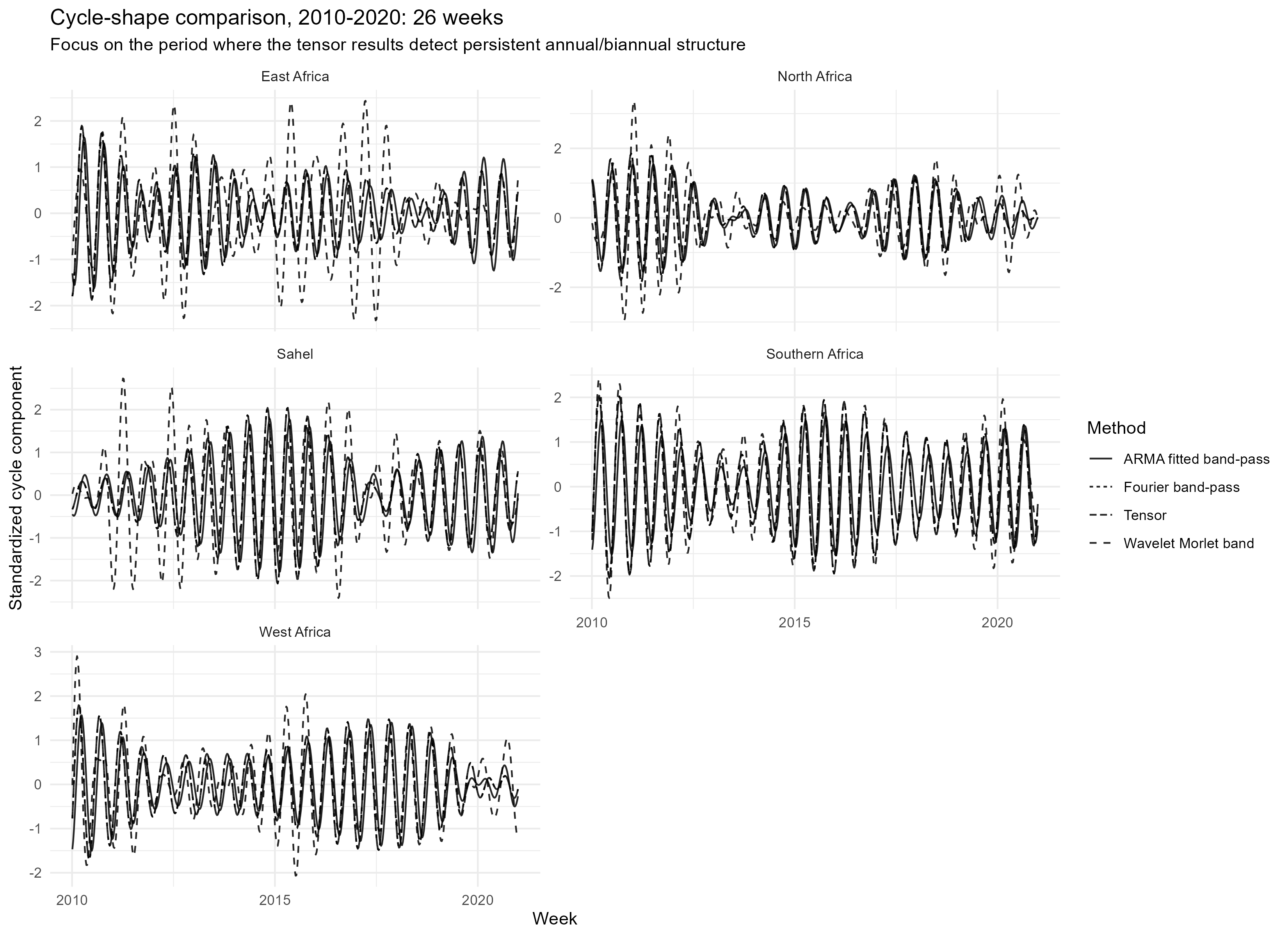}
    \caption{Cycle-shape comparison across methods, 2010--2020: 26-week component.}
    \label{fig:shape-26-zoom}
\end{figure}

\begin{figure}[H]
    \centering
    \includegraphics[width=\textwidth]{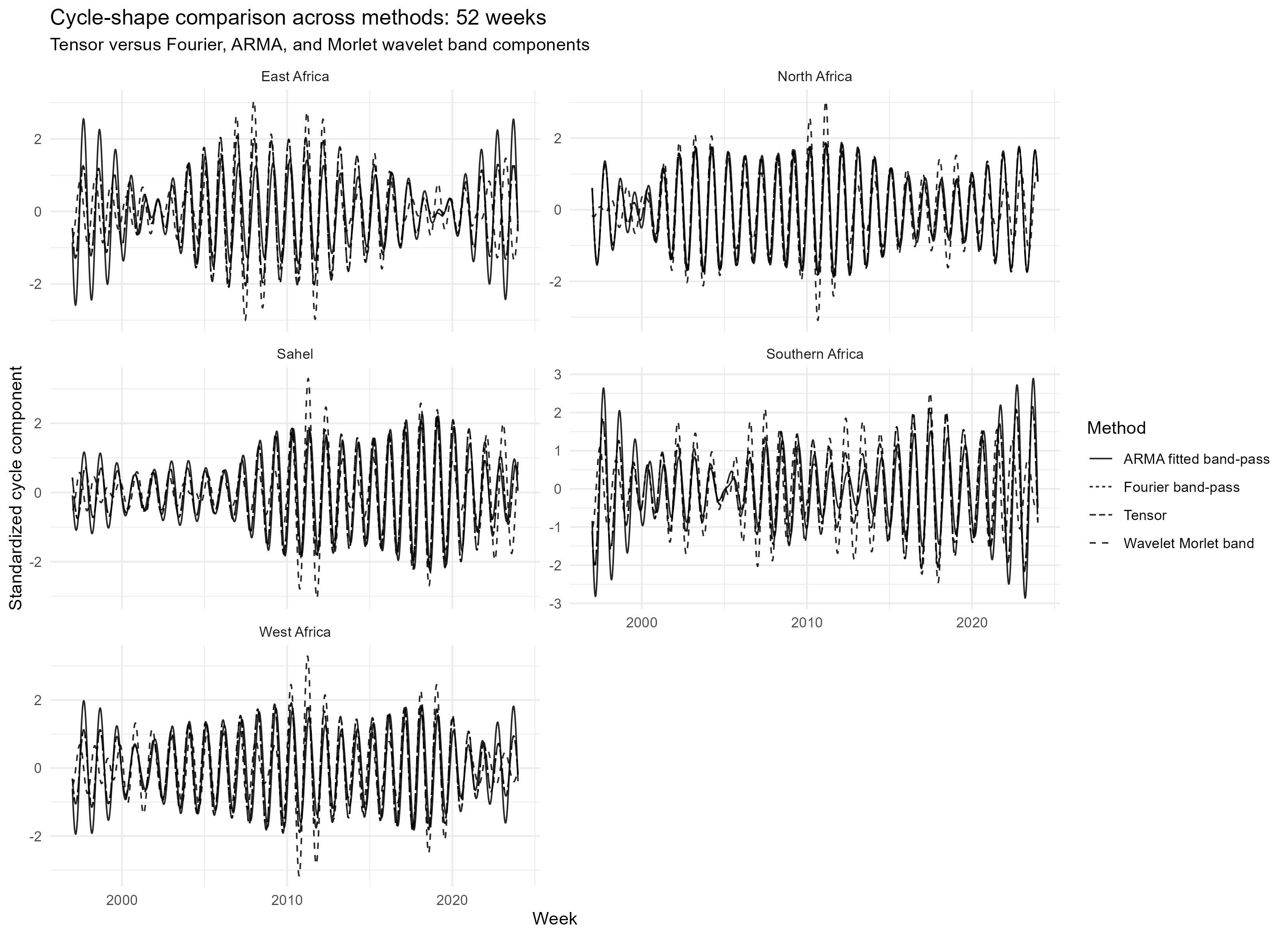}
    \caption{Cycle-shape comparison across methods: 52-week component.}
    \label{fig:shape-52-all}
\end{figure}

\begin{figure}[H]
    \centering
    \includegraphics[width=\textwidth]{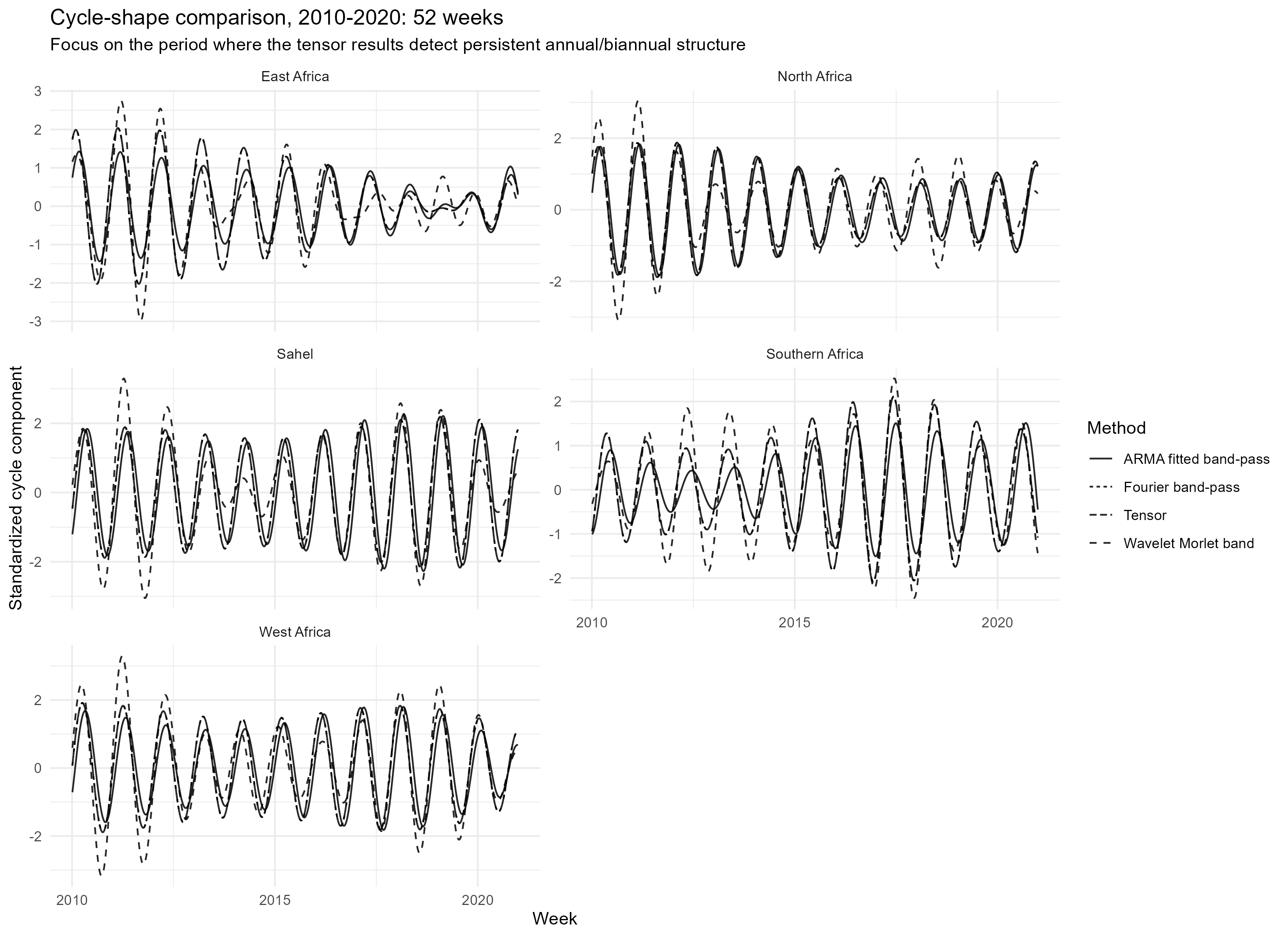}
    \caption{Cycle-shape comparison across methods, 2010--2020: 52-week component.}
    \label{fig:shape-52-zoom}
\end{figure}

\begin{figure}[H]
    \centering
    \includegraphics[width=\textwidth]{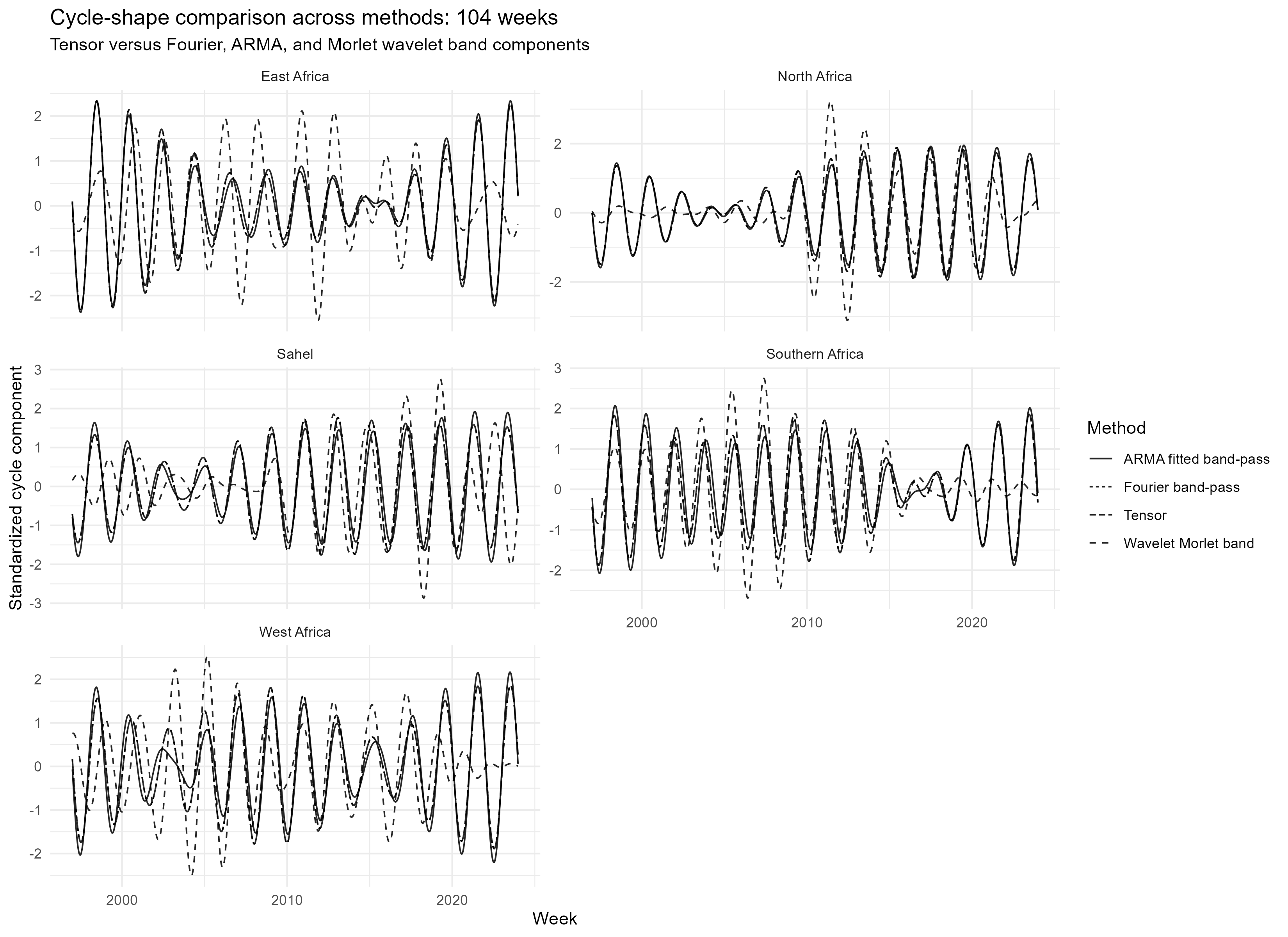}
    \caption{Cycle-shape comparison across methods: 104-week component.}
    \label{fig:shape-104-all}
\end{figure}

\begin{figure}[H]
    \centering
    \includegraphics[width=\textwidth]{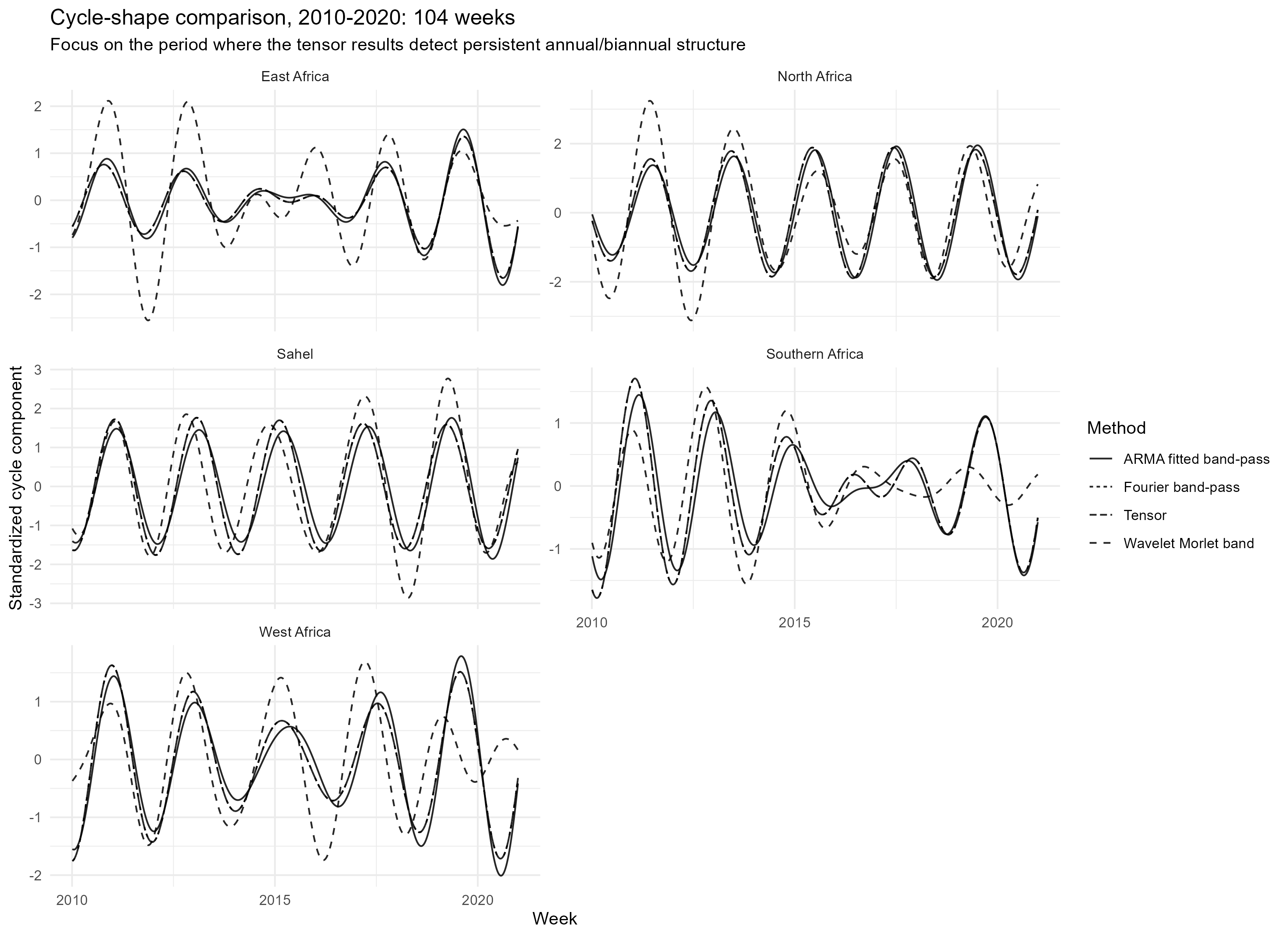}
    \caption{Cycle-shape comparison across methods, 2010--2020: 104-week component.}
    \label{fig:shape-104-zoom}
\end{figure}

Figures~\ref{fig:shape-26-all}--\ref{fig:shape-104-zoom} show the reconstructed components. The 26-week component is visibly unstable and noisy across regions, which is consistent with the main finding that the semiannual component is not robust. By contrast, the 52-week and 104-week components display smoother and more interpretable oscillatory patterns, especially in the 2010--2020 period. The 104-week component is particularly coherent, reinforcing the main result that the biannual-scale component is the most substantively meaningful cycle-like structure in the data.

\FloatBarrier

\FloatBarrier

\FloatBarrier

\FloatBarrier

\FloatBarrier

\FloatBarrier

\begin{figure}[H]
    \centering
    \includegraphics[width=\textwidth]{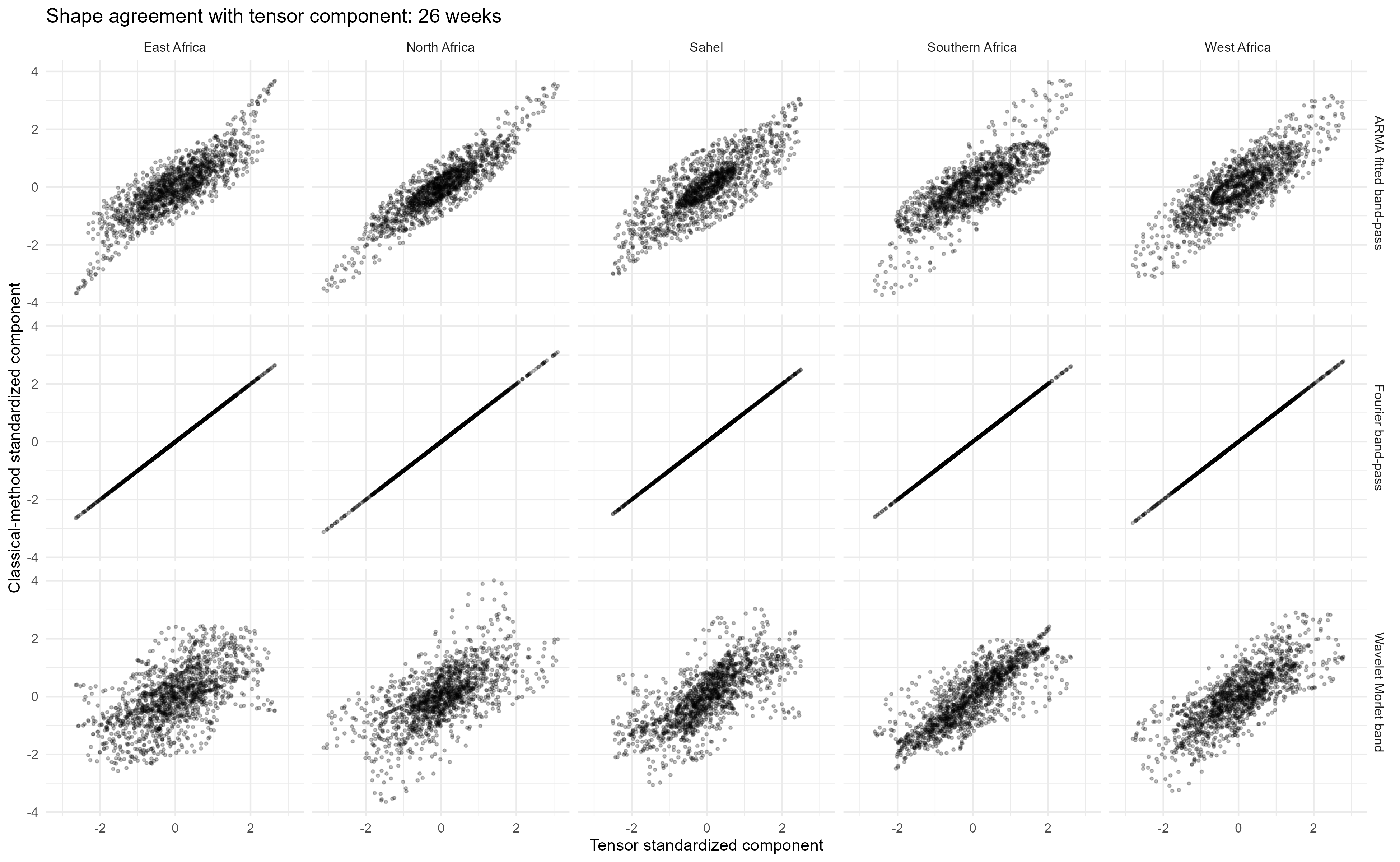}
    \caption{Shape agreement with the tensor component: 26-week component.}
    \label{fig:scatter-26}
\end{figure}

\begin{figure}[H]
    \centering
    \includegraphics[width=\textwidth]{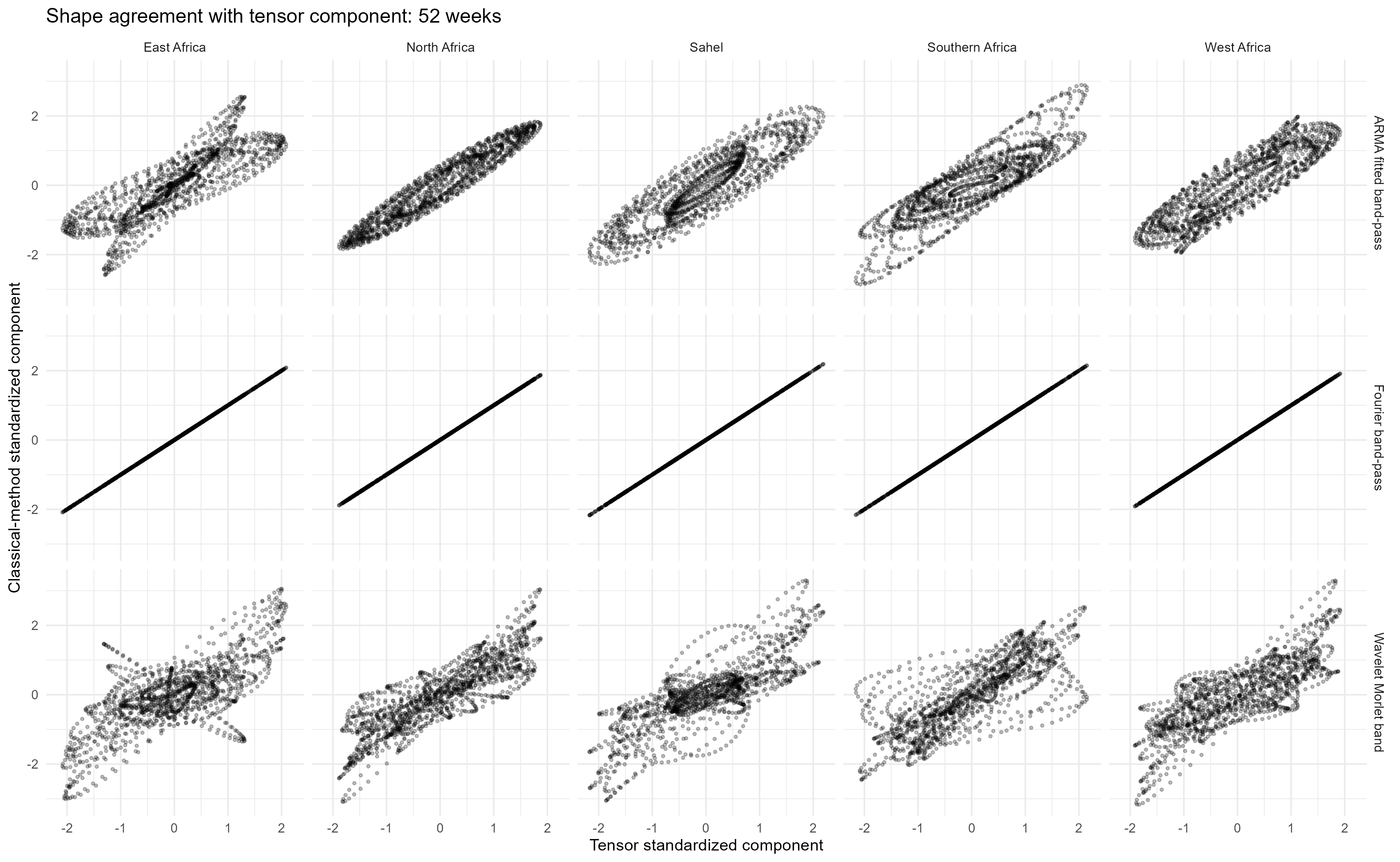}
    \caption{Shape agreement with the tensor component: 52-week component.}
    \label{fig:scatter-52}
\end{figure}

\begin{figure}[H]
    \centering
    \includegraphics[width=\textwidth]{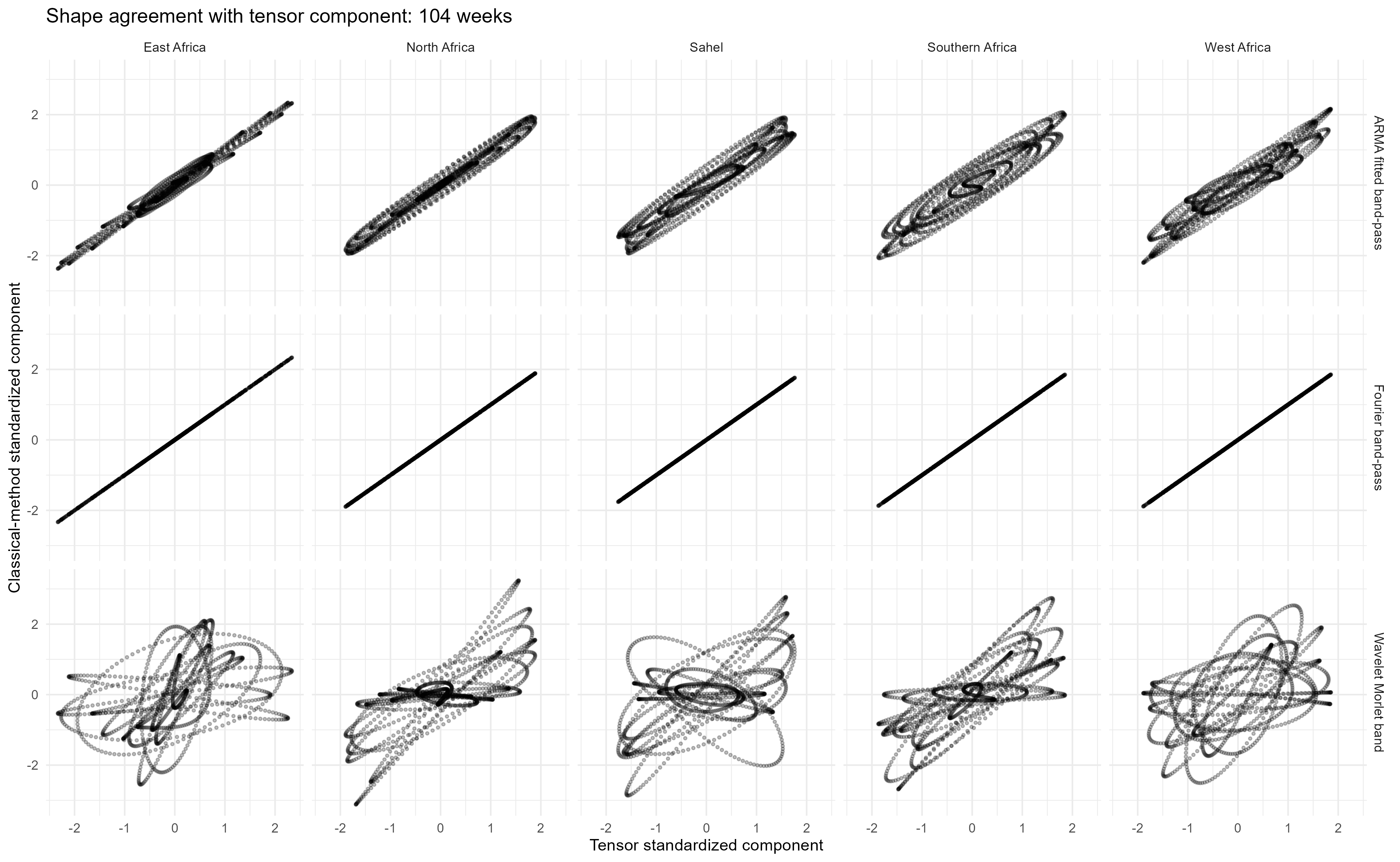}
    \caption{Shape agreement with the tensor component: 104-week component.}
    \label{fig:scatter-104}
\end{figure}

Figures~\ref{fig:scatter-26}--\ref{fig:scatter-104} report pairwise shape agreement between the tensor component and each classical benchmark. The Fourier band-pass components are mechanically close to the tensor reconstructions because both are based on frequency-band extraction around the same target periods. This agreement should therefore be interpreted cautiously: it indicates that the tensor reconstruction is consistent with the frequency-domain shape of the imposed band, but it does not imply that Fourier and the tensor method answer the same question. Fourier operates on regional aggregate series, whereas the tensor method extracts shared structure from the multi-unit object.

The ARMA fitted band-pass components are also highly aligned with the tensor components, especially at longer periods. This is partly because the ARMA fitted values are subsequently filtered around the same target frequency. The ARMA benchmark therefore captures persistence plus imposed band structure, rather than independently detecting time-varying protest cycles. The wavelet components are more diffuse, especially at the 104-week horizon, which is consistent with the fact that the wavelet benchmark is applied to regional aggregate series rather than to the full multi-region tensor.

\FloatBarrier

\FloatBarrier

\FloatBarrier

Overall, this comparison supports the main interpretation of the paper. Classical band-pass methods can reproduce the local shape of annual and biannual oscillations once the target period is imposed. However, the tensor approach remains distinct because it detects and reconstructs these components as shared structures across regional ensembles, rather than as isolated features of separate aggregate time series. The comparison therefore reinforces the central methodological claim: the added value of the tensor-spectral approach lies not only in recovering periodic components, but in doing so while preserving cross-sectional structure.

\section{Subnational North Africa loadings}
\label{app:subreg2_loadings_na}

This appendix reports the subregional loadings associated with the annual and 104-week components inside North African countries. The bars are absolute loadings from the leading singular vector of the target-period frequency slice. Larger values indicate that a subregion contributes more strongly to the detected country-level component. The figures show that the North African cycle signal is spatially concentrated rather than evenly distributed across all subregions. In most countries, capital-city or major urban subregions load strongly, but the relevant geography differs by country and period.

\begin{figure}[H]
    \centering
    \includegraphics[width=\textwidth]{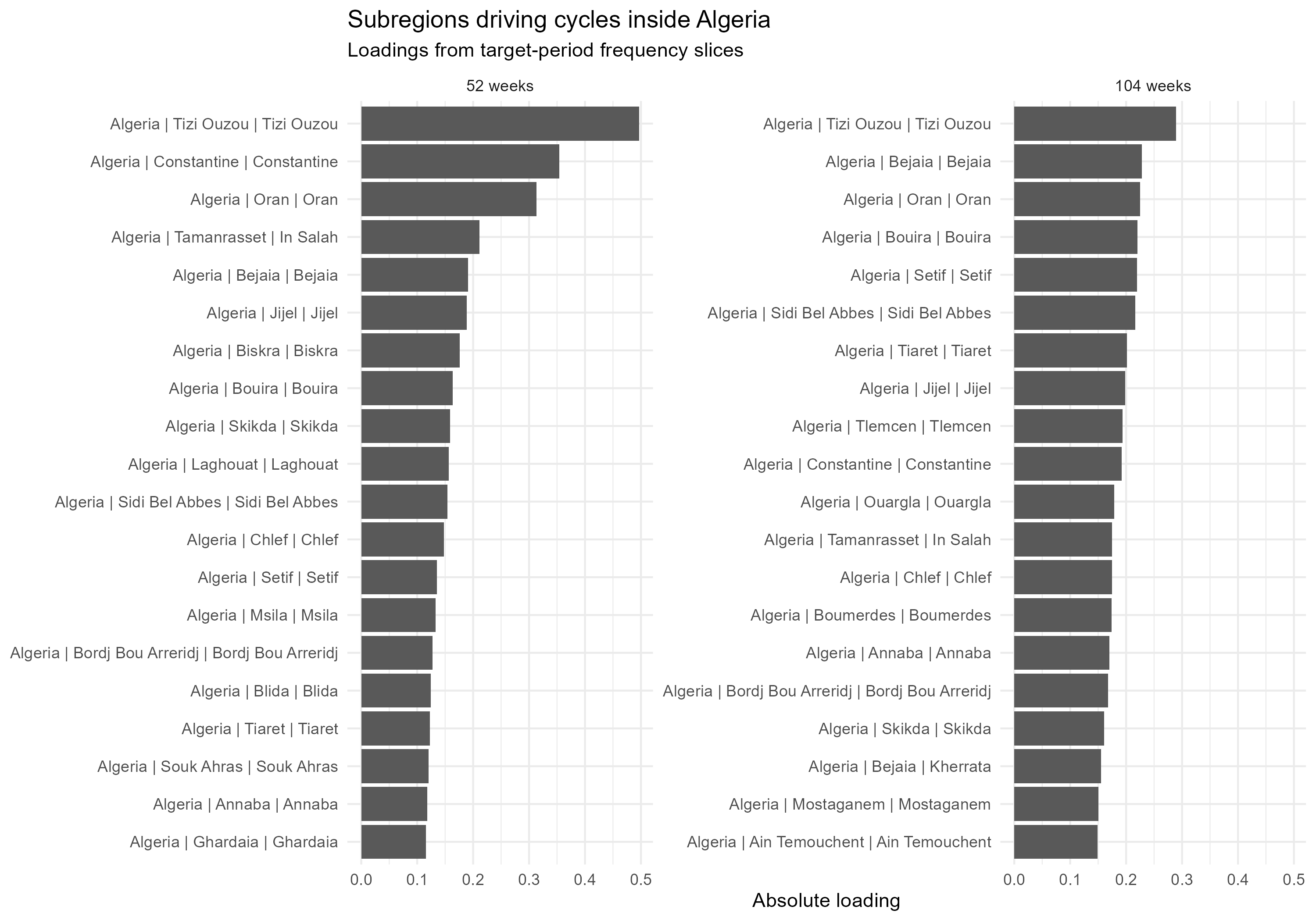}
    \caption{Subregions driving annual and 104-week components inside Algeria. Bars report absolute loadings from the target-period frequency slices.}
    \label{fig:subreg2_loadings_algeria}
\end{figure}

\begin{figure}[H]
    \centering
    \includegraphics[width=\textwidth]{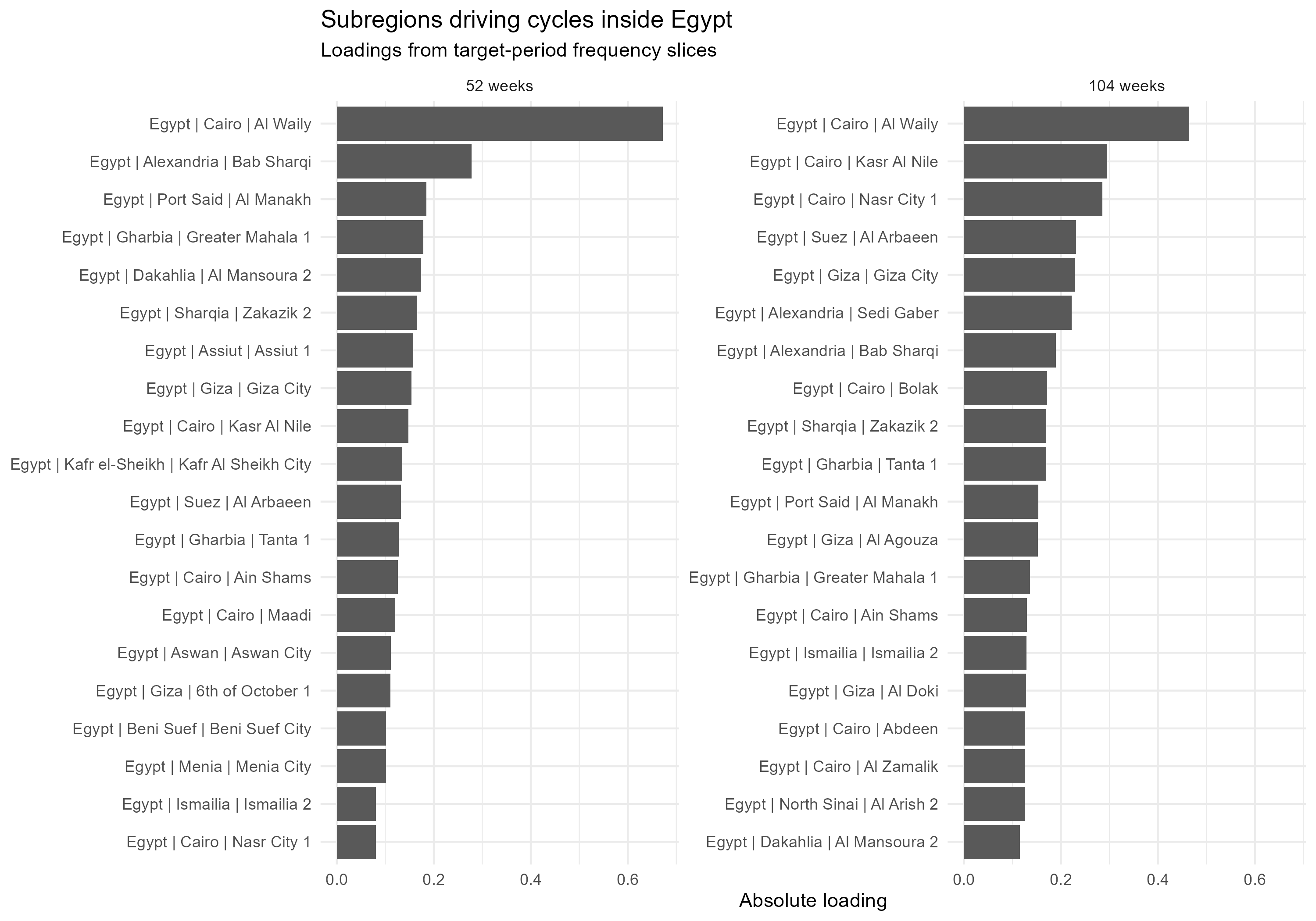}
    \caption{Subregions driving annual and 104-week components inside Egypt. Bars report absolute loadings from the target-period frequency slices.}
    \label{fig:subreg2_loadings_egypt}
\end{figure}

\begin{figure}[H]
    \centering
    \includegraphics[width=\textwidth]{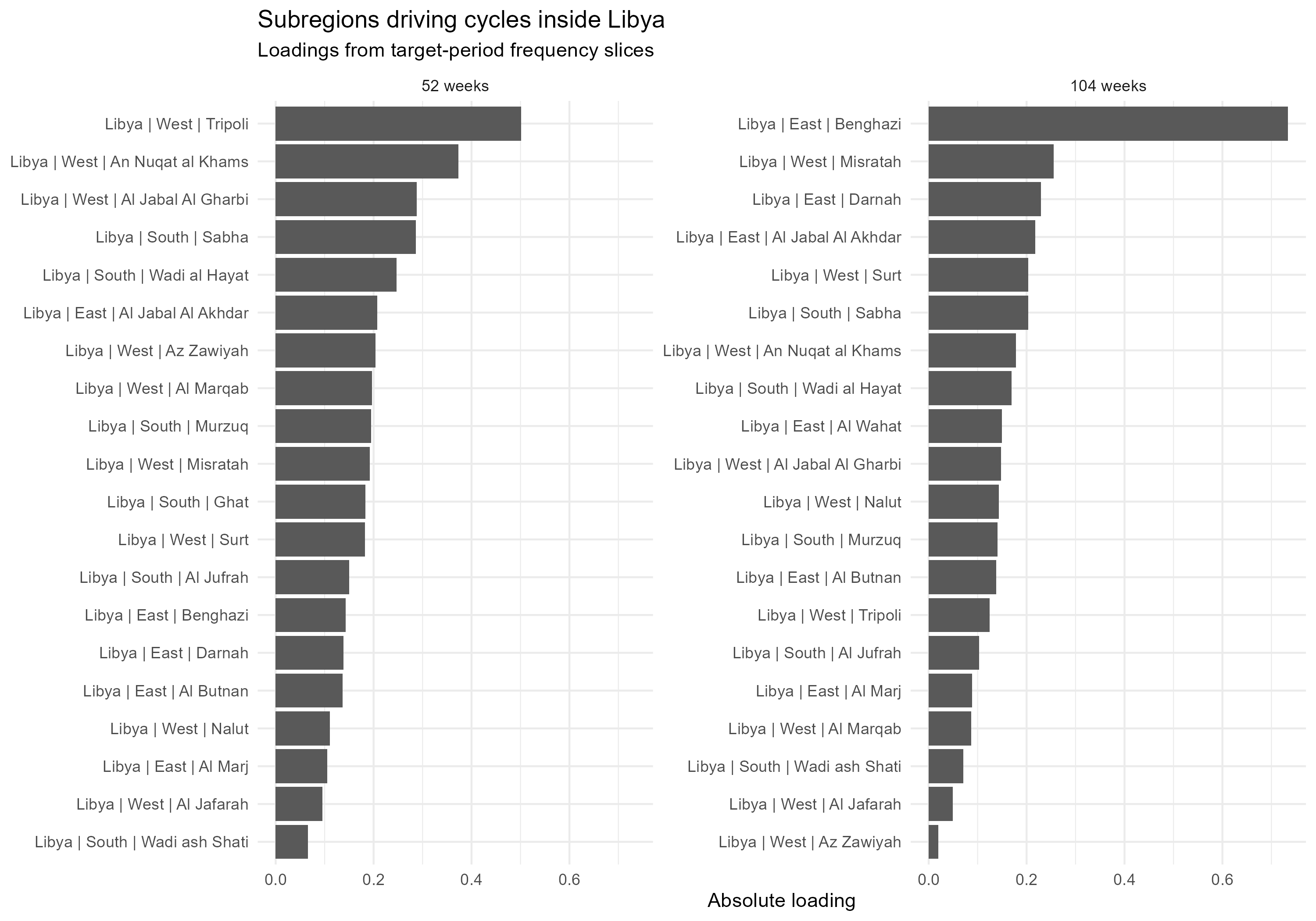}
    \caption{Subregions driving annual and 104-week components inside Libya. Bars report absolute loadings from the target-period frequency slices.}
    \label{fig:subreg2_loadings_libya}
\end{figure}

\begin{figure}[H]
    \centering
    \includegraphics[width=\textwidth]{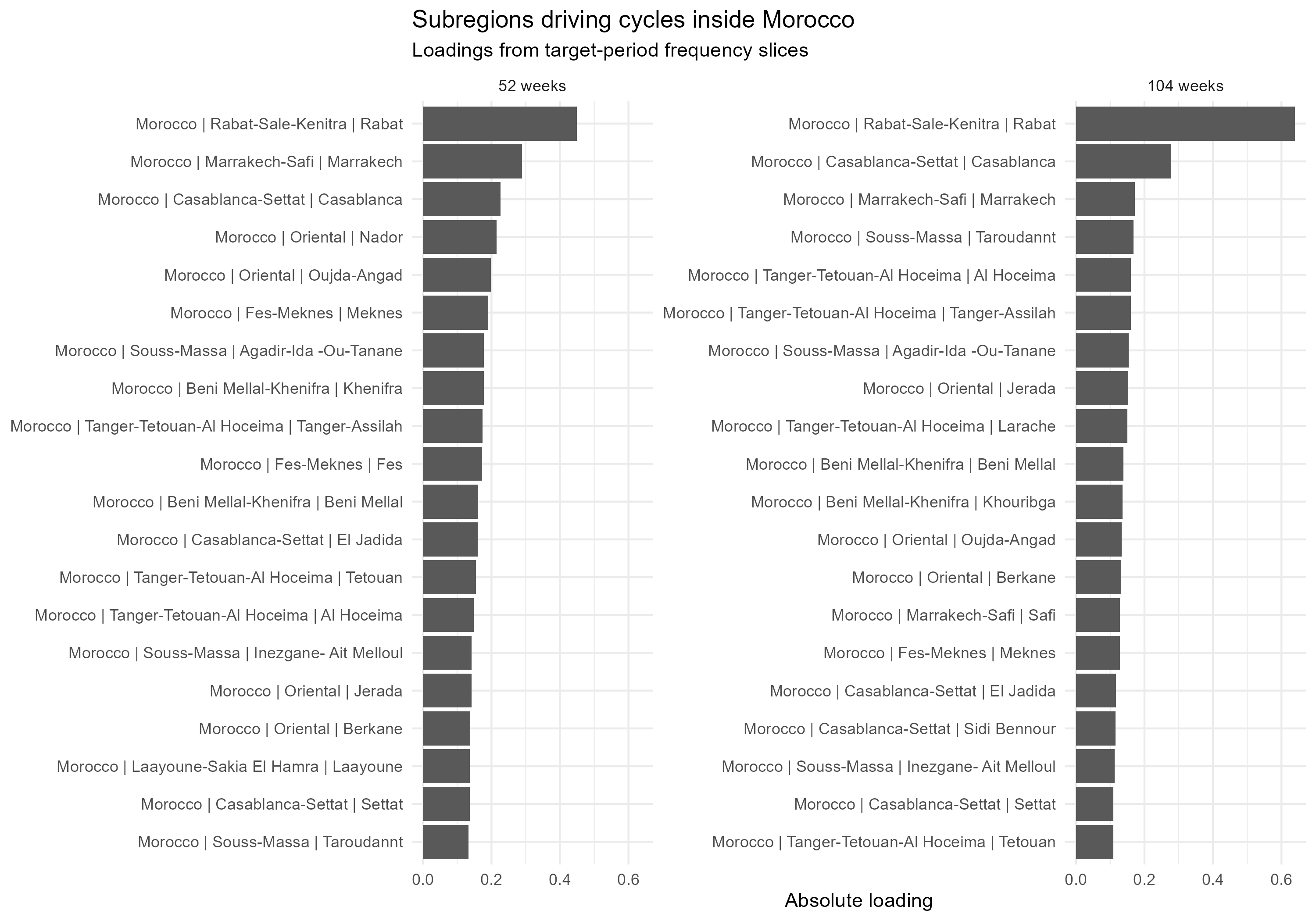}
    \caption{Subregions driving annual and 104-week components inside Morocco. Bars report absolute loadings from the target-period frequency slices.}
    \label{fig:subreg2_loadings_morocco}
\end{figure}

\begin{figure}[H]
    \centering
    \includegraphics[width=\textwidth]{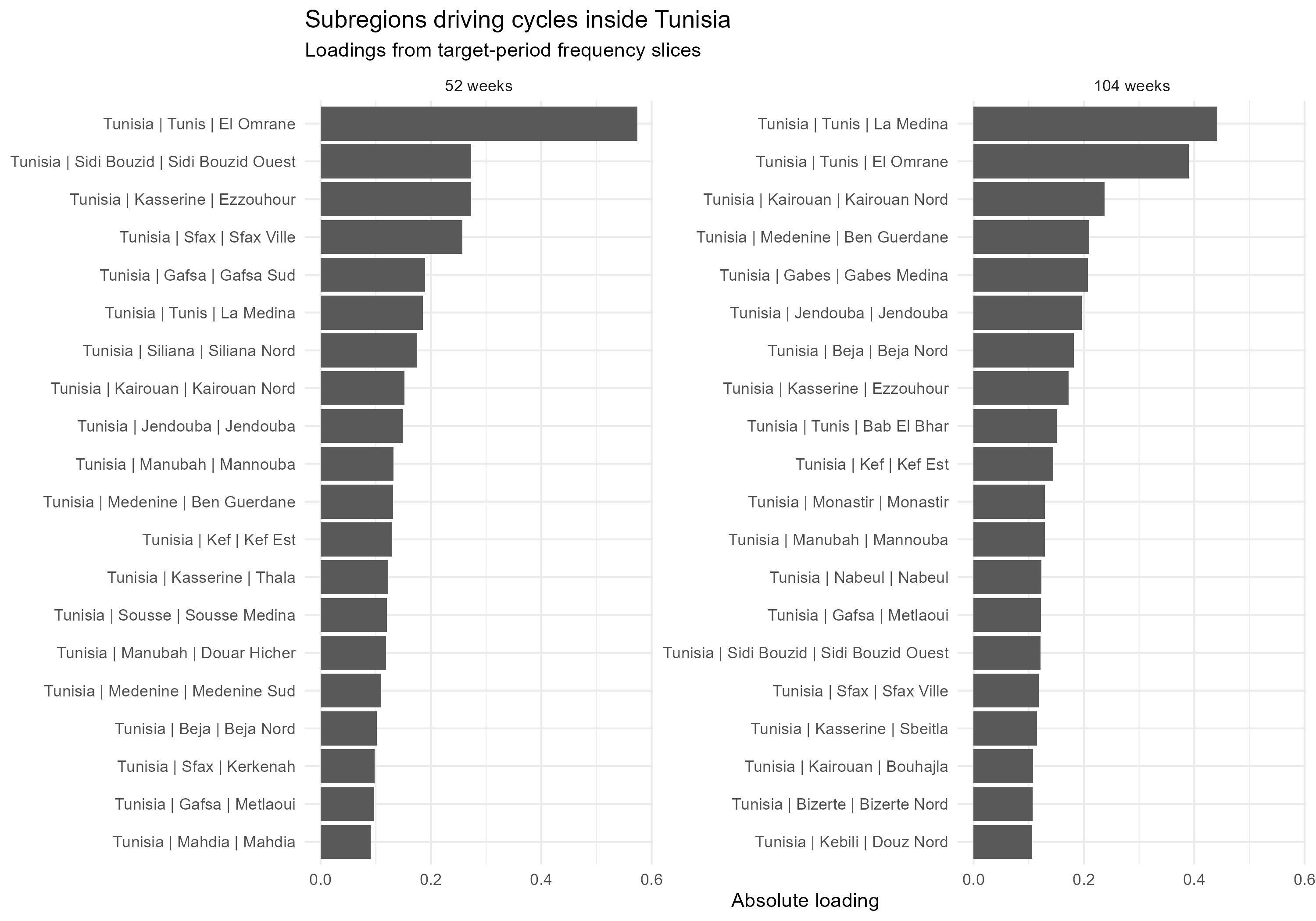}
    \caption{Subregions driving annual and 104-week components inside Tunisia. Bars report absolute loadings from the target-period frequency slices.}
    \label{fig:subreg2_loadings_tunisia}
\end{figure}
\section{Feature loadings inside country-level cycles}
\label{app:feature_loadings_country}

\begin{figure}[H]
    \centering
    \includegraphics[width=\textwidth]{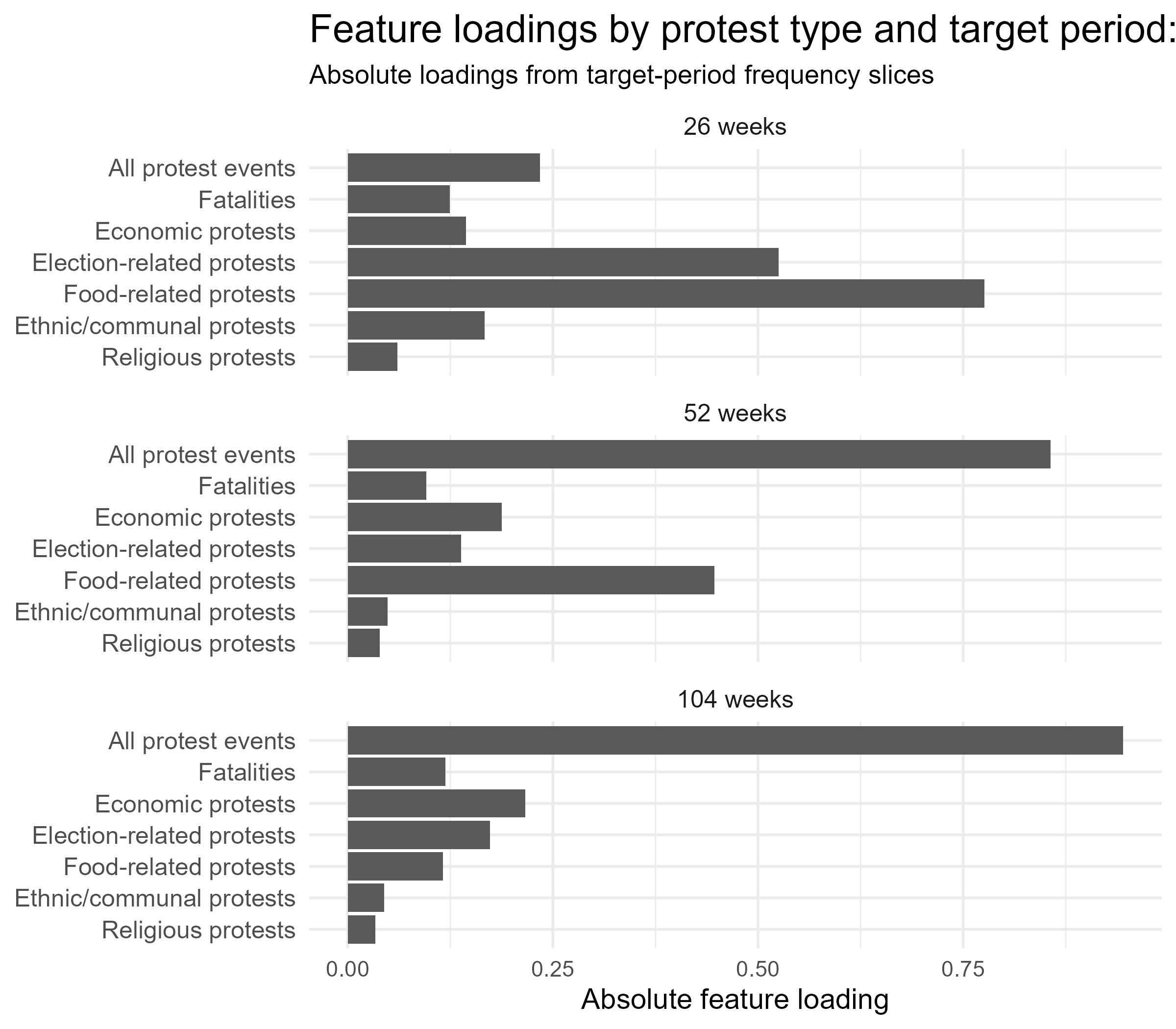}
    \caption{Feature loadings by protest type and target period: Algeria. Bars report absolute loadings from the target-period frequency slices.}
    \label{fig:feature_loadings_algeria}
\end{figure}

\begin{figure}[H]
    \centering
    \includegraphics[width=\textwidth]{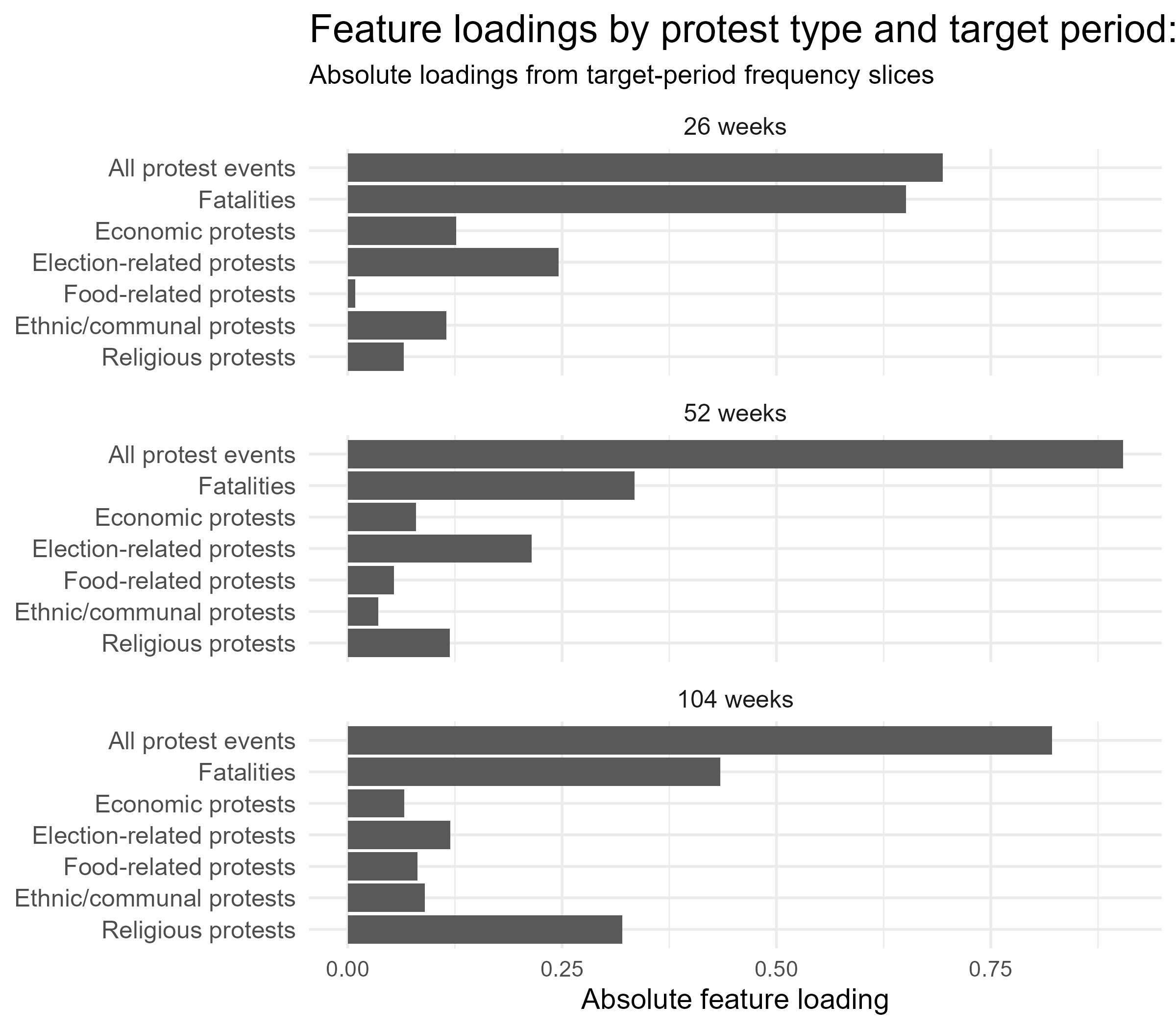}
    \caption{Feature loadings by protest type and target period: Egypt. Bars report absolute loadings from the target-period frequency slices.}
    \label{fig:feature_loadings_egypt}
\end{figure}

\begin{figure}[H]
    \centering
    \includegraphics[width=\textwidth]{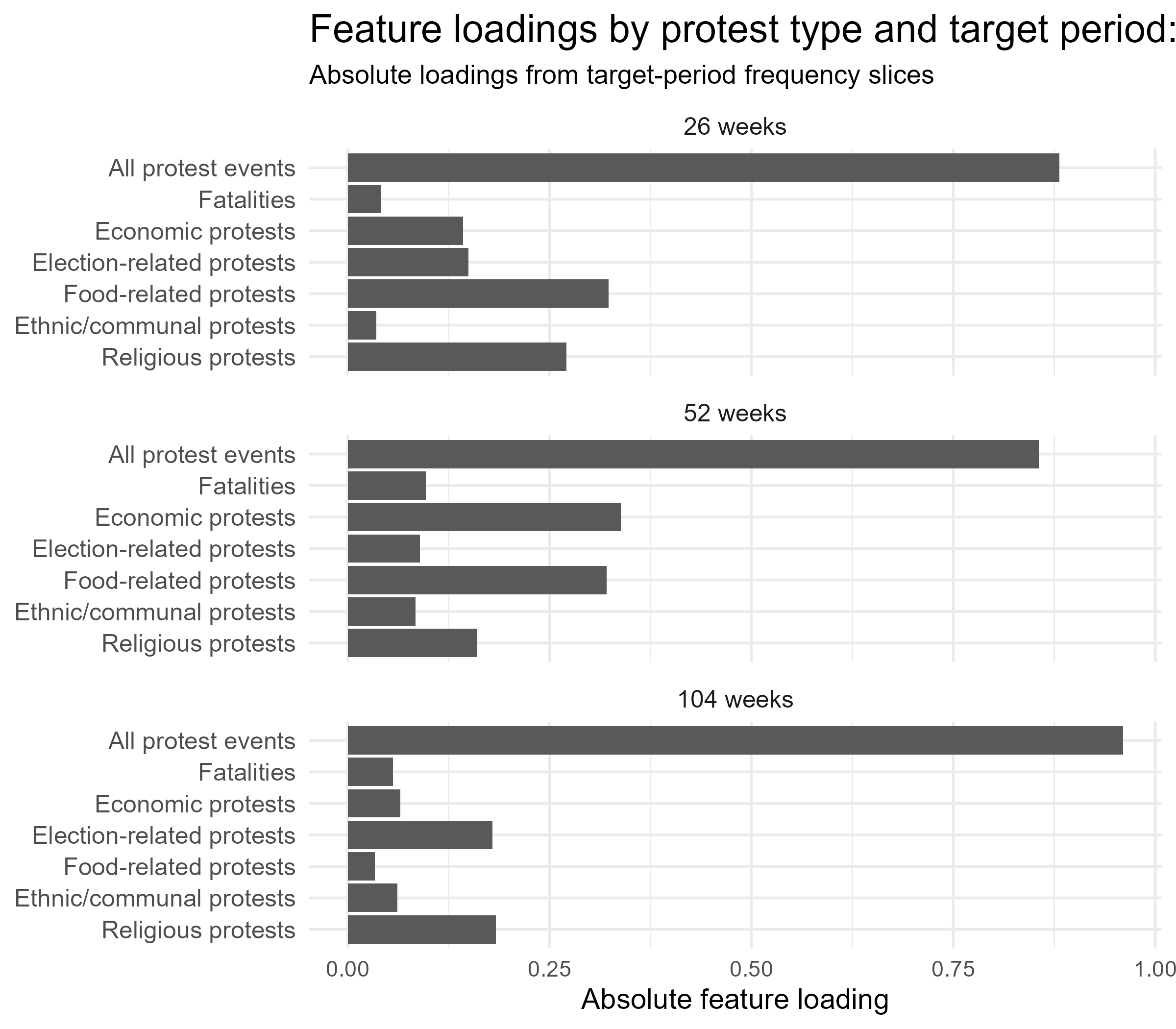}
    \caption{Feature loadings by protest type and target period: Morocco. Bars report absolute loadings from the target-period frequency slices.}
    \label{fig:feature_loadings_morocco}
\end{figure}

\begin{figure}[H]
    \centering
    \includegraphics[width=\textwidth]{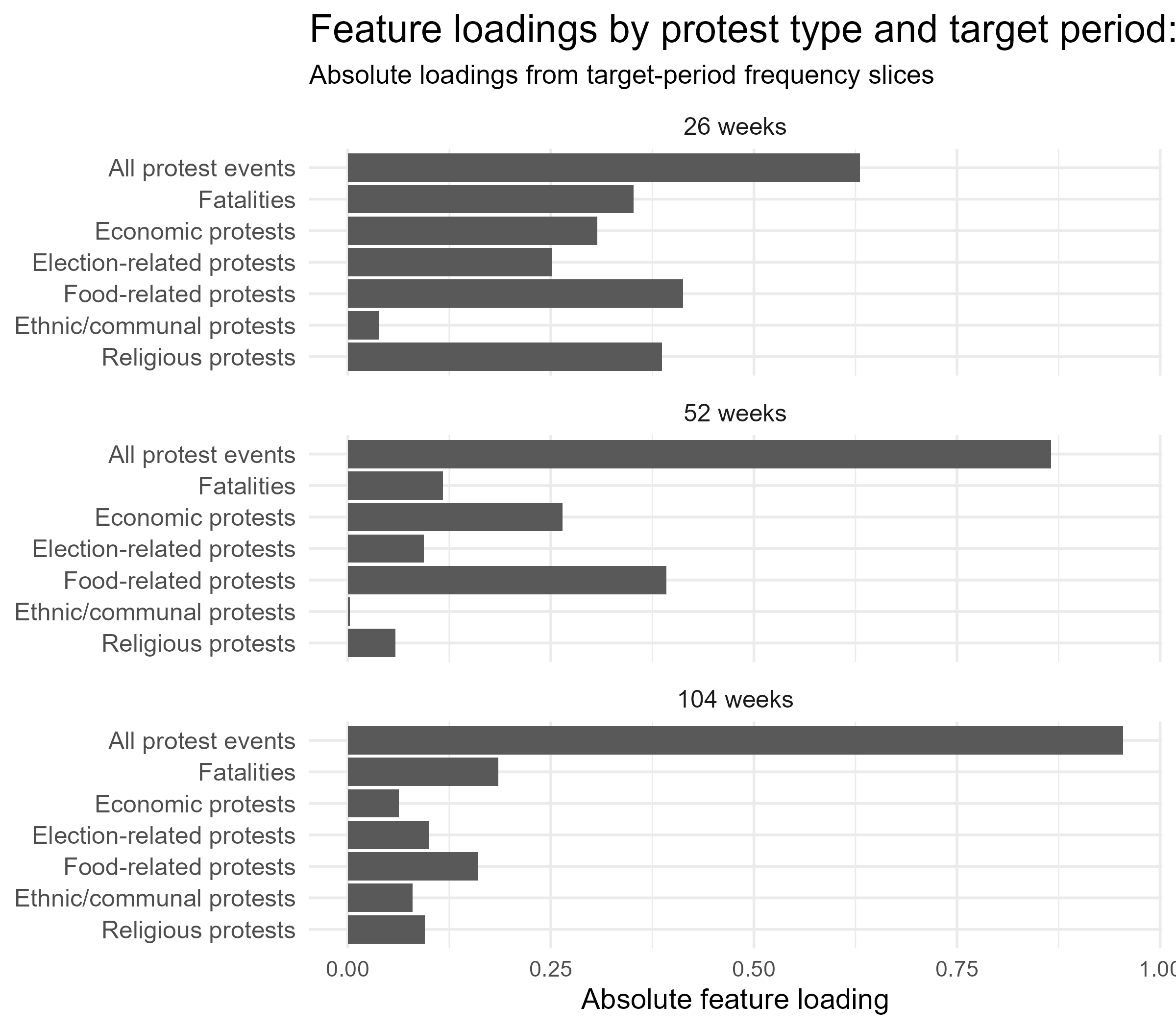}
    \caption{Feature loadings by protest type and target period: Tunisia. Bars report absolute loadings from the target-period frequency slices.}
    \label{fig:feature_loadings_tunisia}
\end{figure}

This appendix reports feature loadings associated with the detected country-level cycle components. These figures complement the subregional loading analysis in Appendix~\ref{app:subreg2_loadings_na}. While the subregional loadings identify where the detected components are spatially concentrated, the feature loadings identify which protest channels contribute most strongly to the same target-period components.
Figures~\ref{fig:feature_loadings_algeria}--\ref{fig:feature_loadings_tunisia} report absolute feature loadings from the target-period frequency slices for Algeria, Egypt, Morocco, and Tunisia. Larger bars indicate that the corresponding feature contributes more strongly to the detected country-level component. The features include all protest events, fatalities, and issue-specific protest categories related to economic, election-related, food-related, ethnic/communal, and religious protest activity.

A first result is that broad protest activity is the dominant channel at the annual and 104-week horizons in most cases. In Algeria, Morocco, and Tunisia, the all-protest-event feature is the largest contributor to the 52-week and 104-week components; in Egypt, it is also clearly dominant at these horizons. This suggests that the medium-run components identified in the main analysis are not simply artifacts of a narrow thematic protest category. They primarily reflect broad mobilization dynamics. 

At the same time, the figures show meaningful country-level heterogeneity, with some protest issues substantially affecting specific cycles. In Algeria, food-related and election-related protests contribute strongly to the shorter 26-week component, while the 52-week and 104-week components are much more clearly organized around overall protest activity. In Egypt, fatalities and all protest events contribute substantially to the 26-week component, but the annual and 104-week components are again driven mainly by broad protest activity, with fatalities and religious protests also contributing to the 104-week horizon. In Morocco, all protest events dominate all three horizons, but food-related and economic protests contribute visibly at the 26- and 52-week horizons. In Tunisia, the all-protest-event channel is again central, although fatalities play a more important role than in Algeria and Morocco, especially at the 52- and 104-week horizons. 

Our findings here reinforce the interpretation that the detected cycles are mainly broad mobilization cycles rather than cycles specific to one issue domain. However, the issue-specific loadings add substantive information: the same temporal horizon can be associated with different forms of contention across countries. For this reason, the feature-loading results should be read as interpretive evidence. They clarify what type of protest activity gives empirical content to the detected country-level cycles, without being treated as separate tests of cycle existence.

\clearpage

\section{Construction of the Protest Issues Variable}
\label{app:protest_issues}

We construct a categorical protest issues variable by applying a 
keyword-matching lexicon to the free-text event descriptions 
(\texttt{notes}) recorded in the protest dataset. The approach 
assigns each protest event a score for eleven substantive issue 
categories based on the presence of predefined keywords in the 
event narrative.

\subsection*{Issue Categories and Keyword Lexicons}

We define eleven issue categories, each associated with a set of 
theoretically motivated keywords. The categories and their 
corresponding lexicons are as follows:

\begin{itemize}
    \item \textbf{Election}: terms related to electoral politics and 
    democratic processes (e.g., \textit{vote}, \textit{ballot}, 
    \textit{referendum}, \textit{fraud}, \textit{candidate}).
    
    \item \textbf{Economy}: terms capturing macroeconomic conditions 
    and distributional grievances (e.g., \textit{inflation}, 
    \textit{unemployment}, \textit{wages}, \textit{poverty}, 
    \textit{recession}).
    
    \item \textbf{Food}: terms related to food security, agricultural 
    conditions, and subsistence (e.g., \textit{hunger}, 
    \textit{famine}, \textit{drought}, \textit{harvest}, 
    \textit{shortage}).
    
    \item \textbf{Ethnicity}: terms capturing ethnic, racial, and 
    identity-based grievances (e.g., \textit{ethnic}, 
    \textit{minority}, \textit{discrimination}, \textit{tribe}, 
    \textit{ancestry}).
    
    \item \textbf{Religion}: terms related to religious practice, 
    identity, and conflict (e.g., \textit{faith}, \textit{mosque}, 
    \textit{scripture}, \textit{prophet}, \textit{ritual}).
    
    \item \textbf{Education}: terms capturing grievances related to 
    schooling and academic institutions (e.g., \textit{school}, 
    \textit{university}, \textit{curriculum}, \textit{tuition}, 
    \textit{scholarship}).
    
    \item \textbf{Foreign Affairs}: terms related to international 
    relations and cross-border events (e.g., \textit{diplomacy}, 
    \textit{treaty}, \textit{sanction}, \textit{ambassador}).
    
    \item \textbf{Domestic Conflict}: terms denoting internal 
    political violence and instability (e.g., \textit{riot}, 
    \textit{rebellion}, \textit{insurgency}, \textit{militant}, 
    \textit{revolution}).
    
    \item \textbf{Human Rights}: terms related to civil liberties and 
    rights-based claims (e.g., \textit{freedom}, \textit{justice}, 
    \textit{torture}, \textit{refugee}, \textit{dignity}).
    
    \item \textbf{Pro-Government}: terms associated with 
    state-supportive mobilization (e.g., \textit{loyal}, 
    \textit{ruling}, \textit{administration}, \textit{order}).
    
    \item \textbf{Other}: a residual category for events whose 
    narratives do not yield a clear issue classification.
\end{itemize}

\subsection*{Matching Procedure}

For each protest event, we count the number of unique keywords from 
each category's lexicon that appear in the event's text description. 
Matching is performed using whole-word regular expressions 
(\texttt{\textbackslash b} word boundaries) and is 
case-insensitive, ensuring that inflected or capitalized forms are 
captured without spurious substring matches. An event receives a 
score for each issue category equal to the number of distinct 
category keywords present in its description.

To reduce processing time across a large event panel, keyword 
matching is parallelized using R's \texttt{parallel} package. We 
initialize a cluster using all available cores minus one, export the 
lexicon and matching function to each worker, and apply the 
procedure to each event description using \texttt{pblapply}. The 
resulting scores are appended to the dataset as separate 
category-level columns.

\subsection*{Issue Classification}

Each protest event is ultimately assigned to the issue category for 
which it receives the highest keyword score. In the event of a tie, 
we retain the first-ranked category in the ordering above, which 
reflects a theoretical priority ordering from explicitly political 
(electoral) to residual (other) issues. Events for which no keyword 
match is found across any category are assigned to the \textit{Other} 
category by default.

\section{Construction of the Protester Count and Repression Score 
Variables}
\label{app:protesters_repression}

\subsection{Protester Count}
\label{app:protesters}

Protest event datasets frequently record crowd size in unstructured 
text fields that mix numeric figures, ranges, and vernacular 
expressions (e.g., ``a few dozen,'' ``several thousand''). We 
construct a numeric protester count variable from the raw 
\texttt{tags} field through a two-stage procedure: text 
normalization followed by numeric extraction and averaging.

\subsubsection*{Stage 1: Text Normalization}

We first apply a dictionary-based substitution function that 
replaces common text-based quantity expressions with their 
approximate numeric equivalents. The substitution list covers a 
range of vague quantifiers and vernacular expressions, from minimal 
group references (e.g., \textit{handful} $\rightarrow$ 5, 
\textit{a few} $\rightarrow$ 3) to large crowd descriptors 
(e.g., \textit{several thousand} $\rightarrow$ 5{,}000, 
\textit{million} $\rightarrow$ 1{,}000{,}000). Substitutions are 
applied case-insensitively. Expressions that are too vague to 
plausibly anchor to a numeric value --- such as \textit{scores}, 
\textit{numerous}, \textit{many}, or \textit{a large number} --- 
are deliberately excluded from the substitution dictionary and are 
treated as missing.

\subsubsection*{Stage 2: Numeric Extraction and Averaging}

Following normalization, we apply an extraction function that 
identifies all numeric values in the processed text, including 
integers and ranges expressed in the form \textit{X to Y}. For 
range expressions, we extract both endpoints. We then compute the 
mean of all numeric values identified in the field. This averaging 
rule is consequential in two respects: it handles cases where a 
field records both a point estimate and a range, and it provides a 
principled central tendency estimate for range-only entries. 
Commas within large numbers (e.g., ``10,000'') are stripped prior 
to extraction to avoid parsing errors. Events for which no numeric 
value can be extracted after normalization are assigned a missing 
value for this variable.

\subsection{Repression Score}
\label{app:repression}

Measuring repression beyond its most extreme form poses a 
fundamental conceptual and empirical challenge. Degrees of 
repression are theoretically central to the repression-dissent 
puzzle, yet non-lethal forms of state coercion present a 
measurement problem that has no obvious solution: how does one 
construct a quantitative, ordinally meaningful measure that 
distinguishes and ranks the use of tear gas, water cannons, 
detention, and rubber bullets? One of the principal advantages of 
focusing on \emph{deadly} repression in the empirical literature 
is precisely that it sidesteps this difficulty. Lethal repression 
reduces to a count of fatalities inflicted by the state on 
protesters---a figure that is numeric, unambiguous, and 
comparable across events and contexts. Non-lethal repression 
admits no such natural metric, and different operationalization 
choices are likely to yield systematically different results.

Existing approaches have addressed this challenge with varying 
degrees of success. Some proxy for repressive intensity using 
protest \emph{issues}, on the logic that certain types of 
contention attract predictably higher or lower levels of state 
response---for instance, protests against nuclear power in West 
Germany have been used as a benchmark for low-repression 
environments \autocite{opp_repression_1990}. Yet issue-based proxies 
are a poor substitute for direct measurement: they conflate the 
characteristics of the protest with those of the state's 
response, and they cannot travel across contexts where the 
repression-issue relationship differs. Others have simply 
abandoned ordinal or cardinal measurement altogether, treating 
repression as a nominal variable \autocite{khawaja_repression_1993}. 
This avoids the scaling problem but forfeits the ability to 
assess whether the \emph{intensity} of repression shapes 
mobilization dynamics.

We adopt a middle path. Rather than relying on issue-based 
proxies or collapsing repression to a binary, we construct a 
weighted keyword score from event-level text descriptions This approach 
preserves ordinality---distinguishing, for instance, between 
intimidation and physical violence---while remaining grounded in 
the information actually recorded for each event.

We construct an event-level repression score from the free-text 
\texttt{notes} field using a weighted keyword lexicon. The 
procedure assigns each protest event a score reflecting the 
intensity of state repressive action described in its narrative.

\subsubsection*{Keyword Lexicon and Weights}

We define a set of repression-relevant terms, each assigned a 
weight reflecting its severity on an implicit scale of coercive 
intensity. The lexicon is as follows:

\begin{table}[h!]
\centering
\small
\begin{tabular}{lc}
\toprule
\textbf{Keyword} & \textbf{Weight} \\
\midrule
intimidation    & 2 \\
arrest          & 2 \\
force           & 2 \\
detention       & 3 \\
detained        & 3 \\
tear gas        & 3 \\
crackdown       & 3 \\
water cannon    & 3 \\
injured         & 3 \\
violence        & 4 \\
beating         & 4 \\
beaten          & 4 \\
rubber bullets  & 4 \\
\bottomrule
\end{tabular}
\caption{Repression keyword lexicon and severity weights.}
\label{tab:repression_keywords}
\end{table}

Weights range from 2 (low-intensity coercion such as intimidation 
or arrest) to 4 (physical violence against protesters). Lethal 
repression terms --- \textit{shot}, \textit{killed}, 
\textit{dead} --- were considered but ultimately excluded from the 
active lexicon; they are retained in the code as commented-out 
entries, reflecting an analytic choice to separate the repression 
score from fatality counts, which are recorded as a distinct 
variable in the dataset.

\subsubsection*{Scoring Procedure}

For each event, the repression score is computed as the weighted 
sum of keyword occurrences across the \texttt{notes} field. 
Specifically, for each keyword $k$ with weight $w_k$, we count the 
number of times $k$ appears in the event description (case 
insensitive) and multiply by $w_k$. The raw score for event $i$ 
is thus:

\begin{equation}
    S_i = \sum_{k} w_k \cdot c_{ik}
    \label{eq:repression_score}
\end{equation}

\noindent where $c_{ik}$ denotes the count of keyword $k$ in event 
$i$'s description.

\subsubsection*{Normalization}

We normalize the raw score to the unit interval $[0, 1]$ via 
max scaling:

\begin{equation}
    \tilde{S}_i = \frac{S_i}{\max_j S_j}
    \label{eq:normalized_score}
\end{equation}

\noindent This maps the observed score distribution onto $[0,1]$ 
while preserving the relative ordering of events. An alternative 
$z$-score standardization --- subtracting the sample mean and 
dividing by the standard deviation --- was considered but not 
adopted, as the max-scaled score is more interpretable as a 
bounded intensity index. Both approaches are retained in the 
replication code.

\end{document}